\documentclass[12pt,letterpaper]{article}

\usepackage[margin=15pt,font=small,labelfont={bf,sf}]{caption}
\usepackage{epsfig}
\usepackage{amsmath}
\usepackage{amssymb}
\usepackage{amsthm}
\usepackage{mathrsfs}
\usepackage{indentfirst}
\usepackage{xspace}
\usepackage{multirow}
\usepackage{hyperref}
\usepackage{cleveref}
\usepackage[dvipsnames]{xcolor}
\usepackage{braket}
\definecolor{darkred}{rgb}{0.5,0.15,0.15}
\hypersetup{colorlinks=true,urlcolor=darkred,linkcolor=darkred,citecolor=darkred}
\usepackage{verbatim}
\usepackage[letterpaper,margin=1in,headheight=15pt]{geometry}
\usepackage{mathpazo}
\usepackage{microtype}
\usepackage{authblk}
\usepackage{tikz-cd}
\usepackage{silence}
\usepackage[missing=]{gitinfo2}
\usepackage{enumitem}
\usepackage{blkarray}
\usepackage{subcaption}
\usepackage{pdfpages}
\usepackage{booktabs}

\usepackage{CJKutf8}

\usepackage{tikz}
\usepackage{circuitikz}
\usetikzlibrary{calc}   
\usetikzlibrary{topaths}
\usetikzlibrary{decorations}
\usetikzlibrary{decorations.pathmorphing}
\usetikzlibrary{braids}

\tikzset{
branchpoint/.pic={code ={
\draw[very thick, ] (-0.1,-0.1)--(0.1,0.1);
\draw[very thick, ] (-0.1,0.1)--(0.1,-0.1);
}
}
}

\newcommand{\fsl}{\ensuremath{\mathfrak{sl}}}
\newcommand{\Z}{\ensuremath{\mathbb{Z}}}
\newcommand{\R}{\ensuremath{\mathbb{R}}}
\newcommand{\C}{\ensuremath{\mathbb{C}}}

\newcommand{\cQ}{\ensuremath{\mathcal Q}}

\DeclareMathOperator{\rma}{\hat a}
\DeclareMathOperator{\rmq}{\hat q}
\DeclareMathOperator{\rmL}{L}

\newtheorem{lemma}{Lemma}[section]
\newtheorem{proposition}{Proposition}[section]

\newcommand{\Iord}{I^{\mathrm{ord}}}
\theoremstyle{definition}
\newtheorem{remark}{Remark}[section]

\numberwithin{equation}{section}

\title{Liouville Blocks from Spectral Networks Part II:  Penner-type Matrix Models and CFT-abelianisation}
\date{{{\tiny \color{gray} \tt}}} 
\author{
 \begin{minipage}[t]{0.35\textwidth}
    \centering
  Lotte Hollands  \\ 
  \href{mailto:l.hollands@hw.ac.uk}{l.hollands@hw.ac.uk} \\ 
    \end{minipage}
  \hspace{0.5cm}
  \begin{minipage}[t]{0.35\textwidth}
    \centering
  Subrabalan Murugesan  \\ 
  \href{mailto:sm2160@hw.ac.uk}{sm2160@hw.ac.uk} 
  \end{minipage}
}
\affil{ \small Department of Mathematics, Heriot-Watt
  University, and\\ Maxwell Institute for Mathematical Sciences, Edinburgh}

\begin{document}

\maketitle
\vspace{-5mm}
\begin{abstract}
\leftskip=0mm
\rightskip=0mm
This is part II of a series of papers investigating the role of spectral networks in quantum Liouville theory, with an emphasis on networks of Fenchel-Nielsen type. Revisiting the Dotsenko-Fateev free-field formalism and its relation to Penner-type matrix models, we choose the screening-charge contours along the trajectories of a degenerate spectral network. At the Fenchel-Nielsen phase, the three-point correlator reproduces the square root of the DOZZ structure constant, up to momentum-independent factors, and the four-point correlator factorises into three-point functions and the conformal block. As the phase varies, the correlators change across flips by quantum dilogarithms, and at Fock-Goncharov phases they provide candidates for Goncharov-Shen blocks.
 
Since this formalism is defined only on singular coverings, we extend it to smooth spectral coverings, in two descriptions: a common frame, in which the boson is continuous on the covering, and own frames, in which the sheets carry opposite background charges and are glued by the Maulik-Okounkov R-matrix. We introduce Heisenberg-Verlinde operators that quantise the spectral coordinates, analyse the Stokes phenomenon at branch-points, which we solve to all orders at $c=1$, and test the construction numerically. For $c\neq1$, the formalism so far reproduces exact WKB at leading order, while at one loop it misses terms associated with the branch-points; we conjecture that, once completed at the branch-points, it generates all Liouville conformal blocks and defines Goncharov-Shen blocks.

\end{abstract}

\newpage

\vspace*{8mm}
\enlargethispage{-5\baselineskip}
\tableofcontents

\newpage

\section{Introduction}

Liouville CFT has played a central role in two-dimensional quantum field theory for several decades. Beginning with the seminal papers \cite{Dorn:1994xn, Zamolodchikov:1995aa}, which proposed exact expressions for its three-point structure constants, Liouville theory emerged as a rare example of an interacting CFT solvable by analytic bootstrap methods \cite{Teschner:1995yf, Teschner:2001rv}. Subsequent developments connected Liouville theory to geometry and topology, most notably through its relation to the quantisation of Teichm\"uller space \cite{Teschner:1995dt, Chekhov:1999tn}, placing it at the intersection of conformal field theory, low-dimensional geometry, and quantum topology. More recently, Liouville theory has been given a rigorous mathematical foundation through probabilistic methods, culminating in a proof of the DOZZ three-point function \cite{kupiainen2019integrabilityliouvilletheoryproof}.

Toda CFTs arise as higher-rank extensions of Liouville theory, in which the single exponential interaction is replaced by a set of interacting fields organised by a Lie algebra. Their properties have been explored using tools such as the higher-rank conformal bootstrap \cite{Fateev:2007ab}, the quantisation of moduli spaces of flat $G$-connections \cite{fock2006moduli}, and the AGT correspondence relating four-dimensional $\mathcal{N}=2$ QFTs to two-dimensional CFTs~\cite{Alday:2009aq, Wyllard:2009hg} (reviewed for instance in \cite{LeFloch:2020uop}). Despite substantial progress, several foundational questions remain open. In particular, a universally accepted closed-form expression for three-point functions of arbitrary primary fields is still lacking (but see \cite{Huang:2011qx,Aganagic:2014oia,Mitev:2017jqj,Coman:2017qgv, Fucito:2023txg} for various very promising approaches). 

In the meantime, the notion of a spectral network was introduced in the influential works \cite{Gaiotto:2009hg, Gaiotto:2012rg}. Aside from being a powerful tool to enumerate the various types of BPS states in four-dimensional $\mathcal{N}=2$ theories \cite{Gaiotto:2010be, Gaiotto:2011tf, Hollands:2016kgm, Hao:2019ryd}, spectral networks were soon found to be essential for understanding coordinate systems and quantisation in higher Teichm\"uller theory \cite{Gaiotto:2012db, Hollands:2013qza}. See for instance \cite{Kineider:2024ttx} for a thorough and pedagogical review. In particular, $\mathcal{W}$-abelianisation provides a systematic method to construct systems of Darboux coordinates on moduli spaces of flat connections, which are known as spectral coordinates \cite{Gaiotto:2012rg, Hollands:2013qza}. One of the main advantages of spectral coordinates is their good WKB properties. This is made precise by the relation of $\mathcal{W}$-abelianisation to the exact WKB analysis \cite{Hollands:2019wbr}. In particular, this leads to a practical approach of computing the generating function of oper connections \cite{Hollands:2017ahy, Hollands:2021itj}, even for higher rank theories \cite{Hollands:2019wbr}. Through the NS-NRS proposals~\cite{Nekrasov:2009rc, Nekrasov:2011bc}, this generating function is related to the semi-classical limit of Toda conformal blocks.

One of the motivations behind this paper is to lift the above relation between spectral networks and Toda conformal blocks to the quantum level, with the ultimate goal of computing Toda three-point functions with arbitrary insertions. For this, we take inspiration from the free-field approach to Toda CFTs \cite{Dotsenko:1984ad, Dotsenko:1984nm}, since its screening contours resemble quantised spectral network trajectories. The relation of the free-field formalism to the theory of matrix models~\cite{Dijkgraaf:2009pc} prompted us to consider free-field correlators with insertions of screening charges along the spectral network trajectories. A similar, but novel, strategy that we refer to as CFT-nonabelianisation was developed in \cite{Hao:2024vlg} for Liouville theory at $c=1$. In contrast to the standard approach of considering a singular spectral curve in the large-$N$ limit, CFT-nonabelianisation sets out with a spectral network on a smooth spectral curve. In this paper, we compare both approaches, before arguing that the framework of \cite{Hao:2024vlg} is ultimately the right one, and we initiate its extension to the case $c \neq 1$, for Liouville theory; the extension to Toda theories is deferred to a follow-up paper.

$\mathcal{W}$-abelianisation generates various types of spectral coordinates, including the celebrated Fock-Goncharov cluster coordinates \cite{fock2006moduli, Gaiotto:2012db}, but it is well-known that Fenchel-Nielsen type spectral coordinates play an elevated role in the context of Toda CFTs. In particular, only when expressed in terms of complexified Fenchel-Nielsen coordinates, the generating function of oper connections reproduces the Yang-Yang function \cite{Nekrasov:2011bc}. Yet, it was found more recently that the perspective of cluster coordinates provides a more complete and unifying picture. Indeed, the generating function of oper connections in terms of cluster coordinates defines a non-perturbative completion (in the sense of \cite{Alim:2021mhp}) of the Yang-Yang function. From the perspective of the four-dimensional $\mathcal{N}=2$ theory, the Yang-Yang function computes the four-dimensional instanton partition function in the Nekrasov-Shatashvili limit \cite{Nekrasov:2009rc}; in addition, the non-perturbative Yang-Yang function encodes the complete four-dimensional BPS particle spectrum \cite{Hollands:2021itj, Grassi:2021wpw}. At present, however, the role of generic cluster coordinates in Toda CFTs is not very well-understood (see \cite{goncharov2019quantum} for some progress in this direction). This paper also attempts to (partially) remedy this.

The main results in part II are as follows:
\begin{itemize}

\item We explain in \S\ref{sec:MM} that it is natural to consider spectral network trajectories as screening charge contours in the traditional free-field formalism, and argue that free-field correlators with Fenchel-Nielsen type contours behave like correlators with closed contours: their screening charges are intertwiners of the Virasoro algebra, so that the blocks factorise through the Virasoro modules of the internal channels. Open contours that end on punctures preserve the conformal Ward identities, but their screening charges are not intertwiners there.

\item In \S\ref{sec:quantum-charts}, we explain how spectral networks enter the quantisation of the moduli space of flat connections $\mathcal M_\text{flat}(C)$. Semi-classically, the generating function of the oper Lagrangian is a flat section of the dilogarithm line bundle, and changes by a dilogarithm across a flip. Upon quantisation, conformal blocks in the chart of a spectral network are wavefunctions on which the quantised spectral coordinates act as a quantum torus, and a flip acts by a quantum dilogarithm. The prequantum line bundle only exists globally on $\mathcal M_\text{flat}(C)$ at $c=1$, where the quantum torus is commutative; there, the picture reproduces the line bundle of eigenblocks of \cite{Hao:2024vlg}, whose Zak transform gives the isomonodromic $\tau$-function (the Kyiv formula \cite{Gamayun:2012ma,Iorgov:2014vla}).

\item In \S\ref{sec:FFexamples}, we explicitly compute traditional free-field correlators in Liouville theory with respect to Fenchel-Nielsen type contours. On the three-punctured sphere, the geometric mean of the correlators at the two phases adjacent to the Fenchel-Nielsen phase reproduces the square-root of the DOZZ structure constant, up to momentum-independent factors of the one-loop contribution, which are not determined by the degenerate networks and have to be supplied by hand (\cref{rem:ordered-vs-analytic}). On the four-punctured sphere, the correlator factorises into two such three-point functions and the Liouville conformal block, to all orders in the complex structure parameter (\cref{sec:app-4pt}).

\item A benefit of the matrix-model description is that the phase of the spectral network, and with it the screening contours, can be varied continuously. In \S\ref{sec:flips}, we show that the free-field correlators capture wall-crossing across the flips of degenerate spectral networks on the four-punctured sphere, at integer numbers of screening charges. At the first flip, the matrix model integrals obey a $q^2$-binomial identity, with $q=e^{-\pi i b^2}$ the quantum-torus parameter of \S\ref{sec:HV-operators}, whose generating function is a compact quantum dilogarithm; we derive it for one and two screening charges. At later flips, the same structure holds with the quantised spectral coordinate of the corresponding saddle connection, which we verify numerically for the first five flips. This is what is expected from the interpretation of spectral networks as charts on a quantisation of $\mathcal M_\text{flat}$ (\S\ref{sec:quantum-charts}).

\item In \S\ref{sec:CFT-ab}, we initiate a more conceptual approach for free-field realisations. We propose an extension of the formalism introduced in~\cite{Hao:2024vlg} for $c=1$ to arbitrary central charge, which we call the CFT-abelianisation map. We find two descriptions, related by a change of variables, on a smooth covering $\Sigma \to C$ (\S\ref{subsec:globalFF}). In the \emph{common frame}, both sheets carry the same free-field realisation of the Virasoro algebra, the boson on $\Sigma$ has a continuous derivative, and the background charge enters through Jacobian factors of the flat metric $|\lambda|^2$. In the \emph{own frames}, the two sheets carry background charges $\pm Q$, and the abelianisation of the Virasoro stress-energy tensor and the Virasoro primaries is well-defined in the presence of branch-cut defects $\mathbf B_\mathcal R$ supporting the Maulik-Okounkov R-matrix \cite{maulik2012quantum}.

\item In \S\ref{sec:relation-abelianisations} we find that, for quantities in the Virasoro sector such as conformal blocks, the branch-cut defects $\mathbf B_\mathcal R$ can be replaced, in the presence of generic primary insertions, with more basic sheet-swapping defects $\mathbf B_\sigma$, which reproduce the traditional free-field formalism on singular coverings. Heisenberg observables, as well as degenerate insertions, are not invariant under this replacement.

\item In \S\ref{subsubsec:degenerate-abelianisation} and \S\ref{sec:HV-operators}, we apply the CFT-abelianisation map to degenerate vertex operators and make contact with the $q$-nonabelianisation map defined in~\cite{Neitzke:2020jik} and further developed in Part I \cite[\S4]{HollandsMurugesanI}. In particular,   
we introduce the $c\ne 1$ generalisation of the Heisenberg-Verlinde operators $X_\gamma$ in~\cite{Hao:2024vlg}, show that they reproduce the Fenchel-Nielsen coordinates and quantise the spectral coordinates $\mathcal X_\gamma$.

\item In \S\ref{subsubsec:abelianisation-spectral-networks}, we abelianise the screening charges, and in \S\ref{sec:branch-points} we analyse them at a simple branch-point. In a local model, we show that a screening charge along each of the three trajectories reproduces the Stokes phenomenon of the Airy equation at leading order in the exact WKB expansion, and that all trajectories carry the same screening current. The screening charges enter through a path-ordered exponential along the trajectories, for which the Stokes multipliers are exactly linear in the normalisation of the screening charges. At $c=1$, we solve the local model to all orders: the screening charges then also act as an exactly marginal deformation at the branch-point, which moves its twist field to the vacuum, with the same normalisation that makes the monodromy trivial. For real $b$, as in our numerical tests, and more generally for $\beta = -b^2 < \frac13$, they decouple from the branch-point, and the construction reproduces the exact WKB analysis at leading order only.

\item In \S\ref{subsec:CFT-nonab}, we conjecture the existence of a CFT-nonabelianisation map for Virasoro conformal blocks. We argue that the resulting correlators can be interpreted as non-perturbative partition functions, in the sense of \cite{Alim:2021mhp}, and that they compute Liouville conformal blocks (i.e.~Nekrasov partition functions) for Fenchel-Nielsen type spectral networks, while providing a definition for Goncharov-Shen blocks \cite{goncharov2019quantum} for Fock-Goncharov type spectral networks. We support these conjectures with numerical tests on the three- and four-punctured spheres. At leading order, the equivariant Heisenberg blocks reproduce the classical Virasoro blocks. We also compute the one-loop term of the Virasoro blocks exactly, and find that it is given by the genus-one free energies of the spectral curve. The equivariant Heisenberg blocks only contain the self-energies of the punctures, and do not reproduce this term, whose $Q^2$ part-has its sources at the branch-points.

\end{itemize}

\subsection{Outline}

The ambition of this paper is to construct Liouville conformal blocks from just the data of a spectral network. The initial perspective that we take in \cref{sec:freefieldformalism} to achieve this is that of the free-field formalism (developed in \cite{Dotsenko:1984nm, Dotsenko:1984ad}). In this formalism, Liouville theory is described in terms of a free boson field supplemented by non-local interaction terms, called screening charges, that are specified by a set of contours on the surface $C$. We introduce the free-field formalism and screening charges in section~\ref{sec:freefieldbasics}. 

Through known relations between the free-field formalism and Penner-type matrix models (see for instance \cite{Dijkgraaf:2009pc}), reviewed in section~\ref{sec:MM}, we find that screening-charge contours of the free-field formalism are closely related to the trajectories of a degenerate spectral network. In particular, we argue that the correspondence between Penner-type matrix models and Liouville conformal blocks can only work if the screening-charge contours are chosen with respect to a degenerate spectral network of Fenchel-Nielsen type. 

In section \ref{sec:FFexamples}, we compute examples of such free-field correlators on the 3- and 4-punctured spheres, and show that they indeed reproduce Liouville conformal blocks. In particular, we reproduce the square-root of the Liouville 3-point function at the Fenchel-Nielsen phase\footnote{More precisely, this expression is computed as the geometric mean of matrix model correlators at adjacent phases, and as an analytic continuation from $\Re(ib)>0$ to $\Re(b)>0$. } (see \cref{eq:ZMM-3pt-FN})
\begin{align}
\begin{aligned}
&Z_\text{FN}^{\beta-\text{mat}}(\alpha_0,\alpha_1,\alpha_\infty)
= \\
& \sqrt{ \frac{ \left( - \gamma(b^2) \, b^{2-2 b^2} \right)^{(Q-\alpha_0-\alpha_1-\alpha_\infty)/b }  \Upsilon_b \left( 2 \alpha_0 \right) \Upsilon_b \left( 2 \alpha_1 \right) \Upsilon_b \left( 2 \alpha_\infty \right) \Upsilon'_b \left( 0 \right) }{\Upsilon_b \left(-\alpha_0+ \alpha_1 + \alpha_\infty \right)\Upsilon_b \left( \alpha_0 - \alpha_1 + \alpha_\infty \right)\Upsilon_b \left( \alpha_0+ \alpha_1 - \alpha_\infty \right) \Upsilon_b \left( \alpha_0+ \alpha_1 + \alpha_\infty - Q \right)  }}.
\end{aligned}
\end{align}
We emphasise that, from the spectral network perspective, it is manifest that free-field correlators on arbitrary surfaces $C$, defined with respect to degenerate Fenchel-Nielsen networks, can be constructed by gluing 3-punctured spheres. We exemplify this for the 4-punctured sphere in  \cref{sec:FF4ptfunction}. There, the free-field correlator factorises into two three-point functions and the conformal block to all orders in $t$; the argument is standard for Coulomb-gas integrals with closed contours and since FN-type contours satisfy the Ward identities for conformal blocks (\S\ref{subsubsec:Ward-open-contours}), the standard argument for Coulomb-gas integrals with closed contours applies.

Furthermore, we interpret matrix-model correlators computed at Fock-Goncharov phases as Goncharov-Shen blocks \cite{goncharov2019quantum}. An example is the correlator (see \cref{eq:3-FG-block1})
\begin{align}
\begin{aligned}
 & Z^{\beta-\text{mat}}_{\text{FG}}(\alpha_0,\alpha_1,\alpha_\infty) \sim\\
& 
 \frac{\Gamma_b \left( - \alpha_0+ \alpha_1+\alpha_\infty  \right) \Gamma_b \left(   \alpha_0 -\alpha_1+\alpha_\infty \right) \Gamma_b \left( Q - \alpha_0 - \alpha_1 +\alpha_\infty \right) \Gamma_b \left(  \alpha_0 + \alpha_1 +\alpha_\infty - Q \right) }{\Gamma_b \left( Q - 2\alpha_0 \right) \Gamma_b \left( Q - 2\alpha_1 \right)\Gamma_b \left( 2 \alpha_\infty \right) } 
\end{aligned}
\end{align}
on the 3-punctured sphere. 

As the phase of the spectral network varies, these correlators jump at the flips of the network. In section~\ref{sec:quantum-charts}, we explain that, from the viewpoint of the quantisation of the moduli space of flat connections, spectral networks provide local charts, and flips act on conformal blocks by quantum dilogarithms; at $c=1$, this reproduces the line bundle of eigenblocks of \cite{Hao:2024vlg}. In section~\ref{sec:flips}, we test this prediction for the free-field correlators, at integer numbers of screening charges, across the flips of the degenerate networks on the four-punctured sphere, where the matrix model integrals obey identities whose generating function is a compact quantum dilogarithm.

However, the previous conclusions have two limitations. First, they require input beyond the matrix model: the momentum-independent factors of the one-loop contribution are not determined by the degenerate networks (see \S\ref{sec:gaussian+flip} and \cref{rem:ordered-vs-analytic}). Second, the standard free-field formalism is defined only with respect to singular spectral curves, so that it captures the flips of degenerate networks, but not wall-crossing for generic networks on smooth coverings.
For a more conceptual understanding, we turn to a novel approach in \cref{sec:CFT-ab} that is inspired by the new construction of $c=1$ conformal blocks proposed in \cite{Hao:2024vlg}. We refer to this novel approach as the \emph{CFT-abelianisation} map, and stress that it is defined even with respect to smooth coverings $\Sigma \to C$. 

Suppose we are given a trivialisation of a smooth double covering $\pi: \Sigma \to C$ (even though the final theory will not depend on the exact details of this trivialisation). Then, we define an $SL(2,\C)$-equivariant free boson theory on $\Sigma$ through the action (see \cref{eq:free-boson-action-cover})
\begin{equation}
    S[\widetilde \varphi] = \frac 1 {8\pi} \int_\Sigma d^2 \widetilde z\, \sqrt{\widehat{g}} \left(\widehat{g}^{\mu \nu}\,\partial_\mu \widetilde \varphi \,\partial_\nu \widetilde \varphi + Q(\widetilde z)\, \widehat{R}\, \widetilde\varphi \right), 
\end{equation}
with a sheet-dependent background charge
\begin{equation}
    Q(\widetilde z) = \begin{cases}
        + \,Q & \text{ on sheet } 1, \\
        - \,Q & \text{ on sheet } 2.
    \end{cases}
\end{equation}
We argue in~\cref{subsec:globalFF} that the resulting field theory is well-defined if we insert the Maulik-Okounkov R-matrix $\mathcal R_{1,2}$~\cite{maulik2012quantum} along lifts to $\Sigma$ of the branch-cuts of the trivialisation. We refer to these insertions on $\Sigma$ as branch-cut defects $\mathbf B_\mathcal R$. Equivalently, the theory can be formulated without a trivialisation in the \emph{common frame}, in which both sheets carry the same background charge and the boson on $\Sigma$ has a continuous derivative; its even part is then fixed by its odd part, and the background charge enters through Jacobian factors of the flat metric $|\lambda|^2$ (see \cref{eq:jacobian-factor}). 

If $\Sigma = \Sigma^\text{sing} \to C$ is a singular double covering, this construction is equivalent to lifting the standard free-field formalism to the cover. For non-singular coverings, this describes a global free-field realisation of the Virasoro algebra.

The Maulik-Okounkov R-matrix intertwines the two free-field realisations $\mathbf{Vir}^{(1,2)}$ of the Virasoro algebra with background charge $\pm Q$, respectively.  Locally, on each sheet of $\Sigma$, the free boson stress-energy tensor (see~\cref{eq:abelianisation-stress-energy-sheet}) 
\begin{equation}
    T_\textrm{Vir}^\text{ab}(z^{(i)}) = -:\!\partial \widetilde \varphi (z^{(i)}) \partial \widetilde \varphi (z^{(i)})\!: + \; Q(z^{(i)})\, \partial^2 \widetilde \varphi(z^{(i)})
\end{equation}
generates the free-field representation $\mathbf{Vir}^{(i)}$. We work out the abelianisation of a generic Liouville vertex operator $V_{\Delta_\alpha}(z)$ on $C$ to $\Sigma$ to be the pair of Heisenberg vertex operators (see \cref{eq:abelianisation-primary-sheet})
\begin{equation}
    V_{\Delta_\alpha}(z) \rightsquigarrow V^\text{ab}_{\alpha}(z) = e^{\alpha \widetilde \varphi} (z^{(1)}) \otimes e^{(\alpha - Q) \widetilde \varphi} (z^{(2)}),
\end{equation}
whereas the abelianisation of the degenerate Liouville vertex operator $V_{2,1}(z)$ is (see \cref{eq:abelianisation-degenerate-S5})
\begin{equation}
    V_{2,1}(z) \rightsquigarrow V^\text{ab}_{2,1}(z) =  e^{-b \widetilde \varphi} (z^{(1)}) \oplus e^{b\widetilde \varphi} (z^{(2)}).
\end{equation}
In the common frame, the former is the odd pair $V_\alpha^{\text{ab},\mathrm c}(z) = e^{2p\,\widetilde\varphi^{\mathrm c}}(z^{(1)})$ of momentum $p = \alpha - \frac Q2$, and the two summands of the latter are the two lifts of the single operator $e^{-b\Phi}$ on $\Sigma$, which are exchanged by analytic continuation around a branch-point (see eqs.~\eqref{eq:abelianisation-primary-common} and~\eqref{eq:abelianisation-degenerate-common}).

After clarifying the relation with the $c=1$ formalism from \cite{Hao:2024vlg}, we find that the above prescription of the CFT abelianisation map is consistent with the $q$-nonabelianisation map worked out in \cite{HollandsMurugesanI}.

This readies us to define the CFT-nonabelianisation map for a general central charge $c$ in section~\ref{subsec:CFT-nonab}. Through the global free-field formalism, we define the space of $SL(2,\C)$-equivariant Heisenberg blocks on the cover $\Sigma$, in the common frame, spanned by (see eq.~\eqref{eq:eq-basis-heis-blocks})
\begin{equation}
    \mathcal F^\text{Heis}_{\vec\alpha}\Big(\prod_{k=1}^n V^{\text{ab},\mathrm c}_{\alpha_k}(z_k)\Big),
\end{equation}
or, equivalently for the Virasoro correlators, by the corresponding correlators of the own-frame pairs~\eqref{eq:abelianisation-primary-sheet} in the presence of the defects $\mathbf B_\mathcal R$.
We note that this resolves another limitation of the standard free-field formalism: there is no longer a restriction on the external momenta $\alpha_k$ or the internal momenta $\vec \alpha$. 

We fix a spectral network $\mathcal{W}$ and insert screening charges, in a given trivialisation of $\Sigma$ (see eqns.~\eqref{eq:screening-12-ab} and \eqref{eq:screening-21-ab}),
\begin{equation}
    \begin{aligned}
         \mathcal Q_{12} &:= \int_{ w_{12}} \widetilde S_+^\text{ab}(z)\, dz \quad \text{ and } \quad \mathcal Q_{21} := \int_{ w_{21}} \widetilde S_-^\text{ab}(z)\, dz
    \end{aligned}
\end{equation}
along the lifts of its critical trajectories, through a path-ordered exponential along each trajectory (see \cref{eq:EW-def}). (In the common frame, every trajectory carries the same current $e^{2b\Phi}$ on its canonical lift, see \cref{eq:screening-common}.)  We argue that the resulting Heisenberg blocks on $\Sigma$ reproduce Liouville conformal blocks on $C$ when $\mathcal{W}$ is of Fenchel-Nielsen type and Goncharov-Shen blocks when $\mathcal{W}$ is of Fock-Goncharov type (see \cref{subsec:CFT-nonab}).

Unfortunately, it is much harder to find analytic expressions for free-field correlators in this formalism. We therefore support our proposal with analytic arguments and numerical tests. Most importantly, we show that the action of the Heisenberg-Verlinde operators (see \cref{eq:HV-operator-common}),
\begin{equation}
    X_\gamma = \exp \bigg(-b \oint_\gamma \partial\Phi \bigg),
\end{equation}
on equivariant Heisenberg blocks reproduces the Fenchel-Nielsen coordinates and quantises the spectral coordinates $\mathcal X_\gamma$ (see~\cref{eq:HV-eval,eq:HV-commutator}).  At a simple branch-point, a screening charge along each of the three trajectories reproduces the Stokes phenomenon of the Airy equation at leading order in the exact WKB expansion; at $c=1$, the screening charges moreover resolve the branch-point to all orders (see \S\ref{sec:branch-points}). Numerically, we show on the four-punctured sphere that the abelianised degenerate correlator satisfies the BPZ equation, and on the three-punctured sphere that the construction reproduces the Goncharov-Shen block at large momenta, including its shift relations (see \S\ref{subsubsec:liouville-blocks} and \S\ref{subsubsec:GS-blocks}).

\subsection{Outlook}

We conclude by outlining several open problems and directions for future research:

\begin{itemize}

\item The CFT-nonabelianisation formalism proposed in \S\ref{subsec:CFT-nonab} requires significant further development. Most importantly, it should be verified that the proposed Heisenberg conformal blocks on $\Sigma$ with respect to Fenchel-Nielsen type spectral networks indeed compute Liouville conformal blocks on $C$, beginning with the screened block on the four-punctured sphere and then beyond genus zero. The main missing ingredient is a description of the branch-points beyond leading order in the exact WKB expansion, where the free-field construction does not yet reproduce the Airy asymptotics for $c\neq1$ (\S\ref{sec:branch-points}). At $c=1$, the screening charges themselves resolve the branch-points to all orders (\S\ref{subsubsec:c1}); for $c\neq1$, an additional ingredient at the branch-points is needed, which should move their state in the twisted sector to the vacuum, while the correction to the Stokes jumps, which is determined by the local exponents at the crossing points, has to be accounted for separately. A related ingredient is the quantum treatment of the even part of the common frame, whose fluctuations we have neglected; its classical treatment fails precisely at the branch-points. At one loop, \cref{eq:oneloop-missing} states precisely what these ingredients must supply: its $Q^2$-part has its sources at the branch-points, while the term $-\frac12\log\frac{da}{du}$ is global, as is the correlator of the twist fields at $c=1$. 

\item Further open points concern the formalism itself. It should reproduce the wall-crossing across the flips of \S\ref{sec:flips} at continuous momenta, beyond degenerate networks, where we expect the compact quantum dilogarithm of the matrix model to be replaced by the non-compact one. Other open points are a description of the screening currents that interpolates between the own frames and the common frame (\S\ref{subsubsec:abelianisation-spectral-networks}), a direct verification that the branch-cut defects $\mathbf B_\mathcal R$ make the theory independent of the trivialisation, and a derivation of the $q$-nonabelianisation map \cite{Neitzke:2020jik, HollandsMurugesanI} from the CFT-nonabelianisation formalism.

\item In \S\ref{sec:quantum-charts}, the identification of conformal blocks with the quantisation of the oper Lagrangian is natural, but beyond leading order in $\beta$ it is not derived: a precise quantum version of the NRS proposal, in which the conformal block is characterised as an intertwiner between two polarisations, is yet to be formulated. Moreover, the prequantum line bundle only exists globally on $\mathcal M_\text{flat}(C)$ at $c=1$. At rational $\beta = p/k$, the quantum torus has a large centre, and one expects the conformal blocks to form a vector bundle of finite rank over $\mathcal M_\text{flat}(C)$. This would be interesting to investigate in detail.

\item The CFT-abelianisation map might be considered as a generalisation to arbitrary surfaces $\Sigma$ of the M2-M5 brane setup in the twisted M-theory perspective of \cite{Gaiotto:2020dsq,Haouzi:2024qyo}. It would be exciting to make this connection more precise.

\item Unitarity in Liouville theory requires $b>0$ and thus $\beta<0$. The matrix models of \cref{sec:freefieldformalism} are instead analysed at $\beta>0$, where the integrals over many screening charges converge and the Lefschetz thimbles are well-defined (\cref{remark:unitarity}), and the Liouville quantities are obtained by analytic continuation; the numerical tests of the flips in \S\ref{sec:flips} are at $\beta>0$ as well. In the global free-field formalism of \cref{sec:CFT-ab}, the incompatibility of the conditions for screening charges to end on punctures in the own frames is an artefact of the trivialisation; in the common frame, each trajectory is subject to a single condition, which can be met for real $b$ (\S\ref{subsubsec:abelianisation-spectral-networks}). Our numerical tests of this formalism are at leading order in the exact WKB expansion, where the results do not depend on $b$ at fixed masses, and we have confirmed them for real, imaginary and complex $b$. The distinction between the two regimes only enters beyond leading order: collisions of screening charges are integrable for fewer than $1/|\beta|$ charges when $\beta<0$, and the screening charges decouple from the branch-points for $\beta<\frac13$, act on the state there for $\frac13\le\beta<1$, are marginal at $\beta=1$ ($c=1$), and diverge there for $\beta>1$ (\S\ref{sec:branch-points}). It is desirable to analyse the construction beyond leading order in both regimes.

\item We would like to generalise all results in this paper to higher rank. One of the original motivations of this project was to find the relation between the higher rank Fenchel-Nielsen coordinates introduced from a spectral network perspective by the first author and Neitzke in \cite{Hollands:2019wbr}, and from a CFT free-field perspective by Coman, Pomoni and Teschner in \cite{Coman:2017qgv}. The latter article prompted us to study the free-field formalism and its relation to $\mathcal{W}$-abelianisation. Our current perspective is that the two systems of coordinates are not related in a simple way, but that it is possible to find a quantisation of the higher Fenchel-Nielsen coordinates of \cite{Hollands:2019wbr} through the free-field formalism.

The free-field formalism, as well as its description in terms of $\beta$-deformed matrix models, has a well-known generalisation to higher rank \cite{Kharchev:1992iv, Kostov:1999xi}. We conjecture that Toda conformal blocks can be computed as $W_K$ free-field correlators in the large $N$ limit, whose contour system is chosen to align with a suitable degenerate network of higher Fenchel-Nielsen type. For the $T_3$ theory we should choose the (massive) circular Fenchel-Nielsen network of \cite{Hollands:2016kgm} in the degenerate limit in which branch-points of the same kind come together. Note that the degenerate limit is the opposite of the massless limit, and that the differentials $(\phi_2, \phi_3)$ lose their dependence on the Coulomb parameter $u$ in this limit. Even better would be to construct these Toda conformal blocks through the global free-field formalism generalised for $W_K$-algebras, which we will discuss in a follow-up paper. At the free-fermion points $c=K-1$, a nonabelianisation map for $W_K$-algebra conformal blocks has recently been proposed in \cite{Hao:2026ogf}, in which the network operator is weighted by the soliton degeneracies of the spectral network, and branch-points of type $(123)$ acquire the dimension $-\frac19$ that cancels their twist fields. The local analysis of \S\ref{sec:branch-points} suggests that $c=K-1$ are precisely the points at which such a construction is exact: away from them, and in particular for real $b$, the screening charges decouple from the branch-points, and the Stokes jumps receive local corrections at the crossing points, which vanish at $c=K-1$, as $\frac38\,b^2(1+b^2)$ does for $K=2$. The higher-rank analogues of the flips of \S\ref{sec:flips} and of the quantum charts of \S\ref{sec:quantum-charts} should then be tested in the same way.

\end{itemize}

\subsection*{Acknowledgements}

First of all, we would like to thank the \href{https://sites.google.com/view/griftseminar} {GRIFT seminar} for creating an inspiring and supportive research environment. We thank Ioana Coman for introducing us to the Coulomb gas formalism and collaborating with us in an early stage of this project. We thank Andy Neitzke for multiple beneficial discussions and, in particular, for suggesting to look into the Maulik-Okounkov R-matrix. We thank Misha Bernstein for introducing us to free-field representations more generally. Many other enlightening discussions were had with Murad Alim, Jennifer Brown, Nitin Chidambaram, Tudor Dimofte, Veronica Fantini, David Jordan, Jasper Kager, Pietro Longhi, Fabrizio del Monte, Sasha Shapiro, Joerg Teschner, Campbell Wheeler, Yegor Zenkevich, amongst others. Specifically, we thank Nitin Chidambaram, David Jordan, Andy Neitzke and Joerg Teschner for their comments on a previous draft. Furthermore, we thank the organisers of the CAMP in the Lakes workshop, the organisers of the MFO Mini-Workshop on Resurgence, Difference Equations and Quantum Modularity, and the organisers of the Chiralisation and QFT workshop, at each of which parts of this work were presented.

\section{Liouville blocks from Penner-type matrix models} \label{sec:freefieldformalism}

We start in \S\ref{sec:freefieldbasics} with introducing the free-field formalism, while emphasising the role of the screening charges. In \S\ref{sec:MM} we phrase free-field conformal blocks, with one type of screening charges, as Penner-type matrix model integrals. We interpret the matrix model as a generalised Landau-Ginzburg model and identify the spectral cover $\Sigma$ using the matrix model potential $W^\text{mat}$. The spectral cover is singular at finite rank $N$ of the matrix model, and smoothens out in the large $N$ limit. 

Penner-type matrix models have long been known to be related to Liouville conformal blocks. In particular, interest in the free-field description of Liouville theory \cite{Dotsenko:1984nm,Dotsenko:1984ad} and its relation to $\beta$-deformed matrix models and the AGT conjecture \cite{Alday:2009aq}, was revived with the appearance of the Dijkgraaf-Vafa paper \cite{Dijkgraaf:2009pc}. Many aspects of the correspondence were fleshed out in subsequent years, culminating in proofs of certain cases \cite{Mironov:2010pi,Alba_2011, Aganagic:2014oia}. 
Even so, with the exception of the follow-up paper~\cite{Cheng:2010yw} with Cheng, the role of the contour system seems largely unexplored. In \S\ref{sec:FFexamples} we argue that the correspondence between Penner-type matrix models and Liouville conformal blocks only works if the contours are chosen with respect to a degenerate network of Fenchel-Nielsen type.

\subsection{Basics of the traditional free-field formalism}\label{sec:freefieldbasics}

We start this section with a brief intro to the original free-field representation~(as introduced in \cite{Dotsenko:1984nm,Dotsenko:1984ad} and reviewed in for instance \cite[chapter 8]{DiFrancesco:1997nk} and \cite[section 3]{Teschner:2001rv}).\footnote{See also \cite[Introduction]{Kapec:2020xaj} for a historic overview.} For simplicity, we start with assuming that $C=\mathbb{P}^1$ is a genus zero Riemann surface. We extend the discussion later in this section to general Riemann surfaces through the gluing procedure.

\subsubsection{Free field algebra}

A (Euclidean) free boson theory on $C$ is defined by the action
\begin{equation}
    S = \frac 1 {4\pi} \int_C d^2 z\, \sqrt{\widehat{g}} \left(\widehat{g}^{\mu \nu}\partial_\mu \varphi \partial_\nu \varphi + Q \widehat{R} \varphi \right). \label{eq:free-boson-action-C}
\end{equation}
As before, $\hat{g}$ is a constant-curvature background metric on $C$ and $Q = b + 1/b$ is the background charge. To discuss (holomorphic) conformal blocks, we restrict ourselves to  the chiral sector of this theory.
In the absence of any interaction terms, the free boson theory admits a straightforward quantisation. In the quantum theory, the bosonic field $\varphi$ has a chiral mode expansion 
\begin{equation}\label{eqn:Liouville-boson-mode}
    \varphi(z) = \rmq - i \rma_0 \log z + \sum_{n\in \Z^\times} \frac i n \rma_n z^{-n},
\end{equation}
in terms of operators $\{\rmq, \rma_n \}_{n \in \Z}$ that obey the (extended) Heisenberg commutation relations
\begin{equation}
    [\rma_n, \rma_m] = \frac{n}{2} \delta_{m+n}, \quad [\rma_m, \rmq] = - \frac{i}{2} \delta_{m,0}. \label{eq:liouville-boson-commutation}
\end{equation}

We define the vacuum $|0\rangle$ as the state annihilated by all non-negative modes $\rma_n$, with $n\ge 0$, whereas the Fock space 
\begin{align}
F_0 \cong \mathbb{C}[\rma_{-1}, \rma_{-2}, \ldots]
\end{align}
is the vector space generated by acting with any negative modes $\rma_{-n}$, with $n>0$, on the vacuum. The Heisenberg current is defined as the field
\begin{align}\label{eq:J-modes}
 J(z) :=  \, \partial_z \varphi(z) = -i \sum_{n \in \mathbb{Z}} \rma_n z^{-n-1},
\end{align}
and the commutation relations for the bosonic modes are equivalent to its OPE 
\begin{equation}
    J(z) J(w) \sim \frac{-1}{2(z-w)^2}. \label{eq:free-boson-ope}
\end{equation}
Altogether, this algebra forms the \emph{Heisenberg vertex algebra}. 

The (holomorphic) stress-energy tensor $T(z)$ of the free boson theory, with background charge $Q$, can be expressed in terms of the Heisenberg current as
\begin{equation}
    T(z)  = \sum_{n \in \Z} \rmL_n z^{-n-2} = - :J(z)^2: +\, Q \, \partial_z J (z). \label{eq:energy-momentum-tensor}
\end{equation}
Its modes $L_n$ can thus be expressed in terms of the bosonic modes $\hat{a}_n$ through the Sugawara relations
\begin{align}
\begin{aligned}
    \rmL_n &=  \sum_{r \in \Z} :\!\rma_{n-r} \rma_r\!:  + i  Q (n+1) \rma_n ~\text{for}~ n\ne 0, \\ 
    \rmL_0 &= 2 \sum_{r > 0} \rma_{-r}\rma_r + \rma_0 ( \rma_0 + i Q), \label{eq:virasoro-embedding-}
    \end{aligned}
\end{align}
This implies that the Virasoro algebra can be embedded into the Heisenberg algebra as a subalgebra of central charge $c= 1 + 6 Q^2$. (The same is true for the anti-holomorphic sector.)

The primary vertex operators of the free boson theory are the (normally-ordered) exponentials\footnote{For convenience, we write $V_\alpha(z)$ for both a Liouville primary operator and its free-field representation. However, we shall later see in \S\ref{sec:CFT-ab} that the free-field representation $V_\alpha(z)$ actually lives on a (degenerate) cover of $C$.}
\begin{equation}
    V_\alpha(z) = :\!e^{2 \alpha \varphi}\!:(z). \label{eq:primaryfield}
\end{equation}
The OPE relations above show that
\begin{align}
T(z)\,V_\alpha(w) \sim \frac{\alpha(Q-\alpha)}{(z-w)^2}\,V_\alpha(w) + \frac{1}{z-w}\,\partial V_\alpha(w),
\end{align}
so that $V_\alpha(z)$ has conformal dimension 
\begin{align}
\Delta(\alpha) = \alpha (Q - \alpha).
\end{align}

Acting with the primary field $V_\alpha(z)$ on the vacuum $|0\rangle$ generates the Fock space $F_\alpha$ with highest weight state
\begin{equation}
    \ket \alpha := \lim_{z \to 0} V_\alpha(z) \ket 0,
\end{equation}
with
\begin{equation}\label{eqn:zero-mode}
    \rma_0 \ket \alpha =  -i \alpha \ket \alpha, \quad \rma_n \ket \alpha = 0 \quad \forall n >0,
\end{equation}
while the remainder of the module is generated by the action of the negative modes on~$\ket \alpha$. The embedding \eqref{eq:virasoro-embedding-} turns the Fock space $F_\alpha$ into a Virasoro module, and one can furthermore show that 
\begin{equation}
    F_\alpha \cong \mathcal V_\alpha
\end{equation}
by comparing the characters of both spaces. Hence, we shall refer to $F_\alpha$ as the free-field realisation of $\mathcal V_\alpha$.

Note that in passing to a free-field realisation, we lose some structure that accompanies the Virasoro algebra. For instance, while the fusion product between two Virasoro modules is of the form
\begin{equation}
    \mathcal V_{\alpha_1} \otimes \mathcal V_{\alpha_2} = \bigoplus_{\alpha} \mathcal V_\alpha,
\end{equation}
the fusion product between the corresponding Fock spaces
\begin{equation}
    F_{\alpha_1} \otimes F_{\alpha_2} = F_{\alpha_1 + \alpha_2} \label{eq:heisenberg-fusion-product}
\end{equation}
is particularly simple (see also~\cite[section~4.3.2]{HollandsMurugesanI}). Nonetheless, we shall see that this will allow us to write down explicit correlation functions in Liouville theory.

The normally ordered product of two primary vertex operators is given by
\begin{align}\label{eq:OPEValpha}
  V_{\alpha_1}(z) V_{\alpha_2}(w) = (z-w)^{-2 \alpha_1 \alpha_2} \,:\! V_{\alpha_1}(z)V_{\alpha_2} (w)\!:.
\end{align}
The above equation is not single-valued for generic momenta $\alpha_1$ and $\alpha_2$, but is instead valued on a logarithmic covering with branch-points at the insertion points $z$ and~$w$. We may trivialise the covering by choosing branch-cuts, and will define the principal branch as the branch where $(z-w)^{2 \alpha_1 \alpha_2}$ is positive when $z-w>0$. Physically, the branch-cuts define (logarithmic) defect lines that end on the operators $V_{\alpha_1}(z)$ and $V_{\alpha_2}(w)$.

Henceforth, we shall implicitly assume normal-ordering everywhere, and avoid writing the product explicitly. We will also refer to the label $\alpha$ as a momentum, anticipating the connection to Liouville theory. From \S\ref{sec:CFT-ab} on, where the distinction matters, we instead call $\alpha$ the charge, and $p = \alpha - \frac Q2$ the momentum.

\begin{remark}\label{remark:zero-mode}
Since the Liouville momentum $\alpha$ has the form $\alpha = \frac{Q}{2} + iP$, with $Q>0$ and $P \in \mathbb{R}$, it is convenient to decompose the zero-mode $\rma_0 = - \frac{i Q}{2} + \hat{P}$. In \S\ref{sec:CFT-ab}, we write $p = \alpha - \frac Q2 = iP$.
\end{remark}

\subsubsection{Free-field correlators}

The background charge $Q$ changes the canonical inner product on the Fock spaces into 
\begin{equation}
    \braket{ \alpha_1 | \alpha_2 } = \delta_{\alpha_1 + \alpha_2 = Q}. \label{eq:inner-product}
\end{equation}
This implies that the dual of $F_\alpha$ is 
\begin{equation}
  F_\alpha^* = F_{Q - \alpha},
\end{equation}
which matches the reflection symmetry of Liouville theory. 

Since the primary field $V_\alpha(z)$ acts as an operator (following~\cref{eq:heisenberg-fusion-product})
\begin{equation}
    V_\alpha(z) :~ F_\beta \to F_{\beta + \alpha} \label{eq:primary-operator-interpretation}
\end{equation}
that shifts Fock space labels, (holomorphic) correlation functions may be defined as vacuum expectation values
\begin{equation}\label{eq:ffcorrelator}
    \langle{V_{\alpha_1}(z_1) \ldots V_{\alpha_n}(z_n)}\rangle := \bra 0 V_{\alpha_1}(z_1) \ldots V_{\alpha_n}(z_n) \ket 0
\end{equation}
of the composition of the corresponding vertex operators. Note that such correlators are defined with respect to an $n$-punctured genus zero surface and are only non-vanishing when
\begin{align}
\sum_{k=1}^n \alpha_k = Q.\label{eq:momentum-conservation}
\end{align}

The correlators~\eqref{eq:ffcorrelator} can be easily computed using the OPE~\eqref{eq:OPEValpha}, producing the (multi-valued) expression
\begin{equation}
    \langle{V_{\alpha_1}(z_1) \ldots V_{\alpha_n}(z_n)}\rangle = \delta_{\sum \alpha_k = Q} \, \prod_{k < l} \, (z_k - z_l)^{-2 \alpha_k \alpha_l}.\label{eq:free-boson-correlation-fn}
\end{equation}
It is tedious but straightforward to show that these correlators satisfy the (holomorphic) conformal Ward identities. Note, in particular, that the commutation relation between a single Virasoro generator~$L_k$ and a primary field $V_\alpha(z)$ (interpreted as in~\cref{eq:primary-operator-interpretation}),
\begin{equation}
    [L_k , V_\alpha (z)] = z^{k+1} \, \partial_z V_\alpha(z) + (k+1) \, z^k \, \Delta(\alpha) \, V_\alpha(z),
\end{equation}
is realised in terms of differential operators. As an immediate consequence, the correlators of primary fields are sufficient to determine all other correlators involving descendants.

The $\delta-$constraint on the right hand side of \cref{eq:free-boson-correlation-fn} is called the momentum conservation constraint. We can try to relax this constraint by inserting operators that are conformally invariant (i.e.~have conformal dimension $\Delta=0$) but carry a non-trivial momentum.  Unfortunately, there are no such local operators. Yet, we observe that the primary field 
\begin{align}
S_+(z) := V_b(z),
\end{align}
with conformal dimension $\Delta(b) =1$, transforms under the action 
\begin{equation}
    [L_k, S_+(z)] = z^k \left(z \partial_z +  (k+1) \right)S_+(z) = \partial\!\left(z^{k+1} S_+(z) \right), \label{eq:total-derivative}
\end{equation}
as a total derivative. Therefore, the non-local operator
\begin{equation}
    \cQ^+_\gamma := \oint_\gamma S_+,
\end{equation}
supported on a \emph{closed} contour $\gamma$ on $C$, fulfils our requirements. The operator~$\cQ_\gamma^+$ is called a \emph{screening charge} in the CFT literature. In the vertex algebra language, it is also known as an intertwiner. Note that adding $N$ screening charges $\cQ^+_\gamma$ loosens the momentum constraint $\sum \alpha_k = Q$ to
\begin{equation}
    \sum_{k=1}^n \alpha_k + N b = Q, \quad N \in \Z_{\ge 0}. \label{eq:charge-conservation-screening-charge}
\end{equation}

\begin{remark}\label{remark:screening-conformal-invariance}
In parts of the free-field literature, the contours are taken to be intervals (usually along the real axis) between the punctures of~$C$.  For instance, in the original papers \cite{Dotsenko:1984ad, Dotsenko:1984nm}, as well as in \cite[around eq.~(3.27)]{Hao:2024vlg}, it is claimed to be sufficient that the resulting integrals are convergent. In other parts of the literature it is argued that it is necessary to work with closed contour systems, generated by Pochhammer-like contours (see for instance \cite{Felder:1991ab,Teschner:1995dt}), in order to preserve the full conformal symmetry. We return to this conundrum in \S\ref{subsubsec:Ward-open-contours}.

In \S\ref{sec:MM} we will see that, from a matrix model perspective, it is natural to consider contour systems defined with respect to arbitrary (degenerate) spectral networks. For FG-type networks this implies the need to allow open contours, whereas FN-type contours are equivalent to closed contours (we make this precise in \cref{subsubsec:Ward-open-contours} as well).

\end{remark}

\begin{remark}\label{remark:Sminus}
    Similarly, it is possible to introduce screening charges 
    \begin{align}
    \cQ^-_\gamma = \oint_\gamma S_-(z)
    \end{align}
    with momentum $1/b$. Since the OPE~\eqref{eq:OPEValpha} of the primary fields $V_b(z)$ and $V_{1/b}$ is single-valued, both types of screening charges can be inserted simultaneously in full free-field correlators without spoiling conformal invariance. In that case, the overall momentum conservation condition is relaxed to  
    \begin{align}
    \sum_{k=1}^n \alpha_k + N b + \frac{N'}{b} = Q, \quad N, N' \in \Z_{\ge 0},
    \end{align}
   reflecting the intrinsic $b \leftrightarrow 1/b$ symmetry in Liouville theory. 
\end{remark}

We conclude that the augmented free-field correlator
\begin{align}
    \mathcal{F}^{\text{ff}}_\Gamma(z_n, \ldots, z_1) &= \int_\Gamma d^N y \, \langle V_{\alpha_1}(z_1) \ldots V_{\alpha_n}(z_n) \, S_+(y_1) \ldots S_+ (y_N) \rangle, \label{eq:conformal-block-with-screening-charges}
\end{align}
which is defined with respect to a closed contour system $\Gamma$ on the surface $C$, still preserves the Virasoro algebra and generalises the momentum constraint to \cref{eq:charge-conservation-screening-charge}. It can furthermore be simply evaluated to
\begin{align} \label{eq:ffintegral}
    \mathcal{F}^{\text{ff}}_\Gamma(z_n, \ldots, z_1) 
    &= \!\prod_{1 \le k < l \le n}(z_k - z_l)^{-2 \alpha_k \alpha_l}  \int_\Gamma d^N y \! \prod_{1 \le s <t \le N} (y_s - y_t)^{-2 b^2} \prod_{s,l} \, (y_s - z_l)^{-2b \alpha_l},
\end{align}
where all factors $(x-y)^{-2b^2}$ are defined on the principal branch of the logarithm.

Free-field correlators $\mathcal{F}^\text{ff}$ are thought to be closely related to the Virasoro conformal blocks~$\mathcal{F}^\text{Vir}$ through a formal analytic continuation from discrete to arbitrary complex values of both external as well as internal momenta \cite{Mironov:2010pi,Alba_2011, Aganagic:2014oia}. This relationship may be best summarised by comparing the decomposition of the full Liouville correlation function either in terms of free-field or Virasoro conformal blocks. After the analytic continuation, it is expected that
\begin{align}\label{eq:FF-Virblocks}
   \sum_{\text{allowed}~\vec{\alpha}} \, \mathcal{F}^{\text{ff},\Gamma}_{\vec{\alpha}}(z) \, \overline{\mathcal{F}}_{\vec{\alpha}}^{\text{ff}, \Gamma}(\bar{z}) \mapsto \int d\nu(\vec{\alpha}) \,\mathcal{F}^{\text{Vir}}_{\vec{\alpha}}(z) \, \overline{\mathcal{F}}^{\text{Vir}}_{\vec{\alpha}}(\bar{z}),
\end{align}
where the contour system \( \Gamma \) is chosen to reflect the fusion channel parametrised by the internal momenta $\vec{\alpha}$, and the measure \( d\nu(\vec{\alpha}) \) is given by the product of Liouville 3-point functions. In particular, the free-field correlator $\mathcal{F}^{\text{ff},\Gamma}_{\vec{\alpha}}$ should be compared with the Liouville conformal block $\mathcal{F}^\text{Liou}_{\vec{\alpha}}$ (see \cite[section~3.1]{HollandsMurugesanI} for definitions).

We will consider explicit examples of this relation in \S\ref{sec:FFexamples}. (In particular, we will argue in that subsection that (degenerate) Fenchel-Nielsen contours lead to Liouville blocks with the desired normalisation.)

\paragraph{\texorpdfstring{Gluing free-field correlation functions\\}{Gluing free-field correlation functions}}
Conformal blocks on Riemann surfaces of higher genus can be obtained using the gluing construction introduced in \cite[section~3.1]{HollandsMurugesanI}  provided there are no contours terminating on the puncture that is being closed. (In particular, if free-field conformal blocks were defined through (degenerate) FN contours, they can always be glued together.) The one ingredient that changes from the previous discussion is the momentum conservation constraint~\eqref{eq:free-boson-correlation-fn}. The Liouville momenta of vertex operator insertions on a genus $g$ surface must now obey the constraint
    \begin{equation}
        \sum_{i=1}^n \alpha_i= Q(1-g). \label{eq:momentum-conservation-genus-g}
    \end{equation}
This may be directly derived from the free-field path integral, but can also be inferred as follows. Suppose that we construct an $n$-point conformal block on a genus $g$ surface by taking a genus zero surface with $2g+n$ vertex operator insertions, and sewing $g$ pairs of insertions using the plumbing construction. Note that this requires each pair of vertex operators that is being sewn together to carry conjugate momenta $\alpha$ and $Q-\alpha$. In other words, each pair that is being sewn together contributes a total charge $Q$ to the momentum conservation relation. The genus zero momentum conservation constraint then reads 
    \begin{equation}
        \underbrace{\alpha_1 + \ldots + \alpha_n}_{\text{not glued}} + g Q = Q \implies \underbrace{\alpha_1 + \ldots + \alpha_n}_{\text{not glued}} = Q(1-g),
    \end{equation}
and thus directly implies the genus $g$-momentum conservation constraint.

\subsection{Penner-type matrix models and spectral networks}\label{sec:MM}

A conventional choice of contours in the free-field literature is a combination of Pochhammer contours. Instead, in this section we argue that it is more natural to consider contour systems defined by (degenerate) spectral networks. We motivate this through the correspondence between free-field correlators and partition functions of Penner-type  matrix models (see for instance the discussion in \cite{Dijkgraaf:2009pc,Schiappa:2009cc} with references to \cite{Kharchev:1992iv,Kostov:1999xi}). 

\subsubsection{Penner-type matrix models}

The partition function of a holomorphic matrix model (featuring for instance in~\cite{Dijkgraaf:2002fc}) is defined as an integral of the form
\begin{align}
Z_\Gamma^\textrm{mat}(\hbar,N) = \int_\Gamma \, dM \, \exp \left( \frac{1}{\hbar} \, \text{Tr} \, W^\text{mat}(M) \right),
\end{align}
over the space of $N \times N$-matrices $M$. The matrix model potential $W^\text{mat}(M)$ is often a holomorphic function, but more generally $d W^\text{mat}$ is allowed to be a closed 1-form \cite{Dijkgraaf:2009pc}.\footnote{Allowing the matrix model potential to be a closed (but not necessarily exact) 1-form is in line with the discussion in \cite[\S3]{Khan:2024yiy}.} The parameter $\hbar$ is the (complex) Planck constant.\footnote{We emphasise that even though $\hbar$-dependence has not always been explicit, it has implicitly been around (see for instance footnote~18 in \cite{HollandsMurugesanI}). So far we have just set it to $1$ to simplify notation.} The integration cycle $\Gamma$ is a middle-dimensional integration cycle chosen such that the integral converges.
$Z_\Gamma^\textrm{mat}$ can be written as an integral over eigenvalues $y_s$ by diagonalising the matrix $M$ (which we assume to be generic here) as
\begin{align}
M = U \Lambda U^\dagger, \quad \textrm{with}~\Lambda = \text{diag}(y_1, \dots, y_N).
\end{align}
The integration measure transforms as
\begin{align}
dM =   \prod_{s=1}^N \, dy_s \, \prod_{s<t} \, (y_s - y_t)^2 \, dU,
\end{align}
where the Vandermonde determinant $\prod (y_s - y_t)^2$ arises from the Jacobian of the change of variables. The resulting partition function 
\begin{align}\label{eq:mm-eigenvalues}
Z_\Gamma^\textrm{mat}(\hbar,N) =  \int_\Gamma \, \prod_{s=1}^N \, dy_s \, \prod_{s<t} \, (y_s - y_t)^2 \, \prod_{s=1}^N \, \exp \left( \frac{1}{\hbar} \,  W^\text{mat}(y_s) \right)
\end{align}
describes a system of particles on the complex plane with logarithmic repulsion and external potential $W^\text{mat}(y)$.

The $\beta$-deformed version of this matrix model is defined by the integral\footnote{This model should be called a "generalised" matrix model, as it cannot be formulated reasonably as an integral over matrices. } 
\begin{align}\label{eq:beta-mm-eigenvalues}
Z^{\beta-\textrm{mat}}_{\Gamma}(\hbar,N) = \int_\Gamma \,  \prod_{s=1}^N \, d y_s \prod_{1 \le s<t \le N} (y_s - y_t)^{2 \beta} \, \prod_{s=1}^N \, \exp \left( \frac{1}{\hbar} \, W^\text{mat}(y_s) \right),
\end{align}
where 
\begin{align}
\beta = \frac{\epsilon_2}{\epsilon_1} = -b^2 \quad \textrm{and} \quad \hbar^2 = -\epsilon_1 \epsilon_2.
\end{align}
Note that the sign of $\beta$ makes a difference: for $\Re(\beta)>0$ different eigenvalues repel each other, whereas for $\Re(\beta)<0$ they instead attract each other.  

The integral~\eqref{eq:beta-mm-eigenvalues} is of a familiar form. Indeed, suppose that
\begin{align}
    W^\text{mat}(y) = - 2 \hbar b \, \sum_{k=1}^n \, \alpha_k \, \log (y-z_k),
\end{align}
which is known as a multi-Penner-type potential. Then we find that $Z^{\beta-\textrm{mat}}_{\Gamma}$ is proportional to the free-field correlator $\mathcal{F}^{\mathrm{ff}}_\Gamma$ with $N$ screening charges $Q_+$, defined in equation~\eqref{eq:ffintegral}. That is, 
\begin{align}\label{eq:FffvsFmat}
 \mathcal{F}^\mathrm{ff}_\Gamma = \prod_{1 \le k < l \le n} (z_k-z_l)^{-2 \alpha_k \alpha_l} \, Z^{\beta-\textrm{mat}}_{\Gamma}.
\end{align}
More intrinsically, the Liouville field $\varphi(y)$ is related to the matrix $M$ as 
\begin{align}
    \partial \varphi(y) = \frac{1}{\hbar} \, \textrm{Tr} \left( \frac{1}{y-M } \right).
\end{align}

In the saddle-point approximation, the integral $Z^{\beta-\textrm{mat}}$ receives its dominant contributions at the critical points of the potential $W^\text{mat}$, for which
\begin{align}
\frac{d W^\text{mat}(y)}{d y} = 0.
\end{align}
The saddle points of $Z^{\beta-\textrm{mat}}$ are thus specified by a distribution of eigenvalues of the matrix~$M$ amongst the critical points $y_c^*$ of the potential $W^\text{mat}$. The number of eigenvalues associated with a critical point $y_c^*$ is known as the filling number $N_c$. 

If we aim to go beyond an $\hbar$-expansion of the matrix model partition function and compute it as an exact function in $\hbar$, the choice of integration cycle $\Gamma$ becomes essential. A suitable class of integration cycles are the Lefschetz thimbles which are determined by the gradient flow of the eigenvalues with respect to the Morse function
\begin{align}\label{eq:LefThimble}
\mathbf{h} = \textrm{Re} \left( \hbar^{-1} W^\text{mat} \right),
\end{align}
starting at the critical points $y_c^*$. We need to be careful with the Vandermonde determinant though: the last statement is true for $\Re(\beta) \ge 0$, when there are no singularities along the trajectories. The analysis for $\Re(\beta) < 0$ is more complicated.

Also, as far as we are aware, a rigorous analysis of matrix model integrals is only available for algebraic potentials $W^\text{mat}$.
In most of our examples (surfaces $C$ with regular punctures), $W^\text{mat}$ is instead of multi-Penner type. Fortunately, exact expressions can be derived for the most essential integrals we need to perform, so that we can still make progress.

If the critical points $y_c^*$ are isolated and non-degenerate, there are exactly two steepest descent trajectories that originate from $y_c^*$. These two trajectories combine into a real 1-dimensional Lefschetz thimble 
\begin{align}
[J^\vartheta_c] \in H_1(C, \mathbf{h}  \to - \infty),
\end{align}
which should be viewed as an $S^0$-fibration over its image in the $W^\text{mat}$-plane, that degenerates to a single point at the critical point $W^\text{mat}(y_c^*)$. 
The $S^0-$fiber generalises to an $(N_c-1)$-dimensional vanishing sphere for $N_c$-dimensional Lefschetz thimbles.
Changing the phase $\vartheta$ may induce Stokes jumps in the Lefschetz thimbles.\footnote{The classical reference for the steepest descent method using Picard-Lefschetz theory is \cite{pham1985descente}, more recent developments include \cite{Kontsevich:2024esg, fantini2024regularity, Angius:2025drr}.} 

\begin{remark}

The resulting matrix model partition function
may be thought of as a multi-dimensional version of the partition function of a 2d Landau-Ginzburg (LG) model. In the latter models, the critical points can be identified with the (finitely many) vacua of the 2d $\mathcal{N}=(2,2)$ QFT. For any fixed phase $\vartheta$, the associated collection of Lefschetz thimbles defines a basis of 2d LG partition functions and jumps in the Lefschetz thimbles can be interpreted as 2d BPS solitons interpolating between the vacua. As explained in detail in \cite[\S5.6]{Bramley:2025zek}, mathematically this wall-crossing can be described elegantly through the exact WKB analysis. 

In the current context, the critical points and the Lefschetz thimbles similarly have an interpretation in terms of the underlying 4d $\mathcal{N}=2$ QFT. As will become clear in the next subsection, the distribution of eigenvalues amongst the critical points parametrises Coulomb vacua, labelled by $\vec{a}$, of the 4d $\mathcal{N}=2$ QFT. The collection of matrix model partition functions 
\begin{align}
\left( Z^{\beta-\textrm{mat}}_{\Gamma_\vartheta, \, \vec{a}} \right)_{\vec{a}}, 
\end{align}
for fixed phase $\vartheta$, forms an infinite-dimensional basis of Liouville blocks (the labels $\vec{a}$ in this context correspond to Liouville momenta~$\vec{\alpha}$). Jumps in the integration cycle $\Gamma_\vartheta$ induce jumps in the partition function, which in this setup are associated with 4d BPS particles present in the spectrum of the 4d $\mathcal{N}=2$ QFT at the chosen vacuum $\vec{a}$. 

\end{remark}

\begin{remark} \label{remark:Smat}
Recall from remark~\ref{remark:Sminus} that the most general free-field correlator not only has insertions of screening charges of type $\cQ_+$, but also of screening charges of type $\cQ_-$. Such correlators are computed by matrix model partition functions of the form 
\begin{align}
\begin{aligned}
\label{eq:two-beta-mm-eigenvalues}
&Z^{\beta-\text{Smat}}_{\Gamma, \Gamma'}(\hbar,N,N') = \\
&\qquad \int_\Gamma \,  \prod_{s=1}^N \, d y_s \int_{\Gamma'} \,  \prod_{s'=1}^{N'} \, d y_{s'}  \, \frac{\prod_{1 \le s<t \le N} (y_s - y_t)^{2 \beta} \, \prod_{1 \le s'<t' \le N'} (y_{s'} - y_{t'})^{2/\beta} }{\prod_{s=1}^N \prod_{s'=1}^{N'} (y_s - y_{s'})^2} \times \\
& \qquad \qquad \times ~ \prod_{s=1}^N \, \exp \left( \frac{b}{\hbar} \, W^\text{Smat}(y_s) \right) \, \prod_{s'=1}^{N'} \, \exp \left( \frac{1}{b \hbar} \, W^\text{Smat}(y_{s'}) \right),
\end{aligned}
\end{align}
where 
\begin{align}
        W^\text{Smat}(y) = - 2 \hbar \, \sum_{k=1}^n \, \alpha_k \, \log (y-z_k).
\end{align}

Note that $b \in i \mathbb{R}$ (when $\beta>0$) implies that the potentials $b W^\text{Smat}$ and $b^{-1} W^\text{Smat}$ have opposite signs. The integration cycle $\Gamma$ (versus $\Gamma'$) should thus be chosen as a Lefschetz cycle with respect to the downward (versus the upward) flow of $\mathbf{h} = \Re (b \hbar^{-1} W^\text{Smat}$). Such matrix models are reminiscent of "physical supermatrix models" and have been analysed in a related context in \cite{Marino:2022rpz}, where it was argued that they capture essential resurgence properties of Painlev\'e tau-functions when $b=i$. 
\end{remark}
 
\begin{remark}\label{remark:unitarity}
Liouville theory is typically defined for $b>0$ (i.e.~$c \ge 25$) and thus $\beta<0$. However, at several points in the above analysis we preferred $\Re (\beta) \ge 0$ over $\Re (\beta)<0$. For $\beta <0$ there are complications in the definition of the Lefschetz thimbles, and also a naive analysis of \cref{eq:two-beta-mm-eigenvalues} suggests that both types of screening charges would need to be inserted along the same downward trajectories.\footnote{This is consistent with the global free-field formalism, in which, for $b^2>0$, both currents are inserted along the canonical lifts of the trajectories (\S\ref{subsubsec:abelianisation-spectral-networks}).} Therefore, the subsequent analysis is largely restricted to $\Re (\beta) \ge 0$. Therefore, the subsequent analysis is largely restricted to $\Re (\beta) \ge 0$, and we obtain the relevant Liouville quantities by analytic continuation in $b$. In the global free-field formalism of section~\ref{sec:CFT-ab}, by contrast, the conditions for screening charges to end on the punctures can be met for real $b$ (\S\ref{subsubsec:abelianisation-spectral-networks}).
\end{remark}

\subsubsection*{Convergence of the free-field integrals} \label{subsubsec:convergence}

For generic $\theta$, the integration cycles $\Gamma_\theta$ end on punctures of $C$. Then, the contour integral~\eqref{eq:beta-mm-eigenvalues} is well-behaved only if the momenta~$\alpha_k$ are appropriately constrained. From the perspective of the free-field formalism, we require that the OPE between the screening operator $S_\pm$ and the vertex operator insertion at the puncture is regular \cite{Dotsenko:1984ad, Dotsenko:1984nm, Hao:2024vlg}. For instance, suppose that a screening contour $\gamma$ supporting~$S_+$ ends on a primary vertex operator $V_\alpha$. Then, the limit
\begin{equation}
    \lim_{y\to z} S_+(y) V_\alpha(z) = \lim_{y\to z} (y-z)^{-2\alpha b} :S_+(y)V_\alpha(z):
\end{equation}
is regular only if 
\begin{align}
    \lim_{y\to z} \, (y-z)^{-2\alpha b} =0
\end{align}
when $y$ moves along the screening charge trajectory towards $z$. 

In particular, if an FN-type trajectory winds in the counter-clockwise direction around a puncture, this implies that
\begin{align}\label{eq:screening-charge-converge}
   \Im (\alpha b)<0.
\end{align} 
That is, $\cQ_+$ (with respect to such a trajectory) is only allowed to end on vertex operators~$V_\alpha$ with $\Im(\alpha b)<0$. If instead $\Im(\alpha b) > \Im(b^2)$, we may consider replacing $V_\alpha(z)$ with $V_{Q-\alpha}(z)$, since the OPE
\begin{equation}
    S_+(y) V_{Q-\alpha}(z) = (y-z)^{-2 (Q-\alpha) b} :S_+(y)V_{Q-\alpha}(z):
\end{equation}
is convergent in this case, since only the imaginary part of the exponent matters along a trajectory that winds around the puncture. Likewise, $\cQ_-(y)$ (with respect to the above FN-type trajectory) can only end on $V_\alpha(z)$ if $\Im(\alpha/b) < 0$, and on $V_{Q-\alpha}(z)$ if $\Im(\alpha/b) > \Im(b^{-2})$. We collect these constraints in \cref{tab:consistency-screening-contours} below.

\begin{table}[h]
    \renewcommand{\arraystretch}{1.5}
    \centering
    \begin{tabular}{c|c|c}
             & $V_\alpha$ & $V_{Q-\alpha}$\\\hline
         $\cQ_+$ & $\Im(\alpha b) < 0$ & $\Im(\alpha b) > \Im(b^2)$\\
         $\cQ_-$ & $\Im(\alpha/b) < 0$ & $\Im(\alpha/b) > \Im(b^{-2})$ 
    \end{tabular}
    \caption{Constraints on the Liouville momentum $\alpha$ imposed by a screening charge $Q_\pm$ ending on the vertex operator $V_\alpha$, or its conjugate $V_{Q-\alpha}$, along FN-type trajectories that wind in the counter-clockwise direction around a given puncture. }
    \label{tab:consistency-screening-contours}
\end{table}

\subsubsection{Ward identities for open contours}\label{subsubsec:Ward-open-contours}

Even though the screening integrals converge subject to the constraints in~\cref{tab:consistency-screening-contours}, one may wonder to what extent they modify the conformal properties of the unscreened correlators. To test this, we insert $\eta(z)T(z)$ into the integral, with $\eta$ meromorphic and holomorphic away from the insertions~$z_i$, and study the behaviour of the resulting function~$f(z)$.

\paragraph{Away from the punctures.} Since $S_+$ has weight~1, its operator product with $T$ is a total derivative,
\begin{align}\label{eq:OPE-stress-energy-screening-op}
    T(z) \, S_+(y) \sim \frac {S_+(y)} {(z-y)^2} + \frac {\partial_y S_+(y)}{z-y} =  \partial_y \left( \frac{S_+(y)}{z-y}  \right),
\end{align}
so that the contour integral $\oint_{\{z\}} \eta(z) \, T(z)\,S_+(y)\,dy$ around a point $z$ away from the punctures vanishes. Moving a screening contour across the insertion $\eta(z)T(z)$ therefore does not change the integral, and $f(z)$ is holomorphic away from the punctures, for arbitrary screening contours.

\paragraph{At the endpoint of a contour.} Let the open contour $\gamma$ end at the insertion $V_\alpha(w)$, and consider the screened operator $\cQ_\gamma V_\alpha(w) = \int_\gamma S_+(y)\,dy\,V_\alpha(w)$. Near $w$,
\begin{align}\label{eq:OPE-stress-energy-screened-op}
\begin{aligned}
    & \eta(z) \, T(z) \left(\cQ_\gamma V_\alpha(w)\right) = \\
    & = \int_{\gamma} \left( \eta(z) \, T(z) \, S_+(y) \right)  dy \, V_\alpha(w)   +  \int_{\gamma} S_+(y) \, dy \left( \eta(z) \, T(z) \, V_\alpha(w) \right).
    \end{aligned}
\end{align}
The second term contains the singular part of $T(z)V_\alpha(w)$. By~\cref{eq:OPE-stress-energy-screening-op}, the first term is the integral of a total derivative, and reduces to its value at the endpoint,
\begin{align}\label{eq:boundaryWard}
    \int_{\gamma} \left( \eta(z) T(z) \, S_+(y) \right)  dy \, V_\alpha(w) = \lim_{y \to w} \eta(z) \, \frac{S_+(y)}{z-y} \, V_\alpha(w),
\end{align}
which would vanish identically if $\gamma$ were closed.\footnote{The free-field construction in~\cite{Coman:2017qgv} makes use of the correspondence between $W_K$-symmetry and the quantum group $U_q(\mathfrak{sl}_K)$ to find closed contours $\gamma$ such that the boundary term identically vanishes.}

Suppose that $\eta$ is holomorphic at $w$. Then, up to the holomorphic factor $\eta$, the boundary term only contributes a simple pole, and
\begin{align}\label{eq:Wardpuncture}
\begin{aligned}
    T(z) \left(\cQ_\gamma V_\alpha(w)\right)
         &= \frac{\Delta_\alpha \, \cQ_\gamma V_\alpha(w) }{(z-w)^2} +  \frac{\cQ_\gamma \, \partial_w V_\alpha(w) + \lim_{y\to w}S_+(y)V_\alpha(w)}{z-w} + \text{reg.}\\
   & = \frac{\Delta_\alpha \, \cQ_\gamma V_\alpha(w) }{(z-w)^2} +  \frac{\partial_w \big(\cQ_\gamma V_\alpha(w)\big) }{z-w} + \text{reg.},
    \end{aligned}
\end{align}
where in the second line we used that varying $w$ moves the endpoint of $\gamma$, so that $\partial_w(\cQ_\gamma V_\alpha) = \cQ_\gamma\,\partial_wV_\alpha + \lim_{y\to w}S_+(y)V_\alpha(w)$. Since no higher poles appear, this confirms that the screened vertex operator $\cQ_\gamma V_\alpha(w)$ is a primary operator of conformal dimension~$\Delta_\alpha$. In particular, correlators with $V_\alpha(w)$ and with $\cQ_\gamma V_\alpha(w)$ satisfy the same Ward identities. If, moreover, the integrand vanishes at the endpoint, as it does under the constraints of~\cref{tab:consistency-screening-contours}, or for a radial approach with $\Re s>0$ (see below), the boundary term drops out of the first line, and
\begin{equation}
     T(z) \left(\cQ_\gamma V_\alpha(w)\right) = \cQ_\gamma\left( \frac{\Delta_\alpha \, V_\alpha(w) }{(z-w)^2} +  \frac{\partial_w V_\alpha(w)}{z-w} \right) + \text{reg.} = \cQ_\gamma \big(T(z) V_\alpha(w)\big) + \text{reg.}
\end{equation}

More generally, consider $\eta(z) = (z-w)^{n+1}$ for any $n\in\mathbb Z$, which extracts the mode $L_n$ of $T(z)$ at $w$. Since $[L_n, S_+(y)] = \partial_y\big((y-w)^{n+1} S_+(y)\big)$, the mode $L_n$ acting on $\cQ_\gamma V_\alpha(w)$ differs from $\cQ_\gamma L_nV_\alpha(w)$ by the boundary term
\begin{align}\label{eq:boundary-modes}
    \lim_{y\to w}(y-w)^{n+1}S_+(y)V_\alpha(w) \;\propto\; \lim_{y\to w} (y-w)^{n+1+s},
\end{align}
with $s = -2\alpha b$. For a contour that approaches $w$ radially, this boundary term vanishes iff $\Re s>-(n+1)$. In particular, it vanishes for all $n \ge 0$ whenever the screening integrand is integrable, i.e.~$\Re s>-1$, which is why $\cQ_\gamma V_\alpha$ is a primary.\footnote{For $-1<\Re s\le0$, the screening charge does not commute with $L_{-1}$, and the two terms in the first line of~\cref{eq:Wardpuncture} are separately divergent, or have no limit; their sum, the derivative $\partial_w(\cQ_\gamma V_\alpha)$ in the second line, is finite. This can be seen by parametrising the contour relative to its endpoint as $y = w+tu$, so that the singular factor $t^s$ is independent of $w$, and implies that the screened operator is still a primary.} For an open contour that approaches $w$ radially, however, the boundary terms with sufficiently negative $n$ never vanish, so that $\cQ_\gamma$ fails to be an intertwiner of the Virasoro algebra.

\paragraph{FN-type contours.} For FN-type networks, the boundary terms vanish for all $n$ under the convergence constraints of~\cref{tab:consistency-screening-contours}. Such contours wind infinitely many times around a puncture before terminating on it. After $N_w$ windings, the boundary term~\eqref{eq:boundary-modes} acquires the factor
\begin{align} \label{eq:boundary-contribution-FN}
    e^{-4\pi i \alpha b N_w},
\end{align}
whose modulus $|e^{-2\pi i \alpha b}|^{2N_w}$ tends to zero as $N_w \to \infty$ precisely when $\Im(\alpha b) < 0$, as in~\cref{tab:consistency-screening-contours}. For FN-type networks, whose trajectories spiral into the punctures with large pitch, this winding factor dominates the radial dependence $(y-w)^{n+1}$, so that the boundary terms vanish for every $n\in\mathbb Z$. (In terms of the monodromy eigenvalue $M = -e^{-2\pi i bp}$, with $p = \alpha - \frac Q2$, the winding factor is $e^{-2\pi i b\alpha} = qM$, with $q = e^{-\pi i b^2}$; see \cref{rem:HV-single-lift}.)

FN-type contours are therefore equivalent to closed contours, and the corresponding screening charges are intertwiners of the Virasoro algebra. As a consequence, $\cQ_\gamma L_Y V_\alpha = L_Y \cQ_\gamma V_\alpha$ for all descendants $L_YV_\alpha$: screened descendants are descendants of the screened operator, and we are free to replace the primary insertion $V_\alpha(w)$ by any of its descendants, with no additional restrictions on $\alpha$ or on the screening contour. This is not the case for radially approaching contours, and it is what the gluing of conformal blocks requires.

This resolves the conundrum of \cref{remark:screening-conformal-invariance}: convergence suffices for the screened vertex operators to be primaries, so that their correlators satisfy all the necessary Ward identities, but the screening charges are intertwiners (as required for descendants and for gluing) only for closed contours or contours equivalent to them, such as FN-type contours.

\paragraph{Endpoints away from the insertions.} If a contour ends at a point $w$ that does not carry an inserted operator, such as a regular point, the corresponding boundary term $\lim_{y \to w}(y-w)^{n+1}S_+(y)$ is not part of the derivative of an inserted operator, and spoils conformal invariance already for $n=-1$, unless the integrand vanishes at the endpoint.\footnote{The same argument applies to a contour that ends at a branch-point $b_0$, where the screening density vanishes as $(y-b_0)^{(1+3b^2)/2}$ (\S\ref{subsubsec:twisted-sector}): the integral converges for $\beta<1$, and the boundary terms with $n\ge-1$ vanish for $\beta<\frac13$, in particular for real $b$.}

\subsubsection{Spectral geometry }\label{sec:MMspecgeom}

The matrix model potential $W^\text{mat}(y)$ is associated with the singular spectral curve 
\begin{align}
    \Sigma^\textrm{sing} : \quad x^2 = \left( {W^\text{mat}}'(y) \right)^2.
\end{align}
Note that this curve simply consists of two copies of the base curve $C= \mathbb{C}$ that are connected at the double branch-points $y_c^*$. Moreover, the paths $\gamma_s$ defined by the Lefschetz condition~\eqref{eq:LefThimble} are trajectories of a \emph{degenerate spectral network} $\mathcal{W}^\vartheta_\textrm{deg}(\lambda)$ on $C$ defined by the quadratic differential
\begin{align}\label{eq:phi2forff}
   - \phi_2 = \left( d W^\text{mat} \right)^{2} =  \left(\, 2 b \hbar \sum_{k=1}^n \frac{ \alpha_k \, dy}{y-z_k}  \right)^2,
\end{align}
with respect to the phase
\begin{align}
    \vartheta = \arg(\hbar).
\end{align}

To describe the spectral geometry more accurately, we should take into account the Vandermonde determinant in the matrix model integral~\eqref{eq:beta-mm-eigenvalues}. For large $N$ it is natural to introduce the eigenvalue density
\begin{align}
    \rho(y) = \frac{1}{N} \sum_{s=1}^N \delta(y - z_s),
\end{align}
and the effective action 
\begin{align}\label{eq:Seff}
S_\textrm{eff}(\rho(y)) = \frac{1}{N \hbar} \int d y \, \rho(y) W^\text{mat}(y) + \beta \int \int d y \, d y' \, \rho(y) \rho(y') \log (y-y') ,
\end{align}
so that
\begin{align}
    Z_\Gamma^{\beta-\text{mat}} = \int \prod_{s=1}^N d y_s \, \exp \left( N^2 S_\textrm{eff}(\rho(y)) \right).
\end{align}

In the limit that $\hbar$ is small, the eigenvalue distribution is localised around the branch-points~$y_c^*$. Yet, due to the additional Vandermonde determinant, the condensed eigenvalues actually repel each other. As a result, the branch-points $y_c^*$ open up in branch-cuts and desingularise the singular spectral curve $\Sigma^\textrm{sing}$ into a smooth curve $\Sigma$ of the form
\begin{align}
    \Sigma: \quad x^2 = \left( {W^\text{mat}}'(y) \right)^2 - 4 f(y)^2 . 
\end{align}
The function $f(y)$ can be determined by imposing the period conditions
\begin{align}\label{eq:fillingfractions}
    \hbar N_c = \frac{1}{2 \pi i } \oint_{A_c} \lambda,
\end{align}
where $\lambda = x dy$ is the tautological 1-form, for each double branch-point $y^*_c$, together with the asymptotic condition $x(y) = {W^\text{mat}}'(y) + \mathcal{O}(1/y)$, when $y \to \infty$. The parameters 
\begin{align}
a_c =\hbar N_c
\end{align}
are known as filling fractions or 't Hooft parameters in the matrix model context, and correspond to the Coulomb parameters of the underlying 4d $\mathcal{N}=2$ QFT.

\begin{remark}\label{remark:FF-generalC}

The relation between free-field correlators and $\beta$-deformed matrix models can be extended to any Riemann surface $C$ by allowing $d W^\text{mat}$ to be a generic closed 1-form $\lambda$ on~$C$ with first-order poles at the punctures \cite{Dijkgraaf:2009pc}. Such a generic differential has $2g-2+n$ first-order zeroes, which corresponds to the number of pair of pants in any pants decomposition of the surface $C$. The eigenvalue distribution amongst those zeroes thus generates $2g-2+n$ filling fractions (also called DV phases in \cite{Mironov:2009ib}). Together with the $g$ additional moduli of the differential $\lambda$ and the overall Liouville momentum constraint, the $2g-2+n$ filling fractions combine into the correct number of $3g-3+n$ independent Coulomb parameters $\vec{a}$ for the 4d $\mathcal{N}=2$ theory $T[C]$.

\end{remark}

\subsubsection{Spectral networks as quantum charts}\label{sec:quantum-charts}

Matrix model partition functions compute free-field correlators (as in \cref{eq:FffvsFmat}), and free-field correlators are expected to compute Virasoro conformal blocks after a (slightly non-trivial) analytic continuation (as in \cref{eq:FF-Virblocks}). With fixed external momenta, the spaces of Virasoro conformal blocks on $C$ form a vector bundle $\mathcal V$ over the moduli space of complex structures on $C$. The conformal Ward identities define a projectively flat connection on $\mathcal V$, whose (projectively) flat sections are the conformal blocks. The aim of this section is to explain how spectral networks enter this geometric picture.

\paragraph{The semi-classical picture}
Recall that the NRS proposal \cite{Nekrasov:2011bc} expresses the semi-classical limit of Liouville conformal blocks on $C$, which are Virasoro conformal blocks times the square-root of the Liouville three-point function, as the generating function of the oper Lagrangian $\mathcal L_\text{oper}\subset\mathcal M_\text{flat}(C)$ in terms of complexified Fenchel-Nielsen coordinates.\footnote{More precisely, this generating function is determined by the NS free energy $F_\text{NS} = \lim_{\epsilon_2 \to 0}\epsilon_2 \log Z$: with the (dimensionless) logarithmic coordinates $x_i = -2\pi i\, a_i/\epsilon_1$ and $y_i = -\partial F_\text{NS}/\partial a_i$ introduced below, the generating function $F$ satisfies $F/2\pi i\beta = F_\text{NS}/\epsilon_2$. The perturbative single-momentum factors of $F_\text{NS}$ differ slightly from the semi-classical Liouville three-point functions (see, for instance, \S3.2.3 of \cite{HollandsMurugesanI}). The difference is one of normalisation. The DOZZ three-point function refers to the exponential normalisation $V_\alpha = e^{2\alpha\varphi}$ of the vertex operators, which is natural in the region $\varphi \to -\infty$ where the Liouville potential is negligible, and which is also the normalisation produced by the free-field formalism. The perturbative contribution to the NS partition function (in the Liouville scheme as defined in \cite{Hollands:2017ahy,Hollands:2021itj}), on the other hand, is symmetric under the reflections $m_i \mapsto -m_i$, and corresponds to the reflection-symmetric normalisation $R(\alpha)^{-1/2}\, V_\alpha$ in the CFT. In the oper picture, the reflections are monodromies: since the accessory parameters behave as $u_i \simeq \frac12 a_i^2$ at leading order, continuing around $u_i = \infty$ maps $a_i$ to $-a_i$, and $\lambda$ to $-\lambda$ (for the conformal cases considered here, this monodromy involves no additional Dehn twist). This exchanges the sheets of the Fenchel-Nielsen spectral network, so that the continuation acts on the FN spectral coordinates by the deck involution, which negates both $a_i$ and the twist coordinates. The oper generating function, computed in these coordinates, is therefore reflection-symmetric, in agreement with the normalisation of the NS partition function rather than that of the DOZZ three-point function. \label{fn:NS-normalisation}}
Here, $\mathcal M_\text{flat}(C)$ denotes the moduli space of flat $SL(2,\C)$-connections on $C$ with fixed conjugacy classes of the monodromies around the punctures, and the oper connections form a complex Lagrangian submanifold $\mathcal L_\text{oper}$. In local Darboux coordinates, in which half of the coordinates can be used to parametrise $\mathcal L_\text{oper}$, the other half are the derivatives of a single function, its generating function. As pioneered in \cite{Hollands:2021itj}, the semi-classical Liouville conformal blocks can be computed directly by evaluating the complexified FN coordinates, realised as spectral coordinates with respect to an FN-type spectral network, on the relevant family of oper connections on $C$.

More generally, any spectral network $\mathcal W$ provides Darboux coordinates on $\mathcal M_\text{flat}(C)$: the spectral coordinates $\mathcal X_\gamma$, with $\gamma \in \Gamma$, obtained by $\mathcal W$-abelianisation. They satisfy 
\begin{align}
\mathcal X_\gamma \mathcal X_\mu = \mathcal X_{\gamma+\mu},
\end{align}
and their Poisson brackets are determined by the intersection pairing $\langle\gamma,\mu\rangle$ on the charge lattice $\Gamma$.\footnote{\label{fn:modified-coordinates} Here and below, $\mathcal X_\gamma$ are the modified spectral coordinates $\mathcal X_\gamma = \tau(\hat\gamma)\,\mathcal X^\text{al}_{\hat\gamma}$ of \cite[(2.15)]{HollandsMurugesanI} (see also \cite[App.~B]{Grassi:2021wpw}), for the spin structure induced by the coordinate $z$ on $C$. They differ by the signs $\tau(\hat\gamma)$ from the holonomies $\mathcal X^\text{al}_{\hat\gamma} = \operatorname{Hol}_{\hat\gamma}\nabla^\text{ab}$ of the almost-flat abelian connection, which are labelled by a $\mathbb Z_2$-extension $\hat\Gamma$ of $\Gamma$. With this choice, the flip takes the form $1+\mathcal X_\gamma$ in~\cref{eq:flip-cluster}, the sign of the quadratic refinement of the saddle connection being absorbed. 
In exact WKB terms, the $\mathcal X_\gamma$ are the Voros symbols $e^{\Pi_\gamma/\hbar}$, i.e.~the exponentiated exact WKB periods without the one-loop sign of \cite[\S3.6]{Grassi:2021wpw}, whereas the almost-flat holonomies include this sign.} It is therefore also possible, as emphasised in \cite{Hollands:2021itj}, to calculate the oper generating function with respect to other types of spectral coordinates, such as Fock-Goncharov coordinates, and it is interesting to explore how the generating function behaves under flip transformations, when the spectral network $\mathcal W$ jumps.\footnote{As explained in \cite{Hollands:2021itj}, the close connection between $\mathcal{W}$-abelianisation and exact WKB analysis implies that the generalised generating function may be interpreted as a non-perturbative NS partition function in the sense of \cite{Alim:2021mhp}.}

To make this explicit, choose a symplectic basis $\{A_i, B_i\}$ of $\Gamma$, with $\langle A_i, B_j\rangle = \delta_{ij}$ and $\langle A_i, A_j\rangle = \langle B_i, B_j\rangle = 0$, and consider the corresponding logarithmic coordinates
\begin{align}
\mathcal{X}_{A_i} = e^{x_i} \quad \textrm{and} \quad \mathcal{X}_{B_i} = e^{y_i}, 
\end{align}
in which the symplectic form reads $\Omega = \sum_i dx_i\wedge dy_i$. Note that the logarithmic coordinates are only defined modulo $2\pi i$: they are coordinates on the universal covering $\C^{2N}$ of the chart $(\C^*)^{2N}$ defined by the spectral coordinates. Wherever $\mathcal L_\text{oper}$ can be parametrised by the $x_i$, it is the graph
\begin{align}
y_i = \frac{\partial F}{\partial x_i}(\vec{x}) 
\end{align}
of the differential of its generating function $F$. The condition that this defines a Lagrangian is the symmetry of the second derivatives of $F$.

At a flip, a saddle connection of class $\gamma \in \Gamma$ appears, and the spectral coordinates of the two networks on either side are related by the cluster transformation \cite{fock2006moduli,Gaiotto:2009hg,IwakiNakanishi2014}
\begin{align}\label{eq:flip-cluster}
\mathcal X'_\mu = \mathcal X_\mu \, (1 + \mathcal X_\gamma)^{-\langle\gamma,\mu\rangle}, \qquad \text{for}\quad \mu \in \Gamma.
\end{align}
The transformation is simplest in a symplectic basis adapted to the flip, with $A_1 = \gamma$. Then $x_1$ and all coordinates $x_i, y_i$ with $i \geq 2$ are invariant, and only $y_1$ changes,
\begin{align}\label{eq:flip-classical}
    y_1' = y_1-\log(1+e^{x_1}), \qquad x'_i = x_i, \qquad y'_i = y_i \quad (i \geq 2).
\end{align}
Since the $x_i$ are unchanged, the oper Lagrangian is the graph of a generating function in both charts, and comparing $y'_i = \partial F'/\partial x_i$ with $y_i = \partial F/\partial x_i$ shows that the generating function changes by the dilogarithm,
\begin{align}\label{eq:flip-generating}
F'(x_1,\ldots,x_N) = F(x_1,\ldots,x_N) + \mathrm{Li}_2(-e^{x_1}),
\end{align}
since $\partial_{x_1}\mathrm{Li}_2(-e^{x_1}) = -\log(1+e^{x_1})$, and since the correction does not depend on the other coordinates. In a symplectic basis that is not adapted to the flip, the class $\gamma = \sum_i (n_i A_i + m_i B_i)$ involves both types of coordinates, the cluster transformation~\eqref{eq:flip-cluster} changes the $x_i$ as well, and the generating functions in the two charts are related by a Legendre-type transformation rather than by the simple shift~\eqref{eq:flip-generating}.

Such transformation properties have a natural geometric interpretation. On the space of logarithmic coordinates of each chart, consider the connection
\begin{align}
\nabla = d - \frac{1}{2\pi i\beta}\, \theta, \qquad \theta = \sum_i y_i\,dx_i,
\end{align}
whose curvature is $\Omega/2\pi i\beta$, since $d\theta = -\Omega$. Here, $2\pi i\beta$ plays the role of the Planck constant of the quantisation discussed below. In the adapted basis, 
\begin{align}
\theta' - \theta = -\log(1+e^{x_1})\,dx_1 = d\,\mathrm{Li}_2(-e^{x_1}),
\end{align}
so that the connections on the two charts are gauge equivalent: if $\nabla s = 0$, then $s' = e^{\mathrm{Li}_2(-e^{x_1})/2\pi i\beta}\,s$ satisfies $\nabla' s' = 0$. The local connections, together with these transition functions, thus define a prequantum line bundle $\mathscr L$, i.e.~a line bundle with connection whose curvature is the symplectic form divided by the Planck constant.\footnote{Strictly speaking, this construction is local, on the spaces of logarithmic coordinates: $\mathscr L$ only descends to a line bundle on $\mathcal M_\text{flat}(C)$ itself if its curvature class is integral, i.e.~for $1/\beta \in \Z$, as at $c=1$ (see below).} The consistency of the transition functions around sequences of flips that return to the same network is the five-term relation of the dilogarithm \cite{Fock:2003xxy,Alexandrov:2011ac}.\footnote{The transition functions depend on the choice of gauge, i.e.~of the local primitive $\theta$: in a basis that is not adapted to the flip, the gauge $\sum_i y_i\,dx_i$ produces transition functions that also contain the generating function of the linear change of basis. In the symmetric gauge $\theta_\text{sym} = \frac12 \sum_i (y_i\, dx_i - x_i\, dy_i)$, which is invariant under linear symplectic transformations, the transition function across the flip is instead $e^{L(x_\gamma)/2\pi i\beta}$ in any basis, with $x_\gamma = \log \mathcal X_\gamma$ and $L(x) = \mathrm{Li}_2(-e^x) + \tfrac12\, x \log(1+e^x)$ a form of the Rogers dilogarithm. It is in this gauge that the five-term relation takes its standard form.} 
Charts of Fenchel-Nielsen type are not reached by a single flip, but through an infinite sequence of them, as we will see in \S\ref{sec:flips}, so that the corresponding transition function is an infinite sum of dilogarithms.

The oper Lagrangian $\mathcal L_\text{oper}$ fits naturally into this picture. The restriction of $\mathscr L$ to $\mathcal L_\text{oper}$ is flat, since $\Omega$ vanishes on it. Moreover, $\mathcal L_\text{oper}$ is parametrised by the opers on $C$, which for fixed boundary data form an affine space, so that this flat line bundle has a flat section, unique up to a constant, for any value of $\beta$.\footnote{Since the monodromy map from opers to $\mathcal M_\text{flat}(C)$ is a local biholomorphism that need not be injective, this is strictly a statement about the pull-back of $\mathscr L$ to the space of opers, which is contractible. It also assumes that the transition functions can be continued along the space of opers, i.e.~that $1+\mathcal X_\gamma \neq 0$ and that a branch of $\mathrm{Li}_2$ can be chosen within the domain of each chart.} In a chart in which $\mathcal L_\text{oper}$ is the graph of $dF$, this section is represented by
\begin{align}
        s = e^{F/2\pi i\beta},
\end{align}
since $\nabla s = \frac1{2\pi i\beta}\big(dF - \sum_i y_i\, dx_i\big)\, s = 0$ on $\mathcal L_\text{oper}$. Under the flip, it transforms by the transition function, evaluated on $\mathcal L_\text{oper}$,
\begin{align}
e^{F'/2\pi i\beta} = e^{\mathrm{Li}_2(-e^{x_1})/2\pi i\beta}\,e^{F/2\pi i\beta},
\end{align}
in agreement with~\cref{eq:flip-generating}. The generating function thus defines a flat section of $\mathscr L$ over $\mathcal L_\text{oper}$, which in the language of geometric quantisation is a semi-classical state.

\paragraph{Quantisation}
The semi-classical picture is the starting point of a quantisation of $\mathcal M_\text{flat}(C)$, with Planck constant $2\pi i\beta$. In a chart, this is the geometric quantisation of the space of logarithmic coordinates $(x_i, y_i)$ with the prequantum line bundle $\mathscr L$, in the polarisation whose leaves are the level sets of the $x_i$. The quantum states are the sections of $\mathscr L$ that are covariantly constant in the directions tangent to these leaves; in the gauge $\theta = \sum_i y_i\,dx_i$, which vanishes along the leaves, they are independent of the $y_i$, and hence represented by wavefunctions $\psi(\vec x)$ of the logarithmic coordinates. The coordinates act by $\hat x_i\,\psi = x_i\,\psi$ and $\hat y_i\,\psi = 2\pi i\beta\,\partial_{x_i}\psi$, so that the quantised spectral coordinates $X_{A_i} = e^{\hat x_i}$ act by multiplication with $e^{x_i}$, and $X_{B_i} = e^{\hat y_i}$ by the shift $x_i \mapsto x_i + 2\pi i\beta$. Independently of the polarisation, the quantised spectral coordinates $X_\gamma$, with $\gamma \in \Gamma$, generate the quantum torus
\begin{align}\label{eq:q-beta}
X_\gamma X_\mu = q^{-2\langle\gamma,\mu\rangle}\, X_\mu X_\gamma, 
\end{align}
with $q = e^{-\pi i b^2}$ so that $q^2 = e^{2\pi i\beta}$, which reduces to the Poisson brackets of the spectral coordinates for $\beta \to 0$.\footnote{Here $X_\gamma$ are the quantisations of the modified spectral coordinates of footnote~\ref{fn:modified-coordinates}, i.e.~of the Voros symbols, for which the flip takes the form $1+X_\gamma$; they are also what the Heisenberg-Verlinde operators of \S\ref{sec:HV-operators} compute. } A polarisation corresponds to the choice of a Lagrangian sublattice of $\Gamma$, spanned by $A_1,\ldots,A_N$.

In conformal field theory, the quantum coordinates are realised by the Heisenberg-Verlinde operators of \S\ref{sec:HV-operators}, which act on abelianised conformal blocks. Through $q$-nonabelianisation they compute the Verlinde loop operators on Liouville conformal blocks \cite{HollandsMurugesanI} (see also \cite{Hao:2024vlg} for $c=1$). The joint eigenvectors $\mathcal F^{\mathcal W}_x$ of the commuting operators $X_{A_i}$, with eigenvalues $e^{x_i}$, define a frame of the space of conformal blocks, i.e.~a basis in which states are represented by wavefunctions $\psi(x)$. For a network of Fenchel-Nielsen type, with the $A_i$ the pants cycles,
\begin{align}
X_A = e^{-2\pi i b p}, \qquad X_B = e^{b\,\partial_p},
\end{align}
where $p$ is the internal momentum, so that the shift $x \mapsto x+2\pi i\beta$ corresponds to $p \mapsto p+b$, and the eigenvectors are the Liouville conformal blocks in the corresponding pants decomposition \cite[\S3.3.2]{HollandsMurugesanI}.\footnote{$X_A$ is the Voros symbol of the pants cycle. It differs by the sign $\tau(\hat A) = -1$ from the eigenvalue $-e^{-i\pi a}$, with $a = 2bp$, of the monodromy around the pants cycle, i.e.~from the almost-flat holonomy used in \cite[(3.99)]{HollandsMurugesanI}. The sign is the one-loop sign of exact WKB \cite[\S3.6]{Grassi:2021wpw}: it arises from the prefactor $\lambda_z^{-1/2}$ of the WKB solutions, since $\lambda_z$ has winding number $-1$ along the pants cycle.} 
For a network of Fock-Goncharov type, the eigenvectors are conformal blocks that diagonalise the quantised Fock-Goncharov coordinates of the $A_i$; following \cite{goncharov2019quantum}, we refer to them as Goncharov-Shen blocks, and construct them in~\S\ref{sec:CFT-ab}.

The space of conformal blocks is thus a representation of the quantised algebra of functions on $\mathcal M_\text{flat}(C)$: in each chart, a representation of the quantum torus on wavefunctions of the logarithmic coordinates, and the representations of different charts are related by the intertwiners discussed below. The prequantum line bundle $\mathscr L$ describes the semi-classical limit of this structure. In particular, the semi-classical state defined by the oper Lagrangian, together with its flat section, has a natural quantum counterpart: the conformal block on~$C$. In a given frame, its wavefunction is the conformal block of that frame, regarded as a function of the eigenvalues at fixed complex structure, $\psi(x) = \mathcal F^{\mathcal W}_x(C)$.\footnote{A change of normalisation $\mathcal F^{\mathcal W}_x \mapsto N(x)\,\mathcal F^{\mathcal W}_x$ is a change of trivialisation of $\mathscr L$, and shifts the twist coordinates $y$ by $2\pi i\beta\,\partial_x\log N(x)$; cf.~footnote~\ref{fn:NS-normalisation} for the corresponding difference between the NS and DOZZ normalisations.} Geometric quantisation only determines the leading order of this state, and at this order the identification is the NRS proposal \cite{Nekrasov:2011bc},
\begin{align}\label{eq:oper-WKB}
\log \psi(x) = \frac{F(x)}{2\pi i\beta} + O(\beta^0),
\end{align}
with $F$ the generating function of $\mathcal L_\text{oper}$ in the corresponding chart. Beyond leading order, the identification is supported by the fact that the equations cutting out $\mathcal L_\text{oper}$ are the classical limits of the Ward identities and of the BPZ equation satisfied by conformal blocks.

Across a flip, at which a saddle connection of class $\gamma$ appears, the spectral coordinates of the two networks are related by the cluster transformation~\eqref{eq:flip-cluster}. Upon quantisation, this transformation has to be replaced by one that preserves the relations~\eqref{eq:q-beta} of the quantum torus. Such a transformation is given by conjugation with a function of the quantised spectral coordinate of the saddle connection, which is the quantum cluster transformation \cite{FockGoncharov2009}
\begin{align}\label{eq:flip-quantum}
X'_\mu = \Phi(X_\gamma)^{-1}\, X_\mu\, \Phi(X_\gamma).
\end{align}
Here, $\Phi$ is a quantum dilogarithm, i.e.~a solution of the difference equation
\begin{align}\label{eq:qdilog-difference}
    \frac{\Phi(x+2\pi i\beta)}{\Phi(x)} = \frac1{1+e^{x}},
\end{align}
regarded as a function of $x = \log X_\gamma$. Indeed, since $X_\mu$ acts as a shift of $x$ by $2\pi i\beta\,\langle\gamma,\mu\rangle$, the conjugation in~\eqref{eq:flip-quantum} produces the ratio of $\Phi$ at shifted arguments. For instance, for $\langle \gamma,\mu\rangle = 1$, one finds $X'_\mu = (1+X_\gamma)^{-1}X_\mu$, which is the quantisation of~\cref{eq:flip-cluster}.

As in the semi-classical picture, the transformation is simplest in a symplectic basis adapted to the flip, with $A_1 = \gamma$. Since the flip leaves the coordinates $x_i$ invariant, it preserves the polarisation, and it therefore acts on the wavefunctions by multiplication,
\begin{align}\label{eq:flip-wavefunction}
\psi' = \Phi(x_1)\,\psi .
\end{align}
This is the quantisation of the transition function $e^{\mathrm{Li}_2(-e^{x_1})/2\pi i\beta}$ of $\mathscr L$. Indeed, the difference equation~\eqref{eq:qdilog-difference} is the quantisation of the differential equation $\partial_x \mathrm{Li}_2(-e^x) = -\log(1+e^x)$, so that its solutions satisfy
\begin{align}
\log\Phi(x) = \frac{\mathrm{Li}_2(-e^x)}{2\pi i\beta} + O(\beta^0),
\end{align}
and~\cref{eq:flip-wavefunction}, applied to the wavefunction~\eqref{eq:oper-WKB} of the oper state, reduces to the transformation~\eqref{eq:flip-generating} of the generating function at leading order in $\beta$.

Along a sequence of flips, however, it is not possible to choose a basis adapted to all of them, since the classes $\gamma_k$ of the saddle connections differ from flip to flip. In a fixed basis, for instance one adapted to a pants cycle $A$, the quantised spectral coordinate $X_{\gamma_k}$ of the $k$-th saddle connection is then not a function of the $x_i$ alone, but involves the shift operators $X_{B_i}$. The $k$-th flip still acts on the wavefunctions by the quantum dilogarithm of $X_{\gamma_k}$,
\begin{align}\label{eq:flip-operator}
    \psi' = \Phi(X_{\gamma_k})\,\psi,
\end{align}
which now acts as an operator, i.e.~as a power series in $X_{\gamma_k}$, rather than by multiplication. For a sequence of flips whose saddle connections differ by multiples of the pants cycle $A$, up to flavour cycles, as for the flips approaching a network of Fenchel-Nielsen type, the operators $X_{\gamma_k}$ are related to $X_{\gamma_0}$ by powers of $X_A$, up to central factors, and the composition of the flips is an ordered product of the operators $\Phi(X_{\gamma_k})$.

The difference equation~\eqref{eq:qdilog-difference} only determines $\Phi$ up to a factor that is periodic under $x \mapsto x+2\pi i\beta$, which is fixed by analyticity requirements. Which solution is relevant depends on $q$. For $|q| = 1$, i.e.~$b \in \R$, it is Faddeev's non-compact quantum dilogarithm \cite{Faddeev:1993rs},
\begin{align}
\Phi(x) = \Phi_b\Big(\frac{x + \pi i b^2}{2\pi b}\Big)^{-1}, \qquad \text{with} \quad \frac{\Phi_b\big(z - \tfrac{ib}2\big)}{\Phi_b\big(z + \tfrac{ib}2\big)} = 1 + e^{2\pi b z}.
\end{align}
For $|q|<1$, the difference equation is instead solved by the compact quantum dilogarithm $\Phi(x) = (-e^x;q^2)_\infty$, which will appear in~\S\ref{sec:flips}.

Finally, sequences of flips that return to the same spectral network have to compose to the identity. For the quantum cluster transformations~\eqref{eq:flip-quantum}, this consistency condition is the pentagon identity of the quantum dilogarithm, which is the quantisation of the five-term relation of the classical dilogarithm. Frames of Fenchel-Nielsen type are not reached by a finite number of flips, but through infinite sequences of them, and Fenchel-Nielsen frames for different pants decompositions are related to one another by fusion kernels \cite{Ponsot:1999uf}.

\paragraph{The case $c=1$}
The case $c=1$, i.e.~$b = i$ and hence $\beta = 1$, is special in two related respects. First, $q^2 = 1$, so that the quantum torus~\eqref{eq:q-beta} becomes commutative: all quantised spectral coordinates $X_\gamma$, and hence all Verlinde loop operators, commute with one another. Second, the prequantum line bundle $\mathscr L$ becomes a genuine line bundle on $\mathcal M_\text{flat}(C)$. For general $\beta$, $\mathscr L$ is only defined locally, on the spaces of logarithmic coordinates of the charts: since $\Omega$ integrates to $(2\pi i)^2$ over the torus spanned by the arguments of $\mathcal X_A$ and $\mathcal X_B$, its curvature class $\Omega/2\pi i\beta$ is not integral, and correspondingly the transition functions $e^{\mathrm{Li}_2(-e^x)/2\pi i\beta}$ are not single-valued functions of the spectral coordinates. At $\beta = 1$, the curvature class is integral, and $\mathscr L$ is the dilogarithm line bundle on $\mathcal M_\text{flat}(C)$ of \cite{Alexandrov:2011ac,Neitzke:2011za,freed2023dilogarithm,Coman:2020qgf,Hao:2024vlg}. One then expects the quantum theory to live on $\mathcal M_\text{flat}(C)$ itself, as in the semi-classical picture, without the need to choose a polarisation. \footnote{More generally, for $\beta = p/k$ with $p,k$ coprime, $q^2$ is a primitive $k$-th root of unity, so that the elements $X_\gamma^k$ are central. The quantum torus then becomes an algebra over the functions on $\mathcal M_\text{flat}(C)$, with generic irreducible representations of dimension $k^N$ \cite{BonahonLiu2007,FockGoncharov2009}, and one may expect the Liouville conformal blocks at generic momenta to form a vector bundle of rank $k^N$ over $\mathcal M_\text{flat}(C)$. The prequantum line bundle $\mathscr L$, on the other hand, exists on $\mathcal M_\text{flat}(C)$ only for $p=1$. For $p>0$ these values of $\beta$ correspond to the central charges $c_{p,k} = 1-6(p-k)^2/pk$ of the minimal models, where the representation theory of the Virasoro algebra, and the free-field construction through screening charges, change qualitatively.}

This is made explicit by the Zak transform of the wavefunctions,
\begin{align}
(Z\psi)(x,y)=\sum_{n \in \Z^N} e^{(x+2\pi i n)\cdot y/2\pi i}\,\psi(x+2\pi in).
\end{align}
Relabelling the sum shows that $Z\psi$ is quasi-periodic,
\begin{align}
(Z\psi)(x+2\pi i n, y) = (Z\psi)(x,y), \qquad (Z\psi)(x, y+2\pi i n) = e^{n\cdot x}\, (Z\psi)(x,y),
\end{align}
and that the quantised spectral coordinates act on it by multiplication, $X_{A_i}$ with $e^{x_i}$ and $X_{B_i}$ with $e^{-y_i}$. Thus $Z\psi$ is a function on $\mathcal M_\text{flat}(C)$, namely the amplitude of the state $\psi$ at the point with spectral coordinates $(e^{x},e^{-y})$. 

In terms of the coordinate $y' = -y$, for which $X_{B_i} = e^{y'_i}$, the quasi-periodicity reads $(Z\psi)(x,y'+2\pi i n) = e^{-n\cdot x}(Z\psi)(x,y')$, which is the transformation law of a section of the dual bundle $\mathscr L^{-1}$.\footnote{Sections of $\mathscr L$ at $2\pi i\beta = 2\pi i$ transform instead with $e^{+n\cdot x}$: the connection form $\frac1{2\pi i}\sum_i y_i\,dx_i$ changes by $d(n\cdot x)$ under $y \mapsto y + 2\pi i n$, and invariance of the connection forces this factor. Since the amplitude of a state is its pairing with the joint eigenvectors of the $X_\gamma$, which transform as sections of $\mathscr L$, it is a section of the dual. The shifts in $x$ and $y$ are compatible, $e^{2\pi i\, n\cdot m}=1$, precisely because the curvature class is integral. Reversing the orientation convention, i.e.~$\beta \to -\beta$, would exchange $\mathscr L$ and $\mathscr L^{-1}$.} At $c=1$, the quantum states are thus sections of $\mathscr L^{-1}$ over $\mathcal M_\text{flat}(C)$, on which the spectral coordinates act as functions, so that no choice of polarisation is needed. This agrees with \cite[\S1.8, \S7.7]{Hao:2024vlg}, where the joint eigenvectors of the Verlinde loop operators, i.e.~the states supported at a single point of $\mathcal M_\text{flat}(C)$, are shown to form a sheaf, conjectured to be generically a line bundle with curvature $\Omega/2\pi i$.\footnote{The conventions of \cite{Hao:2024vlg} differ from ours by the sign of the exponent in the Zak transform, i.e.~by an orientation. }
Across a flip, the trivialisations are expected to be related by the classical transition functions $\xi\,e^{\mathrm{Li}_2(\pm e^{x})/2\pi i}$ \cite[\S6.7]{Hao:2024vlg}, where the constant $\xi$ is the freedom of a flat twist.

In particular, the Zak transform of the oper wavefunction $\psi(x) = \mathcal F^{\mathcal W}_x(C)$ is
\begin{align}
\tau(x,y) = \sum_{n \in \Z^N} e^{(x+2\pi i n)\cdot y/2\pi i}\,\mathcal F^{\mathcal W}_{x+2\pi in}(C).
\end{align}
For large $x$ and $y$, where $\psi \simeq e^{F/2\pi i}$, stationary phase shows that it is concentrated at $y = -\partial_x F$, i.e.~at the point $(x,\partial_xF)$ of the oper Lagrangian, so that it is the counterpart of the semi-classical state of the oper Lagrangian. For a suitably normalised frame of Fenchel-Nielsen type, $\tau$ is the isomonodromic $\tau$-function, which is the content of the Kyiv formula \cite{Gamayun:2012ma,Iorgov:2014vla}. 

\paragraph{The matrix model}
In the matrix model realisation of \S\ref{sec:MM}, the frames correspond to choices of integration cycles for the eigenvalues, i.e.~to Lefschetz thimbles, which are determined by the spectral network and change with it. Each eigenvalue is a screening charge, and adding a screening charge shifts the internal charge by $b$, i.e.~shifts the coordinate $x$ by $2\pi i\beta$. The $\beta$-ensemble integrals at integer numbers of eigenvalues therefore probe the wavefunctions on a lattice of spacing $2\pi i\beta$. The above picture predicts that, across a flip, these integrals transform by the corresponding discrete version of the quantum-dilogarithm rule in $X_\gamma$. This rule can be computed exactly, which we do for the flips of the four-punctured sphere in \S\ref{sec:flips}. The result is a $q^2$-binomial identity, whose generating function is, formally, the compact quantum dilogarithm $(-X_\gamma;q^2)_\infty$, which solves the same difference equation~\eqref{eq:qdilog-difference}.

\subsection{Examples of free-field correlators}\label{sec:FFexamples}

In this section we work through a few examples of free-field correlators. We start with the Gaussian matrix model, which is defined with respect to a particularly simple degenerate network: the spectral covering has one double branch-point and changing the phase $\vartheta$ merely rotates the network. We comment on how the large $N$ limit might be thought of as introducing a non-trivial dependence on $\vartheta$, and identify the large $N$ partition function at the Fenchel-Nielsen phase with the 4d $\mathcal{N}=2$ partition function of a free hypermultiplet. 

We continue with studying three and four-point correlators on the sphere. The associated families of degenerate networks for these theories do undergo topology changes when the phase $\vartheta$ is varied, but fewer than the resolved family. Using the additional insights gained in the previous example, we argue that the large $N$ matrix model partition functions at the FN phase precisely reproduce the corresponding Liouville blocks (that is, square-root of 3-point function times  Virasoro conformal block). Along the way we also analyse examples of free-field correlators that are defined with respect to FG-type networks. 

\subsubsection{Gaussian matrix model}\label{sec:gaussian+flip}

We start with the Gaussian matrix model with potential 
\begin{align}
    W^\text{mat}(y) =  \frac{y^2}{2}
\end{align}
on the complex plane with an irregular singularity at $y=\infty$. This potential is associated with the singular spectral curve
\begin{align}
    \Sigma^\text{sing}: \quad x^2 - y^2 = 0,
\end{align}
which has a double branch-point at $y^*=0$ and is defined by the quadratic differential\footnote{The additional minus-sign appears because the spectral curve is defined by $x^2+\phi_2=0$.}
\begin{align}
    - \phi_2^\text{sing} = \left(\lambda_1^\text{sing}\right)^2, \quad \text{with}~~ \lambda_1^\text{sing}= - y \, dy.
\end{align}

\begin{figure}[h]
   \centering
  \includegraphics[width=0.53\linewidth]{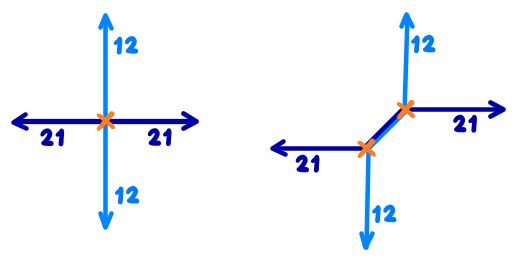}
    \caption{Left: degenerate network $\mathcal{W}^{\vartheta=0}_\text{deg}$. Right: resolved spectral network $\mathcal{W}^{\vartheta=0}(\mu)$. Changing the phase $\vartheta \mapsto \vartheta + \pi$ exchanges the labels $12 \leftrightarrow 21$. }
    \label{fig:gaussian-matrix-model}
\end{figure}

The associated family of degenerate networks $\mathcal{W}^{\vartheta}_\text{deg}$ consists of four trajectories emitted by the double branch-point. For $\vartheta=0$, the two 21-trajectories run along the real axis and the two 12-trajectories along the imaginary axis. This network is illustrated on the left in \cref{fig:gaussian-matrix-model}. Changing $\vartheta \mapsto \vartheta+ \alpha$ rotates the complete network anti-clockwise by an angle $\alpha/2$, so that the 12-trajectories run along the real axis at $\vartheta=\pi$. 

The $12$-trajectories correspond to steepest descent paths for the potential $W^\text{mat}$, while the $21$-trajectories correspond to steepest asscent lines. All matrix model eigenvalues $y_s$ are localised near the double branch-point, and are allowed to move along the union of the two 12-trajectories. 

The matrix model partition function is given by 
\begin{align}\label{eqn:ZMMc=1}
    Z_{\vartheta}^{\beta-\text{mat}} = \frac{1}{N!} \int_{\Gamma_\vartheta} \, \prod_{s=1}^N \, dy_s \prod_{1 \le s < t \le N} (y_s-y_t)^{2\beta} \,\prod_{s=1}^N \, \exp \left( \frac{y_s^2}{\hbar} \right),
\end{align}
where $\vartheta =\text{arg}(\hbar)$. Note that this has the form of Mehta's integral. Specifically, at $\vartheta = \pi$, when $\hbar = -h < 0$, we may choose the integration cycle to be
\begin{align}
\Gamma_{\vartheta = \pi} = \{y_s \in \mathbb{R}: ~y_1> y_2 > \ldots > y_N\}.
\end{align}
The partition function can then be computed using Mehta's integral formula
\begin{align}
\begin{aligned}\label{eqn:Mehta}
   & \frac{1}{(2 \pi)^\frac{N}{2}} \int_{\mathbb{R}^N} \, \prod_{s=1}^N \, dy_s \prod_{1 \le s < t \le N} |y_s-y_t|^{2\beta} \,\prod_{s=1}^N \, \exp \left( -\frac{y_s^2}{ h } \right) = \\
   & \qquad = \, \left(\frac{h}{2} \right)^{\frac{N}{2} + \beta \frac{N(N-1)}{2}} \prod_{s=1}^{N} \, \frac{\Gamma(1+\beta s)}{\Gamma(1+\beta)},
\end{aligned}
\end{align}
which is valid when $h>0$ and $\Re(\beta) \ge 0$.\footnote{More precisely, when $\Re(\beta)>-1/N$.} Note that this excludes the choice $b \in \mathbb{R}$, but includes the choice $b \in i \mathbb{R}$. 

We find that
\begin{align}
\begin{aligned} \label{eqn:Zc=1phase}
  Z_{\vartheta=\pi}^{\beta-\text{mat}} &=  \left(\frac{h}{2} \right)^{\frac{N}{2} + \beta \frac{N(N-1)}{2}} \prod_{s=1}^{N} \, \frac{\Gamma(\beta s)}{\Gamma(\beta)} \,.
\end{aligned}
\end{align}
Analytically continuing \cref{eqn:Zc=1phase}  to $\hbar \in \mathbb{C}$ yields 
\begin{align}\label{eqn:Zc=1AC}
Z^{\beta-\text{mat}}_{\vartheta=\pi}(\hbar) =   \left(-\frac{\hbar}{2} \right)^{\frac{N}{2} + \beta \frac{N(N-1)}{2}} \prod_{s=1}^{N} \, \frac{\Gamma(\beta s)}{\Gamma(\beta)}\,.
\end{align}

\begin{remark}
It is also possible to take $\Gamma_{\vartheta}=\mathbb{R}^N$ to be the full Lefschetz thimble. In that case the integrand of \cref{eqn:ZMMc=1} is not single-valued on the integration cycle, but we can use the identity
\begin{align}
\begin{aligned}\label{eq:Vandermonde-comb}
 \int_{\mathbb{R}^N} \, \prod_{s=1}^N \, d y_s \, \prod_{s<t} \, (y_s-y_t)^{2 \beta} &=   \sum_{\sigma \in S_N} e^{2 \pi i \beta \, \text{Inv}(\sigma)} \int_{y_1 > y_2 > \ldots > y_N} \prod_{s=1}^N \, d y_s \, \prod_{s<t} \, |y_s-y_t|^{2 \beta} \\
  & = \, \frac{1}{N!} \, \prod_{s=1}^{N} \left( \frac{1-e^{2 \pi i s \beta}}{1-e^{2 \pi i \beta}} \right) \int_{\mathbb{R}^N} \, \prod_{s=1}^N \, d y_s \, \prod_{s<t}  |y_s-y_t|^{2 \beta}, 
\end{aligned}  
\end{align}
where Inv$(\sigma)$ counts the number of inversions of the permutation $\sigma$, to express the resulting partition function as
\begin{align}
\begin{aligned} \label{eqn:Zc=1phase-prime}
  \tilde{Z}_{\vartheta=\pi}^{\beta-\text{mat}} &=   \left(\frac{h}{2} \right)^{\frac{N}{2} + \beta \frac{N(N-1)}{2}} \prod_{s=1}^{N} \left( \frac{1-e^{2 \pi i s \beta}}{1-e^{2 \pi i \beta}}  \right)   \frac{\Gamma(\beta s)}{\Gamma(\beta)} \\
  &=  \left(- 1 \right)^{\beta \frac{N(N-1)}{2}}  \left(\frac{h}{2} \right)^{\frac{N}{2} + \beta \frac{N(N-1)}{2}} \prod_{s=1}^{N} \, \frac{\Gamma(1-\beta)}{\Gamma(1-\beta s)}\,,
\end{aligned}
\end{align}
where in the last step we have simplified the expression using the gamma-function identity $\Gamma(x)\Gamma(1-x) = \pi/\sin(\pi x)$. Note that the formulae~\cref{eqn:Zc=1phase} and~\cref{eqn:Zc=1phase-prime} are related by mapping $\Gamma(x)$ to $1/\Gamma(1-x)$.
\end{remark}

The partition function~\eqref{eqn:ZMMc=1} can be calculated at other phases~$\vartheta$ by simply rotating the variables $y_s \mapsto e^{\,\alpha/2} \, y_s$. This yields the same result as the analytic continuation~\eqref{eqn:Zc=1AC}, with the underlying reason that the degenerate network $\mathcal{W}^\vartheta_\text{deg}$ does not undergo any topology changes when we vary the phase. The partition function of the finite~$N$ matrix model is thus invariant under changing the phase, i.e.~
\begin{align}
Z^{\beta-\text{mat}}_{\vartheta}(\hbar) = Z^{\beta-\text{mat}}_{\vartheta=\pi}(\hbar)
\end{align}
for any $\vartheta$.

\paragraph{Large $N$}
The picture changes in the double scaling limit $N \to \infty$ while $\hbar \to 0$, in which it is conventional to treat the combination $\hbar N$ as a continuous parameter. 

Indeed, let us rewrite the product of gamma functions $\Gamma(b x)$ in terms of the double Barnes gamma functions $\Gamma_b(x)$, using the relation
\begin{align}\label{eqn:Gamma-Barnes}
    \Gamma(b x) = \sqrt{2 \pi} \, b^{bx-\frac{1}{2}} \frac{\Gamma_b(x)}{\Gamma_b(x+b)}.
\end{align}
More precisely, the Barnes gamma function $\Gamma_b(x)$ is only defined for $\Re(b)>0$. For $\Re(ib)>0$ we can instead use the alternative function $\widehat\Gamma_b(x) = 1/\Gamma_{ib}(-ix+ib)$, which obeys the difference relation
\begin{align}\label{footnote:BarnesGammab}
\Gamma(b x) = \sqrt{2 \pi} \, (ib)^{bx-\frac{1}{2}} \frac{\widehat{\Gamma}_b(x)}{\widehat{\Gamma}_b(x+b)}.    
\end{align}
We find that\footnote{Since the Barnes gamma function $\Gamma_b(x)$ has  simple poles at $x = -(mb + n/b)$ for $m,n \in \mathbb{N}_{\ge 0}$ and no zeroes, the function $\widehat{\Gamma}_b(x)$ is entire with zeroes at $x= b + (mb + n/b) $ for $m,n \in \mathbb{N}_{\ge 0}$. This implies that \cref{eqn:ZmatGaussianhatGamma} is finite and well-defined. }
\begin{align}\label{eqn:ZmatGaussianhatGamma}
Z^{\beta-\text{mat}}(\hbar) = \left(-\hbar/2 \right)^{\frac{N}{2}}   \left(i b \hbar/2 \right)^{\beta \frac{N(N-1)}{2}}\, \left( \frac{\widehat{\Gamma}_b(0)^N}{\widehat{\Gamma}_b(-b)^N}\right) \frac{\widehat{\Gamma}_b(-bN)}{\widehat{\Gamma}_b( 0)}\,.
\end{align}
The ``analytic continuation'' from the regime $\Re(ib)> 0$ to $\Re(b)>0$ amounts to replacing $\widehat{\Gamma}_b(x)$ with $\Gamma_b(x)$ and $ib$ in the prefactor with $-b$.\footnote{Note that once we replace $\widehat{\Gamma}_b(x)$ with $\Gamma_b(x)$, simple poles are introduced in the numerator and denominator. Also note that, for any choice of $b$ such that
$\Re{b} > 0$ and $\Re(ib) > 0$, both functions $\Gamma_b(x)$ and $\widehat{\Gamma}_b(x)$ exist and obey shift equations that
are essentially the same. This implies that their ratio is essentially an elliptic function with periods $b$ and $b^{-1}$.}

Introducing the filling fraction
\begin{align}\label{eqn:muhbarN}
\mu = \hbar \beta N,
\end{align}
the large $N$ partition function can be formulated as
\begin{align}\label{eqn:ZGaussGammab}
  Z^{\beta-\text{mat}}(\hbar,\mu) = (-\hbar/2)^{\frac{\mu}{2 \hbar \beta}}   \left(i b \hbar/2 \right)^{ \frac{ \mu(\mu+\hbar \beta)}{2\hbar^2 \beta}}\, \left( \frac{\widehat{\Gamma}_b(0)}{\widehat{\Gamma}_b(-b)} \right)^{\frac{\mu}{\hbar \beta}}  \, \frac{\widehat{\Gamma}_b (\frac{\mu}{ \hbar b})}{\widehat{\Gamma}_b(0)}\,,
\end{align}
where we used $\mu/(\hbar b) = -bN$. This partition function is defined with respect to the smooth spectral curve
\begin{align}\label{eqn:gaussian-spectral-curve}
    \Sigma: \qquad x^2 - y^2 +  \frac{\mu}{\pi i}  =0,
\end{align}
which indeed has a compact 1-cycle $A$ with
\begin{align}
\oint_A x\, dy = \mu.
\end{align}
 
In the family of (regular) spectral networks $\mathcal{W}^{\vartheta}(\mu)$ associated with \cref{eqn:gaussian-spectral-curve}, the double branch-point has split into two simple branch-points at $y_\pm^*= \pm \sqrt{\mu/\pi i}$. The spectral network $\mathcal{W}^{\vartheta=\pi}(\mu)$ is, for instance, illustrated on the right in \cref{fig:gaussian-matrix-model}. \emph{If} $\mu$ were thought of as an arbitrary complex parameter, we would find that the family of networks $\mathcal{W}^{\vartheta}(\mu)$ undergoes topology changes at the phases
\begin{align}\label{eqn:BPSphasec=1}
\vartheta_\text{BPS} = \text{arg}(\mu) ~\text{and}~\vartheta_{\overline{\text{BPS}}} = \text{arg}(\mu) +\pi,
\end{align}
corresponding to the two active BPS rays of the associated 4d $\mathcal{N}=2$ theory $T^\text{4d}[C]$. Compare this with the original (fixed) definition $\mu = \hbar \beta N$, for which (with $\Re(\beta) \ge 0$) we would only see the topology change at the phase $\vartheta_\text{BPS} = \arg(\mu)$.
 
The introduction of the filling fraction $\mu$ brings a factor $\hbar$ into the argument of the double Barnes function $\widehat{\Gamma}_b(\mu/\hbar b)$. \emph{If} $\mu \in \mathbb{C}$ were an arbitrarily fixed parameter, the Borel sum of the asymptotic $\hbar$-expansion of the free energy $\log Z^{\beta-\text{mat}}(\hbar,\mu)$ would \emph{no longer} be independent of the phase. Instead, we would find that the Borel sum of $\log Z^{\beta-\text{mat}}(\hbar,\mu)$ undergoes Stokes jumps at all phases $\vartheta$ for which\footnote{Note that the same is true for the analytically continued partition function to $\Re(b)>0$.}
\begin{align}
    \Re \left( e^{-i \vartheta} \, \frac{\mu}{b} \right) = 0.
\end{align}
This agrees with the BPS phases~\eqref{eqn:BPSphasec=1} iff $b \in i \mathbb{R}$.
 
In fact, the non-perturbative large~$N$ partition function would be given by\footnote{We have not been able to find a reference, but have learned a possible method to prove this result from Murad Alim. The analytic continuation to $\Re(b)>0$ is obtained by replacing $\widehat{\Gamma}_b(x)$ with $\Gamma_b(x)$.}
\begin{align}
\begin{aligned}\label{eq:c=1Zflip}
    Z^{\beta-\text{mat}}_\vartheta(\hbar, \mu) \propto ~ \widehat{\Gamma}_b\left(Q- \frac{\mu}{ \hbar b} \right) \qquad \text{for} ~~   \Re \left( e^{-i \vartheta} \, \frac{\mu}{b} \right)   > 0, \\
    Z^{\beta-\text{mat}}_\vartheta(\hbar, \mu) \propto~ \widehat{\Gamma}_b\left( \frac{\mu}{ \hbar b } \right) \qquad \text{for} ~~   \Re \left( e^{-i \vartheta} \, \frac{\mu}{b} \right)  < 0,
\end{aligned}
\end{align}
with Stokes jumps
\begin{align}\label{eq:c=1Stokes}
    S (\hbar, \mu) \propto \widehat S_b\Big(\frac{\mu}{\hbar b}\Big), \qquad \widehat S_b(x) := \frac{\widehat{\Gamma}_b(x)}{\widehat{\Gamma}_b(Q-x)}.
\end{align}
 
The function $\widehat S_b$ is characterised by $\widehat S_b(Q/2) = 1$ together with the shift relations
\begin{align}\label{eq:Stokes-shift}
    \widehat S_b(x+b) = 2\sin(\pi b x)\, \widehat S_b(x), \qquad \widehat S_b(x+b^{-1}) = \frac{\widehat S_b(x)}{2\sin(\pi x/b)},
\end{align}
which follow from the difference relation~\eqref{footnote:BarnesGammab} and its counterpart for shifts by $b^{-1}$. Equivalently, $\widehat S_b(x) = 1/S_{ib}(ib - ix)$ in terms of the double sine function $S_{b}(x) = \Gamma_{b}(x)/\Gamma_{b}(Q-x)$. Let $q = e^{-\pi i b^2}$, $\tilde q = e^{\pi i/b^2}$, and $B_{2,2}(x) = (x-Q/2)^2 - (b^2+b^{-2})/12$ be the second Bernoulli polynomial. Off the line $b^2<0$, $\widehat S_b$ can be written as a ratio of infinite Pochhammer symbols $(x;p)_\infty = \prod_{k=0}^\infty (1-xp^k)$:
\begin{align}
\begin{aligned}
    \widehat S_b(x) &= e^{\frac{\pi i}{2} B_{2,2}(x)}\, \frac{(q^{-2}\, e^{-2\pi i b x}\,;\,q^{-2})_\infty}{(\tilde q^{-2}\, e^{2\pi i x/b}\,;\,\tilde q^{-2})_\infty}, \qquad  && \textrm{for} \quad \Im(b^2) > 0,\\
    \widehat S_b(x) &= e^{-\frac{\pi i}{2} B_{2,2}(x)}\, \frac{(q^{2}\, e^{2\pi i b x}\,;\,q^{2})_\infty}{(\tilde q^{2}\, e^{-2\pi i x/b}\,;\,\tilde q^{2})_\infty}, \qquad && \textrm{for} \quad \Im(b^2) < 0.
\end{aligned}
\end{align}

At $x = \mu/(\hbar b)$ we have $e^{\mp 2\pi i b x} = e^{\mp 2\pi i \mu/\hbar}$ and $e^{\pm 2\pi i x/b} = e^{\mp 2\pi i\mu/(\hbar\beta)}$. For $\Im(b^2)>0$, the numerator is thus a compact quantum dilogarithm in $e^{-2\pi i\mu/\hbar}$ with base $q^{-2} = e^{-2\pi i\beta}$. Its logarithm behaves as $\mathrm{Li}_2(e^{-2\pi i\mu/\hbar})/(2\pi i b^2)$ as $b^2 \to 0$, which is the Kontsevich-Soibelman factor of a hypermultiplet with central charge $\mu$ (cf.~\S\ref{sec:quantum-charts}). The denominator is its modular dual under $b \leftrightarrow b^{-1}$. On the line $b^2<0$ of the matrix model, where $|q| = |\tilde q| = 1$, neither product converges. There the Stokes factor is defined by~\cref{eq:c=1Stokes} itself, i.e.~by the non-compact quantum dilogarithm, and the two product expressions are its expansions on either side of the line.
 
Precisely at the critical phases $\vartheta_\text{BPS}$ and $\vartheta_{\overline{\text{BPS}}}$, it is natural to consider the average partition function. At phase $\vartheta_\text{BPS}$, the average partition function is given by
\begin{align}\label{eq:c=1Zav}
Z^{\beta-\text{mat}}_{\vartheta_\text{BPS}}(\hbar, \mu) \propto \, \sqrt{\widehat{\Gamma}_b\left(\frac{\mu}{ \hbar b} \right) \widehat{\Gamma}_b\left(Q- \frac{\mu}{ \hbar b} \right)} = \left( \widehat{\Upsilon}_b \left( \frac{\mu}{ \hbar b } \right) \right)^{-1/2},
\end{align}
where
\begin{align}
    \widehat{\Upsilon}_b(x) := \frac{1}{\Upsilon_{ib}(ib - ix)} = \frac{1}{\widehat\Gamma_b(x)\,\widehat\Gamma_b(Q-x)},
\end{align}
in parallel with $\widehat\Gamma_b(x) = 1/\Gamma_{ib}(ib - ix)$ and $\Upsilon_b(x) = 1/(\Gamma_b(x)\Gamma_b(Q-x))$. Note that this is also the partition function associated with $\mu$ defined through \cref{eqn:muhbarN}. The average partition function at phase $\vartheta_{\overline{\text{BPS}}}$ is the same (but not detectable strictly through the matrix model analysis).
 
The analytic continuations (from $\Re(ib)>0$ to $\Re(b)>0$) of the expressions~\cref{eq:c=1Zflip} -- \eqref{eq:c=1Zav} are the standard $b$-deformations of the formulae in \S5.3 of~\cite{Hollands:2021itj}. They replace $\widehat\Gamma_b$, $\widehat S_b$ and $\widehat\Upsilon_b$ by $\Gamma_b$, $S_b$ and $\Upsilon_b$. Note that $S_b$ satisfies the same shift relation under $x \mapsto x+b$ as $\widehat S_b$, but the inverse relation under $x \mapsto x+b^{-1}$, $S_b(x+b^{-1}) = 2\sin(\pi x/b)\, S_b(x)$. The two functions differ by a factor that is periodic under both shifts, as for $\Gamma_b$ and $\widehat\Gamma_b$. In particular, the analytic continuation of \cref{eq:c=1Zflip} computes the 4d $\mathcal{N}=2$ partition function of a free hypermultiplet with mass $\mu$, which only has a one-loop contribution, in either the topological string or the anti-topological string normalisation. The analytic continuation of \cref{eq:c=1Zav} computes the same partition function in the CFT normalisation.

\begin{remark}
Eq.~\eqref{eqn:Zc=1phase-prime} can be rewritten as
\begin{align}
\tilde{Z}^{\beta-\text{mat}}(\hbar,N) = \left(-\hbar/2 \right)^{\frac{N}{2}}   \left(\hbar/2 i b \right)^{\beta \frac{N(N-1)}{2}}\, \left( \frac{\widehat{\Gamma}_b(Q)^N}{\widehat{\Gamma}_b(Q+b)^N} \right) \frac{\widehat{\Gamma}_b(Q+ bN)}{\widehat{\Gamma}_b(Q)}\,,
\end{align}
which in terms of the filling fraction $\mu$ reads
\begin{align}
\begin{aligned}
  \tilde{Z}^{\beta-\text{mat}}(\hbar,\mu) &= (-\hbar/2)^{\frac{\mu}{2 \hbar \beta}}   \left(\hbar/2 i b \right)^{ \frac{ \mu(\mu+\hbar \beta)}{2\hbar^2 \beta}}\, \left( \frac{\widehat{\Gamma}_b(Q)}{\widehat{\Gamma}_b(Q+b)} \right)^{\frac{\mu}{\hbar \beta}}  \, \frac{\widehat{\Gamma}_b(Q-\frac{\mu}{ \hbar b})}{\widehat{\Gamma}_b (Q)} \\
  & \propto \widehat{\Gamma}_b(Q-\frac{\mu}{ \hbar b}).
  \end{aligned}
\end{align}
Note that this is proportional to the large $N$ partition function across the wall. This may not be a coincidence as the matrix model partition function, for different choices of contours, and the Borel-summed solutions obey similar difference equations. 
\end{remark}

\begin{remark}

Following the line of this paper, it would have been natural to instead consider the matrix model partition function~\eqref{eq:two-beta-mm-eigenvalues}, which is defined with respect to both types of Liouville screening charges, and therefore contains integrals along both types of spectral network trajectories. Even so, the underlying spectral network would be degenerate and does not undergo any topology changes when varying the phase. We therefore do not expect this generalised partition function to encode Stokes jumps (at finite $N$) either (although it may resolve issues at large $N$ \cite{Marino:2022rpz}). We will argue in \S\ref{sec:CFT-ab} that it is more promising to define a new matrix model partition function with respect to the smooth spectral curve $\Sigma$.  
\end{remark}

\subsubsection{Three-point correlators}\label{sec:FF3ptfunction}

Consider the matrix model potential
\begin{align}
    W^\text{mat}(y) =  \mu_0 \log y +  \mu_1 \log (y-1),
\end{align}
on the sphere with punctures at $y=0,1$ and $\infty$. This potential is associated with the singular spectral curve
\begin{align}
\Sigma^\textrm{sing}: \quad x^2 -  \left( \frac{\mu_0}{y} + \frac{\mu_1}{y-1} \right)^2 = 0,
\end{align}
which has a double branch-point at $y^*= \mu_0/(\mu_0+\mu_1)$ and is defined by the quadratic differential
\begin{align}\label{eq:MM-3pt-phi2}
    \phi_2^\text{sing} = - \left( \frac{\mu_0}{y} + \frac{\mu_1}{y-1} \right)^2 dy^{ 2}.
\end{align}
Without loss of generality, we assume that $\mu_k > 0$ and  arg$(\hbar) = \vartheta$. We also define
\begin{align}
\lambda^\text{sing}_1 = - \left( \frac{\mu_0}{y} + \frac{\mu_1}{y-1} \right) dy.
\end{align}

\begin{figure}[h]
   \centering
  \includegraphics[width=0.8\linewidth]{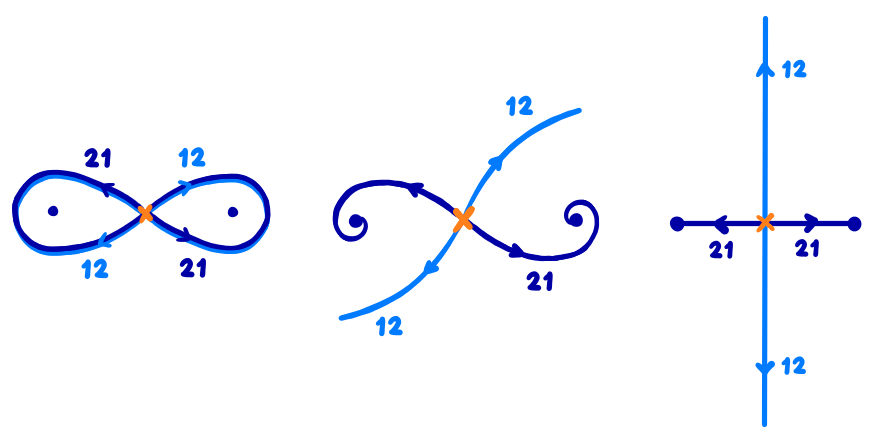}
    \caption{Degenerate networks defined by $\phi^\text{sing}_2$ in eq.~\eqref{eq:MM-3pt-phi2} for $\mu_0=\mu_1=1$. Left: At phase $\vartheta = \pi/2$ the network is of degenerate Fenchel-Nielsen type. Middle: For phases $\pi/2<\vartheta<\pi$ the network starts to unwind itself. Right: The network is simplest at $\vartheta = \pi$ (mod $\pi$).}
    \label{fig:MM-3pt-contours}
\end{figure}

The associated family of degenerate networks $\mathcal{W}^\vartheta_\text{deg}$, when $\vartheta$ varies from $0$ to $2\pi$, is illustrated in Fig.~\ref{fig:MM-3pt-contours}. The spectral network is the simplest at phases $\vartheta = 0$ (mod $\pi$). At phase $\vartheta = 0$ it consists of two horizontal 12-trajectories that start at the branch-point $y^*$ and flow into the punctures at $y=0$ and $y=1$, together with two vertical 21-trajectories that start at the branch-point $y^*$ and flow into the puncture at $y=\infty$. If the phase is varied, the trajectories start winding around the punctures. The phase $\vartheta=\pi/2$ (mod $\pi$) is special since all trajectories of the network are compact. That is, at this phase the degenerate network is of FN type. 

All eigenvalues of the matrix model are associated with the single branch-point, and run along the union of the two $12$-trajectories of the network $\mathcal{W}^\vartheta(\phi_2)$.\footnote{The double branch-point $y_*$ is the critical point of $W^\text{mat}$, and the two 12-trajectories are the two paths of steepest descent of $\Re(W^\text{mat}/\hbar)$ that emanate from it, in opposite directions as at any non-degenerate saddle point. Their union is the Lefschetz thimble through $y_*$: the integrand is analytic at $y_*$, and only the union ends at punctures on both sides, so that it defines an integration cycle without boundary terms (\cref{subsubsec:Ward-open-contours}). A single trajectory would end at the regular point $y_*$, where the Ward identities would acquire boundary terms.}
The matrix model partition function is thus given by 
\begin{align}\label{eq:ZMM3pt}
Z^{\beta-\textrm{mat}}_{\vartheta} = \frac{1}{N!}\int_{\Gamma_\vartheta} \,  \prod_{s=1}^N \, d y_s \prod_{1 \le s<t \le N} (y_s - y_t)^{2 \beta} \, \prod_{s=1}^N \, y_s^{\frac{\mu_0}{\hbar}} \, (y_s-1)^{\frac{\mu_1}{\hbar}},
\end{align}
which has the form of a Selberg integral. See Appendix~\ref{sec:Selberg-integrals} for an introduction to relevant properties of Selberg-type integrals, and for instance \cite{Andrews_Askey_Roy_1999, aomoto2011theory,alma991023686939703276} for much more background on this type of integrals and their relevance to CFT. 

\paragraph{Fock-Goncharov phases}

Similar to the Gaussian example we may take
\begin{align}
\Gamma_{\vartheta = 0} = \{y_s \in \mathbb{R}: ~y_1> y_2 > \ldots > y_N\}.
\end{align}
as the integration cycle at phase $\vartheta= 0$. The matrix model partition function~\eqref{eq:ZMM3pt} is then computed by Selberg's integral formula~\eqref{eq:selberg-integral-formula}. If we write $\hbar = h$, with $h>0$, we find that
\begin{align}
\begin{aligned}\label{eq:ZmatStrebel}
Z^{\beta-\textrm{mat}}_{\vartheta=0} &= \frac{1}{N!} \int_{[0,1]^N}  \, \prod_{s=1}^N d y_s \prod_{1 \le s<t \le N} |y_s - y_t|^{2 \beta} \, \prod_{s=1}^N \, y_s^{\frac{ \mu_0}{h}} \, (y_s-1)^{ \frac{\mu_1}{h}}  \\
& = e^{\frac{\mu_1 N }{h}} \, \prod_{s=0}^{N-1} \, \frac{\Gamma(1+ \frac{\mu_0}{h} + \beta s) \, \Gamma(1 + \frac{\mu_1}{h} + \beta s) \, \Gamma( \beta (s+1))}{\Gamma(- \frac{\mu_\infty}{h} - \beta s) \, \Gamma(\beta)},
\end{aligned}
\end{align}
where in the last equation we have introduced $\mu_\infty  = -2 b \hbar  \alpha_\infty $ through the momentum constraint 
\begin{align}\label{eqn:momentum-conservation-3pt}
Nb = Q + \frac{\mu_0 + \mu_1 + \mu_\infty}{2b \hbar}.
\end{align}
Analytically continuing the result to $\hbar, \mu_k \in \mathbb{C}$ we find  
\begin{align}
\begin{aligned}\label{eq:ZmatStrebel-AC}
Z^{\beta-\textrm{mat}}_{\vartheta=0}(\hbar; \mu_0,\mu_1,\mu_\infty) &=
 e^{ \frac{i \mu_1 N}{\hbar} } \, \prod_{s=0}^{N-1} \, \frac{\Gamma(1+ \frac{\mu_0}{\hbar} + \beta s) \, \Gamma(1 + \frac{\mu_1}{\hbar} + \beta s) \, \Gamma( \beta (s+1))}{\Gamma(- \frac{\mu_\infty}{\hbar} - \beta s) \, \Gamma(\beta)}.
\end{aligned}
\end{align}

At phase $\vartheta=\pi$ the matrix model partition function is instead proportional to the Selberg integral~\eqref{eq:imaginary-Selberg-integral-abs} along the imaginary axis. That is,
\begin{align}
\begin{aligned}\label{eq:ZmatImStrebel}
&Z^{\beta-\textrm{mat}}_{\vartheta=\pi} = \frac{1}{N!\,(2\pi i)^N} \,  \prod_{s=1}^N \, \left(\int_{y^*-i \infty}^{y^*+i \infty} d y_s  \right) \, \prod_{1 \le s < t \le N} |y_s - y_t|^{2\beta} \prod_{s=1}^N \,y_s^{-\frac{\mu_0}{h'}} (y_s-1)^{-\frac{\mu_1}{h'}}  \\
   & \qquad = e^{- \frac{ \mu_1 N}{h'}} \prod_{s=0}^{N-1} \frac{\Gamma(1+\frac{\mu_\infty}{h'} + \beta s) \,  \Gamma(\beta(s+1))}{\Gamma(-\frac{\mu_0}{h'} -\beta s) \, \Gamma(- \frac{\mu_1}{h'} -\beta s) \, \Gamma(\beta)},
   \end{aligned}
\end{align}
where we substituted $\hbar = - h'$ with $h'>0$. When analytically continuing the last expression, using $\hbar = h'$ for consistency in notation with the result at $\vartheta = 0$, we find
\begin{align}
\begin{aligned}\label{eq:ZmatImStrebel-AC}
Z^{\beta-\textrm{mat}}_{\vartheta=\pi}(\hbar; \mu_0,\mu_1,\mu_\infty) &=  e^{- \frac{  \mu_1 N}{\hbar}} \prod_{s=0}^{N-1} \frac{\Gamma(1+\frac{ \mu_\infty}{\hbar} + \beta s) \, \Gamma(\beta(s+1))}{\Gamma(-\frac{ \mu_0}{\hbar} -\beta s) \, \Gamma(- \frac{ \mu_1}{\hbar} -\beta s) \, \Gamma(\beta)}.
\end{aligned}
\end{align}

Comparing the expressions~\eqref{eq:ZmatStrebel-AC} to \eqref{eq:ZmatImStrebel-AC} we note that all gamma-factors $\Gamma(x)$ are mapped to $\Gamma(1-x)^{-1}$ except for the factor $\Gamma(\beta(s+1))/\Gamma(\beta)$, which stays invariant. The reason behind the flipped gamma functions are the topology changes in the degenerate spectral networks when changing the phase from $\vartheta=0$ to $\pi$. The reason that the two gamma-functions that do not depend on the $\mu$'s, do not flip is similar to the discussion in \S\ref{sec:gaussian+flip}: these flips will only be visible in the large $N$ limit (when we consider $\hbar \beta N$ as an arbitrary complex parameter independent of $\hbar$), with respect to the resolved family of networks. To anticipate this, we define 
\begin{align}
\begin{aligned}\label{eq:ZmatImStrebel-AC-prime}
\tilde{Z}^{\beta-\textrm{mat}}_{\vartheta=\pi}(\hbar; \mu_0,\mu_1,\mu_\infty) &=  e^{- \frac{  \mu_1 N}{\hbar}} \prod_{s=0}^{N-1} \frac{\Gamma(1+\frac{ \mu_\infty}{\hbar} + \beta s) \, \Gamma(1-\beta)}{\Gamma(-\frac{ \mu_0}{\hbar} -\beta s) \, \Gamma(- \frac{ \mu_1}{\hbar} -\beta s) \, \Gamma(1-\beta(s+1))}.
\end{aligned}
\end{align}

\begin{remark}\label{rem:ordered-vs-analytic}
    Since the pair factor $|y_s-y_t|^{2\beta}$ in~\cref{eq:ZmatStrebel} and~\cref{eq:ZmatImStrebel} is symmetric, the prefactor $\frac1{N!}$ reduces both to integrals over a single ordering of the eigenvalues. The flipped expression~\eqref{eq:ZmatImStrebel-AC-prime} can be obtained instead with the analytic pair factor $(y_s-y_t)^{2\beta}$ and without the prefactor $\frac1{N!}$: every ordering then contributes with a phase $e^{\pm i\pi\beta}$ per pair, and the sum over orderings produces the ratio
    \begin{equation}
        R_N = \prod_{s=1}^N\frac{\sin\pi\beta s}{\sin\pi\beta} = q^{-N(N-1)/2}\,[N]_{q^2}!
    \end{equation}
    of~\cref{eq:ZmatImStrebel-AC-prime} to~\cref{eq:ZmatImStrebel-AC}. Applied at $\vartheta=0$, the same prescription would multiply~\cref{eq:ZmatStrebel-AC} by a $q$-factorial as well. The geometric mean~\eqref{eq:Zmm3ptFN} thus requires different prescriptions on the two sides of the Fenchel-Nielsen phase, and its momentum-independent factors are not determined by the singular network.
\end{remark}

Finally, we note that if we change the phase $\vartheta$ within the intervals $(-\pi/2,\pi/2)$ (mod $\pi$), the $12$-trajectories start winding around the punctures, but the isotopy class of the spectral network $\mathcal{W}^\vartheta(\phi_2)$ does not change yet.\footnote{Another way to say this is that there are no flips on the 3-punctured sphere.} Since the additional windings can be drawn into the punctures, the matrix model partition function stays invariant as well. 

\paragraph{Fenchel-Nielsen phase}

If we tune the phase towards $\vartheta = \pi/2$ (mod $\pi$), the number of windings around the punctures at $y=0$ and $y=1$ tends to infinity, and there \emph{is} a topology change in the family of spectral networks precisely at the phase~$\vartheta = \pi/2$ (mod $\pi$). At this phase all trajectories are compact, and the network $\mathcal{W}^\vartheta(\phi_2)$ is of degenerate FN type. If we cross the critical phase $\vartheta = \pi/2$ (mod $2\pi$), the matrix model partition function jumps from 
\begin{align}
Z^{\beta-\textrm{mat}}_{\vartheta=0} = Z^{\beta-\textrm{mat}}_{\vartheta=\pi/2^-} \, \to \, \, \tilde{Z}^{\beta-\textrm{mat}}_{\vartheta=\pi/2^+} = \tilde{Z}^{\beta-\textrm{mat}}_{\vartheta=\pi}  \,,
\end{align}
and the other way around for $\vartheta = -\pi/2$ (mod $2\pi$). 

Right at the critical phase $\vartheta_\text{FN} =   \pi/2$ (mod $\pi$) the trajectories of the spectral network overlap, rendering the matrix model contour ill-defined. Just as in $\mathcal{W}$-abelianisation, though, it is natural to consider the average 
\begin{align}
\begin{aligned}\label{eq:Zmm3ptFN}
&Z^{\beta-\textrm{mat}}_{\vartheta_{\textrm{FN}}}  := \sqrt{Z^{\beta-\textrm{mat}}_{\vartheta_\textrm{FN}^+} \, \tilde{Z}^{\beta-\textrm{mat}}_{\vartheta_\textrm{FN}^-}}\, \\
& = \prod_{s=0}^{N-1} \sqrt{ \frac{\Gamma(1+\frac{\mu_0}{\hbar} +\beta s)}{\Gamma(-\frac{\mu_0}{\hbar} -\beta s)} \frac{\Gamma(1+\frac{\mu_1}{\hbar} +\beta s)}{\Gamma(-\frac{\mu_1}{\hbar} -\beta s)}  \frac{\Gamma(1+\frac{\mu_\infty}{\hbar} + \beta s)}{\Gamma(-\frac{\mu_\infty}{\hbar} - \beta s)} \frac{\Gamma( \beta(s+1))}{\Gamma(1- \beta(s+1))} \frac{\Gamma(1-\beta)}{\Gamma( \beta)}}.
\end{aligned}
\end{align}

\begin{remark}\label{rem:KLT}
    The combination in~\cref{eq:Zmm3ptFN} has a natural interpretation. Up to their exponential prefactors, the product of~\cref{eq:ZmatStrebel-AC} and~\cref{eq:ZmatImStrebel-AC-prime} is the Dotsenko-Fateev integral over the complex plane \cite{Dotsenko:1984nm},
    \begin{equation}\label{eq:KLT-3pt}
        Z^{\beta-\textrm{mat}}_{\vartheta=0}\;\widetilde Z^{\beta-\textrm{mat}}_{\vartheta=\pi} = \frac{1}{N!\,\pi^N}\int_{\mathbb C^N}\prod_{s=1}^N d^2y_s\,|y_s|^{\frac{2\mu_0}{\hbar}}\,|1-y_s|^{\frac{2\mu_1}{\hbar}}\prod_{1\le s<t\le N}|y_s-y_t|^{4\beta},
    \end{equation}
    with $\mu_\infty$ fixed by~\cref{eqn:momentum-conservation-3pt}. This is a factorisation of KLT type \cite{Kawai:1985xq}: the integral over $\mathbb C^N$ splits into integrals along the two real contours at $\vartheta=0$ and $\vartheta=\pi$, and $R_N$ of \cref{rem:ordered-vs-analytic} is the kernel that glues them. 
\end{remark}

\paragraph{CFT normalisation}

To bring eq.~\eqref{eq:Zmm3ptFN} in the form of the Liouville three-point function, we rewrite the ratios of gamma functions $\Gamma(x)/\Gamma(1-x)$ in terms of the alternative Upsilon functions $\widehat{\Upsilon}_b(x)  = 1/\Upsilon_{ib}(ib-ix)$, defined for $\Re(ib)>0$ and obeying the relation
\begin{align}\label{eq:Upsilonbhat}
    \widehat{\Upsilon}_b(x+b) = \frac{\Gamma(bx)}{\Gamma(1-bx)} \, (ib)^{1-2bx} \, \widehat{\Upsilon}_b(x).
\end{align}
Similar as in the discussion around \cref{footnote:BarnesGammab}, analytic continuation from $\Re(ib)>0$ to $\Re(b)>0$ essentially replaces the functions $\widehat{\Upsilon}_b(x/b)$ with $\Upsilon_b(x/b)$.\footnote{Again, for any choice of $b$ such that
$\Re{b} > 0$ and $\Re(ib) > 0$, both functions $\Upsilon_b(x)$ and $\widehat{\Upsilon}_b(x)$ exist and obey shift equations that
are essentially the same. This implies that their ratio is essentially an elliptic function with periods $b$ and $b^{-1}$.
}

This yields telescoping products of Upsilon-functions, such as
\begin{align}
\begin{aligned}
   \prod_{s=0}^{N-1} \frac{\Gamma(1+\frac{\mu_k}{\hbar} +\beta s)}{\Gamma(-\frac{\mu_k}{\hbar} -\beta s)} & = \, \prod_{s=0}^{N-1}  \, (ib)^{2(1+\frac{\mu_k}{\hbar}+\beta s)-1} \, \frac{\widehat{\Upsilon}_b\left(-\frac{\mu_k}{b \hbar} + b s \right)}{\widehat{\Upsilon}_b \left( - \frac{\mu_k}{b\hbar} + b (s+1) \right)}  \\
   &= \, (ib)^{N(1+2 \frac{\mu_k}{\hbar}) - b^2 N(N-1)} \, \frac{\widehat{\Upsilon}_b \left( -\frac{\mu_k}{b \hbar} \right)}{\widehat{\Upsilon}_b \left( -\frac{\mu_k}{b\hbar} + N b \right)}\,,
\end{aligned}
\end{align}
and
\begin{align}
\begin{aligned}
   \prod_{s=0}^{N-1} \frac{\Gamma(\beta(s+1)) }{\Gamma(1-\beta(s+1)} & = \prod_{s=0}^{N-1}  \, (ib)^{-2 b^2 (s+1)-1} \, \frac{\widehat{\Upsilon}_b\left( -b s \right)}{\widehat{\Upsilon}_b \left( - b(s+1) \right)}  \\
   &= (ib)^{-b^2 N(N+1) - N} \, \frac{\widehat{\Upsilon}_b \left( 0 \right)}{\widehat{\Upsilon}_b \left( - N b  \right)}\,, \label{eqn:Upsilonwithzeroes}
\end{aligned}
\end{align}
while
\begin{align}
    \left( \frac{\Gamma(1-\beta)}{\Gamma(\beta)} \right)^N =   \left( - b^4 \, \gamma(b^2) \right)^N.
\end{align}
Collecting all powers of $b$, we then find
\begin{align}
\begin{aligned}\label{eq:ZMM-3pt-FN}
 & Z^{\beta-\textrm{mat}}_{\vartheta_{\textrm{FN}}} = \sqrt{    \frac{\left( - \gamma(b^2) \, (ib)^{2-2b^2} \right)^N \,\widehat{\Upsilon}_b \left( -\frac{\mu_0}{b \hbar} \right) \widehat{\Upsilon}_b \left( -\frac{\mu_1}{b\hbar} \right) \widehat{\Upsilon}_b \left( -\frac{\mu_\infty}{b\hbar} \right) \widehat{\Upsilon}_b \left( 0 \right) }{\widehat{\Upsilon}_b \left( \frac{\mu_0- \mu_1 - \mu_\infty }{2b \hbar}\right)\widehat{\Upsilon}_b \left( \frac{-\mu_0+ \mu_1 - \mu_\infty}{2b \hbar}\right)\widehat{\Upsilon}_b \left( \frac{-\mu_0- \mu_1 + \mu_\infty}{2b \hbar}\right) \widehat{\Upsilon}_b \left( -Q-\frac{\mu_0+ \mu_1 + \mu_\infty}{2b \hbar} \right)  }}. \\
 &=\sqrt{   \frac{ \left( - \gamma(b^2) \, (ib)^{2-2 b^2} \right)^{(Q-\alpha_0-\alpha_1-\alpha_\infty)/b }  \widehat{\Upsilon}_b \left( 2 \alpha_0 \right) \widehat{\Upsilon}_b \left( 2 \alpha_1 \right) \widehat{\Upsilon}_b \left( 2 \alpha_\infty \right) \widehat{\Upsilon}_b \left( 0 \right) }{\widehat{\Upsilon}_b \left(-\alpha_0+ \alpha_1 + \alpha_\infty \right)\widehat{\Upsilon}_b \left( \alpha_0 - \alpha_1 + \alpha_\infty \right)\widehat{\Upsilon}_b \left( \alpha_0+ \alpha_1 - \alpha_\infty \right) \widehat{\Upsilon}_b \left( \alpha_0+ \alpha_1 + \alpha_\infty - Q \right)  }},
\end{aligned}
\end{align}
which indeed agrees with the square-root of the Liouville three-point function for $\Re(ib)>0$ quoted (for instance) in eq.~(3.1.39) of \cite{Ribault:2016sla}.
We analytically continue this result to $\hbar \in \mathbb{C}$ and refer to the resulting partition function as $Z^{\beta-\textrm{mat}}_{\vartheta_{\textrm{FN}}} (\hbar;\alpha_0,\alpha_1,\alpha_\infty)$.
The analytic continuation of $Z^{\beta-\textrm{mat}}_{\vartheta_{\textrm{FN}}} (\hbar;\alpha_0,\alpha_1,\alpha_\infty)$ to $\Re(b)>0$ is given by the square-root of the DOZZ formula\footnote{Note that $\Upsilon_b(x)$ has a zero at $x=0$. The correct analytic continuation is therefore instead given by replacing $\widehat{\Upsilon}_b(0)$ with $\Upsilon'_b(0)$.} 
\begin{align}
\begin{aligned}\label{eq:DOZZ}
    &\mathcal{C}(\alpha_0,\alpha_1,\alpha_\infty) = \left( - \gamma(b^2) \, b^{2-2b^2} \right)^{(Q-\alpha_0-\alpha_1 - \alpha_\infty)/b} \times\\
    & \times  \, \frac{\Upsilon_b(2 \alpha_0)\Upsilon_b(2 \alpha_1) \Upsilon_b(2 \alpha_\infty) \Upsilon_b'(0)}{\Upsilon_b(-\alpha_0 + \alpha_1 + \alpha_\infty)\Upsilon_b(\alpha_0 - \alpha_1 + \alpha_\infty) \Upsilon_b(\alpha_0 + \alpha_1 - \alpha_\infty)\Upsilon_b(\alpha_0 + \alpha_1 + \alpha_\infty -Q)},
\end{aligned}
\end{align} 
for the choice of cosmological constant $\pi \mu = -1$. 

\paragraph{Topological string normalisation}

Similarly, using the relation \eqref{eqn:Gamma-Barnes}
we obtain (as previously worked out in \cite{Schiappa:2009cc, Cheng:2010yw})
\begin{align}
\begin{aligned}\label{eq:3-FG-block1}
 & Z^{\beta-\textrm{mat}}_{\vartheta=\pi/2} \sim 
\frac{\widehat{\Gamma}_b \left( Q + \frac{\mu_0}{b \hbar} - Nb \right) \widehat{\Gamma}_b \left( Q + \frac{\mu_1}{b \hbar} - Nb \right) \widehat{\Gamma}_b \left(  - \frac{\mu_\infty}{b \hbar} + Nb \right)  \widehat{\Gamma}_b \left(    - N b \right) }{\widehat{\Gamma}_b \left(Q +\frac{\mu_0}{b \hbar} \right) \widehat{\Gamma}_b \left( Q+\frac{\mu_1}{b \hbar} \right)\widehat{\Gamma}_b \left(  -\frac{\mu_\infty}{b \hbar}  \right) \widehat{\Gamma}_b \left(  0 \right)}  \\
&=
 \frac{\widehat{\Gamma}_b \left( - \alpha_0+ \alpha_1+\alpha_\infty  \right) \widehat{\Gamma}_b \left(   \alpha_0 -\alpha_1+\alpha_\infty \right) \widehat{\Gamma}_b \left( Q - \alpha_0 - \alpha_1 +\alpha_\infty \right) \widehat{\Gamma}_b \left(  \alpha_0 + \alpha_1 +\alpha_\infty - Q \right) }{\widehat{\Gamma}_b \left( Q - 2\alpha_0 \right) \widehat{\Gamma}_b \left( Q - 2\alpha_1 \right)\widehat{\Gamma}_b \left( 2 \alpha_\infty \right) \widehat{\Gamma}_b \left( 0 \right)} ,
\end{aligned}
\end{align}
and
\begin{align}
\begin{aligned}\label{eq:3-FG-block2}
 & Z^{\beta-\textrm{mat}}_{\vartheta=-\pi/2} \sim 
\frac{\widehat{\Gamma}_b \left( - \frac{\mu_0}{b \hbar} + Nb \right) \widehat{\Gamma}_b \left( - \frac{\mu_1}{b \hbar} + Nb \right)\widehat{\Gamma}_b \left( Q + \frac{\mu_\infty}{b \hbar} - Nb \right) \widehat{\Gamma}_b \left( Q + N b \right)}{\widehat{\Gamma}_b \left( - \frac{\mu_0}{b \hbar}  \right) \widehat{\Gamma}_b \left( - \frac{\mu_1}{b \hbar} - Nb \right) \widehat{\Gamma}_b \left( Q+ \frac{\mu_\infty}{b \hbar} \right) \widehat{\Gamma}_b \left(Q  \right) } \\
&  =\frac{\widehat{\Gamma}_b \left( Q+ \alpha_0- \alpha_1-\alpha_\infty \right) \widehat{\Gamma}_b \left( Q - \alpha_0 + \alpha_1 -\alpha_\infty \right)\widehat{\Gamma}_b \left( \alpha_0+ \alpha_1  - \alpha_\infty \right) \widehat{\Gamma}_b \left( 2Q - \alpha_0 - \alpha_1 -\alpha_\infty \right)} {\widehat{\Gamma}_b \left( 2 \alpha_0  \right) \widehat{\Gamma}_b \left( 2 \alpha_1 \right) \widehat{\Gamma}_b \left(  Q - 2\alpha_\infty \right)  \widehat{\Gamma}_b \left( Q \right) }, 
\end{aligned}
\end{align}
where $\sim$ refers to keeping only the $\widehat{\Gamma}_b$-content. These expressions can be interpreted as the square-root of the Liouville three-point function in the (anti-)topological string normalisation. 

\begin{remark} 
Instead of a Fenchel-Nielsen contour, we could also have considered a Pochhammer contour around the punctures at $y=0$ and $y=1$. Such a contour equally has the property that it stays away from the punctures, but the corresponding free-field integral results in yet a different normalisation of the 1-loop factor (see for instance \cref{eq:Pochhammer-integral} for the  evaluation of this contour when $N=1$). 
\end{remark}

\begin{remark}
Note that the matrix model partition function in all three normalisations obeys difference equations similar to the quantum NRS relation on the 3-punctured sphere (see~\cite[\S3.3]{HollandsMurugesanI}). 
\end{remark}

\paragraph{Resolved spectral networks} 
As we reviewed in \S\ref{sec:MMspecgeom}, the singular spectral curve $\Sigma^\text{sing}$ desingularises into a smooth spectral curve $\Sigma$ in the limit $N \to \infty$, in which we perform our analysis with respect to the effective action $S^\text{eff}$ that also takes into account Vandermonde interactions (see \cref{eq:Seff}). In particular, $\Sigma$ has non-zero periods
\begin{align}
   \oint_{A_c} \lambda = \hbar \beta N_c
\end{align}
along closed 1-cycles $A_c$ around double branch-points $y_c^*$ when they open up into branch-cuts (see \cref{eq:fillingfractions}). 

In the above computations, we have computed the matrix model partition functions for contour systems $\Gamma_\vartheta$ defined with respect to degenerate spectral networks~$\mathcal{W}_\text{deg}$ on $\Sigma^\text{sing}$. Yet, we have anticipated that these spectral networks resolve in the large $N$ limit, and hence undergo additional flip transformations, when formulating the partition function~$\tilde{Z}$ in \eqref{eq:ZmatImStrebel-AC-prime}. The final result~\eqref{eq:ZMM-3pt-FN} is in perfect agreement with the Liouville 3-point function. 

Here we ask ourselves what the resolved spectral networks look like, in particular at a FN phase $\vartheta_\text{FN}$. Clearly, the resolved networks must be defined with respect to the resolved differential $\lambda$ on the smoothened $\Sigma$. Suppose that we had started off with a degenerate network $\mathcal{W}^\text{deg}$ of FN type. Then $\mathcal{W}^\text{deg}$ would respect the given pants decomposition of $C$, and hence obey the relation
\begin{align}
   e^{- i \vartheta_\text{FN}} \oint_{\tilde{\gamma}_\alpha} \lambda^\text{sing} \in \mathbb{R},
\end{align} 
for all lifts $ \tilde{\gamma}_\alpha$ of pants cycles to $\Sigma^\text{sing}$. But now, since 
\begin{align}
    e^{- i \vartheta_\text{FN}}  \oint_{A_c} \lambda = \beta N_c \in \mathbb{R},
\end{align}
for any additional 1-cycle $A_c$ on $\Sigma$, it follows that 
\begin{align}
  e^{- i \vartheta_\text{FN}} \oint_{\gamma_\alpha} \lambda\in \mathbb{R},
\end{align} 
for all lifts $\gamma_\alpha$ of pants cycles to $\Sigma$. This implies that the resolved network $\mathcal{W}$ is also of FN type! In other words, Liouville blocks defined as free-field correlators at the FN phase are intrinsically associated with resolved FN-type spectral networks.

To illustrate this, consider the three-point correlators at phase $\vartheta_\text{FN}= \pi/2$ (mod $\pi$). Remember that these were computed with respect to the matrix model potential 
\begin{align}
    W(y) = \mu_0 \log y + \mu_1 \log(y-1), 
\end{align}
where we fixed $\mu_0,\mu_1>0$, so that indeed
\begin{align}
   e^{- i \vartheta_\text{FN}}  \oint_{\tilde{\gamma}_{0,1}} W'(y) \, dy \in \mathbb{R},
\end{align} 
for any lift $\tilde{\gamma}_{0,1} \in H_1(\Sigma^\text{sing},\mathbb{Z})$ of a small 1-cycle around the punctures $y=0,1$. 

Recall that the associated network $\mathcal{W}^\text{deg}_\text{FN}$ is an eight-loop around these two punctures. Also, remember that the mass parameter $\mu_\infty$ at $y=\infty$ is determined by the momentum constraint \eqref{eqn:momentum-conservation-3pt} as
\begin{align}
\frac{\mu_\infty}{\hbar} = - \frac{\mu_0 + \mu_1}{\hbar}- 2 \beta (N-1) - 2 .
\end{align}
The induced network $\mathcal{W}_\text{FN}$ has the topology of molecule I when
\begin{align}
 \mu_\infty <  \mu_0 + \mu_1 , 
\end{align}
and of molecule II when the sign is reversed.

\subsubsection{Four-point correlators}\label{sec:FF4ptfunction}

Next, consider the matrix model potential 
\begin{align}
    W(y) = \mu_0 \log y + \mu_t \log(y-t) + \mu_1 \log (y-1),
\end{align}
on the sphere with punctures at $y=0,t,1$ and $\infty$. This potential is associated with the singular spectral curve
\begin{align}
\Sigma^\textrm{sing}: \quad x^2 -  \left( \frac{\mu_0}{y} +  \frac{\mu_t}{y-t} + \frac{\mu_1}{y-1} \right)^2 = 0,
\end{align}
which has two double branch-points, $y^*_{1}$ and $y^*_{2}$, and is defined by the quadratic differential
\begin{align}\label{eq:MM-4pt-phi2}
        \varphi^\text{sing}_2 = - \left( \frac{\mu_0}{y} + \frac{\mu_t}{y-t} + \frac{\mu_1}{y-1} \right)^2 dy^{ 2}.
\end{align}
Without loss of generality, we assume that $\mu_k > 0$ and that $\hbar = e^{i \vartheta}$. 

\begin{figure}[h]
   \centering
  \includegraphics[width=0.45\linewidth]{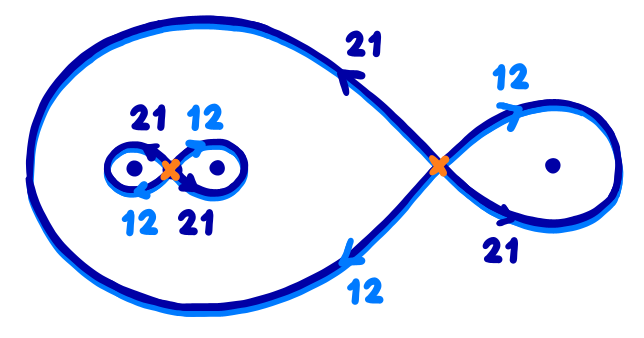}
    \caption{Degenerate network of Fenchel-Nielsen type defined by $\phi_2$ in eq.~\eqref{eq:MM-4pt-phi2} for $\mu_0=\mu_t=\mu_1=1$ and $t=1/5$ at phase $\vartheta=\pi/2$. }   
    \label{fig:MM-FNcontour-4pt}
\end{figure}

\begin{figure}[h]
   \centering
  \includegraphics[width=0.43\linewidth]{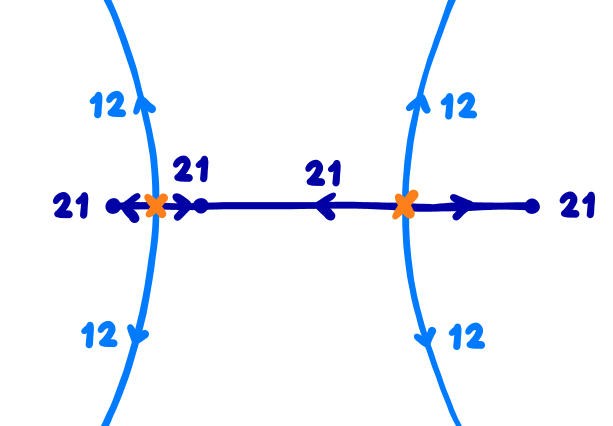}
    \caption{Degenerate network of Fock-Goncharov type defined by $\phi_2$ in eq.~\eqref{eq:MM-4pt-phi2} for $\mu_0=\mu_t=\mu_1=1$ and $t=1/5$ at phase $\vartheta=\pi$. The two extended $21$-trajectories run along the intervals $[0,t]$ and $[t,1]$, respectively. At phase $\vartheta = 0$ the network is the same with swapped labels $12 \leftrightarrow 21$.}\label{fig:swn-4pt-deg-FG}
\end{figure}

The associated family of spectral networks $\mathcal{W}^\vartheta(\phi_2)$ is again of FN type at $\vartheta = \pi/2$ (mod $\pi$) and of FG type otherwise. It is simplest at $\vartheta = 0$ (mod $\pi$). See \cref{fig:MM-FNcontour-4pt} and \cref{fig:swn-4pt-deg-FG}. The 4-punctured sphere family is much richer than the 3-punctured sphere one, though, as it contains an infinite family of flips, such as the ones illustrated in \cref{fig:MM-flipcontour-4pt}.

Note that the spectral network at $\vartheta = \pi/2$ (mod $\pi$) is of FN-type with respect to the pants decomposition whose pants cycle is going around the punctures at $y=0$ and $y=t$. This is because we have chosen all $\mu_k>0$. Other pants decompositions can be obtained by changing the signs of the $\mu_k$'s.

The $N = N_1 + N_2$ matrix eigenvalues cluster around the branch-points $y^*_1$ and $y^*_2$, respectively. As before, we introduce the mass parameter $ \mu_\infty = -2b \hbar \alpha_\infty$ through the momentum conservation relation
\begin{align}
    Nb = Q + \frac{\mu_0+\mu_t+\mu_1+\mu_\infty}{2b \hbar }.
\end{align}
Additionally, we introduce the internal momentum $a = -2b \hbar \alpha$ through the pants cycle via the relations
\begin{align}\label{eq:mom-cons-4pt}
    N_1 b = \frac{\mu_0+\mu_t-a}{2b \hbar}, \quad  N_2 b = Q + \frac{\mu_1+ \mu_\infty+a}{2b \hbar }\,.  
\end{align}
The matrix model partition function is then given by
\begin{align}
\begin{aligned}\label{eq:MM-4pt-Z_N}
& N_1! \, N_2! \, Z^{\beta-\textrm{mat}}_{\vartheta}(N_1,N_2) = \\
& \int_{\Gamma^{(1)}_\vartheta} \,\prod_{s=N_1+1}^{N} \, d y_s  \, \int_{\Gamma^{(2)}_\vartheta}  \,  \prod_{s=1}^{N_1} \, d y_s \prod_{1 \le s<t \le N} (y_s - y_t)^{2 \beta} \, \prod_{s=1}^N \, y_s^{\frac{ \mu_0}{\hbar}} \, (y_s-t)^{\frac{\mu_t}{\hbar}} \, (y_s-1)^{\frac{ \mu_1}
{\hbar}},
\end{aligned}
\end{align}
where the matrix model contours $\Gamma^{(1),(2)}_\vartheta$ follow the 12-trajectories originating from the branch-points $y^*_{1,2}$, respectively.

\paragraph{Fock-Goncharov phase}

The simplest FG type network is found at $\vartheta = 0$ and illustrated in \cref{fig:swn-4pt-deg-FG}. The associated matrix model partition function is simply given by
\begin{align}
\begin{aligned}\label{eq:MM-4pt-ZN-pi2}
N_1! \, N_2! \, &Z^{\beta-\textrm{mat}}_{\pi/2}(N_1,N_2) = 
 \int_{[0,t]^{N_2}} \,\prod_{s=N_1+1}^{N_1+N_2} \, d y_s  \, \int_{[t,1]^{N_1}} \,  \prod_{s=1}^{N_1} \, d y_s \, \times \\
 & \qquad \times \prod_{1 \le s<t \le N_1+N_2} (y_s - y_t)^{2 \beta} \, \prod_{s=1}^{N_1+N_2} \, y_s^{\frac{i \mu_0}{\hbar}} \, (y_s-t)^{\frac{i \mu_t}{\hbar}} \, (y_s-1)^{\frac{i \mu_1}
{\hbar}},
\end{aligned}
\end{align}
where arg$(\hbar) = \pi/2$. It is tempting to try to compute this integral by rescaling the variables~$y_s$ so that they take values in the interval $[0,1]$. We can accomplish the latter by substituting $y_s \mapsto t y_s$ for $1 \le s \le N_1$, and $y_s \mapsto (1-t) y_s + t$ for $N_1 + 1 \le s \le N_1 + N_2$. This yields the integral  
\begin{align}
\begin{aligned}\label{eq:MM-4pt-ZN-pi2-attempt}
 & N_1! \, N_2! \, Z^{\beta-\textrm{mat}}_{\pi/2}(N_1,N_2) = t^{\#} (1-t)^{\#}
 \int_{[0,1]^{N_2}} \,\prod_{s'=1}^{N_2} \, d y_{s'}  \, \int_{[0,1]^{N_1}} \,  \prod_{s=1}^{N_1} \, d y_s \, \times \\
 &  \times \prod_{1 \le s'<t' \le N_2} (y_{s'} - y_{t'})^{2 \beta} \, \prod_{s'=1}^{N_2} \, y_{s'}^{\frac{i \mu_t}{\hbar}} \, (y_{s'}-1)^{\frac{i \mu_1}
{\hbar}} 
 \prod_{1 \le s<t \le N_1} (y_s - y_t)^{2 \beta} \, \prod_{s=1}^{N_1} \,  y_s^{\frac{i \mu_0}{\hbar}} \, (y_s-1)^{\frac{i \mu_t}{\hbar}}   \\
&  \times \prod_{s,s'} \left(y_{s'} - \frac{t}{1-t} \, (y_{s}-1) \right) ^{2 \beta} \,
\prod_{s'=1}^{N_2} \, \left( y_{s'}+\frac{t}{1-t} \right)^{\frac{i \mu_0}{\hbar}} 
\prod_{s=1}^{N_1}\, \left( t y_s-1 \right)^{\frac{i \mu_1}
{\hbar}}.
\end{aligned}
\end{align}
We would now like to expand all terms in the final line using the binomial expansion~\eqref{eq:binomial}, while assuming $t<1$, to reduce the integral to known integrals. Yet, since $y_s$ and $y_{s'}$ take value in the whole interval $[0,1]$, there is no well-defined way of doing this for the first two terms in the last line of \cref{eq:MM-4pt-ZN-pi2-attempt}.. 

\paragraph{Fenchel-Nielsen phase}

So, the matrix model partition function at a generic phase is not easy to evaluate. Yet, at the FN phase, the two matrix model contours are separated by the pants tube. This may be used in our advantage to analytically compute the partition function in a series expansion in the parameter $t$. Observe that 
\begin{align}
    \begin{aligned}
& \sqrt{Z^{\beta-\textrm{mat}}_{\vartheta^-_\textrm{FN}} \, Z^{\beta-\textrm{mat}}_{\vartheta^+_\textrm{FN}} } = \\
& = \sqrt{  \left( Z^{\beta-\textrm{mat}}_{\vartheta^-_\textrm{FN},0} + t Z^{\beta-\textrm{mat}}_{\vartheta^-_\textrm{FN},1} + \mathcal{O}(t^2) \right) \left( Z^{\beta-\textrm{mat}} _{\vartheta^+_\textrm{FN},0} + t Z^{\beta-\textrm{mat}}_{\vartheta^+_\textrm{FN},1} + \mathcal{O}(t^2) \right)} \\
& = \sqrt{Z^{\beta-\textrm{mat}}_{\vartheta^-_\textrm{FN},0} \, Z^{\beta-\textrm{mat}}_{\vartheta^+_\textrm{FN},0} } \left( 1 +  t \, Z^{\beta-\textrm{mat}}_{\text{FN},1} + t^2\, Z^{\beta-\textrm{mat}}_{\text{FN},2}  + \mathcal{O}(t^3) \right). 
    \end{aligned}
\end{align}
with
\begin{align}
    \begin{aligned}
Z^{\beta-\textrm{mat}}_{\text{FN},1} &= \frac{1}{2}  \left(   \frac{Z^{\beta-\textrm{mat}}_{\vartheta^+_\textrm{FN},1}}{Z^{\beta-\textrm{mat}}_{\vartheta^+_\textrm{FN},0}} + \frac{Z^{\beta-\textrm{mat}}_{\vartheta^-_\textrm{FN},1}}{Z^{\beta-\textrm{mat}}_{\vartheta^-_\textrm{FN},0}} \right). 
    \end{aligned}
\end{align}

We may analyse the $t$-expansions of $Z^{\beta-\textrm{mat}}_{\vartheta_\textrm{FN}^\pm}$ at the same time. 
Start by rewriting
\begin{align}
\begin{aligned}
& \int_{\Gamma^{(2)}_{\textrm{FN}^\pm}} \,\prod_{s=N_1+1}^{N} \, d y_s  \, \int_{\Gamma^{(1)}_{\textrm{FN}^\pm}}  \,  \prod_{s=1}^{N_1} \, d y_s \prod_{1 \le s<t \le N} (y_s - y_t)^{2 \beta} \, \prod_{s=1}^N \, y_s^{ \frac{ \mu_0}{\hbar}} \, (y_s-t)^{\frac{\mu_t}{\hbar}} \, (y_s-1)^{\frac{\mu_1}{\hbar}} \\
& = \int_{\Gamma^{(2)}_{\textrm{FN}^\pm}} \,\prod_{s'=1}^{N_2} \, d y_{s'} \, \prod_{1 \le {s'}<{t'} \le N_2} (y_{s'} - y_{t'})^{2 \beta}  \, \prod_{s'=1}^{N_2} \, y_{s'}^{ \frac{\mu_0}{\hbar}} \, (y_{s'}-t)^{ \frac{\mu_t}{\hbar}} \, (y_{s'}-1)^{ \frac{\mu_1}{\hbar}} \\
& ~\times \, \int_{\Gamma^{(1)}_{\textrm{FN}^\pm}}  \,  \prod_{s=1}^{N_1} \, d y_s  \, \prod_{s',s} \,  (y_s - y_{s'})^{2 \beta} \prod_{1 \le s<t \le N_1} (y_s - y_t)^{2 \beta} \, \prod_{s=1}^{N_1} \, y_s^{ \frac{ \mu_0}{\hbar}} \, (y_s-t)^{ \frac{\mu_t}{\hbar}} \, (y_s-1)^{ \frac{\mu_1}{\hbar}}.
\end{aligned}
\end{align}
Now, since $t \approx y_s \ll y_{s'}  \approx 1$, we can approximate
\begin{align}
\begin{aligned}
 & (y_s - 1)^{\frac{\mu_1}{\hbar}} = (-1)^{\frac{\mu_1}{\hbar}} \left( 1 - \frac{\mu_1}{\hbar} \, y_s + \frac{1}{2} \frac{\mu_1}{\hbar} \left( \frac{\mu_1}{\hbar}-1 \right) y_s^2 + \mathcal{O}(t^3) \right),\\
 & (y_s - y_{s'})^{2 \beta}  = (-y_{s'})^{2 \beta} \left( 1 - 2 \beta \, \frac{y_s}{y_{s'}} + \beta (2 \beta-1) \frac{y_s^2}{y_{s'}^2} + \mathcal{O}(t^3)   \right),\\
 & (y_{s'} - t)^{\frac{\mu_t}{\hbar}} = (y_{s'})^{ \frac{\mu_t}{\hbar}} \left( 1 - \frac{\mu_t}{\hbar} \frac{t}{y_{s'}} + \frac{1}{2} \frac{\mu_t}{\hbar} \left( \frac{\mu_t}{\hbar}-1 \right)  \frac{t^2}{y_{s'}^2} + \mathcal{O}(t^3) \right).
 \end{aligned}
\end{align}
Using the relations~\eqref{eq:mom-cons-4pt}, we thus find that the 4-point function $Z^{\beta-\textrm{mat}}_{\vartheta^\pm_\textrm{FN}}$ at leading order in~$t$ is given by 
\begin{align}
\begin{aligned}
    & Z_{\vartheta^\pm_\textrm{FN},0}^{\beta-\textrm{mat}}(\hbar; a,\mu_{0,t,1,\infty})   = \, (-1)^{\#}\, \times \\
& \quad \times \, \frac{1}{N_2!}\int_{\Gamma^{(2)}_{\textrm{FN}^\pm}} \,\prod_{s'=1}^{N_2} \, d y_{s'} \, \prod_{1 \le {s'}<{t'} \le N_2} (y_{s'} - y_{t'})^{2 \beta}  \, \prod_{s'=1}^{N_2} \, y_{s'}^{ \frac{a}{\hbar}} \, (y_{s'}-1)^{ \frac{\mu_1}{\hbar}} \\
& \qquad \times \, \frac{1}{N_1!} \int_{\Gamma^{(1)}_{\textrm{FN}^\pm}}  \,  \prod_{s=1}^{N_1} \, d y_s  \, \prod_{1 \le s<t \le N_1} (y_s - y_t)^{2 \beta} \, \prod_{s=1}^{N_1} \, y_s^{ \frac{\mu_0}{\hbar}} \, (y_s-t)^{ \frac{\mu_t}{\hbar}}.
    \end{aligned}
\end{align}
That is, at leading order in $t$ the 4-point function factorises as a product of 3-point functions, which we already computed in eq.~\eqref{eq:ZMM-3pt-FN}. 

Rescaling $y_s \mapsto t y_s$, we find that
\begin{align}
\begin{aligned}
    &Z_{\vartheta^\pm_\textrm{FN},0}^{\beta-\textrm{mat}}(\hbar; a,\mu_{0,t,1,\infty}) 
     = \, (-1)^{\#} \, t^{-\left(\frac{a-\mu_0 - \mu_t }{2b \hbar  } \right)\left(Q + \frac{\mu_0 + \mu_t + a}{2b \hbar  }\right)} \times \\
    & \quad \times Z^{\beta-\textrm{mat}}_{\vartheta^\pm_\textrm{FN}}(\hbar; \mu_0,\mu_t, -2b \hbar   Q - a) \, Z^{\beta-\textrm{mat}}_{\vartheta^\pm_\textrm{FN}}(\hbar;a,\mu_1,\mu_\infty).
    \end{aligned}
\end{align}
This is the form we expect for the Liouville 4-point function at leading order in $t$. Note that the internal momentum corresponding to the argument $-2b \hbar Q-a$ is equal to the conjugate momentum
\begin{align}
\left( \frac{-2b \hbar Q-a}{- 2b \hbar  } \right)= Q - \alpha = \alpha^*
\end{align}
and that 
\begin{align}
    -\left(\frac{a-\mu_0 - \mu_t }{2b \hbar } \right)\left(Q + \frac{\mu_0 + \mu_t + a}{2b \hbar }\right) = \Delta_\alpha - \Delta_{\alpha_0} - \Delta_{\alpha_t} + 2 \alpha_0 \alpha_t.
\end{align}
If we substitute the 3-point function $\tilde{Z}^{\beta-\textrm{mat}}_{\vartheta^+_\textrm{FN}}$ for $Z^{\beta-\textrm{mat}}_{\vartheta^+_\textrm{FN}}$, we find that the average 4-point correlator at leading order in $t$ is given by
\begin{align}
\begin{aligned}
\label{eq:ZMM-4pt-F}
     & \sqrt{Z_{\vartheta^+_\textrm{FN},0}^{\beta-\textrm{mat}} Z_{\vartheta^-_\textrm{FN},0}^{\beta-\textrm{mat}}} =  (-1)^{\#} \, t^{2 \alpha_0 \alpha_t} \,
     t^{\Delta_\alpha - \Delta_{\alpha_0} - \Delta_{\alpha_t}} \, \sqrt{ \mathcal{C}(\alpha_0,\alpha_t, \alpha^*) \, \mathcal{C}(\alpha,\alpha_1,\alpha_\infty)},
\end{aligned}
\end{align}
where $\mathcal{C}$ denotes the Liouville 3-point function from~\cref{eq:DOZZ}.

The first-order correction in $t$ to the 4-point function $Z^{\beta-\textrm{mat}}_{\vartheta^\pm_\textrm{FN}}$ is given by the integral 
\begin{align}
\begin{aligned}
&Z_{\vartheta^\pm_\textrm{FN},1}^{\beta-\textrm{mat}}(\hbar;a,\mu_{0,t,1,\infty}) 
 = - \frac{\mu_1}{\hbar} \, Z_{\vartheta^\pm_\textrm{FN},0}^{\beta-\textrm{mat}}[\sum_{s=1}^{N_1}y_s] (\hbar;a,\mu_{0,t,1,\infty}) \\
 & - 2 \beta \, Z_{\vartheta^\pm_\textrm{FN},0}^{\beta-\textrm{mat}}[\sum_{s,s'=1}^{N_1,N_2} y_s/y_{s'}](\hbar;a,\mu_{0,t,1,\infty})   - \frac{ \mu_t}{\hbar} \, Z_{\vartheta^\pm_\textrm{FN},0}^{\beta-\textrm{mat}}[\sum_{s'=1}^{N_2} 1/y_{s'}]  (\hbar;a,\mu_{0,t,1,\infty}) ,
\end{aligned}
\end{align}
where we introduced the notation 
\begin{align}
    \begin{aligned}
& Z_{\vartheta^\pm_\textrm{FN},0}^{\beta-\textrm{mat}}[X(y_{s'},y_s) ] (\hbar;a,\mu_{0,t,1,\infty}) := \,  (-1)^{\#}\, t^{-\left(\frac{a-\mu_0 - \mu_t }{2b \hbar } \right)\left(Q+ \frac{\mu_0 + \mu_t + a}{2b \hbar  }\right)} \times  \\
& \quad \times \, \frac{1}{N_2!}\int_{\Gamma^{(2)}_{\textrm{FN}^\pm}} \,\prod_{s'=1}^{N_2} \, d y_{s'} \, \prod_{1 \le {s'}<{t'} \le N_2} (y_{s'} - y_{t'})^{2 \beta}  \, \prod_{s'=1}^{N_2} \, y_{s'}^{ \frac{a }{\hbar }} \, (y_{s'}-1)^{ \frac{\mu_1}{\hbar}} \\
& \qquad \times \, \frac{1}{N_1!} \int_{\Gamma^{(1)}_{\textrm{FN}^\pm}}  \,  \prod_{s=1}^{N_1} \, d y_s  \, X(y_{s'},y_s) \, \prod_{1 \le s<t \le N_1} (y_s - y_t)^{2 \beta} \, \prod_{s=1}^{N_1} \, y_s^{ \frac{\mu_0}{\hbar}} \, (y_s-1)^{ \frac{\mu_t}{\hbar}}.
    \end{aligned}
\end{align}
Since these integrals are defined on the 3-punctured sphere, we may as well compute them at the FG phases where the spectral network is at its simplest form. 

A slight generalisation of the Selberg integral formula, known as Aomoto's integral formula~\eqref{eq:Aomoto's-formula}, tells us that
\begin{align}
Z_{\vartheta^\pm_\textrm{FN},0}^{\beta-\textrm{mat}}[\sum_{s=1}^{N_1} y_s] (\hbar;a,\mu_{0,t,1,\infty}) =    N_1 \left( \frac{\mu_0 + \hbar + \beta \hbar(N_1-1) }{ \mu_0 + \mu_t + 2 \hbar + 2 \beta \hbar( N_1-1)} \right) Z_{\vartheta^\pm_\textrm{FN},0}^{\beta-\textrm{mat}} (\hbar;a,\mu_{0,t,1,\infty}),
\end{align}
and that
\begin{align}
Z_{\vartheta^\pm_\textrm{FN},0}^{\beta-\textrm{mat}}[\sum_{s'=1}^{N_2} 1/y_{s'}] (\hbar;a,\mu_{0,t,1,\infty}) =    N_2 \left( \frac{a + \mu_1 + \hbar + \beta \hbar(N_2-1) }{a } \right) Z_{\vartheta^\pm_\textrm{FN},0}^{\beta-\textrm{mat}} (\hbar;a,\mu_{0,t,1,\infty}).
\end{align}
We then find that
\begin{align}
\begin{aligned}\label{eq:MM1-inst}
& \frac{Z_{\vartheta^\pm_\textrm{FN},1}^{\beta-\textrm{mat}}(\hbar;a,\mu_{0,t,1,\infty}) }{Z_{\vartheta^\pm_\textrm{FN},0}^{\beta-\textrm{mat}}(\hbar;a,\mu_{0,t,1,\infty}) } +  \frac{\mu_t \mu_1}{2 b^2 \hbar^2} =  \\
&= \,  \frac{1}{2} \left( 2 b N_1 \left( \frac{\mu_0 + \hbar + \beta \hbar(N_1-1) }{ \mu_0 + \mu_t + 2 \hbar + 2 \beta \hbar( N_1-1)} \right) - \frac{ \mu_t}{b \hbar } \right) \times \\
& \qquad \times \left(   2 b N_2 \left( \frac{ a +  \mu_1 + \hbar + \beta \hbar (N_2-1)}{a} \right) - \frac{ \mu_1}{b \hbar} \right) \\
& =  \, \frac{(\Delta_{\alpha} -\Delta_{\alpha_0} + \Delta_{\alpha_t}  ) (   \Delta_{\alpha} + \Delta_{\alpha_1}  - \Delta_{\alpha_\infty} )  }{2 \Delta_\alpha }.
\end{aligned}
\end{align}
This agrees with the Liouville result up to the $\alpha$-independent term $\mu_t \mu_1/ 2b^2 \hbar^2 = 2 \alpha_t \alpha_1$. In \cref{eq:FmatFN-4pt} we will see that this term exponentiates to the factor $(1-t)^{2 \alpha_t \alpha_1}$, which is then cancelled by the additional vertex-operator contractions in the free-field correlator.

In particular,
\begin{align}
\frac{Z^{\beta-\textrm{mat}}_{\vartheta^+_\textrm{FN},1}}{Z^{\beta-\textrm{mat}}_{\vartheta^+_\textrm{FN},0}}=\frac{Z^{\beta-\textrm{mat}}_{\vartheta^-_\textrm{FN},1}}{Z^{\beta-\textrm{mat}}_{\vartheta^-_\textrm{FN},0}},
\end{align}
which is consistent with the fact that the choice of resolution of the FN-type network only alters the 1-loop contribution to the Nekrasov partition function, while leaving the instanton contribution invariant \cite{Hollands:2017ahy}.

Although we have computed the matrix model expansion~\eqref{eq:ZMM-4pt-F} for $\mu_k>0$ and $\hbar = e^{i \vartheta_\textrm{FN}}$, we may now analytically continue the result to $\mu_k, \hbar \in \mathbb{C}$. A further analytic continuation from $\Re(ib)>0$ to $\Re(b)>0$, which replaces the three-point functions $Z^{\beta-\text{mat}}(\hbar; \mu_1, \mu_2,\mu_3)$ with $\sqrt{C( \alpha_1, \alpha_2,\alpha_3)}$, shows that (at first order in $t$, and in fact to all orders, as we show below) the matrix model partition function at the FN phase $\vartheta_\text{FN}$ can be expanded as
\begin{align}
\begin{aligned}\label{eq:FmatFN-4pt}
     & Z^{\beta-\textrm{mat}}_{\vartheta_\textrm{FN}} (\hbar;a,\mu_{0,t,1,\infty}) = (-1)^{\#} \, t^{2 \alpha_0 \alpha_t} (1-t)^{2 \alpha_1 \alpha_t} \, \times  \\
     & \qquad \times \, t^{\Delta_\alpha - \Delta_{\alpha_0} - \Delta_{\alpha_t}} \, \sqrt{\mathcal{C}(\alpha_0,\alpha_t, \alpha^*) \, \mathcal{C}(\alpha,\alpha_1,\alpha_\infty)} \, \mathcal{F}^\alpha_{\mathbb{P}^1}(V_{\alpha_0},V_{\alpha_t},V_{\alpha_1},V_{\alpha_\infty}),
\end{aligned}
\end{align}
with $\mu_k = -2b \hbar \alpha_k$. Since the corresponding free-field correlator is given by 
\begin{align}
\mathcal{F}^\text{ff}_{\vartheta_\textrm{FN}} (\hbar;a,\mu_{0,t,1,\infty}) = t^{-2\alpha_0 \alpha_t} (1-t)^{-2\alpha_1 \alpha_t}  Z^{\beta-\textrm{mat}}_{\vartheta_\textrm{FN}} (\hbar;a,\mu_{0,t,1,\infty}), 
\end{align}
see \cref{eq:FffvsFmat}, we conclude that the free-field correlator at the FN phase is in perfect agreement with the Liouville result up to first order in $t$. 

In fact, this computation can be extended to higher orders in $t$. While at first order only Aomoto's formula~\eqref{eq:Aomoto's-formula} is needed, since the $t$-dependence enters through the averages of $\sum_s z_s$, at higher orders the expansion of the integrand involves arbitrary symmetric polynomials in the positions of the screening charges, namely products of power sums, whose Selberg averages are given by Kadell's formula for Jack polynomials~\eqref{eq:Kadell-formula} \cite{KADELL199733}. This formula generalises Aomoto's, to which it reduces for the elementary symmetric polynomials, and like Aomoto's it holds over any twisted cycle, in particular over the FN-type contours. Comparing with the Virasoro Gram matrices up to level four, we find agreement through order $t^4$, in exact arithmetic at generic values of the parameters.

Moreover, \cref{eq:FmatFN-4pt} holds to all orders in $t$, by an argument that is standard for Coulomb-gas representations of conformal blocks, which we review in \cref{sec:app-4pt}. By Wick's theorem, the free-field correlator is the matrix element of two screened vertex operators, obtained by integrating the screening currents of the $N_1$ and $N_2$ charges against $V_{\alpha_t}(t)$ and $V_{\alpha_1}(1)$. Since the screening current has weight~1, its commutators with the Virasoro modes are total derivatives, so that the screened vertex operators are intertwiners of the Virasoro algebra whenever the screening contours produce no boundary terms. In the standard treatment, this is achieved with closed Pochhammer contours \cite{TsuchiyaKanie1986,Felder:1988zp}. The FN-type contours may be used instead: since they wind infinitely many times around the punctures before terminating on them, their boundary terms vanish under the convergence conditions of \cref{tab:consistency-screening-contours}, so that they are equivalent to closed contours (\cref{subsubsec:Ward-open-contours}). For generic momenta, the intermediate Fock module is a Verma module \cite{FeiginFuchs1990}, and inserting a basis of descendants then factorises the correlator into two three-point functions and the conformal block. From the point of view of the spectral network, the $t$-dependence is therefore fixed by the Virasoro algebra, and the only non-standard ingredients are the three-point functions: they depend on the resolution $\textrm{FN}^\pm$ of the network, which affects the normalisation but not the conformal block.

\begin{remark}\label{remark:MMS-comparison}
    A similar perturbative computation was performed in \cite{Mironov:2010zs} for a different choice of contour system. With contours instead chosen as the intervals $[0,t]$ and $[0,1]$ along the real axis, an exact agreement with the conformal block is claimed. See in particular their eq.~(34) for a first-order check with all parameters turned on. However, we believe the $t$-expansion inferred from their eq.~(14) might not be correct, although their final claim of exact agreement is consistent with our result for the free-field correlator. Indeed, since the coordinates $u_i$ and $v_j$ are valued in the entire interval $[0,1]$, it is not appropriate to approximate 
    \begin{align}
    (t u_i - v_j)^{2 \beta} = v_j^{2 \beta} \left(1- \frac{t u_i}{v_j} \right)^{2 \beta} = v_j^{2 \beta} \left( 1 - 2 \beta \, \frac{t u_i}{v_j} + \mathcal{O}(t^2) \right),
    \end{align}
    since $u_i$ can be of order 1 and $v_j$ of order $t$. In other words, the binomial formula 
    \begin{align}\label{eq:binomial}
        (a+b)^c = a^c \, \sum_{k=0}^\infty \, {c \choose k}  \left( \frac{b}{a} \right)^k 
    \end{align}
    is valid only when $|b/a|<1$.
\end{remark}

\subsubsection{Flip transformation}\label{sec:flips}

\begin{figure}[h]
   \centering
  \includegraphics[width=0.33\linewidth]{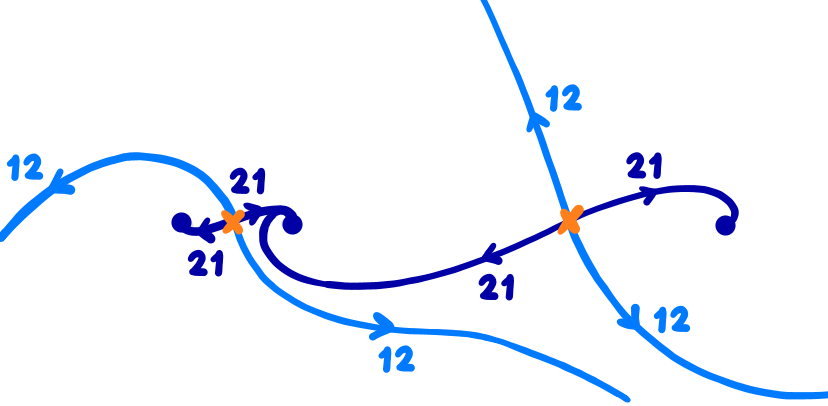}
  \vspace*{.5cm}
    \includegraphics[width=0.33\linewidth]{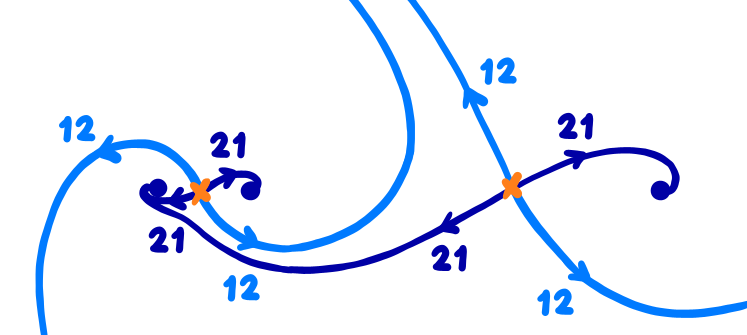}
  \vspace*{.7cm}
    \includegraphics[width=0.32\linewidth]{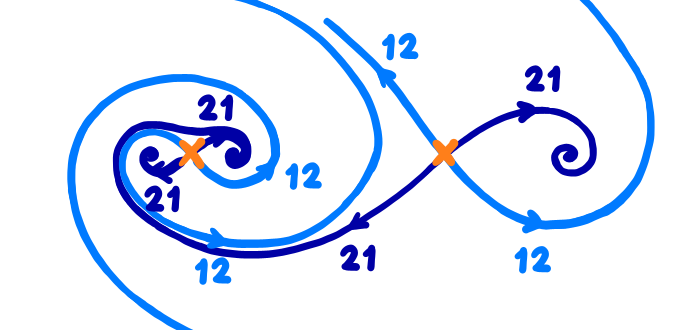}
    \caption{Two flip transitions connecting FG networks defined by $\phi_2$ in eq.~\eqref{eq:MM-4pt-phi2} for $\mu_0=\mu_t=\mu_1=1$ and $t=1/5$ at phase $\vartheta \approx -0.75 \pi$, $\vartheta \approx -0.68 \pi$ and $\vartheta \approx -0.57 \pi$, respectively. These are the first two of an infinite series of flip transitions resulting in the FN-type network at phase $\vartheta=-\pi/2$.}
    \label{fig:MM-flipcontour-4pt}
\end{figure}

The degenerate network $\mathcal{W}_\text{deg}^\vartheta$ undergoes an infinite series of flips when the phase~$\vartheta$ varies from $-\pi$ to $-\pi/2$, the first two of which are illustrated in \cref{fig:MM-flipcontour-4pt}. The first flip interchanges the $21$-trajectory that originates from the double branch-point on the right and runs to the puncture at $y=t$ with the $12$-trajectory running below it. In this process, the class of the saddle connection, which connects the two double branch-points on the cover $\Sigma^\text{sing}$, stays invariant, as it should for a flip (cf.~\S\ref{sec:quantum-charts}). The second flip interchanges the new $21$-trajectory with the other $12$-trajectory that originates from the double branch-point on the left, and leaves invariant the cycle that runs in between these trajectories and connects the double branch-points. This pattern continues for all subsequent flips, which accumulate at the FN-type network at $\vartheta = -\pi/2$.

The aim of this section is to show that the free-field correlators capture the wall-crossing across these flips, at least at integer numbers of screening charges. Across each flip, the matrix model integrals obey an identity whose structure is precisely the one predicted in \S\ref{sec:quantum-charts}: a $q^2$-binomial expansion, whose generating function is a compact quantum dilogarithm.

\paragraph{Set-up}
Take $0<t<1$ and $\mu_k>0$. The two critical points of $W$ are then real, with $0<y_1^*<t<y_2^*<1$. As described above, the degenerate networks $\mathcal W^\vartheta_\text{deg}$ undergo an infinite sequence of flips as $\vartheta$ increases from $-\pi$ to $-\frac\pi2$. They occur at the phases $\vartheta_k = \arg(-Z_k)$ with
\begin{align}\label{eq:flip-phases}
    Z_k = R + 2\pi i\big(\mu_t + 2\lceil k/2\rceil\mu_0 + 2\lfloor k/2\rfloor \mu_t\big), 
\end{align}
where $R = 2\,\Re\big(W(y_2^*) - W(y_1^*)\big) > 0$.

At the $k$-th flip, a saddle connection appears between the two double branch-points above $y_1^*$ and $y_2^*$. This saddle connection has a lift to each of the two sheets of the cover~$\Sigma^\text{sing}$ and we denote by $\gamma_k$ the closed cycle obtained by traversing one lift forward and the other backward, so that $Z_k = \oint_{\gamma_k}\lambda$. Passing from one flip to the next, the saddle connection winds once more around $y=0$ and around $y=t$, alternately, so that
\begin{align}
    \gamma_{k+1} = \gamma_k + C_k, \qquad C_k = \begin{cases} C_0 & k \text{ even},\\ C_t & k \text{ odd},\end{cases}
\end{align}
where $C_0$ and $C_t$ are the closed cycles obtained by lifting to the two sheets, with opposite orientations, a loop based at $y_1^*$ that winds once around $y=0$ or $y=t$. Their periods are $\oint_{C_0}\lambda = 4\pi i\mu_0$ and $\oint_{C_t}\lambda = 4\pi i\mu_t$, in agreement with~\cref{eq:flip-phases}. After two flips, the saddle connection has changed by the cycle $A = C_0 + C_t$, i.e.~$\gamma_{k+2} = \gamma_k + A$, whose period $\oint_A\lambda = 4\pi i(\mu_0+\mu_t)$ is the period of a pants cycle. The cycles $C_0$ and $C_t$ each have intersection number one with $\gamma_0$, so that $\langle\gamma_0,\gamma_k\rangle = k$ and $\langle\gamma_0,A\rangle = 2$.

Let $J_c(\vartheta)$ denote the descending thimble of $\Re(W/e^{i\vartheta})$ through $y_c^*$, i.e.~the contour $\Gamma^{(c)}_\vartheta$ of \cref{eq:MM-4pt-Z_N}. At the $k$-th flip, the thimble through $y_1^*$ jumps, while the thimble through $y_2^*$ does not. We therefore compare the integrals over $J_1^\pm = J_1(\vartheta_k \pm\delta)$, just after and just before the flip, with mixed integrals over $J_1^-$ and $J_2 = J_2(\vartheta_k - \delta)$. All of these are evaluated for the same integrand, with $\hbar = e^{i\vartheta_k}$.

\paragraph{One screening charge}
For a single screening charge, the integral $I_1(J) = \int_J f(y)\,dy$ of $f = e^{W/\hbar}$ jumps according to the Picard-Lefschetz formula \cite{pham1985descente}. At the first flip,
\begin{align}\label{eq:flip-N1}
    I_1(J_1^+) = I_1(J_1^-) + c_0\, I_1(J_2), \qquad c_0 = - e^{2\pi i \mu_t/\hbar}.
\end{align}
The coefficient $c_0$ has a simple interpretation. Its sign is the intersection number of $J_1$ with the ascending cycle of $y_2^*$. The factor $e^{2\pi i\mu_t/\hbar}$ is the monodromy of $f$ along the saddle connection: since $\gamma_0$ winds around the puncture at $y=t$, continuing $W$ along it from $y_1^*$ to $y_2^*$ differs from its principal value at $y_2^*$ by $2\pi i\mu_t$. In other words, the jump coefficient is a flavour charge of the saddle connection.

\paragraph{Ordered integrals}
For several screening charges, the integrand contains the factors $(y_j-y_i)^{2\beta}$, which are multivalued. To obtain well-defined integrals, we consider ordered integrals
\begin{align}
    \Iord_N(J) = \int_{s_1<\dots<s_N}\prod_i \, f(y_i)\,dy_i \, \prod_{i<j} \, (y_j-y_i)^{2\beta},
\end{align}
where $y_i = y(s_i)$ for a parametrisation $s$ of $J$. We fix the branch of $\arg(y_j - y_i)$ by requiring that it tends to the tangent angle $\arg y'(s_i)$ as the two points collide, with the tangent angle continued from its value at the critical point of $J$.\footnote{The choice of the critical point as the reference point matters: normalising the tangent angle at an end of the contour instead breaks the identities below for odd $k$.} Similarly, we write $\Iord_{N_1,N_2}$ for the mixed integral with $N_1$ ordered charges on $J_1^-$ and $N_2$ on $J_2$, with the branch of the cross factor fixed by $\arg(y_2^*-y_1^*)=0$. These are related to the unordered integrals by $Z_N = [N]_{q^2}!\,\Iord_N$, and similarly $Z_{N_1,N_2} = [N_1]_{q^2}!\,[N_2]_{q^2}!\,\Iord_{N_1,N_2}$.

\paragraph{Two screening charges}
For two screening charges, the ordered integrals $\Iord_2(J)$ and $\Iord_{N_1,N_2}$ with $N_1+N_2=2$ obey, at the first flip, the identity
\begin{align}\label{eq:flip-N2}
    \Iord_2(J_1^+) = \Iord_{2,0} + c_0\, q^{2n_0}\, \Iord_{1,1} + c_0^2\, q^{2m_0}\, \Iord_{0,2},
\end{align}
with $(m_0,n_0) = (1,0)$, where $q^2 = e^{2\pi i\beta}$ with $q$ as in~\cref{eq:q-beta}. This identity can be derived by hand. Viewing $J_1^+$ as the concatenation of $J_1^-$ and $J_2$, ordered pairs of points on it split into three pieces: both points on $J_1^-$, one point on each contour, and both points on $J_2$. Each piece carries the branch of $(y_2-y_1)^{2\beta}$ inherited from the concatenated path, and converting it to the reference branches produces the powers of $q^2$.
The cross pair acquires $q^{2n_0}$, where $\pi n_0$ is the change of $\arg(y-y_1^*)$ as $y$ slides along the saddle connection. The pair on $J_2$ acquires $q^{2m_0}$, where $\pi m_0$ is the difference between the branches of $\arg(y_2-y_1)$ for two points on $J_2$ inherited from $J_1^+$ and fixed by the reference convention, i.e.~the total turning of the tangent along the saddle connection, up to a shift by $\pi$ if $J_2$ is traversed backwards in $J_1^+$.
The integers are thus determined by the shape of the saddle connection, before any integral is evaluated.

Two special values of $\beta$ make this structure particularly transparent. At $\beta=1$, i.e.~$q^2=1$, the integrand is symmetric and single-valued, so that $Z_N = N!\,\Iord_N$. The unordered integral $Z_2(J_1^+)$ is then the integral over the square of the chain $J_1^+ = J_1^- + c_0J_2$, i.e.
\begin{align}
    Z_2(J_1^+) = Z_{2,0} + 2c_0Z_{1,1} + c_0^2Z_{0,2},
\end{align}
which is equivalent to $\Iord_2(J_1^+) = \Iord_{2,0}+c_0\Iord_{1,1}+c_0^2\Iord_{0,2}$. Since all powers of $q^2$ equal one, this case tests the coefficients $c_k$, but not the integers $m_k$ and $n_k$. At $\beta=\frac12$, i.e.~$q^2=-1$, the integrand is $\prod_i f(y_i)$ times the Vandermonde determinant, which is single-valued but antisymmetric. The unordered integrals $Z_N$ over a single contour, and $Z_{N_1,N_2}$ with $N_1\ge2$ or $N_2\ge2$, therefore vanish, consistently with $[N]_{-1}!=0$ for $N\ge2$, so that the identity for unordered integrals is empty. The identity for ordered integrals, however, does not vanish: since $q^{2m}=(-1)^m$ and $q^{2n}=(-1)^n$, it only involves signs, and thus tests the parities of $m_k$ and $n_k$. For generic $\beta$, the integers are determined completely.

\paragraph{General flips}
The same reasoning applies to any number of screening charges and to all flips. We claim that for every $N\ge1$ and every flip~$k$,\footnote{We have verified this numerically for $k \leq 4$ by tracing the thimbles with an adaptive solver for the parameter sets $(\mu_0,\mu_t,\mu_1) = (2.5,0.3,2.5)$ with $t=0.2$, $(0.1,0.1,1.0)$ with $t=0.05$, and $(0.12,0.07,1.0)$ with $t=0.05$; the last set distinguishes the contributions of $\mu_0$ and $\mu_t$ to $c_k$. For $N=1$, the coefficient $c_k$ is confirmed for all $k\le4$ (for the first parameter set, $c_k$ is exponentially small for $k\ge1$, so that we test it there only for $k=0$).
For $N=2$, the predicted integers give the best fit among all integer pairs in every case, for $k\le4$ and $\beta\in\{0.3,0.37,\frac12,1\}$; for instance, at $\beta=0.37$ the residual is $2.8\cdot10^{-5}$ for $(m_1,n_1)=(2,1)$ and $2.4\cdot10^{-5}$ for $(m_2,n_2)=(3,2)$, against $8\cdot10^{-2}$ for the next-best pairs. For $N=3$, the identity holds without free parameters for $k\le3$.\label{fn:flip-numerics}}
\begin{align}\label{eq:flip-general}
    \Iord_N(J_1^+) = \sum_{j=0}^N c_k^{\,j}\, q^{\,2 m_k \binom j2 + 2 n_k\,j(N-j)}\,\Iord_{N-j,j}(J_1^-,J_2),
\end{align}
with 
\begin{align}\label{eq:ck}
    c_k = (-1)^{k+1}\exp\Big[\frac{2\pi i}{\hbar}\big(\mu_t + \lceil k/2\rceil\mu_0 + \lfloor k/2\rfloor\mu_t\big)\Big], \quad m_k=k+1, \quad n_k=k.
\end{align}
Note that $n_k = k$ is the intersection number $\langle\gamma_0,\gamma_k\rangle$, which reappears below as the exponent in the commutation relation of $\hat X_{\gamma_0}$ and~$\hat X_{\gamma_k}$.

The derivation for two charges carries over to $N$ charges. Ordered configurations on a concatenated path split exactly into ordered configurations on its pieces. Where the concatenated path runs back and forth along a segment, it forms a \emph{hairpin}: a contour that runs along a path and returns along it in the opposite direction, turning around its endpoint, the tip of the hairpin. Since the integrand is regular at the tip, the contributions of the two legs cancel, as the hairpin can be contracted onto the path. This does require the collisions of charges on the two legs to be integrable, which for $N$ charges holds for $\Re\beta>-1/N$, and for $N=2$ reduces to $\Re(2\beta)>-1$ \cite{Felder:1991ab, Gomez:1990er}.\footnote{Near a collision of $k$ charges at overall separation $\rho$, the pair factors scale as $\rho^{\beta k(k-1)}$ and the measure of the relative coordinates as $\rho^{k-2}d\rho$, so that the integral converges if and only if $\Re\beta>-1/k$. For $N$ charges, the strongest condition is the one for $k=N$.}
Moreover, the phase that converts the branch of a pair factor inherited from $J_1^+$ into the reference branch depends only on the contours carrying its two points. With $N-j$ charges on $J_1^-$ and $j$ charges on $J_2$, the $\binom j2$ pairs on $J_2$ and the $j(N-j)$ cross pairs therefore contribute $q^{2m_k}$ and $q^{2n_k}$ each, as in the case of two charges, which gives the exponent in~\cref{eq:flip-general}.

For $k\ge1$, three further facts enter:
\begin{enumerate}
\item \emph{The factor $c_k$.} For one charge, the jump is given by the Picard-Lefschetz formula, $I_1(J_1^+) = I_1(J_1^-) + c_k I_1(J_2)$. The sign $(-1)^{k+1}$ is the corresponding intersection number, which alternates with $k$, and the exponential is the monodromy of $f=e^{W/\hbar}$ along the saddle connection, which picks up $2\pi i$ times the residue at each puncture that the saddle connection winds around: $\mu_t$ at $k=0$, and one further $\mu_0$ or $\mu_t$ at each flip, alternately. Each charge on $J_2$ picks up the same factor, so that $j$ charges contribute $c_k^{\,j}$.
\item \emph{The order of the contours.} $J_1^+$ differs from $J_1^-$ by $J_2$ as a cycle, but as a path it shares its initial piece with $J_1^-$ for even $k$ and its final piece for odd $k$. For odd $k$, the charges on $J_2$ therefore precede those on $J_1^-$ along $J_1^+$, and bringing them into the order of~\cref{eq:flip-general} exchanges the order of each cross pair, which shifts its branch by $\pi$. This is why the reference tangent angle has to be taken at the critical point of the contour.
\item \emph{The integers $m_k$ and $n_k$.} The inherited and reference branches differ by $\pi m_k$ for two points on $J_2$, and by $\pi n_k$ for a cross pair. Each additional loop of the saddle connection around a puncture is expected to add $\pi$ to both, so that $(m_k,n_k)$ increase by one at every flip, starting from $(m_0,n_0)=(1,0)$ derived above. We have not derived this for $k\ge1$; it is verified numerically for $k\le4$ (footnote~\ref{fn:flip-numerics}).
\end{enumerate}

\paragraph{The first flip as a quantum dilogarithm}
We now show that the identities~\eqref{eq:flip-general} are precisely the transformations predicted in \S\ref{sec:quantum-charts}: across the $k$-th flip, the integrals jump by the compact quantum dilogarithm
\begin{align}\label{eq:flip-qdilog}
    (-X_{\gamma_k};q^2)_\infty,
\end{align}
i.e.~by the solution $\Phi(x) = (-e^x;q^2)_\infty$ of the difference equation~\eqref{eq:qdilog-difference}, evaluated on the quantised spectral coordinate $X_{\gamma_k}$ of the saddle connection, as in~\cref{eq:flip-operator}. Since the identities involve integer numbers of screening charges, they probe the wavefunctions of \S\ref{sec:quantum-charts} only on a lattice of values of $x$, which we make precise below. We first explain the mechanism for the first flip.

The mechanism is the $q^2$-binomial theorem. If two variables $a$ and $b$ satisfy $ba = q^2\, ab$, then
\begin{align}\label{eq:q-binomial}
    \frac{(a+b)^N}{(q^2;q^2)_N} = \sum_{j=0}^N \frac{a^{N-j}}{(q^2;q^2)_{N-j}}\;\frac{b^j}{(q^2;q^2)_j},
\end{align}
where $(q^2;q^2)_N = (1-q^2)^N\,[N]_{q^2}!$. Normalised by the $q$-Pochhammer symbols, the $q$-binomial coefficients thus split into a factor for the $a$'s and a factor for the $b$'s, and the terms with $j$ factors of $b$ carry the weight $1/(q^2;q^2)_j$.

At the first flip, the $N$ charges on $J_1^+ = J_1^- + c_0 J_2$ play the role of $(a+b)^N$. Each charge lies either on $J_1^-$, contributing a factor $a$, or on $J_2$, where it picks up the monodromy factor~$c_0$ along the saddle connection, contributing a factor $b$. The non-commutativity $ba = q^2 ab$ reflects the branch of the cross factor $(y_j - y_i)^{2\beta}$ between charges on the two contours, which changes by a power of $q^2$ when their order is exchanged. In terms of the unordered integrals $Z_N = [N]_{q^2}!\,\Iord_N$ and $Z_{N_1,N_2} = [N_1]_{q^2}!\,[N_2]_{q^2}!\,\Iord_{N_1,N_2}$, the identity~\eqref{eq:flip-general} at the first flip becomes
\begin{align}\label{eq:flip-euler}
    \frac{Z_N(J_1^+)}{(q^2;q^2)_N} = \sum_{j=0}^N \frac{q^{j(j-1)}\,c_0^{\,j}}{(q^2;q^2)_j}\;\frac{Z_{N-j,j}(J_1^-,J_2)}{(q^2;q^2)_{N-j}},
\end{align}
which has the form of~\cref{eq:q-binomial}, with one new ingredient: the factor $q^{j(j-1)} = q^{2m_0\binom j2}$, the phase acquired by the $\binom j2$ pairs of charges on $J_2$, due to the turning of the saddle connection. With this factor, the weights of the terms with $j$ charges on $J_2$ are precisely the coefficients of Euler's expansion of the compact quantum dilogarithm,
\begin{align}\label{eq:euler}
    (-z;q^2)_\infty = \sum_{j\ge0} \frac{q^{j(j-1)}}{(q^2;q^2)_j}\, z^j .
\end{align}
The sum over $j$ thus resums all numbers of charges moved onto $J_2$ into $(-z;q^2)_\infty$, where $z$ stands for the operation that moves one charge from $J_1^-$ onto $J_2$ and multiplies it by $c_0$. At fixed $N$, the sum stops at $j=N$, so that only the first $N$ Taylor coefficients of $(-z;q^2)_\infty$ enter: the full quantum dilogarithm is obtained for $N\to\infty$, as an identity of formal power series in $z$. Since $J_2$ is attached to $J_1^-$ along the saddle connection, and $c_0$ is the monodromy along it, this operation realises $X_{\gamma_0}$, so that the first flip acts by $(-X_{\gamma_0};q^2)_\infty$.

\paragraph{All flips on the lattice of integer charges}
The sum over $j$ cannot be written as a product of generating functions for the two contours, since the mixed integrals $Z_{N-j,j}$ do not factorise. It can, however, be rewritten as an operator identity on the lattice of momenta probed by integer numbers of charges, which is equivalent to~\cref{eq:flip-general}, and hence holds for every $N$ and every flip~$k$ for which~\cref{eq:flip-general} holds. Adding a screening charge shifts the internal momentum by $b$, i.e.~$x$ by $2\pi i\beta$, so that $N_1$ charges on $J_1^-$ and $N_2$ on $J_2$ correspond to the lattice point
\begin{align}
    x_{N_1} = x_0 + 2\pi i\beta\,N_1, \qquad e^{x_{N_1}} = e^{x_0}\,q^{2N_1},
\end{align}
with $x_0$ fixed by the external data. We interpret the mixed integral $Z_{N_1,N_2}(J_1^-,J_2)$ as the component at this point of the wavefunction in the frame defined by the pair of contours. Consider functions $g(N_1,N_2)$ of two non-negative integers, extended by zero to negative arguments, and let
\begin{align}
    (Ug)(N_1,N_2) = q^{2N_1}\,g(N_1,N_2), \qquad (Tg)(N_1,N_2) = g(N_1-1,N_2+1).
\end{align}
Then $U$ is the quantised spectral coordinate $X_A$ of the pants cycle, up to the central factor $e^{x_0}$, while $T$ lowers $x$ by $2\pi i\beta$, i.e.~it acts as $X_B^{-1}$: indeed, $TU = q^{-2}UT$ agrees with $X_B^{-1}X_A = q^{-2}X_AX_B^{-1}$ in~\cref{eq:q-beta}. In the matrix model, $T$ transfers one screening charge from $J_1^-$ to $J_2$ and preserves $N=N_1+N_2$.

For $g(N_1,N_2)=\Iord_{N_1,N_2}(J_1^-,J_2)$, the identities~\eqref{eq:flip-general} state that, for every $N$,
\begin{align}
    \Iord_N(J_1^+) = \Big[\sum_{j\ge0} q^{2\binom j2}\,\widehat X_{\gamma_k}^{\,j}\, g\Big](N,0), \qquad \text{with} \quad \widehat X_{\gamma_k} = c_k\, q^{-2k}\, U^k\, T,
\end{align}
where only the terms with $j\le N$ contribute. The weights $q^{2\binom j2}$ become those of~\cref{eq:euler} after normalising the mixed integrals by $(q^2;q^2)_{N_1}$: with 
\begin{align}
\widehat g(N_1,N_2) = Z_{N_1,N_2}(J_1^-,J_2)/(q^2;q^2)_{N_1},
\end{align}
one has $g(N-j,j) = (1-q^2)^N\,\widehat g(N-j,j)/(q^2;q^2)_j$ and $\Iord_N=(1-q^2)^N Z_N/(q^2;q^2)_N$, so that
\begin{align}\label{eq:flip-lattice}
    \frac{Z_N(J_1^+)}{(q^2;q^2)_N} = \Big[(-\widehat X_{\gamma_k};q^2)_\infty\,\widehat g\Big](N,0), \qquad \text{with} \quad (-\widehat X;q^2)_\infty = \sum_{j\ge0}\frac{q^{j(j-1)}}{(q^2;q^2)_j}\,\widehat X^{\,j}.
\end{align}
For $k=0$, this is~\cref{eq:flip-euler}.

\paragraph{Relation to the continuous quantisation}
Define lattice wavefunctions $\psi(x_{N_1}) = \widehat g(N_1,N-N_1)$ in the old frame and $\psi'(x_N) = Z_N(J_1^+)/(q^2;q^2)_N$ in the new frame. Then~\cref{eq:flip-lattice} is the restriction to the lattice of $\psi' = \Phi(X_{\gamma_k})\,\psi$, cf.~\cref{eq:flip-operator}, with $X_{\gamma_k}\to\widehat X_{\gamma_k}$, at the point $N_1=N$ at which all charges lie on the first contour. This tests the quantum dilogarithm less than the continuous statement of \S\ref{sec:quantum-charts} does, in two ways.
\begin{enumerate}
\item \emph{Lattice.} The difference equation~\eqref{eq:qdilog-difference} determines $\Phi$ only up to a factor periodic under $x\mapsto x+2\pi i\beta$, which is constant on the lattice. Integer numbers of charges therefore do not distinguish the compact from the non-compact solution, i.e.~$|q|<1$ from $|q|=1$. This requires continuing from integer $N$ to continuous~$x$.
\item \emph{Truncation.} At fixed $N$, the series~\eqref{eq:flip-lattice} terminates at $j=N$, since $\widehat g$ vanishes for $N_1<0$. The identity is then an exact relation between finite sums, also at $|q|=1$, where $(-z;q^2)_\infty$ does not converge, but it tests $\Phi$ only up to order $N$ in $X_{\gamma_k}$. The full quantum dilogarithm requires $N\to\infty$, which we understand as an identity of formal power series.
\end{enumerate}
The semi-classical statement~\eqref{eq:flip-generating} is recovered for $\beta\to0$ and $N\to\infty$ at fixed $x_N$, where the lattice becomes dense and $\log\Phi(x)\to\mathrm{Li}_2(-e^x)/2\pi i\beta$.

Finally, the operator $\widehat X_{\gamma_k} = c_k\,q^{-2k}U^kT$ has the properties of the quantised spectral coordinate of $\gamma_k$. The power $U^k$ reflects $\langle\gamma_0,\gamma_k\rangle=k$: it gives $\widehat X_{\gamma_0}\widehat X_{\gamma_k}=q^{-2k}\widehat X_{\gamma_k}\widehat X_{\gamma_0}$, in agreement with~\cref{eq:q-beta}, since each flip adds a cycle $C_0$ or $C_t$ that intersects $\gamma_0$ once, and whose coordinate is proportional to $U$ up to central factors. The alternation between $\mu_0$ and $\mu_t$ enters only through the central factor $c_k$. The shift $T$ is present for every $k$ because the basis labelled by the number of charges on $J_1^-$ is adapted to none of the flips: $\widehat X_{\gamma_k}$ is not a function of $U$ alone, so that the quantum dilogarithm acts as an operator, as in~\cref{eq:flip-operator}, and not by multiplication as in~\cref{eq:flip-wavefunction}.

\subsubsection{General correlators}

\begin{figure}[h]
   \centering
  \includegraphics[width=0.3\linewidth]{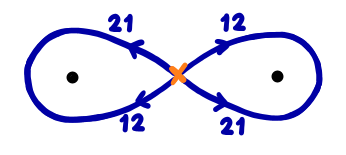}
    \caption{A degenerate spectral network of Fenchel-Nielsen type on the three-punctured sphere, with punctures at $z=\pm 1$ and $z=\infty$, for $\phi_2 = \frac{z^2}{(z^2 - 1)^2} (dz)^2$ at $\vartheta = \pm \pi/2$.}
    \label{fig:degenerate-FN-example}
\end{figure}

The relation~\eqref{eq:FmatFN-4pt} between free-field correlators at the FN phase and Liouville blocks can be easily generalised to arbitrary rational curves $C$. Indeed, fix a \emph{directed} pair of pants decomposition, in which two boundary components of every pair of pants are labelled as ingoing and one boundary component as outgoing, such that (internal) ingoing boundary components are glued to outgoing ones. Then there is a unique degenerate FN network $\mathcal{W}_\text{deg}^\text{FN}$ that respects this pants decomposition, up to isotopy and the $\mathbb{Z}_2$-choice of labellings. This network is isotopic to the degenerate FN molecule in~\cref{fig:degenerate-FN-example} on each pair of pants, and oriented such that the two punctures at finite distance correspond to the ingoing boundary components and the puncture at infinity to the outgoing one. 

Now, write down the most general meromorphic 1-form $\lambda^\text{sing}$ on $C$ that has a first-order pole with residue
\begin{align}
 \mu_k = -   2 b \hbar   \alpha_k
\end{align}
at each of the ingoing punctures $z_k$, and reproduces the isotopy class of the degenerate network $\mathcal{W}_\text{deg}^\text{FN}$ for $\mu_k>0$ at a certain phase $\vartheta_\text{FN}$ (mod $\pi$).
Define the matrix model potential $W^\text{mat}$ through the relation
\begin{align}
    d W^\text{mat} = \lambda^\text{sing},
\end{align}
and specify the matrix model contour $\Gamma_\text{FN}$ as the union of all $12$-trajectories of the degenerate network defined by $\lambda^\text{sing}$. 

Since all computations will be similar to the ones performed for the 4-punctured sphere, we propose that the large $N$ matrix model partition function 
\begin{align}
Z_{\Gamma_\textrm{FN}}^{\beta-\textrm{mat}} = \int_{\Gamma_\text{FN}} \,  \prod_{s=1}^N \, d y_s \prod_{1 \le s<t \le N} (y_s - y_t)^{2 \beta} \, \prod_{s=1}^N \, \exp \left( \frac{1}{\hbar} \, W^\text{mat}(y_s) \right),
\end{align}
when analytically continued to $\mu_k, \hbar \in \mathbb{C}$, computes the Liouville conformal block $\mathcal{F}^\textrm{Liou}$, up to a multiplicative $U(1)$-factor (i.e.~a factor that depends only on the external momenta). (Note that this proposal relies on the prescription above \cref{eq:ZmatImStrebel-AC-prime} for the $\Gamma$-functions that do not depend on any momenta, which is needed to recover the correct 1-loop contribution, but is not determined by the degenerate network; see \cref{rem:ordered-vs-analytic}.) 

We expect a similar relation for any surface $C$. In this generalisation, the 1-form $\lambda^\text{sing}$ depends on the $g$ additional moduli from \cref{remark:FF-generalC}. This 1-form may for instance be obtained from a Strebel differential $\phi_2^\text{Str}$ on $C$ in the degeneration limit in which each pair of simple zeroes on a single pair of pants come together.

\section{Liouville blocks through CFT-nonabelianisation}\label{sec:CFT-ab}

In the previous section, we successfully recovered Liouville conformal blocks from degenerate FN-type networks using the free-field formalism, demonstrating how powerful a tool this can be. However, there are two unresolved issues:
\begin{enumerate}
    \item  The free-field formalism is naturally defined for integer screening charges, so correlators with generic continuous momenta arise only after (somewhat ill-defined) analytic continuation.
    \item The free-field correlators do not capture the complete wall-crossing information that we expect the 4d $\mathcal{N}=2$ partition function to encode. In particular, they only capture wall-crossing for flips of \emph{degenerate} networks (and restricted to integer screening charges).
\end{enumerate}
Our analysis of the second problem indicates that a more systematic approach comes from extending the free-field formalism to smooth spectral curves. As it turns out, such an extension naturally resolves the need for analytic continuation and generalises the free-field formalism to arbitrary surfaces. This was precisely the reasoning behind \cite{Hao:2024vlg}, in the $c=1$ setting, which we seek to generalise below to $c \neq 1$. In the remainder of this section, unless explicitly stated, we strictly assume that $c \ne 1$, i.e.~$Q \ne 0$.

\subsection{Reformulation of the traditional free-field formalism}\label{sec:reformulation-ff}

In this section, we rephrase the traditional free-field formalism for Liouville theory in terms of an abelianised boson $\widetilde{\varphi}$ living on the (singular) spectral cover. That the free-field formalism can be naturally formulated on the cover follows in essence from writing the Liouville boson $\varphi$ as a linear combination
\begin{align}\label{eq:Liouvilleboson-difference}
    \partial\varphi = \frac{1}{2} \left( \partial\varphi_1 - \partial\varphi_2 \right),
\end{align}
where the fields $\varphi_i$ are to be interpreted as the restrictions of a single boson on the cover to its $i$th sheet \cite{Dijkgraaf:2009pc} (see also~\cite{Gaiotto:2020dsq} for related work). More generally, we consider a smooth covering $\Sigma \to C$ together with an open, simply-connected neighbourhood $U \subset  C^\circ = [C - \text{branch-points}]$ with local coordinate $z$.

\subsubsection{The semi-classical picture}

We start with relating Liouville theory to the WKB analysis of an oper connection. The null-vector condition for $V_{2,1}$ gives the BPZ equation $\big(\partial_z^2 + b^2\, T_\text{Vir}(z)\big)\psi = 0$. With $\epsilon := \epsilon_1 = \hbar/b$, so that $\epsilon_2 = -b\hbar = -b^2\epsilon$, it reads
\begin{align}\label{eqn:BPZ-hbar}
    \big(\epsilon^2\partial_z^2 + \hbar^2\,T_\text{Vir}(z)\big)\psi(z) = 0,
\end{align}
where $\hbar^2T_\text{Vir}$ has the double pole $\hbar^2\Delta_{\alpha_k} = -(\hbar p_k)^2 + \frac14(\hbar Q)^2$ at $z_k$, with $\hbar Q = (1+b^2)\,\epsilon$. There are two ways to reach the semi-classical regime, in which the WKB expansion in $\epsilon$ applies.
\begin{itemize}
    \item \emph{In two steps.} We first take the Nekrasov-Shatashvili limit $b \to 0$ at fixed $\epsilon$, so that $\epsilon_2\to0$, with the masses $m_k = 2b\,p_k = b(2\alpha_k - Q)$ fixed, normalised as in \cite[eq. (3.54)]{HollandsMurugesanI}. In this limit, $\psi$ becomes a section of $K^{-1/2}$, and~\cref{eqn:BPZ-hbar} becomes the oper equation
    \begin{align}\label{eqn:t2oper}
        \left( \epsilon^2 \partial_z^2 +t_2(z,\epsilon) \right) \psi(z)=0, \qquad t_2(z,\epsilon) = \lim_{b \to 0} \hbar^2 T_\text{Vir}(z),
    \end{align}
    with the oper a differential operator $K^{-1/2} \to K^{3/2}$ and $t_2$ a projective connection, with the double pole $\frac{\epsilon^2}4\big(1 - m_k^2\big)$ at $z_k$ (cf.~\cite[eq. (3.58)]{HollandsMurugesanI}). We then take the classical limit $\epsilon \to 0$, with $\frac12\epsilon m_k = \hbar p_k$ fixed, in which the double pole reads $-(\hbar p_k)^2 + \frac14\epsilon^2$.
    \item \emph{At fixed $b$.} Alternatively, we take $\hbar\to0$ at fixed $b$ and fixed $\hbar p_k$, i.e.~large momenta $p_k = L\hat p_k$, as in the matrix model of \S\ref{sec:MM} and in our numerical checks. Eq.~\eqref{eqn:BPZ-hbar} then has the same form as~\cref{eqn:t2oper}, with $t_2 = \hbar^2T_\text{Vir}$, and its WKB expansion in $\epsilon$ applies in the same way. It differs from the oper only at order $b^2$: in the weight $\Delta_{2,1} = -\frac12-\frac34b^2$ of $\psi$, in the central term of the transformation of $\hbar^2T_\text{Vir}$, and in the subleading term of its double pole, $-(\hbar p_k)^2 + \frac14(1+b^2)^2\epsilon^2$.
\end{itemize}

Perturbative solutions in $\epsilon$ follow from the Riccati equation $S_i^2+ \epsilon S'_i=-t_2$ and take the form
\begin{align}
    \psi_i (z,\epsilon) = \exp \left( \frac{1}{\epsilon} \int^z S_i(z') dz' \right) = \frac{1}{\sqrt{S_\text{odd}(z,\epsilon)}} \exp \left( \pm \frac{1}{\epsilon} \int^z S_\text{odd}(z',\epsilon) \right),
\end{align}
where $S_\text{even} = (S_1 + S_2)/2$, $S_\text{odd} = (S_1 - S_2)/2$, and the Riccati equation implies that $S_\text{even} = -\frac{\epsilon}{2} \partial_z \log S_\text{odd}$ is exact. Furthermore, when $t_2$ is even in $\epsilon$ (which it is in our context), we find that
\begin{align}\label{eq:relationS1S2}
    S_1(z,\epsilon) = - S_2(z,-\epsilon),
\end{align}
so that $S_\text{odd}$ is even and $S_\text{even}$ is odd in $\epsilon$.

The oper equation~\cref{eqn:t2oper} can be factorised as
\begin{align}
    \left( \epsilon \partial_z + S_i(z,\epsilon) \right)\left( \epsilon \partial_z - S_i(z,\epsilon) \right) \psi(z,\epsilon)=0,
\end{align}
which for $i=1$, using \cref{eq:relationS1S2}, becomes
\begin{align}\label{eq:oper-Miura}
\left( \epsilon \partial_z + S_1(z,\epsilon) \right)\left( \epsilon \partial_z + S_2(z,-\epsilon) \right) \psi(z,\epsilon)=0.
\end{align}
In other words, the factorisation~\cref{eq:oper-Miura} evaluates sheet 1 at $+\epsilon$ and sheet 2 at $-\epsilon$, in which case the two sections are exactly odd,
\begin{align}
 S_1(z,\epsilon) + S_2(z,-\epsilon) =0. \label{eq:Riccati-sections-odd}
\end{align}

We shall refer to this as the \emph{own frames} of the two sheets. Instead, we refer to the \emph{common frame} when we evaluate both sheets at the same $\epsilon$. That is, the two descriptions differ by a frame flip $\epsilon \to - \epsilon$ on one of the sheets. Note that in the common frame, where solutions to the BPZ equation are naturally written, we find that
\begin{align}
    S_1(z,\epsilon) + S_2(z,\epsilon) = 2 S_\text{even}(z,\epsilon) = - \epsilon \partial_z \log S_\text{odd}(z,\epsilon) \neq 0.\label{eq:common-frame-even}
\end{align}
The two frames thus differ only in the even part: $S_\text{odd}$ is even in $\epsilon$ and unchanged by the frame flip, whereas $S_\text{even}$ is odd in $\epsilon$ and changes sign, so that it cancels in the own frames~\eqref{eq:Riccati-sections-odd} but not in the common frame. Also note that $S_\text{even}$ carries the twist of the sections around a branch-point: since $S_\text{odd} \sim (z-b_0)^{1/2}$ near a branch-point $b_0$, the holonomy of $S_\text{even}/\epsilon$ around the lift of $b_0$ to $\Sigma$ is
\begin{align}
\exp \left( \frac{1}{\epsilon} \oint S_\text{even} \right) = \exp \left( -\frac{1}{2} \oint d \log S_\text{odd} \right) = -1,
\end{align}
which is the familiar $-1$ twist of abelianised flat connections.

\subsubsection{The quantum Miura relation}\label{subsec:quantum-Miura}

The factorisation~\eqref{eq:oper-Miura} resembles the \emph{quantum Miura relation}
\begin{equation}
    (Q \partial - \partial \varphi_1 (z)) (Q \partial - \partial \varphi_2(z)) =  \sum_{k=0}^2 W_{(k)}(z) (Q \partial)^{2 - k}, \label{eq:miura-liouville}
\end{equation}
which defines a free-field realisation of the $W_2$-algebra in terms of two non-interacting bosonic fields $\varphi_i(z)$ on $C$. (Here and in the remainder of this subsection, $\partial = \partial_z$, with $z$ a local coordinate on $C$.) The two are related by the semi-classical identification
\begin{align}\label{eq:semiclassical-dictionary}
    \hbar Q \leftrightarrow \epsilon, \qquad \hbar\,\partial\varphi_i \leftrightarrow -S_i,
\end{align}
which follows from the degenerate field: for $\psi = e^{-b\varphi}$, $\epsilon\,\partial\log\psi = -\hbar\,\partial\varphi$, and $\hbar^2 T^{(1)}_\text{Vir}$ becomes $-S^2 - \hbar Q\, S'$. Since $\hbar Q = (1+b^2)\,\epsilon$, this is the Riccati equation in the limit $b \to 0$; at finite $b$, the parameter $\epsilon$ is replaced by $(1+b^2)\epsilon$, which is the origin of the $b$-dependence of the Jacobian factors in \S\ref{subsec:globalFF}. In the following, we suppress the factor $\hbar$ and write $Q \leftrightarrow \epsilon$, $\partial\varphi_i \leftrightarrow -S_i$.
The bosons have mode expansions\footnote{These mode expansions describe the two bosons locally, over a region of $C$ that contains no branch-points, where the two lifts of a point never coincide and $\partial\varphi_1$ and $\partial\varphi_2$ have no singular operator product. Globally, on a smooth covering, they are the restrictions to the two sheets of a single boson on $\Sigma$ (see footnote~\ref{fn:Phi-local} and \S\ref{subsec:globalFF}), whose propagator between the two lifts is singular only at the branch-points; near a branch-point, the sum $\partial\varphi_1+\partial\varphi_2$ in~\cref{eq:W1} is the even part of this boson, and its odd part is a twisted boson (\S\ref{subsubsec:twisted-sector}).}
\begin{equation}
    \partial \varphi_1 (z):= -i\sum_{n \in \Z} (\mathrm a_n \otimes 1)\, z^{-n-1} \quad \text{ and } \quad \partial \varphi_2(z) := -i \sum_{n \in \Z} (1\otimes \mathrm a_n)\, z^{-n-1}, \label{eq:miura-bosons}
\end{equation}
satisfying the commutation relations $[\mathrm a_n, \mathrm a_m] = n \delta_{m + n}$ (note the difference in normalisation when compared to \cref{eq:liouville-boson-commutation}).

The $W_{(k)}$ are the spin~$k$ generators: $W_{(0)} = 1$ is the free-field identity, whereas the spin~$1$ generator
\begin{align}\label{eq:W1}
    - W_{(1)} = \partial{\varphi}_1 + \partial{\varphi}_2
 \end{align}
 generates a Heisenberg algebra that commutes with the Virasoro algebra inside the $W_2$-algebra, and the spin~$2$ generator equals
\begin{equation}
    W_{(2)} = \partial \varphi_1 \partial \varphi_2 - Q \partial^2 \varphi_2.
     \label{eq:energy-momentum-tensor-miura}
\end{equation}

We may decouple the Heisenberg algebra by setting
\begin{align}
    - W_{(1)} = \partial{\varphi}_1 + \partial{\varphi}_2  = 0 \label{eq:W1-zero}
 \end{align}
in which case the spin 2 generator,  when written in terms of the Liouville boson~\cref{eq:Liouvilleboson-difference}, corresponds to the familiar free-field stress-energy tensor~\eqref{eq:energy-momentum-tensor}
\begin{equation}\label{eq:abelianisation-miura-bosons}
    T_\text{Vir} = -\partial \varphi \partial \varphi  + Q \partial^2 \varphi .
\end{equation}
Indeed the latter has modes $\hat{a}_n = \frac{1}{2}(a_n \otimes 1 - 1 \otimes a_n)$, which satisfy \cref{eq:liouville-boson-commutation}.  Note that in the semi-classical limit the constraint \eqref{eq:W1-zero} corresponds precisely to the oddness \cref{eq:Riccati-sections-odd} of the own frames.

The free-field realisation~\eqref{eq:energy-momentum-tensor-miura} acts on the tensor product
\begin{equation}
    F_{\alpha_1}^{(1)} \otimes F_{\alpha_2}^{(2)}
\end{equation}
where $F^{(i)}_{\alpha_i}$ is the Fock space for the bosonic field $\varphi_i$. Observe that the constraint $W_{(1)}=0$ forces $\alpha_1 = - \alpha_2$. Then, a quick computation of conformal dimensions, using the mode expansion
\begin{equation}
    \begin{aligned}
        \rmL_n =  -\sum_{r \in \Z} :\!\mathrm a_{n-r}\otimes \mathrm a_r\!:  - i  Q (n+1) 1\otimes\mathrm a_n \quad \text{ for all } n \in \Z, \\
    \end{aligned} \label{eq:Virasoro-embedding-S5}
\end{equation}
for \cref{eq:energy-momentum-tensor-miura}, shows that
\begin{equation}
    F^{(1)}_\alpha \otimes F^{(2)}_{-\alpha} \cong \mathcal V_{\alpha}
\end{equation}
as Virasoro representations, and that the free-field primary vertex operator
\begin{equation}\label{eq:double-Fock-vertex-op}
   e^{\alpha \varphi_1}(z_k)\otimes e^{-\alpha \varphi_2}(z_k)
\end{equation}
is a Virasoro primary vertex operator of weight $\Delta_\alpha = \alpha (Q-\alpha)$ inserted at the puncture $z_k$.

In order to relate this to the original set up in~\S\ref{sec:freefieldbasics}, we identify the Fock space $F_\alpha$ for the Liouville boson $\partial \varphi$ with the tensor product
\begin{equation}
     F_\alpha := F_\alpha^{(1)} \otimes F_{-\alpha}^{(2)},
\end{equation}
and the primary vertex operator $V_\alpha(z_k) = e^{2\alpha \varphi}(z_k)$ with
\begin{align}
    V_\alpha(z_k) := e^{\alpha \varphi_1}(z)\otimes e^{-\alpha \varphi_2}(z_k).
\end{align}

\subsubsection{Lifting to the cover}

We now interpret the bosons $\varphi_1$ and $\varphi_2$ in terms of a single boson on the cover $\Sigma$, at least in the simply-connected neighbourhood $\pi^{-1}(U)$ away from branch-points. The semi-classical Miura relation~\cref{eq:oper-Miura} suggests a natural way of doing so: since it reads sheet 1 at $+\epsilon$ and sheet 2 at $-\epsilon$, it is natural to attach different background charges~$\pm Q$ to the two sheets, i.e. to work in the own frames \eqref{eq:Riccati-sections-odd}.

Let $\Phi$ be a unit-normalised bosonic field living on the pre-image $\pi^{-1}(U)$, such that\footnote{\label{fn:Phi-local} Eq.~\eqref{eq:Phi-in-varphi} below defines $\Phi$ locally, on the pre-image of a region $U$ free of branch-points, where the two sheets are simply two copies of $U$ and $\Phi$ restricts to $\varphi_i$ on sheet~$i$. In the own frames, the background charge is attached to the sheet labels, $+Q$ on sheet~1 and $-Q$ on sheet~2. Whether $\Phi$ extends to a single continuous field on a smooth covering, i.e.~whether $\varphi_1$ and $\varphi_2$ are exchanged by the monodromy around a branch-point, depends on how the background charge is attached; we return to this in~\S\ref{subsec:globalFF}.}
\begin{align}
    \partial \varphi_1(z) = \partial \Phi(z^{(1)})  \quad \textrm{and} \quad    \partial \varphi_2(z) = \partial \Phi(z^{(2)}),\label{eq:Phi-in-varphi}
\end{align}
where $z^{(i)}$ denotes the lift of the coordinate $z \in U$ to sheet $i$ of $\pi^{-1}(U)$ for a choice of trivialisation of the covering.
Note that \cref{eq:Phi-in-varphi} is consistent with $\varphi_1$ and~$\varphi_2$ being non-interacting fields on the base because they lift to different sheets of $\pi^{-1}(U)$.

We split $\Phi$ into its odd and even parts under the deck involution $\sigma: \Sigma \to \Sigma$,
\begin{align}
\widetilde{\varphi} = \frac{1}{2} ( \Phi - \sigma^* \Phi) \quad \textrm{and} \quad \chi = \frac{1}{2} ( \Phi + \sigma^* \Phi).\label{eq:odd-even-boson}
\end{align}
On sheet 1, these restrict to the Liouville boson, $\widetilde{\varphi}(z^{(1)}) = \varphi(z)$, and to the decoupled boson $\chi(z^{(1)}) = \frac{1}{2} (\varphi_1 + \varphi_2)(z)$, respectively. Modulo the decoupled even part, we thus have
\begin{align}
    \partial \varphi_1(z) = \partial \widetilde\varphi(z^{(1)};+Q)  \quad \textrm{and} \quad    \partial \varphi_2(z) = \partial \widetilde\varphi(z^{(2)};-Q), \label{eq:own-frames-odd}
\end{align}
where the second argument denotes the background charge of the realisation on that sheet. The abelianised boson $\widetilde\varphi$ is normalised like the Liouville boson.

In particular, \cref{eq:abelianisation-miura-bosons} allows us to lift the free-field stress-energy tensor $T_\text{Vir}(z)$ and the free-field primary operators $V_\alpha(z)$ to the cover $\pi^{-1}(U)$ as
\begin{equation}
    \begin{aligned}
        T_\text{Vir}^\text{ab}(z) &:= \partial \widetilde\varphi(z^{(1)}) \partial \widetilde\varphi(z^{(2)}) - Q\, \partial^2 \widetilde\varphi(z^{(2)}), \quad \text{and} \\
        V_\alpha^\text{ab}(z_k) &:= e^{\alpha \widetilde \varphi} (z_k^{(1)}) \otimes e^{-\alpha \widetilde \varphi} (z_k^{(2)}) = e^{2\alpha \widetilde \varphi} (z_k^{(1)}), \quad \text{respectively}, \label{eq:abelianisation-stress-tensor-primary}
    \end{aligned}
\end{equation}
where the second equality follows from the oddness of $\widetilde\varphi$.

Note that the latter pair is manifestly consistent with the own frames: the charge $\alpha$ in the $+Q$-realisation on sheet~1 and the charge $-\alpha$ in the $-Q$-realisation on sheet~2 have the same conformal weight $\alpha (Q-\alpha) = (-\alpha)(-Q+\alpha)$, whereas their momenta $p=\alpha - Q/2$ and $-p$ are opposite. In other words, it is the momentum $p$, rather than $\alpha$ itself, which is odd between the two sheets. Semi-classically, $p$ corresponds to the mass $m_k = 2b p_k$ at~$z_k$: in the classical limit, $\lambda$ has the residue $\frac12\epsilon\, m_k = \hbar\, p_k$, so that the monodromy eigenvalue $M = -e^{-i\pi m_k}$ of the WKB solutions is $-e^{-\frac{2\pi i}{\epsilon}\mathrm{Res}\,\lambda}$, where the sign arises from their prefactor $\lambda_z^{-1/2}$.\footnote{In the matrix model of \S\ref{sec:MM}, which is defined at fixed $b$, $\lambda_1^\text{sing} = -dW^\text{mat}$ instead has the residue $2b\hbar\,\alpha_k$ at $z_k$. Since $\hbar\alpha_k = \hbar p_k + \frac12(1+b^2)\,\epsilon$, the two normalisations of $\lambda$ differ by the factor $2b$ at leading order, and the exponents $W^\text{mat}/\hbar$ and $\frac2\epsilon\int\lambda$ agree. The subleading shift $\frac12(1+b^2)\epsilon = \frac12\hbar Q$ is the background-charge correction of \S\ref{subsec:globalFF}; in the $\beta$-ensemble, it arises from the term proportional to $(1-\beta)\,\epsilon_1 = \epsilon_1 - \epsilon_2 = \hbar Q$ in the loop equations.} We shall refer to $T_\text{Vir}^\text{ab}(z)$ and $V_\alpha^\text{ab}(z_k)$ as the \emph{abelianisations} of the stress-energy tensor $T_{\text{Vir}}(z)$ and the primary operator $V_\alpha(z_k)$ respectively.

The goal of the remainder of this section is to ensure that the above abelianisation map is well-defined for arbitrary smooth coverings~$\Sigma$. Observe that the constraint $W_{(1)} = 0$ on the base lifts to the constraint
\begin{equation}
    \partial \widetilde \varphi(z^{(1)};+Q) + \partial \widetilde \varphi(z^{(2)};-Q) = 0
\end{equation}
on the cover, which holds identically for the odd boson $\widetilde{\varphi}$. We shall refer to this as the $SL(2,\C)$-equivariance of $\widetilde \varphi$. Note that it effectively renders the bosonic field $\widetilde \varphi$ non-local on $\pi^{-1}(U)$: we may identify the insertions
\begin{equation}\label{eq:relations-tildephi}
    \frac 1 2 \left(\partial \widetilde \varphi(z^{(1)};+Q) - \partial \widetilde \varphi (z^{(2)};-Q) \right) \leftrightarrow \partial \widetilde \varphi (z^{(1)},+Q ) \leftrightarrow - \partial \widetilde \varphi (z^{(2)};-Q).
\end{equation}

\subsubsection{Singular coverings}\label{subsec:singular-ab}

Suppose that $C = \mathbb P^1$ is devoid of branch-cuts, and the covering $\Sigma^\text{sing} = \pi^{-1}(C)$ is the union of two disjoint copies $C \sqcup C$ of the base, as typical in the traditional free-field formalism (i.e.~the degenerate covering does not admit any simple, but only double branch-points). Then, the field theory is well-defined on the covering. In terms of the unit-normalised boson $\Phi$, the abelianised vertex operators read
\begin{align}
e^{2\alpha_k\widetilde\varphi}(z_k^{(1)}) = e^{\alpha_k\Phi}(z_k^{(1)})\,e^{-\alpha_k\Phi}(z_k^{(2)}).
\end{align}
This implies that the free-field correlation function in terms of $\Phi$ reads
\begin{equation}
     \biggl \langle \prod_{k=1}^{n} e^{\alpha_k \Phi}(z_k^{(1)}) \, e^{-\alpha_k\Phi}(z_k^{(2)})\biggr \rangle_{\pi^{-1}(U)} =  \, \biggl \langle \prod_{k=1}^{n} e^{\alpha_k \Phi}(z_k^{(1)}) \biggr \rangle_{U,+Q} \, \biggl \langle \prod_{k=1}^{n} e^{-\alpha_k \Phi}(z_k^{(2)}) \biggr \rangle_{U,-Q} \label{eq:free-field-factorised}
\end{equation}
and factorises such that
\begin{equation}
    \begin{aligned} \label{eq:neutrality-constraints}
        \biggl \langle \prod_{k=1}^{n} e^{\alpha_k \Phi}(z_k^{(1)}) \biggr \rangle_{U,+Q} &= \delta_{\sum \alpha_k = Q} \, \prod_{k < l} \, (z_k^{(1)} - z_l^{(1)})^{-\alpha_k \alpha_l} \quad \text{and }\\
        \biggl \langle \prod_{k=1}^{n} e^{-\alpha_k \Phi}(z_k^{(2)}) \biggr \rangle_{U,-Q}  &= \delta_{\sum (-\alpha_k) = -Q} \,\prod_{k < l}\, (z_k^{(2)} - z_l^{(2)})^{-\alpha_k \alpha_l}.
    \end{aligned}
\end{equation}
The two neutrality constraints are in fact the same constraint $\sum \alpha_k = Q$, as the two sheets carry opposite charges in opposite frames.

Recall that the origin of the neutrality constraints is the zero mode of $\widetilde\varphi$. On the disconnected covering $\pi^{-1}(U)$, the function that equals $+c$ on the first sheet and $-c$ on the second is locally constant and odd under $\sigma$. It is therefore a zero mode of $\widetilde\varphi$ and integrating over it produces the neutrality constraint.\footnote{Writing $\widetilde\varphi = s\,\varphi_0 + \widetilde\varphi'$, with $s=\pm1$ on the two sheets and $\widetilde\varphi'$ orthogonal to the odd zero mode, the vertex operators on both sheets and the background charges $\pm Q$ (via $\int\sqrt g\,R = 8\pi$ on each sheet) contribute $\exp\!\big(2(\sum_k\alpha_k - Q)\varphi_0\big)$. Integrating over $\varphi_0$ along the imaginary axis gives $\delta(\sum_k\alpha_k - Q)$, a single constraint shared by the two sheets. } Since there is a single odd zero mode, the two $\delta$-functions in \cref{eq:neutrality-constraints} express one and the same condition.

The same mechanism determines how screening charges enter. By~\cref{eq:abelianisation-stress-tensor-primary} with $\alpha = b$ and $\alpha=\frac1b$, the screening currents $S_+ = e^{2b\varphi}$ and $S_- = e^{\frac2b\varphi}$ at a point $y$ lift to $e^{b\widetilde\varphi}(y^{(1)})\,e^{-b\widetilde\varphi}(y^{(2)})$ and $e^{\frac1b\widetilde\varphi}(y^{(1)})\,e^{-\frac1b\widetilde\varphi}(y^{(2)})$, with opposite charges at the two lifts of $y$.

Following the matrix model (\cref{remark:Smat}), we insert $N_{12}$ currents $S_+$ along $12$-trajectories and $N_{21}$ currents $S_-$ along $21$-trajectories, so that the constraint becomes
\begin{equation}
  \sum_k \alpha_k + b\,N_{12} + \frac1b\,N_{21} = Q .
\end{equation}
Note that the integrand factorises into the two sheet correlators as in \cref{eq:free-field-factorised}, but the screening integrals do not: each integration variable $y$ appears in both factors. For $N_{21} = 0$, one obtains the $\beta$-ensemble matrix integral of \S\ref{sec:MM}, rather than a product of two independent matrix integrals; for $N_{12}, N_{21} > 0$, the integral is of the two-component Coulomb-gas type of~\cite{Dotsenko:1984nm}.

Clearly, the free-field correlation function~\eqref{eq:free-field-factorised} is the pull-back of the Liouville boson correlation function~\eqref{eq:free-boson-correlation-fn}
\begin{equation}\label{eq:eq:free-field=base}
   \braket {V_{\alpha_1}(z_1)\ldots V_{\alpha_n}(z_n)}_U = \biggl \langle \prod_{k=1}^{n} e^{2 \alpha_k \varphi}(z_k) \biggr \rangle_{U} = \, \delta_{\sum \alpha_k = Q} \, \prod_{k < l}\, (z_k- z_l)^{-2\alpha_k \alpha_l}
\end{equation}
on the base $C$ under the covering map $\pi: \Sigma^\text{sing} \to C$. More importantly, the Heisenberg correlation function~\eqref{eq:free-field-factorised} on the cover, and the Virasoro correlation function~\eqref{eq:eq:free-field=base} on the base are conformally equivalent under the identification~\eqref{eq:abelianisation-stress-tensor-primary}. This equivalence also extends in the presence of screening charges.

Thus, we are able to lift the traditional free-field formalism expressed in terms of the Liouville boson $\varphi$ on the base $C=\mathbb P^1$ to a theory of a non-local bosonic field $\widetilde \varphi$ on the degenerate cover $\Sigma^\text{sing}$. In order to extend the free-field formalism to smooth coverings $\Sigma$, we shall have to treat the action of a branch-cut on $\widetilde \varphi$ with more care.


\subsection{Global free-field representation on smooth coverings}\label{subsec:globalFF}

On a singular covering the two sheets are disjoint, and the construction of \S\ref{sec:reformulation-ff} is merely a relabelling of the free-field theory on the base. On a smooth covering $\Sigma \to C$ the sheets meet at simple branch-points and we have to make sure that the cover field~$\widetilde{\varphi}$ varies smoothly from one sheet to the other. Note that this is guaranteed when the field $\Phi$ is continuous on $\Sigma$. Below we argue that this is not possible in the own frames but can be achieved by a suitable choice of sheet bosons $\varphi_i$ in the common frame. We then formulate a rephrasing in terms of the own frames.

\paragraph{Continuity on the cover.} In terms of the odd and even parts of $\Phi$, defined in \cref{eq:odd-even-boson}, which we denote by $\widetilde\varphi^{\mathrm c}$ and $\chi$ from now on, to distinguish the odd part from the Liouville boson $\widetilde\varphi$ of the own frames, the sheet bosons read
\begin{align}\label{eq:sheet-fields-odd-even}
    \varphi_1(z) = \chi(z) + \widetilde\varphi^{\mathrm c}(z^{(1)}), \qquad \varphi_2(z) = \chi(z) - \widetilde\varphi^{\mathrm c}(z^{(1)}),
\end{align}
where $\chi(z) = \chi(z^{(1)}) = \chi(z^{(2)})$ is defined on the base. The field $\Phi$ is continuous on the connected surface $\Sigma$ precisely when the monodromy around each branch-point exchanges $\varphi_1$ and $\varphi_2$. This is the quantum counterpart of the exchange $\lambda_1 \leftrightarrow \lambda_2$ of the two sheets of $\lambda$ around a simple turning point. By~\cref{eq:sheet-fields-odd-even}, this amounts to two conditions around each branch-point:
\begin{enumerate}
    \item the odd part changes sign, $\partial\widetilde\varphi^{\mathrm c}(z^{(1)}) \to -\partial\widetilde\varphi^{\mathrm c}(z^{(1)})$,
    \item the even part is single-valued, $\partial\chi \to \partial\chi$.
\end{enumerate}
The question is therefore whether the sheet bosons $\varphi_i$ can be chosen such that both conditions hold, while they still produce the Virasoro stress-energy tensor.

\paragraph{Semi-classical analysis.} In the semi-classical limit of \S\ref{sec:reformulation-ff}, the own and common frames correspond to two different decompositions of the WKB data into odd and even parts.
\begin{itemize}
    \item In the own frames~\eqref{eq:oper-Miura}, the even part vanishes and the two sheets carry $S_1(z,\epsilon) = S_\text{odd} + S_\text{even}$ and $S_2(z,-\epsilon) = -(S_\text{odd} + S_\text{even})$, with $S_\text{even/odd} = S_\text{even/odd}(z,\epsilon)$. This violates the first condition: since $S_\text{odd} \sim (z-b_0)^{1/2}$ changes sign around a branch-point $b_0$ while $S_\text{even} = -\frac\epsilon2\,\partial\log S_\text{odd}$ does not, the continuation of the sheet-1 value is $-S_\text{odd} + S_\text{even}$, which differs from the sheet-2 value by $2S_\text{even}$.
    \item In the common frame~\eqref{eq:common-frame-even}, the two sheets carry $S_{1,2} = S_\text{even} \pm S_\text{odd}$. The odd part $S_\text{odd}$ changes sign and the even part $S_\text{even} = -\frac\epsilon2\,\partial\log S_\text{odd}$ is single-valued, since $\log S_\text{odd}$ only shifts by a constant around $b_0$. So both conditions hold.
\end{itemize}
The reason behind this is that in the common frame both $S_i$ solve the \emph{same} Riccati equation $S^2 + \epsilon S' = -t_2$. Given its leading term $\pm\lambda$, a formal solution is unique and its coefficients are meromorphic on $\Sigma$, so both $S_i$  are the two branches of a single formal series on $\Sigma$. In the own frames, sheet~2 is read at $-\epsilon$ and solves $S^2 - \epsilon S' = -t_2$ instead, so it cannot be the continuation of sheet~1.\footnote{These are statements about formal series. Their Borel resummations jump across Stokes lines, which is what the spectral network and the screening charges account for.}

\paragraph{The quantum condition.}
To formulate the quantum version of this requirement, recall that a single boson $\varphi$, normalised like the Liouville boson, may realise the Virasoro algebra in two ways, differing only in the sign of the background charge:
\begin{align}
  T^{(1)}_\text{Vir}[\varphi] &= - {:} \partial\varphi \, \partial \varphi{:} +  Q \, \partial^2 \varphi, &
  T^{(2)}_\text{Vir}[\varphi] &= - {:} \partial\varphi \, \partial \varphi{:} -  Q \, \partial^2 \varphi. \label{eq:T-pm-base-expression}
\end{align}
We denote these two free-field realisations of the Virasoro algebra by $\mathbf{Vir}^{(1)}$ and $\mathbf{Vir}^{(2)}$. Note that they are isomorphic, since
\begin{align}
T^{(2)}_\text{Vir}[\varphi] = T^{(1)}_\text{Vir}[-\varphi].
\end{align}
That is, flipping the sign of the boson is equivalent to flipping the sign of the background charge. Under the semi-classical identification~\eqref{eq:semiclassical-dictionary}, $\mathbf{Vir}^{(1)}$ and $\mathbf{Vir}^{(2)}$ correspond to reading a sheet at $+\epsilon$ and at $-\epsilon$, respectively: with $\partial\varphi = -S$ and $Q = \epsilon$, $T^{(1)}_\text{Vir}$ becomes $-S^2 - \epsilon S' = t_2$, the Riccati equation at $+\epsilon$. The own frames~\eqref{eq:own-frames-odd} thus carry $\mathbf{Vir}^{(1)}$ on sheet~1 and $\mathbf{Vir}^{(2)}$ on sheet~2, consistent with $\varphi_2 = -\varphi_1$.

This is why the own frames \emph{cannot} satisfy the continuity conditions above. In the own frames $\chi=0$, so that the second condition holds trivially, and the odd part is $\varphi_1$ itself. Since the stress-energy tensor is single-valued on $C$, the monodromy around a branch-point must map $T^{(1)}_\text{Vir}[\varphi_1]$ to itself. If only the odd part changed sign, however, it would be mapped to $T^{(1)}_\text{Vir}[-\varphi_1] = T^{(2)}_\text{Vir}[\varphi_1]$, which differs from $T^{(1)}_\text{Vir}[\varphi_1]$ by $2Q\,\partial^2\varphi_1$. Hence, for $Q \neq 0$, the odd part of the own frames cannot change sign around a branch-point. This is the quantum counterpart of the mismatch $2S_\text{even}$ found above.

If, instead, both sheet bosons carry the \emph{same} realisation, exchanging $\varphi_1$ and $\varphi_2$ does preserve the stress-energy tensor, and the continuity conditions \emph{can} be met by a suitable choice of $\chi$. Choosing $\mathbf{Vir}^{(1)}$ on both sheets, i.e.~semi-classically reading both sheets at $+\epsilon$ as in~\eqref{eq:common-frame-even}, we require
\begin{align}\label{eq:common-frame-T}
    T(z) = -(\partial\varphi_1)^2 + Q\,\partial^2\varphi_1 = -(\partial\varphi_2)^2 + Q\,\partial^2\varphi_2 .
\end{align}
Inserting~\cref{eq:sheet-fields-odd-even}, the difference of the two expressions is $-4\,\partial\chi\,\partial\widetilde\varphi^{\mathrm c} + 2Q\,\partial^2\widetilde\varphi^{\mathrm c}$, so that the even part is fixed by the odd part,
\begin{align}\label{eq:chi-from-odd}
    \partial\chi = \frac Q2\, \partial \log \partial\widetilde\varphi^{\mathrm c} .
\end{align}
This is the counterpart of $S_\text{even} = -\frac\epsilon2\,\partial\log S_\text{odd}$ under the identification~\eqref{eq:semiclassical-dictionary}, with $\partial\chi \leftrightarrow -S_\text{even}$ and $\partial\widetilde\varphi^{\mathrm c} \leftrightarrow -S_\text{odd}$. Since $\log\partial\widetilde\varphi^{\mathrm c}$ only shifts by a constant when $\partial\widetilde\varphi^{\mathrm c}$ changes sign, the even part~\eqref{eq:chi-from-odd} is single-valued, and $\Phi$ is continuous on $\Sigma$. Substituting~\cref{eq:chi-from-odd} back into~\cref{eq:common-frame-T} gives
\begin{align}\label{eq:common-frame-schwarzian}
    T(z) = -(\partial\widetilde\varphi^{\mathrm c})^2 + \frac{Q^2}{2}\,\{w,z\}, \qquad \partial_z w = \partial\widetilde\varphi^{\mathrm c},
\end{align}
where $\{w,z\} = (w''/w')' - \frac12 (w''/w')^2$ is the Schwarzian derivative. This expression is manifestly invariant under $\widetilde\varphi^{\mathrm c} \to -\widetilde\varphi^{\mathrm c}$, as required by the continuity of $\Phi$. It is the transformation law of the stress-energy tensor from the coordinate $w$ to $z$: since $\partial_z\widetilde\varphi^{\mathrm c} = w'\,\partial_w\widetilde\varphi^{\mathrm c}$, \cref{eq:common-frame-schwarzian} reads $T(z) = (w')^2\, T(w) + \frac{c-1}{12}\{w,z\}$ with $T(w) = -(\partial_w\widetilde\varphi^{\mathrm c})^2$ and $c - 1 = 6Q^2$. In the coordinate $w$, the background charge is therefore absent, and it only enters through the anomalous term; the $c=1$ part of the anomaly is accounted for by the normal ordering of $\widetilde\varphi^{\mathrm c}$.

Two remarks are in order. First, we have written~\crefrange{eq:common-frame-T}{eq:common-frame-schwarzian} as classical expressions in the fields. As operator identities, these require a definition of the composite field $\log\partial\widetilde\varphi^{\mathrm c}$. We explain how we deal with this at the end of the paragraph on the common frame. Second, since sheet~1 carries the same field $\varphi_1 = \varphi$ in both frames, $\widetilde\varphi^{\mathrm c} = \varphi - \chi$ differs from the Liouville boson by the even part; it is this shift that lets it change sign around the branch-points.

\paragraph{The flat coordinate and Jacobian factors.} To evaluate correlators in the common frame, we replace $\partial\widetilde\varphi^{\mathrm c}$ in~\cref{eq:chi-from-odd} by its semi-classical value. Under the identification~\eqref{eq:semiclassical-dictionary}, this is $-S_\text{odd}$, minus the odd part of the WKB solutions, so that, up to an irrelevant constant,
\begin{align}\label{eq:chi-semiclassical}
    \chi \simeq \frac Q2 \log S_\text{odd} .
\end{align}
At the semi-classical level, this is not an approximation: under $Q \leftrightarrow \epsilon$, \cref{eq:chi-semiclassical} is the relation~\eqref{eq:common-frame-even} between the even and odd parts, and it holds to all orders in $\epsilon$ as an identity of formal series. Correspondingly, with $\partial_z w = S_\text{odd}$, \cref{eq:common-frame-schwarzian} is the Riccati equation satisfied by $S_1$ and $S_2$, rewritten in terms of their odd part.

The leading term of $S_\text{odd}$ defines the geometry of the covering. Write $\lambda = \lambda_z\, dz$ in a local coordinate $z$ on the base, so that $S_\text{odd} = \lambda_z + O(\epsilon^2)$. Away from its zeros (the ramification points) and poles (the punctures), $\lambda$ defines a local coordinate $w$ on $\Sigma$ by $dw = \lambda$, unique up to an additive constant. We call it the \emph{flat coordinate}, since the metric $|\lambda|^2 = |dw|^2$ is flat. Since $\sigma^*\lambda = -\lambda$, the deck involution acts as $w \mapsto -w + \text{const}$, so that $|\lambda|^2$ is $\sigma$-invariant.\footnote{The full series $S_\text{odd}\,dz$ similarly defines a quantum-corrected flat coordinate, whose periods are the quantum periods $\oint S_\text{odd}\,dz$. In this paper, we only need its leading term.} To leading order in $\epsilon$, \cref{eq:chi-semiclassical} becomes
\begin{align}\label{eq:chi-classical}
    \chi \simeq \frac Q2 \log \lambda_z = \frac Q2 \log \frac{dw}{dz},
\end{align}
up to a constant, and the second term of~\cref{eq:common-frame-schwarzian} becomes the Schwarzian derivative of the flat coordinate, i.e.~the anomalous term in the transformation of $T$ from $w$ to $z$. Consequently, an insertion of $e^{a\Phi}$ on a single sheet, $e^{a\Phi}(z^{(i)}) = e^{a\chi(z)}\, e^{a\widetilde\varphi^{\mathrm c}}(z^{(i)})$, carries the factor
\begin{align}\label{eq:jacobian-factor}
    e^{a\chi(z)} \simeq \lambda_z^{aQ/2} = \Big(\frac{dw}{dz}\Big)^{aQ/2}.
\end{align}

We call~\cref{eq:jacobian-factor} a \emph{Jacobian factor}: it is the factor by which a field of weight $aQ/2$, the background-charge part of the weight of $e^{a\Phi}$, changes between the coordinates $w$ and $z$. For the degenerate field $V_{2,1}$, inserted on a single sheet as $e^{-b\Phi}(x)$, i.e.~with $a = -b$, it equals $\lambda_z^{-bQ/2}$.\footnote{Note that this is the background-charge part of its conformal weight $\Delta_{-b/2} = -bQ/2 - b^2/4$. The remaining part $-b^2/4$ is carried by the self-image factor $E(x,\sigma x)^{b^2/4}$ of $e^{-b\widetilde\varphi^{\mathrm c}}(x)$, which follows from the odd propagator~\eqref{eq:odd-propagator} below: since the prime form is a $-1/2$-form in each argument, this factor has weight $-b^2/8$ at each of the two lifts of $z$. Only the two factors together account for the full conformal weight of the degenerate field, and in our numerical checks of the BPZ equation, omitting either of them spoils the equation at subleading order.} For $b \to 0$, where $\frac{bQ}2 \to \frac12$, the Jacobian factor reduces to the leading part $\lambda_z^{-1/2}$ of the prefactor $S_\text{odd}^{-1/2}$ of the WKB solutions $\psi_i$. Odd pairs such as $V_\alpha^\text{ab}$ do not see $\chi$, and carry no Jacobian factors. The higher-order terms of $S_\text{odd}$ correct the Jacobian factors.\footnote{At the quantum level, these corrections are of the same order as other effects that we do not control here, which is why we only use the leading factors~\eqref{eq:jacobian-factor}.}

The leading-order expression~\eqref{eq:chi-classical} has two features worth noting. Near a puncture, where $\lambda$ has a simple pole, $\{w,z\} \simeq \frac12 (z-z_k)^{-2}$, so the second term of~\cref{eq:common-frame-schwarzian} contributes $Q^2/4$ to the double pole of $T$. Together with the contribution $-p_k^2$ of the first term, this gives the conformal weight $\Delta_{\alpha_k} = \frac{Q^2}4 - p_k^2 = \alpha_k(Q-\alpha_k)$. In the common frame, the background-charge part of the conformal weights is thus carried by the flat coordinate, and the odd field only sees the momentum~$p_k$, as anticipated in \S\ref{sec:reformulation-ff}. Near a ramification point $b_0$, on the other hand, $w \propto (z-b_0)^{3/2}$ and $\{w,z\} = -\frac58 (z-b_0)^{-2}$, so that at leading order the second term of~\cref{eq:common-frame-schwarzian} has a double pole $-\frac{5Q^2}{16}(z-b_0)^{-2}$, although $T$ is regular at $b_0$. In the full series~\eqref{eq:chi-semiclassical} this pole cancels order by order, since~\eqref{eq:common-frame-schwarzian} is then equivalent to the Riccati equation. Each order of $S_\text{odd}$, however, is more singular at $b_0$ than the previous one: the expansion is effectively in powers of $\epsilon\,(z-b_0)^{-3/2}$, and is not uniform in a neighbourhood $|z-b_0| \lesssim |\epsilon|^{2/3}$ of the ramification point. The Jacobian factors~\eqref{eq:jacobian-factor} are therefore reliable away from the ramification points, while the corrections near them are local.

\paragraph{The common frame.} In the common frame, we thus treat the odd part $\widetilde\varphi^{\mathrm c}$ as a free field on~$\Sigma$, and the even part through the Jacobian factors~\eqref{eq:jacobian-factor}. No branch-cuts or trivialisation are needed. The odd part has the propagator
\begin{align}\label{eq:odd-propagator}
    \big\langle \widetilde\varphi^{\mathrm c}(x)\, \widetilde\varphi^{\mathrm c}(y) \big\rangle = -\frac12 \log E(x,y) + \frac12 \log E(x, \sigma y),
\end{align}
where $E$ denotes the prime form on $\Sigma$.\footnote{This is the odd projection of the free-boson propagator $\langle\Phi(x)\Phi(y)\rangle = -\log E(x,y)$ on $\Sigma$: bilinearity and the $\sigma$-invariance of the prime form, $E(\sigma x,\sigma y) = E(x,y)$ (as a $-\frac12$-form in each argument), give~\cref{eq:odd-propagator}. Equivalently, $\partial_x\partial_y$ of~\cref{eq:odd-propagator} is the $\sigma$-odd part of the canonical bidifferential: the unique bidifferential that is odd in each variable, has a double pole $\frac12(x-y)^{-2}$ at $y=x$ (and the induced pole at $y=\sigma x$), and has vanishing odd $A$-periods. For $g(\Sigma)>0$, this is the chiral propagator in a fixed sector of internal momenta.} Only the first term is singular as $y \to x$, and the normal ordering of the vertex operators removes precisely this singularity. The second term describes the interaction of $\widetilde\varphi^{\mathrm c}(x)$ with its image under the deck involution, and is finite for $x \neq \sigma x$. 

Note also that the neutrality constraint~\eqref{eq:neutrality-constraints} of~\S\ref{sec:reformulation-ff} disappears. It arose from the integral over the zero mode of $\widetilde\varphi^{\mathrm c}$, the odd locally constant function equal to $\pm c$ on the two sheets. On a connected covering, the only locally constant functions are constants, which are even, which implies that $\widetilde\varphi^{\mathrm c}$ does not have zero mode; equivalently, every odd source is automatically neutral. This is why there is no momentum constraint on smooth coverings (see~\S\ref{subsubsec:equiv-heis-blocks}). For $g(\Sigma) > 0$, the odd holomorphic differentials provide additional zero modes, but these do not impose constraints; instead, they label the internal momenta of the chiral correlators.

At the quantum level, treating $\widetilde\varphi^{\mathrm c}$ as a free field and $\chi$ through~\cref{eq:chi-classical} is an approximation to~\cref{eq:chi-from-odd}, in which the fluctuations of the composite field $\log\partial\widetilde\varphi^{\mathrm c}$ are neglected. It reproduces the BPZ equation for the degenerate field at large momenta, up to corrections of relative order $L^{-2}$, as we check numerically for the four-punctured sphere in \S\ref{subsubsec:liouville-blocks}. A systematic treatment of the corrections, both near the ramification points and in the internal channels, is left for future work.

\paragraph{The own frames, the Maulik-Okounkov R-matrix and branch-cut defects.}

The lift of \S\ref{sec:reformulation-ff}, however, uses the own frames~\eqref{eq:own-frames-odd}, in which the background charge is attached to the sheet labels: $+Q$ on sheet~1 and $-Q$ on sheet~2. Expressing the field through $\varphi_1$ and $\varphi_2$ then requires a trivialisation of the covering, and the labels swap across the lifts of its branch-cuts. By~\cref{eq:relations-tildephi}, the abelianised stress-energy tensor then changes as
\begin{equation}
     \partial \widetilde\varphi(z^{(1)}) \partial \widetilde\varphi(z^{(2)}) - Q\, \partial^2 \widetilde\varphi(z^{(2)}) \longrightarrow  \partial \widetilde\varphi(z^{(1)}) \partial \widetilde\varphi(z^{(2)}) + Q\, \partial^2 \widetilde\varphi(z^{(2)}) \label{eq:problem-stress-tensor-ab}
\end{equation}
across such a lift. The reason is that exchanging $\varphi_1 \leftrightarrow \varphi_2$ in the quantum Miura relation~\eqref{eq:miura-liouville} amounts to $\varphi \mapsto -\varphi$, which by~\cref{eq:T-pm-base-expression} maps $\mathbf{Vir}^{(1)}$ to $\mathbf{Vir}^{(2)}$, i.e.~$Q \mapsto -Q$. In the own frames, sheet~1 carries $\mathbf{Vir}^{(1)}$ and sheet~2 carries $\mathbf{Vir}^{(2)}$. Hence, in the own frames, the field cannot simply be continued across the lift of a branch-cut. It must be glued with a frame flip $Q \mapsto -Q$, which is not a mere relabelling (i.e.~the deck involution).

\begin{figure}[h]
   \centering
  \includegraphics[width=0.45\linewidth]{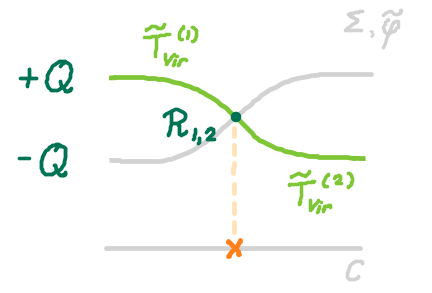}
  \caption{The Maulik-Okounkov R-matrix $\mathcal R_{1,2}$ intertwines the free-field realisation $\mathbf{Vir}^{(1)}$ (with background charge $+Q$) on sheet 1 with the free-field realisation $\mathbf{Vir}^{(2)}$ (with background charge $-Q$) on sheet 2 of the double covering $\Sigma \to C$. }\label{fig:global-Vir}
\end{figure}

An operator implementing this frame flip is the \emph{Maulik-Okounkov (MO) R-matrix}~\cite{maulik2012quantum},\footnote{The idea that the Maulik-Okounkov R-matrix might be required in the $c \neq 1$ generalisation of CFT-abelianisation was suggested to us by Andy Neitzke.} defined by~\cite{Litvinov:2020zeq}
\begin{align}\label{eqn:MO-relation}
\mathcal{R}_{1,2} \, (Q \partial - \partial {\varphi}_1) (Q \partial - \partial {\varphi}_2)  = (Q \partial - \partial {\varphi}_2) (Q \partial - \partial {\varphi}_1)  \mathcal{R}_{1,2},
\end{align}
which implies that it intertwines the two realisations,
\begin{align}\label{eqn:R-action-T}
\mathcal{R}_{1,2} \,  T^{(1)}_\text{Vir}(z) =  T^{(2)}_\text{Vir}(z)\,  \mathcal{R}_{1,2}.
\end{align}
Writing $F_{\alpha}^{(\pm Q)}$ for the Fock module generated from the highest-weight state $\ket{\alpha, \pm Q}$ of charge $\alpha$ in the realisation with background charge $\pm Q$, we normalise $\mathcal R_{1,2}$ by
\begin{align}\label{eq:R-normalisation}
    \mathcal R_{1,2}\ket{\alpha, Q} = \ket{\alpha - Q, -Q}
\end{align}
on highest-weight states. The properties of $\mathcal R_{1,2}$ that we need are the following. 
\begin{enumerate}
    \item \emph{It intertwines the two orderings of the Miura product.} On $F_{\alpha_1}^{(1)}\otimes F_{\alpha_2}^{(2)}$, $\mathcal R_{1,2}$ satisfies~\cref{eqn:MO-relation} without exchanging the two factors,
    \[ \mathcal R_{1,2} : F_{\alpha_1}^{(1)}\otimes F_{\alpha_2}^{(2)} \longrightarrow F_{\alpha_1}^{(1)}\otimes F_{\alpha_2}^{(2)}, \]
    unlike the permutation $(12)$, which instead intertwines the two realisations by exchanging them,
    \[ (12): F_{\alpha_1}^{(1)}\otimes F_{\alpha_2}^{(2)} \longrightarrow F_{\alpha_2}^{(2)} \otimes F_{\alpha_1}^{(1)}. \]
    
    \item \emph{It preserves the momentum.} 
    In the single-boson description on the sheets, it is the intertwiner
    \begin{align}
        \mathcal R_{1,2}: F_{\alpha}^{(+Q)} \longrightarrow F_{\alpha - Q}^{(-Q)},
    \end{align}
    normalised by~\cref{eq:R-normalisation}; the shift $\alpha\mapsto\alpha-Q$ is forced by~\cref{eqn:R-action-T}, since $\alpha(Q-\alpha) = (\alpha-Q)(-Q-(\alpha-Q))$. So, source and target have the same momentum, $p = \alpha - \frac Q2 = (\alpha - Q) + \frac Q2$, so that $\mathcal R_{1,2}$ only flips the background charge. 
    
    Semi-classically, it flips $\epsilon\to-\epsilon$ without changing the flag of solutions at the punctures, i.e.~it is the frame flip $(S,\epsilon)\mapsto(-S,-\epsilon)$: since $\sigma^*S_1 = S_2$ at fixed $\epsilon$, \cref{eq:relationS1S2} gives $-\sigma^*S_1(z,\epsilon) = S_1(z,-\epsilon)$, and hence
    \begin{align}
        (\mathcal R_{1,2})^\text{cl} = -\sigma^*.
    \end{align}
    \item \emph{Explicit form.} Its matrix elements are meromorphic in the momentum, with simple poles exactly at the degenerate charges $\alpha_{r,s}$, at level $rs$ \cite[eqs.~(2.6)--(2.7)]{Litvinov:2020zeq}: there, certain descendants generated by $\mathbf{Vir}^{(1)}$ vanish in the Fock module, while the corresponding descendants generated by $\mathbf{Vir}^{(2)}$ do not.
\end{enumerate}

Note that the additional minus sign in $(\mathcal R_{1,2})^\text{cl}=-\sigma^*$ implies that it is \emph{not} simply the exchange of the two sheets. The latter is instead implemented by the operator
    \begin{align}
        \mathcal R^\textrm{Liou} = (12) \circ \mathcal R_{1,2},
    \end{align}
which composes $\mathcal R_{1,2}$ with the permutation operator $(12)$. Since $(12)$ exchanges the two bosons, i.e.~$\widetilde\varphi \mapsto -\widetilde\varphi$, it negates both the charge and (by~\cref{eq:T-pm-base-expression}) the background charge, so that it maps
    \begin{align}
    (12) \ket{\alpha, Q} = \ket{-\alpha,-Q}.
    \end{align}
This implies that
\begin{align}
(\mathcal R^\textrm{Liou})^\text{cl} = \sigma^*
\end{align}
and that $\mathcal R^\textrm{Liou}$ acts within a single realisation as
    \begin{align}
        \mathcal R^\textrm{Liou}\ket{\alpha, Q} = \ket{Q-\alpha, Q},
    \end{align}
i.e.~it flips $p \mapsto -p$. For generic $\alpha$, away from the poles of property~3, $\mathcal R^\textrm{Liou}$ is an isomorphism $F_\alpha \simeq F_{Q-\alpha}$ of Virasoro representations, and it squares to the identity, since both $\mathcal R^\textrm{Liou}$ and its inverse act trivially on highest-weight states and the Fock modules are irreducible. It is known as the \emph{Liouville reflection operator}, here normalised to act trivially on highest-weight states (see also \cite[\S14.3]{maulik2012quantum}). In \cite{Litvinov:2020zeq}, $\mathcal R^\text{Liou}$ corresponds to Zamolodchikov's Liouville S-matrix $\hat S$, and $\mathcal R_{1,2}$ to $\pi\hat S$. It commutes with the Virasoro modes, but not with the Heisenberg modes, since it changes the zero mode.

Now fix a trivialisation $\tau$ of $\Sigma \to C$, i.e.~branch-cuts on $C$ together with a labelling of the sheets over each component of their complement. In the own frames, sheet~$i$ carries $\mathbf{Vir}^{(i)}$. Where a branch-cut swaps the labels, the state propagating on $\Sigma$ must be converted from one realisation to the other, and by property~2 this is implemented by $\mathcal R_{1,2}$. We therefore insert line defects supporting $\mathcal R_{1,2}$ along the lifts of the branch-cuts, across which the background charge changes sign, and call them \emph{branch-cut defects} $\mathbf{B}_\mathcal R$. We define the \emph{global free-field realisation} of $\mathbf{Vir}$ as the $SL(2,\mathbb{C})$-equivariant bosonic field theory on $\Sigma$, in the presence of $\mathbf B_\mathcal R$, generated by
\begin{equation}
    T_\text{Vir}^\text{ab}(z) = \partial \widetilde\varphi(z^{(1)}) \partial \widetilde\varphi(z^{(2)}) - Q\, \partial^2 \widetilde\varphi(z^{(2)}). \label{eq:abelianisation-stress-energy}
\end{equation}
By $SL(2,\C)$-equivariance, $T_\text{Vir}^\text{ab}$ can equivalently be written locally on either sheet,
\begin{equation}
    T_\text{Vir}^\text{ab}(z) = \widetilde T_\text{Vir}^{(1)}(z^{(1)}) = \widetilde T_\text{Vir}^{(2)}(z^{(2)}), \qquad \widetilde T_\textrm{Vir}^{(i)}(z^{(i)}) = -{:}\partial \widetilde \varphi \, \partial \widetilde \varphi{:}(z^{(i)}) \pm Q\, \partial^2 \widetilde \varphi(z^{(i)}), \label{eq:abelianisation-stress-energy-sheet}
\end{equation}
with $+$ for $i=1$ and $-$ for $i=2$; these are identities because $\widetilde\varphi$ is normalised like the Liouville boson. Locally, sheet~$i$ thus carries $\mathbf{Vir}^{(i)}$, and the defects $\mathbf{B}_\mathcal R$ are the interfaces between the two (\cref{fig:global-Vir}). The defects are designed so that this realisation does not depend on the trivialisation $\tau$, up to the global choice of exchanging all labels, which is equivalent to choosing $Q$ or $-Q$.\footnote{Verifying this independence directly, for instance by moving a branch-cut across an internal channel, is the sharpest test of the action of $\mathbf B_\mathcal R$ on intermediate states.}

\paragraph{Two descriptions.} We thus have two descriptions of the abelianised theory on a smooth covering, which differ in where the non-linearity of the background charge is located.
\begin{enumerate}[label=(\alph*)]
    \item \emph{Common frame.} The sheet bosons are $\varphi_{1,2} = \chi \pm \widetilde\varphi^{\mathrm c}$, and both sheets carry the same realisation $\mathbf{Vir}^{(1)}$, so that $\Phi$ is continuous on $\Sigma$. No trivialisation is needed: going around a branch-point is analytic continuation on $\Sigma$, which exchanges the two lifts, and the sheet labels are fixed by the sign of $\lambda$. The odd part $\widetilde\varphi^{\mathrm c}$ is a free field with the propagator~\eqref{eq:odd-propagator}. The even part, however, is not independent: by~\cref{eq:chi-from-odd} it is the composite field $\frac Q2\log\partial\widetilde\varphi^{\mathrm c}$, which we evaluate classically, through the Jacobian factors~\eqref{eq:jacobian-factor}.
    \item \emph{Own frames.} A trivialisation $\tau$ is fixed, the background charge $\pm Q$ is attached to the sheet labels, and the two realisations are glued across the lifts of the branch-cuts by the defects $\mathbf B_\mathcal R$. On each sheet the field is free, with the full central charge $c$.
\end{enumerate}
Each description is good at something the other is not. The common frame is local and independent of the trivialisation, and it reproduces the expected local structure at a branch-point: a degenerate field $V_{2,1}$ behaves as $(x-b_0)^{-1/4}$ on either lift, and continuation around $b_0$ exchanges the lifts with factors $\gamma_\pm$ satisfying $\gamma_+\gamma_- = -1$. Its weakness is the composite even part: the classical treatment of $\chi$ fails where $\partial\widetilde\varphi^{\mathrm c}$ vanishes, i.e.~at the branch-points. The own frames, conversely, are exact representation theory on each sheet, but the defects $\mathbf B_\mathcal R$ are non-local in the free-field modes.

The two descriptions are related by a change of variables, which is what $\mathbf B_\mathcal R$ implements: it converts the continuous field of~(a) into the sheet-labelled field of~(b). On sheet~1 both descriptions use the same field $\varphi_1$; on sheet~2 they use $\varphi_2 = 2\chi-\varphi_1$ and $-\varphi_1$, respectively. The non-linearity of the common frame, the composite even part, thus reappears in the own frames as the non-locality of the defects. At large momenta, this can be made precise; we compare the two descriptions explicitly for the three-punctured sphere in \S\ref{subsubsec:generic-vertex-ops}, once the vertex operators are defined in both.

\paragraph{Large momenta.} One regime in which the R-matrix prescription can be tested is that of large momenta, $p\sim L$, where the abelianisation should reproduce the WKB analysis of \S\ref{sec:reformulation-ff}. Indeed, the R-matrix simplifies in this regime: on a Fock state of level $N$ with $k$ oscillators, one finds level by level that
\begin{align}
    \mathcal R^\textrm{Liou} = (-1)^k e^{QN/p}\big(1+O(Q/p^2)\big),
\end{align}
whose leading term is the classical limit $(\mathcal R^\textrm{Liou})^\text{cl}=\sigma^*$. This expansion holds at fixed level, but the states that matter at large momenta are coherent states, with occupation numbers of order $L^2$. On these, $\mathcal R_{1,2}$ acts as a classical transformation of the currents $u_i = \partial\varphi_i$, which we can determine directly. Writing the image of the currents as $u_1' = u_2-\delta$ and $u_2'=u_1+\delta$, so that $\delta=0$ would be the plain exchange of the sheets, the relation~\eqref{eqn:MO-relation} reduces to
\begin{align}\label{eq:R-riccati}
    Q\,\partial\delta = \delta^2-(u_2-u_1)\,\delta .
\end{align}
For $u_2-u_1\gg Q$, its solution is $\delta = (u_2-u_1) + Q\,\partial\log(u_2-u_1)+O(Q^2)$, so that across a defect the sheet currents are shifted by $\mp Q\,\partial\log(2\partial\widetilde\varphi)$.

Since the defects implement the change from the own frames to the common frame, the common-frame field on sheet~2 is the own-frame one conjugated with $\mathcal R_{1,2}$, 
\begin{align}
\partial\Phi(z^{(2)};Q) = \mathcal R_{1,2}^{-1}\,\partial\varphi_2(z)\,\mathcal R_{1,2}.
\end{align}
 Semi-classically, the own frames read sheet~2 at $-\epsilon$ and the common frame at $+\epsilon$, and since $S_\text{odd}$ is even and $S_\text{even}$ odd in $\epsilon$, the two are related by
\begin{align}
    S_2(z,\epsilon) = S_2(z,-\epsilon) - \epsilon\,\partial\log\big(S_2(z,-\epsilon)-S_1(z,-\epsilon)\big).
\end{align}
This is the exact form of the shift found from~\cref{eq:R-riccati} under $Q\leftrightarrow\epsilon$; the two agree to first order in $\epsilon$, which is the accuracy to which we solved~\cref{eq:R-riccati}. The shift itself is the even part of the common frame: by~\cref{eq:chi-from-odd}, $2\partial\chi = Q\,\partial\log\partial\widetilde\varphi^{\mathrm c}$ corresponds to $-2S_\text{even} = \epsilon\,\partial\log S_\text{odd}$. At large momenta, the branch-cut defects therefore do exactly what the composite even part does in the common frame: they convert the own-frame field on sheet~2 into the continuous field of the common frame.

\subsubsection{Generic vertex operators}\label{subsubsec:generic-vertex-ops}

Next, we determine how Liouville vertex operators are abelianised on a smooth covering. We derive the abelianisation in the own frames, in the presence of the branch-cut defects $\mathbf B_\mathcal R$, where it follows from representation theory, and then give its common-frame form, which we use in computations. As in \S\ref{subsec:globalFF}, $\widetilde\varphi$ denotes the odd field in the own frames, i.e.~the Liouville boson, and $\widetilde\varphi^{\mathrm c}=\varphi - \chi$ the odd part in the common frame.

\paragraph{Own frames.} An abelianised vertex operator should not depend on where the branch-cut defects are placed. By property~2 of $\mathcal R_{1,2}$ and the normalisation~\eqref{eq:R-normalisation}, $\mathcal R_{1,2}$ identifies
\begin{equation}
    e^{\alpha \widetilde \varphi}(z^{(1)}) \longleftrightarrow e^{(\alpha - Q) \widetilde \varphi} (z^{(2)}) \label{eq:R-action-primary}
\end{equation}
across a branch-cut defect $\mathbf B_\mathcal R$; the point itself does not move, but its label changes from~1 to~2, since the sheet labels swap across the lift of the cut. This identification follows from the state-operator correspondence.

Since $\mathcal R_{1,2}$ intertwines the two stress-energy tensors~\eqref{eqn:R-action-T}, $\mathbf B_\mathcal R$ is a topological interface, which can be deformed freely as long as it does not cross an insertion. Moving it past a puncture $z_k$ without crossing it leaves behind a small closed defect loop around $z_k$, inside which the original realisation persists. The vertex operator $e^{\alpha\widetilde\varphi}(z_k^{(1)})$ corresponds to the highest-weight state $\ket{\alpha,Q}$ on a circle inside the loop, and crossing the loop acts on it by $\mathcal R_{1,2}$. Shrinking the loop onto the puncture thus yields the local operator corresponding to $\mathcal R_{1,2}\ket{\alpha,Q} = \ket{\alpha - Q,-Q}$, i.e.~$e^{(\alpha-Q)\widetilde\varphi}(z_k^{(2)})$, with the same momentum $p$ (property~2). Descendants are mapped as in property~3, which is not local in the Heisenberg modes.\footnote{This requires the defect to be deformable into a line plus a closed loop around the insertion, which is always possible around a puncture but not around a branch-point, where the defect ends. A small circle around a branch-point necessarily crosses the defect, and the states on it lie in a twisted sector, in which $\widetilde\varphi$ has half-integer modes, rather than in the Fock modules on which $\mathcal R_{1,2}$ acts.}

\begin{figure}[h]
   \centering
\includegraphics[width=0.5\linewidth]{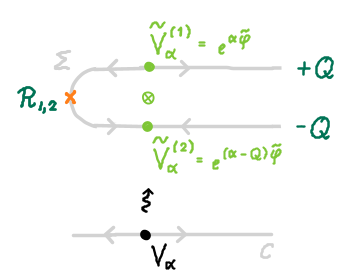}
  \caption{The abelianisation of the vertex operator $V_\alpha(z)$ on the base $C$ into the pair $\widetilde V_\alpha^{(1)}(z^{(1)})$ and $\widetilde V_{\alpha}^{(2)} (z^{(2)})$ on the cover $\Sigma$, in the own frames with branch-cut defects $\mathbf B_\mathcal R$.}\label{fig:CFT-ab-vertex-op}
\end{figure}

As illustrated in \cref{fig:CFT-ab-vertex-op}, we therefore propose that, in the own frames, a Liouville vertex operator is abelianised as
\begin{equation}
    \widetilde V_\alpha^\text{ab}(z) = \widetilde V_\alpha^{(1)}(z^{(1)}) \otimes \widetilde V_\alpha^{(2)}(z^{(2)}), \qquad
    \widetilde V_\alpha^{(1)} =  e^{\alpha \widetilde \varphi}, \quad \widetilde V_\alpha^{(2)} = e^{(\alpha - Q)\widetilde \varphi}.\label{eq:abelianisation-primary-sheet}
\end{equation}
By~\eqref{eq:R-action-primary}, the pair is mapped to itself upon crossing a branch-cut defect. We call
\begin{align}
    \left(\widetilde V_\alpha^{(1)}(z^{(1)}), \, \widetilde V_\alpha^{(2)}(z^{(2)})\right) \label{eq:sl2-equivariant-pair}
\end{align}
an $SL(2, \C)$-\emph{equivariant} pair of vertex operators on $\Sigma$: in the presence of $\mathbf B_\mathcal R$, the equivariance constraint $\partial\widetilde\varphi(z^{(1)}) + \partial\widetilde\varphi(z^{(2)}) = 0$ pairs $\ket{\alpha} \otimes \ket{\alpha - Q}$, rather than $\ket{\alpha}\otimes\ket{-\alpha}$ (cf.~\cite[\S13.4.5]{maulik2012quantum}).
Each insertion is a primary of weight $\Delta_\alpha = \alpha(Q-\alpha)$ with respect to the stress-energy tensor of its own sheet, but only the pair as a whole is a primary operator with respect to $T_\text{Vir}^\text{ab}$. By property~2, both insertions carry the \emph{same} momentum $p = \alpha - \frac Q2$. This is in contrast with the pair $e^{\alpha\widetilde\varphi}(z^{(1)})\, e^{-\alpha\widetilde\varphi}(z^{(2)})$ of \S\ref{sec:reformulation-ff}, which carries opposite momenta $\pm p$.

Note that another way to express equivariance is as the property
\begin{align}
(12)\,\widetilde V_\alpha^{(2)}(z^{(2)}) = \widetilde V_{Q-\alpha}^{(1)}(z^{(1)}).
\end{align}
Indeed, since $(12)$ negates both the charge and the background charge while relabelling the sheets, it maps $e^{(\alpha-Q)\widetilde\varphi}(z^{(2)})$, of charge $\alpha - Q$ in the $-Q$ realisation, to $e^{(Q-\alpha)\widetilde\varphi}(z^{(1)})$, of charge $Q-\alpha$ in the $+Q$ realisation.

Since $\Delta_\alpha = \Delta_{Q-\alpha}$, there is a second abelianisation of the same Liouville vertex operator~$V_{\Delta_\alpha}$, namely $\widetilde V_{Q-\alpha}^\text{ab}$:
\begin{equation}
    V_{\Delta_\alpha}(z) \rightsquigarrow \widetilde V_\alpha^\text{ab}(z) \quad \text{ or } \quad V_{\Delta_\alpha}(z) \rightsquigarrow  \widetilde V_{Q-\alpha}^\text{ab}(z). \label{eq:abelianisation-vertex-operators}
\end{equation}
We choose the first when $|M| \le 1$ and the second otherwise, where $M = -e^{-i \pi m}$, with $m = 2b p$, is the eigenvalue of the monodromy around the puncture, i.e.~the almost-flat holonomy of \cite[(3.80)]{HollandsMurugesanI}. This is the choice of the decaying WKB solution in $\mathcal W$-abelianisation. In what follows, we assume $|M| \le 1$.\footnote{The own-frame description can also be formulated on the base $C$: with a single realisation $\mathbf{Vir}^{(i)}$ on all of $C$, the branch-cuts carry line defects supporting $\mathcal R^\textrm{Liou}$, which relate the abelianisations of $V_\alpha$ and $V_{Q-\alpha}$; semi-classically, they permute the local WKB solutions on either side of the cut, in agreement with $(\mathcal R^\textrm{Liou})^\text{cl} = \sigma^*$.}

\paragraph{Common frame.} In the common frame there are no branch-cut defects, and the vertex operator at a puncture $z$ is the odd pair
\begin{equation}\label{eq:abelianisation-primary-common}
    V_\alpha^{\text{ab},\mathrm c}(z) = e^{p\Phi}(z^{(1)})\, e^{-p\Phi}(z^{(2)}) = e^{p\widetilde\varphi^{\mathrm c}}(z^{(1)})\, e^{-p\widetilde\varphi^{\mathrm c}}(z^{(2)}), \qquad p = \alpha - \tfrac Q2,
\end{equation}
with the odd charges $\pm p$ at the two lifts: since $\Phi(z^{(1,2)}) = \chi(z)\pm\widetilde\varphi^{\mathrm c}(z^{(1)})$, the even part takes the same value at both lifts and drops out. Since $\widetilde\varphi^{\mathrm c}$ is odd, the pair is the single insertion ${:}e^{2p\widetilde\varphi^{\mathrm c}}{:}(z^{(1)})$, up to the normalisation of its self-image factor, which is the form we use with the propagator~\eqref{eq:odd-propagator}. The odd field carries the momentum $p$ rather than the charge $\alpha$ for the following reason. On sheet~1, both frames carry the same field $\varphi_1 = \chi + \widetilde\varphi^{\mathrm c}$, and the own-frame vertex operator gives $\partial\varphi_1$ the residue $-\alpha$ at $z$. By~\cref{eq:chi-classical}, $\partial\chi \simeq \frac Q2\, \partial\log\lambda_z$ has the residue $-\frac Q2$ at the simple pole of $\lambda$, so that $\partial\widetilde\varphi^{\mathrm c} = \partial\varphi_1 - \partial\chi$ has the residue $-\alpha + \frac Q2 = -p$, which is the residue produced by~\cref{eq:abelianisation-primary-common} through the propagator~\eqref{eq:odd-propagator}.

Since $\widetilde\varphi^{\mathrm c}$ is a free field, correlators of the pairs~\eqref{eq:abelianisation-primary-common} follow from~\cref{eq:odd-propagator}: for the charges $a_k = 2p_k$, they are given by $\exp\big(\frac12\sum_{k,l} a_k a_l \langle\widetilde\varphi^{\mathrm c}(z_k^{(1)})\widetilde\varphi^{\mathrm c}(z_l^{(1)})\rangle\big)$, where for $k=l$ normal ordering removes the singular term and leaves $\frac12\log E(z_k^{(1)},z_k^{(2)})$. Each insertion therefore produces a \emph{self-image factor}, and
\begin{align}\label{eq:self-image}
\Big\langle \prod_k {:}e^{2p_k\widetilde\varphi^{\mathrm c}}{:}(z_k^{(1)}) \Big\rangle
= \prod_k E\big(z_k^{(1)},z_k^{(2)}\big)^{p_k^2}\,
\prod_{k<l} \left[\frac{E\big(z_k^{(1)},z_l^{(1)}\big)}{E\big(z_k^{(1)},z_l^{(2)}\big)}\right]^{-2p_kp_l}.
\end{align}
Since $E$ is a $-\frac12$-form in each argument, the self-image factor $E(z_k^{(1)},z_k^{(2)})^{p_k^2}$ has weight $-\frac{p_k^2}2$ at each lift, i.e.~it accounts for the part $-p_k^2$ of $\Delta_{\alpha_k} = \frac{Q^2}4 - p_k^2$. The remaining part $\frac{Q^2}4$ is carried by the flat coordinate (see the discussion after~\cref{eq:chi-classical}), so that correlators contain an additional factor of weight $\frac{Q^2}4$ at each puncture. Its weight fixes it only up to a function of the moduli; one representative is $E(z_k^{(1)},z_k^{(2)})^{-Q^2/4}$, which gives the total self-image factor $E(z_k^{(1)},z_k^{(2)})^{-\Delta_{\alpha_k}}$. Its precise form is tied to the normalisation of the vertex operators, which we do not fix here.

The self-image factor also governs the local behaviour at the ramification points. Near a branch-point $b_0$, let $t$ be a local coordinate on $\Sigma$ with $z = b_0 + t^2$, so that $\sigma$ acts as $t \mapsto -t$. In the coordinate $t$, the prime form behaves as $E(x,y) \simeq x - y$, so $E(t,-t) \simeq 2t$. Converting both arguments to the coordinate $z$, as a $-\frac12$-form in each, multiplies this by $(\partial_t z)^{1/2}$ at $t$ and at $-t$, i.e.~by $(2t)^{1/2}(-2t)^{1/2}$, so that
\begin{equation}
    E\big(z^{(1)},z^{(2)}\big) \simeq \pm 4i\, (z - b_0)
\end{equation}
vanishes linearly as $z \to b_0$.\footnote{We have also confirmed this numerically on the torus covering of the four-punctured sphere.} The odd part of the self-image factor thus behaves as $(z_k - b_0)^{p_k^2}$ when a puncture approaches a branch-point.

The second abelianisation in~\cref{eq:abelianisation-vertex-operators}, of $V_{Q-\alpha}$ with momentum $-p$, is the same odd pair at the other lift: $e^{-2p\widetilde\varphi^{\mathrm c}}(z^{(1)}) = e^{2p\widetilde\varphi^{\mathrm c}}(z^{(2)})$, since $\widetilde\varphi^{\mathrm c}$ is odd. In the common frame, the choice $|M| \le 1$ thus amounts to choosing the lift that carries $e^{2p\widetilde\varphi^{\mathrm c}}$.

\paragraph{Example: the three-punctured sphere.} Consider punctures $z_1, z_2, z_3$ with momenta $p_k$, and the spectral curve $\lambda_z^2 = \phi_2(z)$, with double poles at the punctures and two simple zeros $b_\pm$, the branch-points. Its cover has genus zero, and we use the coordinate $t$ on $\Sigma\cong\mathbb P^1$ defined by
\begin{align}
    z = c + \tfrac d2\big(t + t^{-1}\big),\qquad c = \tfrac12(b_++b_-),\quad d = \tfrac12(b_+-b_-).
\end{align}
In this coordinate the geometry is explicit:
\begin{itemize}
    \item the deck involution is $t\mapsto 1/t$, and the ramification points are $t=\pm1$, over $b_\pm$;
    \item each puncture $z_k$ has the two lifts $t_k$ and $1/t_k$, where we choose $t_k$ to be the lift at which $\lambda$ has the residue $+b\,p_k$;
    \item the unit circle $|t|=1$ is mapped onto the segment between $b_-$ and $b_+$, via $z = c + d\cos\theta$. It is therefore the lift of the branch-cut, and it separates the two sheets, $|t|>1$ and $|t|<1$.
\end{itemize}
We write $E(t,t')$ for the prime form on $\Sigma$, in the base coordinate $z$ at both points. Since $t\mapsto1/t$ is a symmetry, $E(1/t,1/t') = \pm E(t,t')$ and $E(t,1/t') = \pm E(1/t,t')$.

\emph{Common frame.} The vertex operator $V_{\alpha_k}$ becomes the odd pair with charges $\pm p_k$ at $t_k$ and $1/t_k$. By~\cref{eq:self-image}, with the representative $E^{-Q^2/4}$ of the background-charge factor at each puncture, the correlator is
\begin{align}\label{eq:3pt-common}
\begin{aligned}
    & \log\big\langle\textstyle\prod_k V_{\alpha_k}\big\rangle_\text{c} =\\ & = \sum_k\big(p_k^2-\tfrac{Q^2}4\big)\log E(t_k,1/t_k) + \sum_{i<j}2p_ip_j\Big[\log E(t_i,1/t_j) - \log E(t_i,t_j)\Big],
    \end{aligned}
\end{align}
where the first term contains the self-energies, $p_k^2-\frac{Q^2}4 = -\Delta_{\alpha_k}$.

\emph{Own frames.} We take the segment $[b_-,b_+]$ as the branch-cut, so that the defect $\mathbf B_\mathcal R$ sits on the unit circle. The own-frame correlator is then a matrix element $\langle\Psi_2|\mathcal R_{1,2}|\Psi_1\rangle$ in radial quantisation on $\Sigma$, where $|\Psi_1\rangle$ is created by the insertions on sheet~1 and $\langle\Psi_2|$ by those on sheet~2. By~\cref{eq:abelianisation-primary-sheet}, $V_{\alpha_k}$ inserts the charge $\alpha_k$ at $t_k$ and the charge $\alpha_k-Q$ at $1/t_k$. At leading order, $\mathcal R_{1,2}$ acts by the zero-mode shift~\eqref{eq:R-normalisation} together with the identification of the field on sheet~2 with $-\varphi_1$. The correlator is then Gaussian, except that all contractions across the unit circle change sign:
\begin{align}\label{eq:3pt-own}
\begin{aligned}
    \log\big\langle\textstyle\prod_k V_{\alpha_k}\big\rangle_\text{o} &= {}\sum_k\alpha_k(\alpha_k-Q)\log E(t_k,1/t_k) \\
    &+ \sum_{i<j}\Big[\alpha_i(\alpha_j-Q)+\alpha_j(\alpha_i-Q)\Big]\log E(t_i,1/t_j) \\
    &- \sum_{i<j}\Big[\alpha_i\alpha_j+(\alpha_i-Q)(\alpha_j-Q)\Big]\log E(t_i,t_j),
\end{aligned}
\end{align}
where we have used the symmetry of $E$ to collect the terms.

\emph{Comparison.} With $\alpha_k = \frac Q2+p_k$, the coefficients in~\cref{eq:3pt-own} are
\begin{align}
\begin{aligned}
    &\alpha_k(\alpha_k-Q) = p_k^2-\tfrac{Q^2}4,\qquad
    \alpha_i(\alpha_j-Q)+\alpha_j(\alpha_i-Q) = 2p_ip_j-\tfrac{Q^2}2,\\
   & \alpha_i\alpha_j+(\alpha_i-Q)(\alpha_j-Q) = 2p_ip_j+\tfrac{Q^2}2 .
\end{aligned}
\end{align}
The self-energies thus agree exactly, and the cross terms agree up to their $Q^2$ parts:
\begin{align}
    \log\big\langle\textstyle\prod_k V_{\alpha_k}\big\rangle_\text{o} - \log\big\langle\textstyle\prod_k V_{\alpha_k}\big\rangle_\text{c} = -\frac{Q^2}2\sum_{i<j}\log\Big[E(t_i,t_j)\,E(t_i,1/t_j)\Big].
\end{align}
This difference does not depend on the momenta. At large momenta, $p_k = L\hat p_k$, the two descriptions therefore agree at orders $L^2$ and $L$, and differ at order $L^0$ only by a momentum-independent factor, which reflects the different placement of the background charge.\footnote{We have checked numerically that the difference is independent of $L$ to working precision.} Together with~\cref{eq:R-riccati}, the two descriptions thus agree at leading order and in their classical content.

\subsubsection{Relating the singular and smooth abelianisations}\label{sec:relation-abelianisations}

\begin{figure}[h]
   \centering
\includegraphics[width=\linewidth]{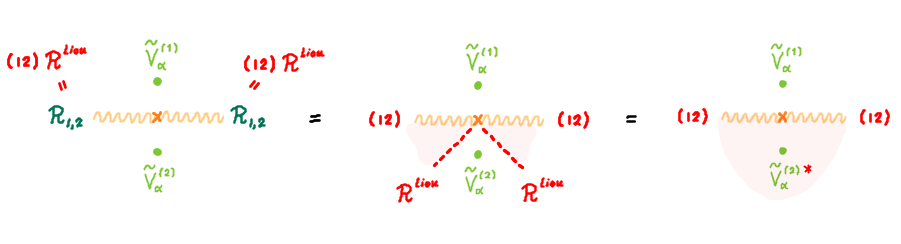}
  \caption{Relation between the two descriptions on the cover $\Sigma$. On the left, the lifted branch-cuts are dressed with $\mathcal R_{1,2}$. Writing $\mathcal R_{1,2} = (12) \, \mathcal R^\text{Liou}$, we move the line defects supporting $\mathcal R^\text{Liou}$ towards each other on sheet~2, where they annihilate, conjugating all vertex operators on sheet~2 (with respect to the background charge $-Q$). The result, on the right, is the abelianisation of \S\ref{sec:reformulation-ff}, with branch-cuts dressed by $(12)$.}\label{fig:rel-orientations}
\end{figure}

On singular coverings, vertex operators were abelianised in \S\ref{sec:reformulation-ff} as
\begin{equation}
    V_\alpha^\text{ab}(z) = e^{\alpha \widetilde \varphi} (z^{(1)}) \otimes e^{-\alpha \widetilde \varphi} (z^{(2)}), \label{eq:abelianisation-primary}
\end{equation}
whereas the own frames on smooth coverings led to~\cref{eq:abelianisation-primary-sheet}. To relate the two, decompose $\mathcal R_{1,2} = (12)\, \mathcal R^\text{Liou}$, i.e.~write $\mathbf{B}_\mathcal R$ as the product of a branch-cut defect $\mathbf{B}_{\sigma}$ supporting the permutation operator $(12)$ and a line defect~$\mathbf{D}^\text{Liou}$ supporting $\mathcal R^\text{Liou}$. Unlike $\mathbf B_\mathcal R$ and~$\mathbf B_\sigma$, which are interfaces between $\mathbf{Vir}^{(1)}$ and $\mathbf{Vir}^{(2)}$, $\mathbf D^\text{Liou}$ is a line defect within a single realisation. It is topological with respect to the Virasoro algebra, since $\mathcal R^\text{Liou}$ commutes with the Virasoro modes~\cite{Litvinov:2020zeq}, but moving it across an insertion on sheet~$i$ conjugates the charge, $\alpha \mapsto Q_i - \alpha$, with $Q_i = \pm Q$ the background charge on that sheet. Moving the two defects $\mathbf D^\text{Liou}$ emitted at each lift of a branch-point together on sheet~2, where they annihilate since $\mathcal R^\textrm{Liou}$ squares to the identity, therefore maps $e^{(\alpha - Q)\widetilde\varphi}(z^{(2)}) \mapsto e^{-\alpha\widetilde\varphi}(z^{(2)})$, and leaves the defects~$\mathbf B_\sigma$, under which the pairs~\eqref{eq:abelianisation-primary} are invariant (\cref{fig:rel-orientations}). We refer to the two configurations as the \emph{$\mathbf B_\mathcal R$-description} and the \emph{$\mathbf B_\sigma$-description}, respectively. For $Q = 0$, where $\mathcal R_{1,2}$ is the identity, both reduce to the $c=1$ abelianisation map of~\cite{Hao:2024vlg}.

The two descriptions agree for quantities in the Virasoro sector: correlators of $T_\text{Vir}^\text{ab}$ and of the abelianised vertex operators, and hence conformal blocks, are unchanged by moving $\mathbf D^\text{Liou}$. This allows us to use the simpler $\mathbf B_\sigma$-description in \S\ref{subsec:CFT-nonab}. Heisenberg observables, such as insertions of $\partial\widetilde\varphi$ and the Heisenberg-Verlinde operators of \S\ref{sec:HV-operators}, are not invariant, since $\mathcal R^\textrm{Liou}$ does not commute with the Heisenberg modes. Semi-classically, $(12)$ acts as $\widetilde\varphi \mapsto -\widetilde\varphi$, whereas the analytic continuation of the WKB solutions around a branch-point is $\sigma^* = (\mathcal R^\textrm{Liou})^\text{cl}$. The defects $\mathbf B_\sigma$ therefore glue the WKB data with the opposite momentum, and only the $\mathbf B_\mathcal R$-description, like the common frame, is compatible with the continuation of the WKB solutions on $\Sigma$ (cf.~\cref{remark:HV-standard}).

On a singular covering $\Sigma^\text{sing} = C \sqcup C$ as in \S\ref{sec:reformulation-ff}, there are no simple branch-points and hence no defects, and the own frames are globally consistent. The $\mathbf B_\sigma$-description then reduces to the abelianisation of \S\ref{sec:reformulation-ff}: the pairs~\eqref{eq:abelianisation-primary}, with correlators that factorise as in~\eqref{eq:free-field-factorised} and the single neutrality constraint $\sum_k \alpha_k = Q$. The pairs~\eqref{eq:abelianisation-primary-sheet} of the $\mathbf B_\mathcal R$-description would instead impose $\sum_k (\alpha_k - Q) = -Q$ on sheet~2, which is incompatible with $\sum_k \alpha_k = Q$ on sheet~1 for more than two insertions; on a singular covering, the $\mathbf B_\sigma$-description is therefore the natural one. A smooth covering degenerates to a singular one when its simple branch-points collide in pairs into double branch-points. In the $\mathbf B_\sigma$-description, the cut joining two colliding branch-points shrinks, and the defect $\mathbf B_\sigma$ along it disappears, so that the correlators reduce to those of \S\ref{sec:reformulation-ff}. In the common frame, the degeneration is visible in the zero modes: as $\Sigma$ separates into two components, the odd locally constant function, equal to $\pm c$ on the two sheets, becomes a zero mode of $\widetilde\varphi^{\mathrm c}$ again, and integrating over it reinstates the neutrality constraint that is absent on smooth coverings (\S\ref{subsec:globalFF}).

\subsubsection{Degenerate vertex operators} \label{subsubsec:degenerate-abelianisation}

For degenerate charges, the isomorphism $F_\alpha \simeq F_{Q-\alpha}$ breaks down. For instance, for $Q \neq 0$ only $\alpha_{2,1} = -b/2$, and not $Q - \alpha_{2,1}$, satisfies the null-vector condition
\begin{equation}
    \big(\rmL_{-2} + b^{-2} \rmL_{-1}^2 \big) \ket{\alpha_{2,1}} = 0
\end{equation}
in $\mathbf{Vir}^{(1)}$. (For $Q=0$, both $\pm i/2$ are degenerate, due to the coincidental identification of $-b/2$ and $(-1/2b)^*$ for $b=\pm i$.) Accordingly, $\mathcal R^\text{Liou}$ and $\mathcal R_{1,2}$ are singular on degenerate modules (property~3 and \cite[eqs.~(2.6)--(2.7)]{Litvinov:2020zeq}), and~\cref{eq:abelianisation-primary-sheet} does not apply. In the own frames, we therefore treat degenerate insertions as operators acting on the vertex operators at the punctures, rather than as insertions that can be transported across the defects. We discuss the abelianisation of degenerate operators in the three descriptions of \S\ref{sec:relation-abelianisations}, and compare them at the end.

\paragraph{Own frames.} Instead of~\cref{eq:abelianisation-primary-sheet}, we use the fusion rule
\begin{equation}
    \mathcal V_{2,1} \otimes \mathcal V_{\alpha} = \mathcal V_{\alpha - b/2} \oplus \mathcal V_{\alpha + b/2}, \label{eq:fusion-Virasoro-sec5}
\end{equation}
whose right-hand side consists of generic representations, abelianised as the equivariant pairs
\begin{align}
    \bigg( \widetilde F_{\alpha - b/2}^{(1)} \otimes  \widetilde F_{\alpha - b/2 - Q }^{(2)} \bigg) \oplus \bigg(  \widetilde F_{\alpha+b/2}^{(1)} \otimes \widetilde F_{\alpha + b/2 - Q}^{(2)} \bigg). \label{eq:degenerate-fusion-sheet}
\end{align}
Since a charge $\alpha'$ corresponds to the momentum $\alpha' - \frac Q2$ on sheet~1 and $\alpha' + \frac Q2$ on sheet~2, the two pairs carry the momenta $p - \frac b2$ and $p + \frac b2$, respectively, on both sheets, where $p = \alpha - \frac Q2$. We would like to reproduce~\cref{eq:degenerate-fusion-sheet} by abelianising the degenerate representation as the sum
\begin{equation}
    \mathcal V_{2,1} \rightsquigarrow  \widetilde F_\text{deg}  =  \widetilde F_{- b}^{(1)}   \oplus  \widetilde F_{b}^{(2)} \label{eq:degenerate-F-MO}
\end{equation}
of degenerate representations with respect to the background charge on each sheet.\footnote{The summands are degenerate of type $(3,1)$ with respect to the sheet-wise Virasoro algebras; only their combination reproduces the fusion rule of $V_{2,1}$ on the base.} Its fusion with the equivariant pair of $\mathcal V_\alpha$ gives
\begin{equation}
    \widetilde F_\text{deg} \otimes \bigg( \widetilde F_{\alpha}^{(1)} \otimes  \widetilde F_{\alpha - Q}^{(2)} \bigg) = \bigg(  \widetilde F_{\alpha - b}^{(1)} \otimes \widetilde F_{\alpha - Q}^{(2)} \bigg) \oplus \bigg(  \widetilde F_{\alpha}^{(1)} \otimes \widetilde F_{\alpha + b - Q}^{(2)} \bigg), \label{eq:fusion-product-mo-orientation}
\end{equation}
whose summands are not equivariant pairs: they carry the momenta $(p-b,\,p)$ and $(p,\,p+b)$ on the two sheets.

On the base, however, only the average of the momenta on the two sheets is visible. The momentum of an operator at $z$ on $C$ is measured by the contour integral of the current along a loop around $z$, which lifts to the odd cycle $\gamma = \frac12(\gamma^{(1)} - \gamma^{(2)})$ around $z^{(1)}$ and $z^{(2)}$. Since the sign of $b$ is reversed on sheet~2, for charges $\alpha_1$ and $\alpha_2$ on the two sheets this gives
\begin{equation}
    -\frac b2\oint_{\gamma^{(1)}} \partial\widetilde\varphi + \frac b2\oint_{-\gamma^{(2)}} \partial\widetilde\varphi = -\pi i b\,(\alpha_1 + \alpha_2) = -\pi i b\,(p_1+p_2),
\end{equation}
where the shifts $\mp\frac Q2$ between charges and momenta cancel between the sheets. The equivariant pairs, which carry the average $\frac12(p_1+p_2)$ on both sheets, are therefore the natural representatives of what the base sees. For the summands of~\cref{eq:fusion-product-mo-orientation}, the averages are $p\mp\frac b2$, in agreement with~\cref{eq:degenerate-fusion-sheet}, and we identify the two. This is consistent with \cite[\S4.3]{HollandsMurugesanI}. We therefore abelianise the degenerate operator as
\begin{equation}
        \widetilde V_{2,1}^\text{ab}(z) = \widetilde V_{2,1}^{(1)}(z^{(1)}) \oplus  \widetilde V_{2,1}^{(2)}(z^{(2)}), \qquad
        \widetilde V_{2,1}^{(1)} = e^{-b \widetilde \varphi}, \quad \widetilde V_{2,1}^{(2)} =  e^{ b \widetilde \varphi}, \label{eq:abelianisation-degenerate-S5}
\end{equation}
whose summands are degenerate with respect to $\widetilde T_\text{Vir}^{(1)}$ and $\widetilde T_\text{Vir}^{(2)}$, respectively. This makes the own frames well suited to local arguments: each summand is a degenerate representation of the Virasoro algebra on its sheet, and OPEs with other insertions can be read off exactly, such as the integer exponents that make a trajectory transparent on one sheet.

\begin{remark}
    For comparison, the two abelianisations~\eqref{eq:abelianisation-vertex-operators} of a generic vertex operator are, in the own frames, the equivariant pairs
    \begin{equation}\label{eq:direct-sum-ab-generic-vertex-op}
        e^{\alpha \widetilde \varphi}(z^{(1)}) \otimes e^{(\alpha - Q)\widetilde \varphi}(z^{(2)}) \qquad\text{or}\qquad e^{(Q-\alpha )\widetilde \varphi}(z^{(1)}) \otimes e^{-\alpha \widetilde \varphi}(z^{(2)}).
    \end{equation}
    These are equivalent up to the reflection amplitude, and the WKB condition $|M| \le 1$ selects one of them. The two summands of~\cref{eq:abelianisation-degenerate-S5}, by contrast, lead to the inequivalent momenta $p\mp\frac b2$, i.e.~to the two independent solutions of the BPZ equation, and both contribute.
\end{remark}

Unlike the generic vertex operators, however, the degenerate insertion cannot be moved across a branch-cut defect, as would be needed for loop operators and for free-field parallel transport. Indeed, crossing the lift of a branch-cut acts on an insertion by $\mathcal R_{1,2} = (12)\,\mathcal R^\text{Liou}$. The relabelling $(12)$ maps a charge $\alpha'$ in the $-Q$ realisation to $-\alpha'$ in the $+Q$ realisation, so that both summands of~\cref{eq:abelianisation-degenerate-S5} correspond to the same charge $-b$ in the $+Q$ realisation. But $\mathcal R^\text{Liou}$ has a pole at the degenerate charge $\alpha_{3,1}=-b$ (property~3), so that the image of the degenerate insertion is no longer a vector in a Fock module, and its free-field correlators are not defined. The own-frame description of the degenerate field therefore cannot be continued across a branch-cut.\footnote{The residue of $\mathcal R^\textrm{Liou}$ at the degenerate charge annihilates the Virasoro descendants and maps onto the singular submodule of $F_{Q+b}$, which is generated by a screening charge in the sense of~\cite{Felder:1988zp}: at level~3, the singular vector equals $6(1+b^2)(1+2b^2)(1+3b^2)\,\mathcal Q_-\ket{2b}$. This suggests that, on degenerate insertions, the branch-cut defects act through screening charges.}

\paragraph{Common frame.} In the common frame, the two summands of~\cref{eq:abelianisation-degenerate-S5} are the two lifts of a single operator on $\Sigma$,
\begin{equation}\label{eq:abelianisation-degenerate-common}
    e^{-b\Phi}(z^{(i)}) = e^{-b\chi(z)}\, e^{-b\widetilde\varphi^{\mathrm c}}(z^{(i)}), \qquad i = 1,2,
\end{equation}
each carrying the Jacobian factor $\lambda_z^{-bQ/2}$ and the self-image factor $E(z^{(1)},z^{(2)})^{b^2/4}$ of \S\ref{subsec:globalFF}. They correspond to the two WKB solutions $\psi_{1,2}$ of the BPZ equation.\footnote{For the four-punctured sphere, we have checked numerically that~\cref{eq:abelianisation-degenerate-common} satisfies the BPZ equation up to corrections of relative order $L^{-2}$ for large momenta $p_k = L \hat p_k$ (see \S\ref{subsubsec:liouville-blocks} for more details).} Since $\partial\Phi$ is continuous on $\Sigma$, there are no branch-cut defects, and the two lifts are exchanged by analytic continuation around a branch-point $b_0$, up to a constant phase: as $\lambda_z \propto (z-b_0)^{1/2}$ and $E(z^{(1)},z^{(2)}) \propto (z-b_0)$, the prefactor $\lambda_z^{-bQ/2}E^{b^2/4}$ picks up $e^{2\pi i(-\frac{bQ}4 + \frac{b^2}4)} = e^{-\frac{i\pi}2}$. This phase is independent of $b$, and is precisely the formal monodromy of the Airy prefactor $(z-b_0)^{-1/4}$. The exchange of the two lifts is expected from the identification of $\widetilde V_{2,1}^{(i)}$ with the boundary of a $GL(1,\C)$-skein on sheet~$i$; in the own frames, it is obstructed by the pole of $\mathcal R^\text{Liou}$. The common frame is therefore the natural description whenever the degenerate insertion is continued around a branch-point, as for parallel transport, Stokes data and loop operators. Its treatment of the even part $\chi$ through~\cref{eq:chi-classical}, however, neglects the fluctuations of $\chi$, and is therefore only reliable at leading orders.

\begin{remark}
    As noted in \cite[\S4.3.1]{HollandsMurugesanI}, generic and degenerate vertex operators correspond to inequivalent brane insertions in the parent 6d theory, where abelianised degenerate operators are individual brane insertions on the sheets of $\Sigma$. The abelianisation~\eqref{eq:abelianisation-degenerate-S5} is consistent with this.
\end{remark}

\paragraph{The $\mathbf B_\sigma$-description.} In the $\mathbf B_\sigma$-description, the branch-cuts carry only the relabelling~$(12)$. For generic vertex operators, the $\mathbf B_\sigma$-description computes the same Virasoro correlators as the $\mathbf B_\mathcal R$-description, and it reduces to the abelianisation of \S\ref{subsec:singular-ab} on singular coverings (\S\ref{sec:relation-abelianisations}). In contrast to the other two descriptions, the standard abelianisation~\eqref{eq:abelianisation-primary} of the degenerate field in the $\mathbf B_\sigma$-description,
\begin{equation}
    V_{2,1}^\text{ab}(z) = e^{- \frac{b}{2} \widetilde \varphi} (z^{(1)}) \otimes e^{\frac{b}{2} \widetilde \varphi} (z^{(2)}),  \label{eq:ab-deg-V-standard}
\end{equation}
is well-defined, since $\ket{\alpha_{2,1}} \otimes \ket{-\alpha_{2,1}}$ satisfies the null-vector condition on the respective sheets. As an insertion of the odd field, it equals $e^{- b \widetilde \varphi} (z^{(1)})$, or equivalently $e^{b \widetilde \varphi} (z^{(2)})$.

Such insertions also arise physically: the matrix model correlator with such an insertion obeys a BPZ-like equation \cite{Aganagic:2011mi, Manabe:2015kbj}, corresponding to non-compact brane insertions $\psi = \exp(b \varphi)$ or $\psi^*= \exp(-b \varphi)$ on the respective sheets.\footnote{Here, $\psi$ versus $\psi^*$ is determined by the orientation of the M2 brane relative to the M5 brane; see~\cite[\S3]{Gaiotto:2020dsq} for more details.} The second solution of the BPZ equation is obtained by acting with a screening charge $\cQ_+$ \cite{Cheng:2010yw, Coman:2017qgv}; since $V_{2,1}$ supports at most one $\cQ_+$, the two span the $2$-dimensional representation of $U_q(\fsl_2)$~\cite{Coman:2017qgv}.\footnote{Here, $q$-deformation means that $\mathrm{Rep}\,SL(2,\C)$ and $\mathrm{Rep}_q SL(2,\C)$ are equivalent as categories but not as braided tensor categories; see e.g.~\cite[Example~1.19]{Gunningham:2019kac}.} This suggests the abelianisation
\begin{equation}
    V_{2,1}^\text{ab}(z) \oplus \cQ_+^\text{ab}\cdot V_{2,1}^\text{ab}(z), \qquad \cQ_+^\text{ab}\cdot V_{2,1}^\text{ab}(z) := \int S_+^\text{ab}(y)\, dy\,  V_{2,1}^\text{ab}(z), \label{eq:abelianisation-deg-standard}
\end{equation}
with the current $S_+^\text{ab}$ of \S\ref{subsubsec:abelianisation-spectral-networks}. Acting on $\widetilde F^{(1)}_\alpha \otimes\widetilde F^{(2)}_{-\alpha}$, its two summands produce $\widetilde F^{(1)}_{\alpha \mp b/2} \otimes\widetilde F^{(2)}_{-\alpha \pm b/2}$, reproducing the fusion rule~\eqref{eq:fusion-Virasoro-sec5}.\footnote{Unlike the Fock modules in~\cref{eq:abelianisation-degenerate-S5}, the pair~\eqref{eq:ab-deg-V-standard} is a singular vector in the tensor product of the two Fock modules: its difference part satisfies the null-vector condition, and its sum part is annihilated by the positive modes of the sum current. By \cite[\S3.2]{Litvinov:2020zeq}, R-matrices that exchange a further Fock module with such a pair act on it in a simple way (eq.~(3.15) there). For Virasoro there is no further Fock module, and the pole of $\mathcal R_{1,2}$ on the pair itself remains; the property becomes relevant for higher-rank $W$-algebras.} This is the familiar Coulomb-gas construction of the solutions of the BPZ equation.

\paragraph{Comparison.} The three descriptions agree on the Virasoro content of the degenerate field, but not on its abelian data. The $\mathbf B_\sigma$-description produces the Coulomb-gas basis~\eqref{eq:abelianisation-deg-standard}, built from a screening charge, rather than the WKB basis $(\psi_+,\psi_-)$: although~\cref{eq:ab-deg-V-standard} equals the summands of~\cref{eq:abelianisation-degenerate-S5} as an insertion of the odd field, the two differ as representations of the sheet-wise Virasoro algebras, and cannot be related by moving the defects $\mathbf D^\text{Liou}$, since $\mathcal R^\text{Liou}$ is singular on degenerate modules. The $\mathbf B_\sigma$-description is moreover not compatible with the continuation of the WKB solutions on $\Sigma$ (\S\ref{sec:relation-abelianisations}): semi-classically, $(12)$ acts as $\widetilde\varphi\mapsto-\widetilde\varphi$, whereas the WKB solutions are continued by $\sigma^* = (\mathcal R^\text{Liou})^\text{cl}$, and correspondingly its Heisenberg-Verlinde operators do not produce the expected holonomies (\cref{remark:HV-standard}). The own frames and the common frame, by contrast, both produce the WKB basis, and agree summand by summand away from the branch-cuts. They differ, as in \S\ref{subsec:globalFF}, in what they describe exactly. The own frames give the exact operator products of each summand on its sheet, which we use for local arguments; only the common frame continues the degenerate field around a branch-point, which we need in the local model of \S\ref{subsubsec:airy-model} and in the numerical tests.

\subsubsection{Screening charges}\label{subsubsec:abelianisation-spectral-networks}

Next, we insert screening operators along the lifts of the critical trajectories of the spectral network~$\mathcal W$. On the base, the Virasoro algebra has the two screening currents $S_+ = e^{2b\varphi}$ and $S_- = e^{\frac2b\varphi}$ of weight~1, which are exchanged by $b\leftrightarrow\frac1b$. In the matrix model of \cref{remark:Smat}, defined on a singular covering with a global trivialisation, $12$-trajectories carry $S_+$ and $21$-trajectories carry $S_-$. On a smooth covering, screening currents differ from the vertex operators at the punctures in three respects: they are light, i.e.~they do not affect $\lambda$; their trajectories end at branch-points, which we discuss in \S\ref{sec:branch-points}; and the labels $12$ and $21$ refer to a trivialisation, and are exchanged across the branch-cuts.

\begin{figure}[h]
   \centering
  \includegraphics[width=0.7\linewidth]{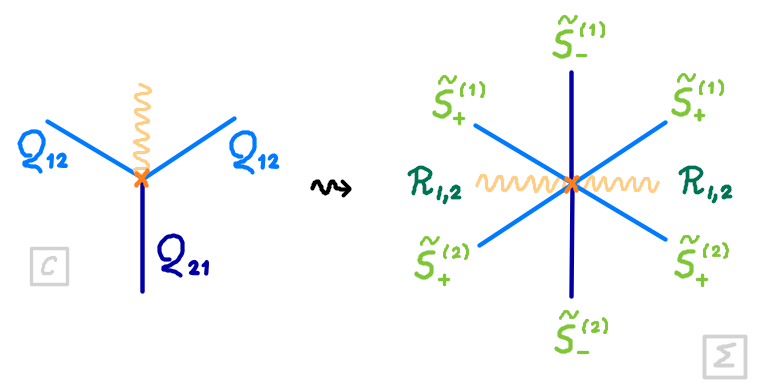}
  \caption{CFT abelianisation of the screening charges $\mathcal Q_{ij}$ on the base $C$ in terms of the screening currents $\widetilde{S}^{(i)}_\pm$ on the cover $\Sigma$, in a fixed trivialisation. }\label{fig:CFT-ab-screening-charge}
\end{figure}

\paragraph{Own frames.} Away from the branch-points, \eqref{eq:abelianisation-primary-sheet} with $\alpha = b$ and $\alpha = \frac1b$ gives the abelianised screening currents
\begin{equation}\label{eq:screening-own}
    \widetilde S_+^\text{ab} = e^{b \widetilde \varphi}(z^{(1)}) \otimes e^{-\frac 1 b \widetilde \varphi} (z^{(2)}), \qquad \widetilde S_-^\text{ab} = e^{\frac 1 b \widetilde \varphi}(z^{(1)}) \otimes e^{- b \widetilde \varphi} (z^{(2)}).
\end{equation}
These are equivariant pairs: both lifts of $\widetilde S_\pm^\text{ab}$ carry the same momentum $\pm\big(b - \frac Q2\big)$, and the two currents are related by the Liouville reflection, $\widetilde S_-^\text{ab} \propto \mathcal R^\text{Liou}\,\widetilde S_+^\text{ab}$. In a given trivialisation, we insert the screening charges
\begin{equation}
    \mathcal Q_{12}:= \int_{w_{12}} \widetilde S_+^\text{ab}(z)\, dz, \label{eq:screening-12-ab}
\end{equation}
\begin{equation}
    \mathcal Q_{21}:= \int_{w_{21}} \widetilde S_-^\text{ab}(z)\, dz, \label{eq:screening-21-ab}
\end{equation}
which on $C$ are line operators, and on $\Sigma$ integrals of bilocal expressions (\cref{fig:CFT-ab-screening-charge}). Each current combines a factor of each kind: on sheet~$i$ of an $ij$-trajectory, it is the $b$-type factor, and on sheet~$j$ the $\frac1b$-type factor, of weight~1 in the realisation of that sheet. For instance, the sheet-2 factor $e^{-\frac1b\widetilde\varphi}$ of $\widetilde S_+^\text{ab}$ has charge $-\frac1b$ in the $-Q$ realisation, which the relabelling $(12)$ maps to $\frac1b$ in the $+Q$ realisation. Accordingly, across an $ij$-trajectory, the component of the degenerate field~\eqref{eq:abelianisation-degenerate-S5} on sheet~$i$ has a non-integer OPE exponent with the current, proportional to $b^2$, while the component on sheet~$j$ has the integer exponent~$1$, and is exactly transparent to the trajectory; we explain in \S\ref{subsubsec:parallel-transport} how this produces the Stokes matrices of exact WKB.

Since $\mathbf B_\mathcal R$ is topological for the Virasoro algebra, a branch-cut can be moved through a screening contour. The swept segment of a $12$-trajectory then becomes a $21$-trajectory, which requires $\widetilde S_-^\text{ab}$. The branch-cut acts by $\mathcal R_{1,2} = (12)\,\mathcal R^\text{Liou}$, which is regular on $\widetilde S_+^\text{ab}$, since $b$ and $\frac1b$ are not degenerate charges, and transports it to an equivariant pair that differs from $\widetilde S_-^\text{ab}$ by a Liouville reflection; in the Virasoro sector, this merely rescales that part of the screening charge. However, $\mathcal R_{1,2}$ is a map of modules, not of products of insertions. It maps a single insertion of charge $a$ to the charge $a-Q$ on the other sheet, preserving its weight; since this map is affine, two insertions of charges $\alpha$ and $b$ transported separately carry the total charge $\alpha+b-2Q$, whereas their fused module of charge $\alpha+b$ is mapped to $\alpha+b-Q$. The leading OPE exponent, a difference of weights, is only preserved in the latter case. Sheet-wise OPEs in the own frames therefore depend on the trivialisation near the insertions. For the degenerate field, the corresponding obstruction is the pole of $\mathcal R^\text{Liou}$ (\S\ref{subsubsec:degenerate-abelianisation}).

\paragraph{Common frame.} In the common frame, each critical trajectory $w$ lifts to the 1-chain
\begin{equation}\label{eq:screening-chain}
    \widehat w = \widetilde w - \sigma(\widetilde w)
\end{equation}
on $\Sigma$, where the canonical lift $\widetilde w$ is the lift on which $e^{-i\vartheta}\lambda$ is positive along the direction of the trajectory; in a trivialisation, it lies on sheet~$i$ for an $ij$-trajectory. Since $\widehat w$ is defined without reference to a trivialisation, every trajectory is treated in the same way, and the labels $12$ and $21$ only record on which sheet $\widetilde w$ lies. The two screening currents take the form
\begin{equation}\label{eq:screening-common}
    e^{2b\Phi}(y) = e^{2b\chi}\, e^{2b\widetilde\varphi^{\mathrm c}}(y), \qquad e^{\frac2b\Phi}(y) = e^{\frac2b\chi}\, e^{\frac2b\widetilde\varphi^{\mathrm c}}(y).
\end{equation}
They carry the Jacobian factors $\lambda_y^{bQ}$ and $\lambda_y^{Q/b}$ and the self-image factors $E(y,\sigma y)^{b^2}$ and $E(y,\sigma y)^{b^{-2}}$ of \S\ref{subsec:globalFF}, so that both have weight $bQ - b^2 = Q/b - b^{-2} = 1$. Their odd parts carry the charges $\pm b$, respectively $\pm\frac1b$, at the two lifts of $y$; writing them as single-sheet exponentials is a choice of representative.

Each current is inserted on the lift along which its semi-classical factor decays. For $e^{2b\Phi}$, this is $\widetilde w$. For $e^{\frac2b\Phi}$, whose exponent differs by the factor $b^{-2}$, it is $\widetilde w$ for $b^2>0$, and $\sigma(\widetilde w)$ for $b^2<0$. In the latter case, as in the matrix model, the two kinds of current sit on opposite lifts of each trajectory, which reproduces both the assignment of $S_\pm$ to $12$- and $21$-trajectories and the structure of the own-frame currents~\eqref{eq:screening-own}. Which of the two currents is needed is fixed by the degenerate field: the screening charges have to produce its Stokes jumps (\S\ref{sec:branch-points}), and for $V_{2,1}$ only $e^{2b\Phi}$ does, since the odd contraction of~\eqref{eq:abelianisation-degenerate-common} with $e^{\frac2b\Phi}$ has the integer exponent~$1$. We therefore insert $e^{2b\Phi}$ along the canonical lifts of all trajectories; the currents $e^{\frac2b\Phi}$ play the same role for the dual degenerate field $V_{1,2}$. The abelianisation of the generic vertex operators, which only involves $\alpha$ and $Q$, does not depend on this choice. The odd image of $e^{2b\Phi}$ on the other lift has the charge $-b$, and hence the exponent $-b^2$ with the component of the degenerate field there, rather than the integer exponent of the own frames. 
Across a trajectory, the component of the degenerate field on the canonical lift therefore jumps, while the other component is transparent only up to exponentially small terms; we work this out in the local model of \S\ref{subsubsec:airy-model}, and use it for the parallel transport in \S\ref{subsubsec:parallel-transport}.

\paragraph{The $\mathbf B_\sigma$-description.} Here the currents are
\begin{equation}
    S_+^\text{ab} = e^{b \widetilde \varphi}(z^{(1)}) \otimes e^{- b \widetilde \varphi} (z^{(2)}), \qquad S_-^\text{ab} = e^{\frac 1 b \widetilde \varphi}(z^{(1)}) \otimes e^{- \frac{1}{b} \widetilde \varphi} (z^{(2)}),
\end{equation}
the $c \ne 1$ generalisations of the screening contours of \cite{Hao:2024vlg}; for $b=i$, the individual factors can be identified with free fermions $\psi_\pm$. They enter the Coulomb-gas abelianisation~\eqref{eq:abelianisation-deg-standard} of the degenerate field, but, like the $\mathbf B_\sigma$-description itself, are not compatible with the continuation of the WKB solutions (\S\ref{subsubsec:degenerate-abelianisation}).

\paragraph{Endpoints at punctures.} As in \S\ref{subsubsec:convergence}, a screening charge may only end on a vertex operator with suitably constrained charge (\cref{tab:consistency-screening-contours}). Near a puncture, the trajectories are logarithmic spirals, $y - z_k = \rho\, e^{i\theta}$ with $\theta \simeq -c\log\rho$, where the pitch $c$ is fixed by the phase of $e^{-i\vartheta} m_k$, and $(y-z_k)^s \to 0$ along the trajectory if and only if $\Re s + c\,\Im s > 0$. For the FN-type networks considered here, which are close to the phase at which the trajectories around the puncture close, $|c|$ is large, and for a trajectory winding counter-clockwise into the puncture the condition reduces to $\Im s > 0$.

In the common frame, the exponent $s$ combines the odd contraction with the Jacobian factor $\lambda_y^{bQ} \propto (y-z_k)^{-bQ}$. On a $12$-trajectory, the charge $+b$ of the odd part of $e^{2b\Phi}$ approaches $z_k^{(1)}$, where the odd pair~\eqref{eq:abelianisation-primary-common} carries $+2p$, so that $s = -2bp - bQ = -2\alpha b$, the OPE exponent of $S_+$ with $V_\alpha$ on the base. On a $21$-trajectory, it approaches $z_k^{(2)}$, so that $s = 2bp - bQ = -2(Q-\alpha)b$, the exponent of $S_+$ with $V_{Q-\alpha}$. Each trajectory is therefore subject to a single condition,
\begin{equation}
    \Im(\alpha b) < 0 \quad \text{($12$-trajectory)}, \qquad \Im(\alpha b) > \Im(b^2) \quad \text{($21$-trajectory)}, \label{eq:consistency-screening-contours-2}
\end{equation}
i.e.~$12$-trajectories naturally end on $\widetilde V^\text{ab}_\alpha$ and $21$-trajectories on $\widetilde V^\text{ab}_{Q-\alpha}$, in agreement with the choice~\eqref{eq:abelianisation-vertex-operators} and with eq.~(3.27) of \cite{Hao:2024vlg}.\footnote{Since $|M| \le 1$ is equivalent to $\Im(\alpha b) \le \frac12 \Im(b^2)$, neither condition holds in the gap $0 \le \Im(\alpha b) \le \Im(b^2)$, which is centred on $|M| = 1$ and closes when $b^2$ is real.} For $e^{\frac2b\Phi}$, with $b^2>0$, the same computation with $b$ replaced by $\frac1b$ gives
\begin{equation}
    \Im(\alpha / b) < 0 \quad \text{($12$-trajectory)}, \qquad \Im(\alpha / b) > \Im(b^{-2}) \quad \text{($21$-trajectory)}. \label{eq:consistency-screening-contours-3}
\end{equation}
At leading order in the WKB expansion, where $\alpha \simeq p$ is large, these conditions reduce to the decay of the integrand along the trajectory, which holds by construction of the spectral network.

In the own frames, the sheet-wise OPEs of $\widetilde S_+^\text{ab}$ with the equivariant pair would instead require
\begin{equation}
    \Im(\alpha b) < 0 \quad\text{and}\quad \Im(\alpha/b) > \Im(b^{-2}), \label{eq:consistency-screening-contours-1}
\end{equation}
i.e.~simultaneously the conditions for $\mathcal Q_+$ to end on $V_\alpha$ and for $\mathcal Q_-$ to end on $V_{Q-\alpha}$, which cannot both hold for $b\in\R_+$. Since sheet-wise OPEs depend on the trivialisation near the puncture (see the own-frame discussion above), these conditions are an artefact of the own frames, and we use~\eqref{eq:consistency-screening-contours-2} in what follows.

\begin{remark}
Screening contours may end on punctures: the Ward identities for primaries still hold, but the Ward identities for conformal blocks fail there (\S\ref{subsubsec:Ward-open-contours}). FN-type contours are equivalent to closed contours, for which both hold.
\end{remark}

\paragraph{Comparison.} The two descriptions agree on the canonical lift of each trajectory, where both carry the current of $b$-type, but distribute the currents differently on the other lift. In the own frames, each current is an equivariant pair that combines one factor of each kind, so that the component of the degenerate field on the other lift has an integer exponent with it, and the trajectory is exactly transparent to it; the sheet-wise operator products, however, depend on the trivialisation. In the common frame, the other lift carries the odd image of the $b$-type current, so that this transparency only holds up to exponentially small terms; in exchange, the description does not depend on a trivialisation, and leads to a single condition at each puncture, which is the one realised in our numerical checks. How the two lifts of the degenerate field are transported across a trajectory, and how this reproduces the Stokes matrices of exact WKB, is worked out in \S\ref{subsubsec:parallel-transport}. As for the degenerate field, we use the own frames for exact local statements within a fixed trivialisation, and the common frame whenever an insertion is continued across the lifts of the branch-cuts.

\subsubsection{Heisenberg-Verlinde operators}\label{sec:HV-operators}

We define loop operators by smearing the degenerate vertex operator along a loop. This is most natural in the common frame, where the degenerate operator is the single operator $e^{-b\Phi}$ on $\Sigma$. The Heisenberg-Verlinde (HV) operator supported on a loop $\gamma$ on $\Sigma$ is
\begin{equation}
    X_\gamma = \exp \bigg(-b\oint_{\gamma} \partial\Phi \bigg). \label{eq:HV-operator-common}
\end{equation}
It is defined for any loop, including loops that cross the lifts of the branch-cuts. For an odd cycle $\gamma = (\gamma^{(1)} - \gamma^{(2)})/2$, the even part $\chi$ drops out, and only $\widetilde\varphi^{\mathrm c}$ contributes.

For example, let $\gamma$ be an odd, clockwise-oriented cycle around a puncture supporting the odd pair~\eqref{eq:abelianisation-primary-common}. By~\cref{eq:odd-propagator}, $\partial\widetilde\varphi^{\mathrm c}$ has residue $-p$ at $z^{(1)}$ and $+p$ at $z^{(2)}$, so that $\oint_\gamma \partial\widetilde\varphi^{\mathrm c} = 2\pi i p$ and
\begin{equation}
    X_\gamma = e^{-2\pi i b p} = e^{-\pi i b (2\alpha - Q)} = -M, \label{eq:HV-eval}
\end{equation}
while $X_{\sigma_*\gamma} = -M^{-1}$. The HV operator on an odd cycle thus computes the Voros symbol of the cycle, i.e.~the modified spectral coordinate $\mathcal X_\gamma$, as expected since it quantises the FN spectral coordinates \cite[\S4.2.3, \S4.3]{HollandsMurugesanI}.\footnote{The HV operator differs from the monodromy eigenvalue $M = \mathcal X^\text{al}_{\hat\gamma}$ by the one-loop sign of exact WKB \cite[\S3.6]{Grassi:2021wpw}, which arises from the even part $-\frac12\,d\log S_\text{odd}$ of the WKB series; its counterpart $\chi$ drops out on odd cycles (see \cref{rem:HV-single-lift}).} 

The value of $X_\gamma$ only depends on the Fock module, not on the state: $\oint\partial\widetilde\varphi^{\mathrm c}$ measures the zero mode, and the derivatives $\partial^n\widetilde\varphi^{\mathrm c}$ in a descendant only produce poles of order $n+1 \ge 2$ in the OPE with $\partial\widetilde\varphi^{\mathrm c}$. Consequently, if a pants cycle $\mathfrak{a}$ on $C$ carries the momentum $p$, the HV operator on its odd lift $A^\text{odd} = (A^{(1)} - A^{(2)})/2$ is diagonal, with eigenvalue the (modified) FN length coordinate 
\begin{align}
\mathcal X_{A} = e^{-2\pi i b p}.
\end{align}
In other words, the internal momentum is the $A^\text{odd}$-period of $\partial\widetilde\varphi^{\mathrm c}$, divided by $2\pi i$.

\begin{remark}\label{rem:HV-single-lift}
    On a single lift, the even part $\chi$ does not drop out:
    \begin{equation}\label{eq:HV-single-lifts}
        X_{\gamma^{(1)}} = e^{-2\pi i b\alpha} = q\,M, \qquad X_{\gamma^{(2)}} = e^{-2\pi i b(Q-\alpha)} = q\,M^{-1}.
    \end{equation}
    Indeed, $\partial_z\Phi = \partial_z\widetilde\varphi^{\mathrm c} + \partial_z\chi$ with $\chi \simeq \frac Q2\log\lambda_z$ by~\cref{eq:chi-classical}. Near the puncture, $\lambda_z \simeq \hbar p/(z-z_k)$, so that the odd part gives $\oint_{\gamma^{(1)}}\partial\widetilde\varphi^{\mathrm c} = 2\pi i p$, as in the cylinder coordinate $w \simeq \hbar p\log(z-z_k)$, where the background charge is absent. The even part adds $\partial_z\chi \simeq -\frac Q2(z-z_k)^{-1}$, which shifts the momentum $p$ to the charge $\alpha = p + \frac Q2$. This is the abelian counterpart of the familiar shift between the cylinder and the plane for a boson with background charge.

    As $b\to0$, \cref{eq:HV-single-lifts} reproduces the monodromy eigenvalues $M^{\pm1}$, i.e.~the almost-flat holonomies of \cite{HollandsMurugesanI}, including their sign. This sign is the one-loop sign of exact WKB \cite[\S3.6]{Grassi:2021wpw}, which originates from the factor $\lambda_z^{-1/2}$ in the WKB solutions; the shift of $\chi$ is its quantum counterpart. On the odd cycle $\gamma = \frac12(\gamma^{(1)}-\gamma^{(2)})$, the shift cancels, so that $X_\gamma = -M$, whereas $X_{\gamma^{(1)}}X_{\gamma^{(2)}} = q^2$ only depends on the background charge.

    Similarly, near a ramification point, $\chi \simeq \frac Q2\log t$ in the coordinate $t = (z-b_0)^{1/2}$, which shifts by $i\pi Q$ around $t=0$. A single lift encircling the ramification point therefore picks up $e^{\mp i\pi bQ} = -q^{\pm1}$, depending on its orientation, which reduces to the monodromy $-1$ of the almost-flat connection as $b\to0$. Since the twisted sector at a branch-point has no zero mode (\S\ref{subsubsec:twisted-sector}), this is the only contribution.
\end{remark}

In the own frames with $\mathbf B_\mathcal R$, smearing~\cref{eq:abelianisation-degenerate-S5} gives
\begin{equation}
    X_\gamma = \exp \bigg(\oint_{\gamma} b(\widetilde z) \, \partial\widetilde \varphi(\widetilde z) \bigg), \qquad b(\widetilde z) = \begin{cases}
            - \,b & \text{ on sheet } 1, \\
            + \,b & \text{ on sheet } 2.
        \end{cases} \label{eq:HV-operator}
\end{equation}
Around a puncture, the charges $\alpha$ and $\alpha - Q$ of the equivariant pair~\eqref{eq:abelianisation-primary-sheet} give $\oint_{\gamma^{(1)}}\partial\widetilde\varphi = 2\pi i \alpha$ and $\oint_{-\gamma^{(2)}}\partial\widetilde\varphi = -2\pi i (\alpha - Q)$, and hence again $X_\gamma = e^{-\pi i b(2\alpha - Q)} = -M$. For loops that cross the lifts of the branch-cuts, however, \cref{eq:HV-operator} requires care, since $\mathcal R_{1,2}$ is not local in the Heisenberg modes, and is singular on the degenerate field (\S\ref{subsubsec:degenerate-abelianisation}); in the common frame, this issue does not arise.

Finally, by~\cref{eq:odd-propagator}, the periods of $\partial\widetilde\varphi^{\mathrm c}$ along odd cycles satisfy the log-commutation relation (cf.~\cite[Eq.~6.5]{Hao:2024vlg})\footnote{Their $U(1)$~current~$\widetilde J$ is defined with an additional factor of $i$ compared with our~$\partial\widetilde \varphi$.}
\begin{equation}
    \bigg[\oint_{\gamma} \partial \widetilde \varphi^{\mathrm c}, \oint_{\gamma'} \partial \widetilde \varphi^{\mathrm c}\bigg] = 2\pi i \braket{\gamma, \gamma'},
\end{equation}
where the singular term and the image term of~\cref{eq:odd-propagator} combine into the intersection pairing $\braket{\gamma,\gamma'}$ of the odd cycles. By the Baker-Campbell-Hausdorff formula,
\begin{equation}
    X_\gamma X_{\gamma'} = q^{-2\braket{\gamma, \gamma'}} X_{\gamma'} X_\gamma, \qquad q = e^{-i\pi b^2}, \label{eq:HV-commutator}
\end{equation}
which justifies the claim of \cite{HollandsMurugesanI} that $X_\gamma$ quantises the spectral coordinate $\mathcal X_\gamma$.

\begin{remark}\label{remark:HV-standard}
    In the $\mathbf B_\sigma$-description, \cref{eq:HV-operator} gives $X_\gamma = 1$ on odd cycles around a puncture, since the pair~\eqref{eq:abelianisation-primary} carries opposite momenta on the two sheets; choosing $b(\widetilde z)$ with the same sign on both sheets, as~\cref{eq:abelianisation-deg-standard} might suggest, does not reproduce~\cref{eq:HV-eval} either. This is as expected from \S\ref{sec:relation-abelianisations}: HV operators are Heisenberg observables, which are not invariant under moving the defects $\mathbf D^\text{Liou}$ that relate the two descriptions.
\end{remark}

\subsection{Screening charges at branch-points}\label{sec:branch-points}

In the traditional free-field formalism on $C$, simple branch-points lead to singularities, due to the monodromy of the Liouville boson. For $Q = 0$, it was shown in \cite{Hao:2024vlg} that these are resolved by inserting screening charges along the three trajectories emitted by the branch-point. As shown in \cite{Hao:2024vlg}, at $c=1$, the screening charges do two things. They produce the Stokes jumps of the degenerate field across the trajectories, so that its monodromy around the branch-point becomes trivial. And they act on the state at the branch-point itself: the ramification point carries a twist field, on which the degenerate field is not regular, and the screening charges ending there move it to the vacuum. As we show in \S\ref{subsubsec:c1}, both effects are fixed by the same normalisation of the screening charges.

In this section, we show how this works for $Q\ne0$. The first effect survives, at leading order in the exact WKB expansion; the second does not, since the screening charges decouple from the branch-point for real $b$. We first describe the state at a branch-point in the common frame, then compute the Stokes jump of the degenerate field in a local model, and combine the screening charges into a network operator, which reproduces the parallel transport of exact WKB at leading order. Finally, we solve the local model at $c=1$ to all orders, which makes the similarities and differences explicit. Throughout, we work in the common frame, which, unlike the own frames, allows the degenerate field to be continued around the branch-points (\S\ref{subsubsec:degenerate-abelianisation}).

\subsubsection{The twisted sector}\label{subsubsec:twisted-sector}

Near a simple branch-point $b_0$, we use the local coordinate $t = (z-b_0)^{1/2}$ on $\Sigma$, in which the deck involution acts as $t\mapsto -t$. The two lifts of a point $z$ near $b_0$ are $t$ and $-t$, so that the bosons of~\S\ref{subsec:quantum-Miura} are $\varphi_1(z) = \Phi(t)$ and $\varphi_2(z) = \Phi(-t)$. Near a branch-point they are therefore not independent, as in the mode expansions~\cref{eq:miura-bosons}, which apply away from the branch-points, but instead the two lifts of the single field $\Phi$. We decompose $\Phi$ into its even part $\chi = \frac12(\varphi_1+\varphi_2)$, which satisfies $\partial\chi = -\frac12\,W^{(1)}$ by~\cref{eq:W1}, and its odd part
\begin{equation}
    \widetilde\varphi^{\mathrm c}(z) = \tfrac12\big(\Phi(t)-\Phi(-t)\big).
\end{equation}
Since $\Phi$ is single-valued on $\Sigma$, its fluctuating part has a mode expansion in integer powers of $t$, $\partial_t\Phi(t) = \sum_{n\in\Z}a_n\,t^{-n-1}$ with $[a_m,a_n] = m\,\delta_{m+n,0}$. The odd part only retains the odd powers of $t$, i.e.~the modes $a_n$ with $n$ odd. In the coordinate $z$ on the base, where $\partial_z = \frac1{2t}\partial_t$, these are half-integer powers of $z-b_0$:
\begin{equation}\label{eq:twisted-modes}
    \partial\widetilde\varphi^{\mathrm c}(z) = \sum_{r\in\mathbb Z + \frac12} \tilde a_r\,(z-b_0)^{-r-1}, \qquad \tilde a_r = \tfrac12\,a_{2r}, \qquad [\tilde a_r, \tilde a_s] = \frac r2\,\delta_{r+s,0}.
\end{equation}
On the base, $\widetilde\varphi^{\mathrm c}$ is thus a $\mathbb Z_2$-twisted boson, with propagator $-\frac12\log\frac{t-t'}{t+t'}$, the local form of~\cref{eq:odd-propagator}. In its vacuum,
\begin{equation}
    \big\langle -{:}(\partial\widetilde\varphi^{\mathrm c})^2{:}\big\rangle = \frac1{16}(z-b_0)^{-2},
\end{equation}
so that the ramification point carries the twist field of weight $\frac1{16}$ of a $c=1$ boson. 

The even part is not an independent field: in the common frame it is fixed by the odd part through $\chi = \frac Q2\log\partial\widetilde\varphi^{\mathrm c}$. To obtain a free-field description, we replace $\partial\widetilde\varphi^{\mathrm c}$ by its classical value, which gives $\chi \simeq \frac Q2\log\lambda_z = \frac Q4\log(z-b_0)$ as in~\cref{eq:chi-classical}; $\chi$ then acts as a classical background, with a charge at $b_0$, which produces the Jacobian factors. This approximation is justified where the classical value of $\partial\widetilde\varphi^{\mathrm c}$ dominates its fluctuations, i.e.~at distances from $b_0$ large compared with $|\epsilon|^{2/3}$, which is where the Stokes data and the parallel transport are evaluated at leading order in the exact WKB expansion. At $b_0$ itself, where the classical value vanishes, it breaks down. Finally, since the twisted modes contain no zero mode, a loop around $b_0$ does not measure a momentum of $\widetilde\varphi^{\mathrm c}$, so that only $\chi$ contributes to the Heisenberg-Verlinde operators around~$b_0$ (\cref{rem:HV-single-lift}), and there is no neutrality condition on the number of screening charges ending at a branch-point.

Insertions near $b_0$ are correlators in this twisted sector. The self-image factor of a single-lift insertion $e^{a\Phi}$ is the twisted one-point function $\langle e^{a\widetilde\varphi^{\mathrm c}}\rangle = \big(4(z-b_0)\big)^{a^2/4}$. For the degenerate field~\eqref{eq:abelianisation-degenerate-common}, it combines with the Jacobian factor $(z-b_0)^{-bQ/4}$ into the $b$-independent prefactor $(z-b_0)^{-1/4}$ of the WKB solutions. For the screening currents, the self-image and Jacobian factors give the densities
\begin{equation}\label{eq:screening-density-bp}
    \big(4(y-b_0)\big)^{b^2}(y-b_0)^{\frac{bQ}2}\,dy \propto (y-b_0)^{\frac12(1+3b^2)}\,dy, \qquad (y-b_0)^{\frac12(1+3b^{-2})}\,dy,
\end{equation}
for $e^{2b\Phi}$ and $e^{\frac2b\Phi}$, respectively. For $\beta<1$, the density of $e^{2b\Phi}$ is integrable at $b_0$, so that the screening charges converge there, and for $\beta<\frac13$, in particular for real $b$, it vanishes at $b_0$, so that the screening charges leave the action of the modes $L_n$, $n\ge-1$, at $b_0$ unchanged (\S\ref{subsubsec:Ward-open-contours}): screening contours ending at a branch-point then do not modify the local Ward identities, and do not change the weight of the state at $b_0$. This is the main difference with $c=1$, where the density $(y-b_0)^{-1}dy$ of $e^{2b\Phi}$ is scale invariant at $b_0$, so that the screening charges do act on the state there (\S\ref{subsubsec:c1}). For $c\neq1$, their role is only to make the degenerate field single-valued, as we show in the remainder of this section. These exponents, and with them the thresholds in $\beta$, are those of the construction with $\chi$ treated classically; since this treatment breaks down at $b_0$, they may be modified by the quantum corrections of $\chi$, which we do not control.

Two points remain open. First, in the twisted sector, the stress-energy tensor has a double pole at $b_0$: the term $\frac{Q^2}2\{w,z\}$ in~\cref{eq:common-frame-schwarzian} contributes $-\frac{5Q^2}{16}(z-b_0)^{-2}$, and the twist field contributes $\frac1{16}(z-b_0)^{-2}$, so that $b_0$ carries the weight $\frac{1-5Q^2}{16}$ rather than~$0$. Correspondingly, the degenerate field has the exponents $-\frac14$ and $\frac54$ there, rather than the exponents $0$ and $1$ of the Airy functions. In the exact WKB series, the corresponding pole cancels order by order, but in the free-field construction this requires the fluctuations of $\partial\widetilde\varphi^{\mathrm c}$ in $\chi = \frac Q2\log\partial\widetilde\varphi^{\mathrm c}$, which are large near $b_0$, where the classical value vanishes. Since the screening charges commute with $L_0$, they cannot change this weight. At $c=1$, by contrast, the Schwarzian term is absent, and the twist-field contribution is removed by the screening charges themselves (\S\ref{subsubsec:c1}).
Second, in the own frames, a small circle around $b_0$ crosses the defect $\mathbf B_\mathcal R$, so that the states on it are twisted by $(12)\,\mathcal R^\text{Liou}$ rather than by $(12)$. Since $\mathcal R^\text{Liou}$ is not an automorphism of the Heisenberg algebra, this sector is not a Fock module. As $(12)\,\mathcal R^\text{Liou}$ acts trivially on the Virasoro algebra, it could carry the Virasoro vacuum, as the Liouville block requires; its free-field description is left for future work.

\subsubsection{The Airy model}\label{subsubsec:airy-model}

The interplay of the screening charges and the degenerate field near $b_0$ can be made explicit in a local model. We take
\begin{align}
\lambda = \sqrt{z - b_0}\, dz
\end{align}
and, without loss of generality, the phase $\vartheta = 0$. In the coordinate $t$, $\lambda = 2t^2\, dt$, and the canonical lifts of the three trajectories are the rays $\arg t \in \{0, \frac{2\pi}3, \frac{4\pi}3\}$, on which $t^3 > 0$; they are related by the $\mathbb Z_3$-rotation $t \mapsto e^{2\pi i/3}t$.

In the coordinate $z$, $\lambda_z = t$ and $E(t,-t) \propto t^2 = z - b_0$. The degenerate field~\eqref{eq:abelianisation-degenerate-common} at the lift $t$ therefore gives
\begin{equation}\label{eq:airy-degenerate}
    \psi_\pm(z) = \lambda_z^{-bQ/2}\, E(t,-t)^{b^2/4}\, e^{\pm \frac1\epsilon \int_{b_0}^z \lambda} \propto (z-b_0)^{-1/4}\, e^{\pm \frac{2}{3\epsilon}(z-b_0)^{3/2}},
\end{equation}
which is exactly the WKB form of the Airy functions.

Our goal is to show that a screening insertion reproduces the Stokes phenomenon of the Airy equation at leading order. Across a trajectory, the Airy functions jump by a unipotent triangular matrix: in the basis $(\psi_+,\psi_-)$, the solution that is dominant along the trajectory picks up a constant multiple of the recessive one. We therefore compute how the screened degenerate field
\begin{equation}\label{eq:screened-deg-field}
    \Psi_+(z) = \Big\langle e^{-b\Phi}(t)\,\Big(1 + \mu\int_w e^{2b\Phi} + \dots\Big)\ldots\Big\rangle
\end{equation}
changes as $z$ crosses a trajectory $w$. Here, the dots inside the bracket denote terms with several screening insertions, and the dots outside the heavy vertex operators.

To first order in $\mu$, this requires the correlator of the degenerate field with a single screening insertion~\eqref{eq:screening-common} at a point $y$ of $w$, with lift $u = (y-b_0)^{1/2}$ on the corresponding ray. Relative to $\psi_+$, the insertion contributes the factor
\begin{equation}
    \frac{\big\langle e^{-b\Phi}(t)\, e^{2b\Phi}(u)\ldots\big\rangle}{\big\langle e^{-b\Phi}(t)\ldots\big\rangle}\, dy,
\end{equation}
which is a product of the following factors. The Jacobian factor of the screening insertion is $\lambda_y^{bQ} = u^{1+b^2}$, its self-image factor is $E(u,-u)^{b^2} \propto u^{2b^2}$, and the measure is $dy = 2u\,du$. In the presence of the heavy vertex operators, its odd part takes its classical value $\partial\widetilde\varphi^{\mathrm c} \simeq -\lambda/\hbar$, which gives $e^{-\frac{2b}{\hbar}\int_{b_0}^y\lambda} = e^{-\frac{4}{3\epsilon}u^3}$, with $\epsilon = \hbar/b$. Finally, by the odd propagator~\eqref{eq:odd-propagator}, its odd contraction with the degenerate field is
\begin{equation}
\exp\big((2b)(-b)\,\langle\widetilde\varphi^{\mathrm c}(t)\,\widetilde\varphi^{\mathrm c}(u)\rangle\big) = \left(\frac{E(t,u)}{E(t,-u)}\right)^{b^2},
\end{equation}
whose two factors are the OPEs with the two lifts $\pm t$ of the degenerate field, with exponents~$\pm b^2$. Up to a constant, which we absorb into the normalisation $\mu$ of the screening charge, the insertion thus contributes
\begin{equation}\label{eq:airy-screening}
    2u^{2+3b^2}\, e^{-\frac{4}{3\epsilon}u^3} \left(\frac{t-u}{t+u}\right)^{b^2} du,
\end{equation}
where $2u^{2+3b^2}du$ is the density~\eqref{eq:screening-density-bp}. Since $u^{3b^2}$ is not single-valued around $u = 0$, the integrand picks up the phase $e^{2\pi i b^2}$ under the $\mathbb Z_3$-rotation. This reflects the constant shift of $\chi$ around the ramification point, and we absorb it into the normalisations $\mu$ of the screening charges on the three trajectories, so that they contribute equally.

Dividing~\cref{eq:screened-deg-field} by $\psi_+ = \langle e^{-b\Phi}(t)\ldots\rangle$ and using~\cref{eq:airy-screening} gives
\begin{align}
    \begin{aligned}
           &\Psi_+(z) = \psi_+(z)\,\big(1 + \mu\, I(t) + O(\mu^2)\big), \\
           & \textrm{with} \quad I(t) = \int_0^\infty 2u^{2+3b^2}\, e^{-\frac{4}{3\epsilon}u^3} \Big(\frac{t-u}{t+u}\Big)^{b^2} du,
    \end{aligned}
\end{align}
where the integral runs along the ray. Since $\psi_+$ is continuous across the ray, the jump of $\Psi_+$ is $\mu\,\psi_+\,\Delta I$. As $z$ crosses the trajectory, $t$ crosses the ray at a point $r>0$, and the branch-point of the integrand at $u=t$ crosses the contour. For $u<r$, the integrand is continuous across the ray. For $u>r$, $t-u$ has the argument $\pm\pi$ on the two sides, so that $\big(\frac{t-u}{t+u}\big)^{b^2} = e^{\pm i\pi b^2}\big(\frac{u-r}{u+r}\big)^{b^2}$. Hence
\begin{equation}
    \Delta I = 2i\sin(\pi b^2) \int_r^\infty 2u^{2+3b^2}\, e^{-\frac{4}{3\epsilon}u^3}\Big(\frac{u-r}{u+r}\Big)^{b^2} du .
\end{equation}
For $r \gg |\epsilon|^{1/3}$, the integral is dominated by the region $u - r = s = O(\epsilon/r^2)$, in which
\begin{equation}
    u^{2+3b^2} \simeq r^{2+3b^2}, \qquad \Big(\frac{u-r}{u+r}\Big)^{b^2} \simeq \Big(\frac{s}{2r}\Big)^{b^2}, \qquad e^{-\frac{4}{3\epsilon}u^3} \simeq e^{-\frac{4}{3\epsilon}r^3}\, e^{-\frac{4r^2}{\epsilon}s},
\end{equation}
so that
\begin{align}
\begin{aligned}
    \Delta I & \simeq 2i\sin(\pi b^2)\, 2^{1-b^2}\, r^{2+2b^2} e^{-\frac{4}{3\epsilon}r^3}\int_0^\infty s^{b^2} e^{-\frac{4r^2}{\epsilon}s}\, ds \\ & = 2i\sin(\pi b^2)\,\Gamma(1+b^2)\, 2^{1-b^2} \Big(\frac\epsilon4\Big)^{1+b^2} e^{-\frac{4}{3\epsilon}r^3}.
\end{aligned}
\end{align}
The jump thus contains the detour factor $e^{-\frac{4}{3\epsilon}r^3} = e^{-\frac2\epsilon\int_{b_0}^z\lambda}$. Since $\psi_\pm$ have the same prefactor up to a constant, this factor equals $\psi_-/\psi_+$, and the jump of $\Psi_+$ is a constant multiple of $\psi_-$:
\begin{align}\label{eq:airy-jump}
\begin{aligned}
    & \psi_+ \longmapsto \psi_+ + c\, \psi_-, \qquad c = \mu\,c_1, \qquad \\
    &c_1 = 2i\sin(\pi b^2)\, \Gamma(1+b^2)\, 2^{1-b^2} \Big(\frac\epsilon4\Big)^{1+b^2} \Big(1 + O\big(\epsilon\,(z-b_0)^{-3/2}\big)\Big),
\end{aligned}
\end{align}
which is the form of the Stokes jumps of the Airy functions.\footnote{We have checked~\cref{eq:airy-jump} numerically, for several values of $b$.} That $c$ is independent of $z$ at leading order, as required for a jump between two bases of solutions of the BPZ equation, is a non-trivial consequence of the exponents in~\cref{eq:airy-screening}: the power $r^{2+2b^2}$ from the Jacobian factor, the self-image factor, the measure and the odd contraction cancels exactly against the power $r^{-2-2b^2}$ from the width of the Laplace integral. At $c=1$, the odd contraction has a pole rather than a branch-point at $u=t$, and the jump is a residue, which is exactly proportional to $\psi_-$ (\S\ref{subsubsec:c1}).

The recessive solution $\psi_-$, i.e.~the degenerate field at the lift $-t$, also jumps, since its odd contraction with the screening insertion, $\big(\frac{t+u}{t-u}\big)^{b^2}$, is singular at $u = t$. This jump is suppressed relative to $\psi_-$ by $e^{-\frac{4}{3\epsilon}(z-b_0)^{3/2}}$, i.e.~it lies beyond all orders in the WKB expansion. Two further conclusions follow. First, all three trajectories must carry the current $e^{2b\Phi}$: the current $e^{\frac2b\Phi}$ has an integer exponent in its OPE with the degenerate field, and does not produce a Stokes jump. Second, at leading order in the WKB expansion, a single screening insertion suffices: each further charge beyond the crossing point carries an additional factor $e^{-\frac{4}{3\epsilon}u^3}$ with $u>r$, and is exponentially suppressed, while the charges that are not crossed only dress the two basis solutions. This is made precise by the network operator below.

\subsubsection{The network operator}\label{subsubsec:introducing-screening}

Free-field correlators on $\Sigma$ can only reproduce Virasoro blocks on $C$ if they do not detect the branch-points, i.e.~if the Liouville-Verlinde operators around branch-points are trivial. Such an operator is obtained by moving a degenerate insertion $V_{2,1}(z)$ around a branch-point inside $\mathcal F^\text{Liou}\big(V_{2,1}(z)\ldots\big)$. On the cover, this block is abelianised into the basis
\begin{equation}
    B(z) = \left( \mathcal F^\text{Heis} \big( \widetilde V_{2,1}^{(1)}(z^{(1)})\ldots \big), \, \mathcal F^\text{Heis} \big( \widetilde V_{2,1}^{(2)}(z^{(2)})\ldots \big) \right)
\end{equation}
of Heisenberg correlators, and the requirement is that $B(z)$ returns to itself along any small loop around a branch-point. Without screening charges it does not: continuing around a branch-point exchanges the two basis elements, up to the phase $e^{-i\pi/2}$ of the Airy prefactor (\S\ref{subsubsec:degenerate-abelianisation}). As in $\mathcal W$-abelianisation, the missing triangular transformations are supplied by a spectral network.

We fix a spectral network $\mathcal W$ on $C$ and insert screening charges along the lifts of its critical trajectories, through the operator
\begin{equation}\label{eq:EW-def}
    E[\mathcal W] := \prod_{w} \, \mathrm P\exp\Big(\mu_w\int_w \widetilde S^\text{ab}(u)\,du\Big),
\end{equation}
with 
\begin{equation}
    \mathrm P\exp\Big(\mu_w\int_w \widetilde S^\text{ab}\Big) = \sum_{n\ge0}\ \mu_w^n\int_{u_1<\dots<u_n} \, \prod_{i=1}^n \,\widetilde S^\text{ab}(u_i)\,du_i,
\end{equation}
which generalises the operator of the same name in \cite{Hao:2024vlg} to $Q\neq0$. The product runs over the critical trajectories $w$, with the screening currents of \S\ref{subsubsec:abelianisation-spectral-networks}, and the factors for different trajectories commute. Each trajectory is oriented away from the branch-point that emits it, and the points $u_i$ are ordered along it. The constants $\mu_w$ normalise the screening charges; physically, they measure the soliton degeneracies associated with the trajectories.  They are not fixed by the free-field construction, but by the requirement that the monodromy around each branch-point be trivial: the Stokes matrices produced by the three trajectories, whose entries are proportional to the $\mu_w$, must compose to the identity with the exchange of the two basis elements. We show in \S\ref{subsubsec:parallel-transport} how this fixes the $\mu_w$.\footnote{In local computations, the constants $\mu_w$ can be eliminated by a suitable choice of coordinates, but this is no longer generically true in higher rank~\cite{Hao:2026ogf}. The number of screening charges is not constrained, since a smooth covering has no zero mode that could impose a neutrality condition (\S\ref{subsec:globalFF}). For $\beta<0$, i.e.~real $b$, $n$ charges on one trajectory collide integrably only for $n<1/|\beta|$, and the higher terms are defined by analytic continuation from $\beta>0$; at leading order in the exact WKB expansion, only single insertions contribute to the Stokes data.}

The path ordering in $E[\mathcal W]$, rather than the exponential $\exp(\mu_w\mathcal Q_w)$ of the screening charge $\mathcal Q_w = \int_w\widetilde S^\text{ab}$, is natural for three reasons.
\begin{itemize}
    \item \emph{It fixes the branch of the integrand.} The integrand of $n$ screening charges on the same trajectory is multivalued in their relative positions, through the pair factors $(u_j-u_i)^{2\beta}$, which change by $q^{\pm2}$ when two charges are exchanged. Integrating over all of $w^n$, as in $\exp(\mu_w\mathcal Q_w)$, therefore requires a rule for point-splitting coinciding charges. On the ordered domain of~\cref{eq:EW-def}, the branch is fixed by the orientation of $w$, as for the ordered integrals of \S\ref{sec:flips}, and no such rule is needed.\footnote{With $\mathcal Q_w^n$ the point-split product, $\mathrm P\exp(\mu_w\int_w\widetilde S^\text{ab}) = \sum_n \mu_w^n\mathcal Q_w^n/[n]_{q^2}!$, since the sum over orderings of the phases of the pair factors is $[n]_{q^2}!$. At first order, $E[\mathcal W]$ agrees with $\exp(\mu_w\mathcal Q_w)$.}
    \item \emph{It factorises along a trajectory.} If $w = w_1\cdot w_2$ is split into an initial piece $w_1$, adjacent to the branch-point, and a final piece $w_2$, an ordered configuration on $w$ is an ordered configuration on $w_1$ followed by one on $w_2$, so that
    \begin{align}\label{eq:Pexp-factorisation}
        \mathrm P\exp\Big(\mu\int_{w_1\cdot w_2}\Big) = \mathrm P\exp\Big(\mu\int_{w_1}\Big)\,\mathrm P\exp\Big(\mu\int_{w_2}\Big).
    \end{align}
    The exponential does not factorise in this way, since the screening charges on the two pieces $q^2$-commute. The same structure underlies \S\ref{sec:flips}, where the ordered integrals over two pieces of a contour organise into the $q^2$-binomial expansion, whose generating function is the compact quantum dilogarithm.
    \item \emph{It makes the Stokes multipliers exactly linear in $\mu_w$.} Let the degenerate field cross the trajectory $w$ far from the branch-point, at the point $u_*\in w$. The jump of the first basis element across $w$ comes from the configurations in which one screening charge, at $u$, lies beyond the crossing point, where its OPE with $\widetilde V_{2,1}^{(1)}$ is discontinuous across the trajectory. By~\cref{eq:Pexp-factorisation},
    \begin{equation}\label{eq:jump-decoupling}
    \begin{aligned}
        & \Delta\,\mathcal F^\text{Heis}_{E[\mathcal W]}\big(\widetilde V_{2,1}^{(1)}(z^{(1)})\ldots\big)=\\
        &= \mu_w\int_{w_{>u_*}}\!du\,\operatorname{Disc}\Big\langle \widetilde V_{2,1}^{(1)}(z^{(1)})\,\mathrm P\exp\Big(\mu_w\!\int_{w_{<u}}\!\widetilde S^\text{ab}\Big)\,\widetilde S^\text{ab}(u)\,\mathrm P\exp\Big(\mu_w\!\int_{w_{>u}}\!\widetilde S^\text{ab}\Big)\ldots\Big\rangle_{\vec\alpha}\\
        &= \mu_w \, c_1\,\Big\langle \widetilde V_{2,1}^{(2)}(z^{(2)})\,\mathrm P\exp\Big(\mu_w\!\int_{w_{<u_*}}\!\widetilde S^\text{ab}\Big)\,\mathrm P\exp\Big(\mu_w\!\int_{w_{>u_*}}\!\widetilde S^\text{ab}\Big)\ldots\Big\rangle_{\vec\alpha}\\
        &= \mu_w \, c_1\,\mathcal F^\text{Heis}_{E[\mathcal W]}\big(\widetilde V_{2,1}^{(2)}(z^{(2)})\ldots\big).
    \end{aligned}
    \end{equation}
    Here $\operatorname{Disc}$ denotes the discontinuity of the integrand across the trajectory. In the third line, the charges other than the one at $u$ decouple from it and from the degenerate field, and the integral over $u$ reduces to the jump $\Delta I$ of \S\ref{subsubsec:airy-model}, which fuses $\widetilde V_{2,1}^{(1)}$ with the screening charge into the other lift $\widetilde V_{2,1}^{(2)}$ with the coefficient~$c_1$; the remaining charges recombine into $E[\mathcal W]$ by~\cref{eq:Pexp-factorisation}.\footnote{The second equality holds up to corrections decreasing as $2b^2\langle u\rangle/r$ in the distance $r$ from the branch-point, which we have confirmed numerically in the local model at second order. With $\exp(\mu_w\mathcal Q_w)$ instead, the remaining charges do not recombine into the same operator, and the higher orders modify $c$.} The jump coefficient is therefore $c = \mu_w \, c_1$ to all orders in $\mu_w$, so that the normalisation fixed by the triviality of the monodromy at first order is exact.
\end{itemize}

\subsubsection{Parallel transport and trivial monodromy}\label{subsubsec:parallel-transport}

\begin{figure}[h]
    \centering
    \includegraphics[width=0.7\linewidth]{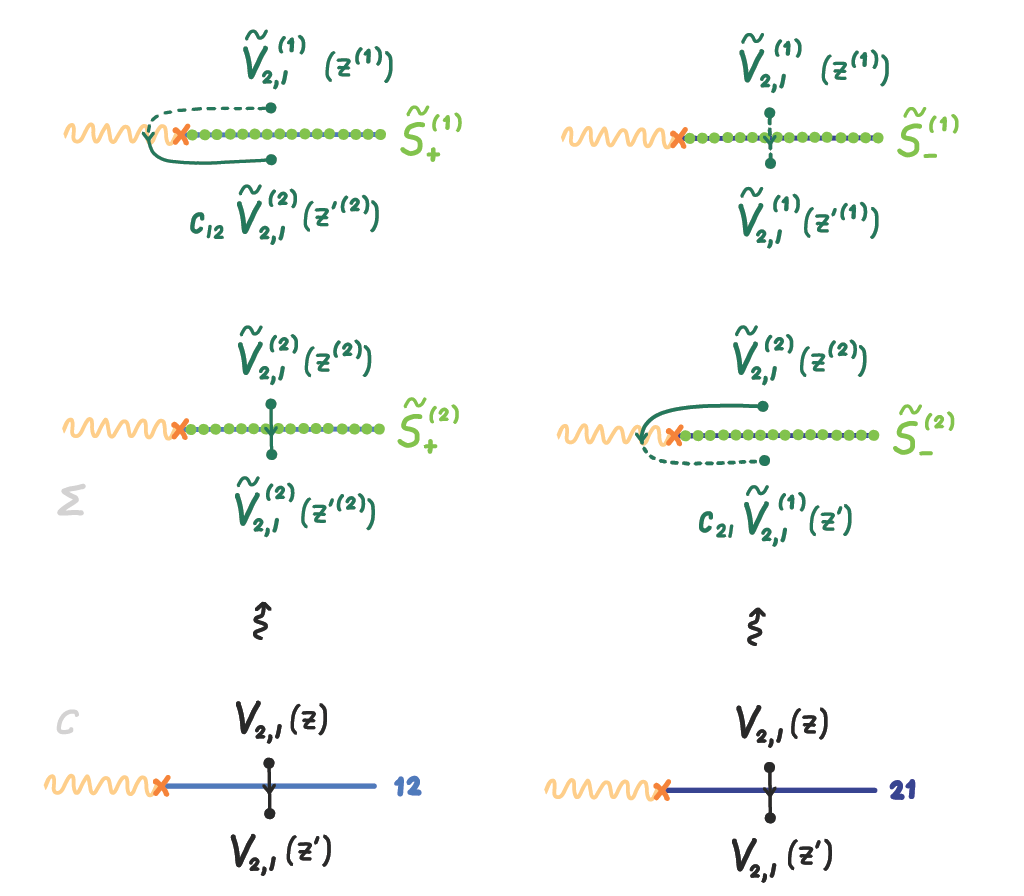}
    \caption{Through CFT abelianisation, the nonabelian parallel transport of the degenerate vertex operator $V_{2,1}(z)$ across a critical $ij$-trajectory on $C$ is described on sheet $i$ of the covering by the OPE of the lift $\widetilde V^{(i)}_{2,1}(z)$ with the screening current. If the OPE has an integer exponent, $\widetilde V^{(i)}_{2,1}(z)$ simply moves through the lift of the trajectory. Otherwise, the parallel transport receives an additional contribution associated with the detour path.}
    \label{fig:CFT-ab-PT}
\end{figure}

The exact WKB analysis of the BPZ equation predicts how $B(z)$ changes as $z$ moves: diagonally within a connected component of $C\backslash\mathcal W$, by an exchange of the two elements around a branch-point, and by a triangular transformation across a critical trajectory. The first two follow directly from the global free-field construction, since within a component the degenerate insertion does not cross a screening contour. Across a critical $12$-trajectory, the triangular form is produced by the OPEs of the two lifts of the degenerate field with the screening current (\cref{fig:CFT-ab-PT}). Let $z$ and $z'$ lie close to each other on either side of the trajectory.
\begin{itemize}
\item \emph{Sheet~2.} In the own frames, the OPE of $\widetilde V_{2,1}^{(2)}=e^{b\widetilde\varphi}$ with the sheet-2 part $e^{-\frac1b\widetilde\varphi}$ of $\widetilde S_+^\text{ab}$ has the exponent $-b\cdot(-\frac1b)=1$. Since this is an integer, the integrand is single-valued around the contour, and the blocks on either side can be identified,
\begin{equation}
    \mathcal F^\text{Heis}_{E[\mathcal W]}\big(\widetilde V_{2,1}^{(2)}(z^{(2)})\ldots\big) = \mathcal F^\text{Heis}_{E[\mathcal W]}\big(\widetilde V_{2,1}^{(2)}(z'^{(2)})\ldots\big).
\end{equation}
That is, the trajectory is transparent to the degenerate field on sheet~2.\footnote{In the common frame, the transparency holds up to exponentially small terms (\S\ref{subsubsec:airy-model}).}
\item \emph{Sheet~1.} The OPE of $e^{-b\widetilde\varphi}$ with $e^{b\widetilde\varphi}$ has the non-integer exponent $b^2$. The integrand therefore has a branch-point on the contour, and the blocks on either side differ by the contribution of the screening charges beyond the crossing point. Near the crossing point, the screening charge approaches the degenerate field, and their fusion turns $\widetilde V^{(1)}_{2,1}$ into its lift on the other sheet. By~\cref{eq:airy-jump} and~\cref{eq:jump-decoupling}, the jump equals $c\,\psi_-$ with $c=\mu_w c_1$, at leading order in the exact WKB expansion and to all orders in $\mu_w$. The ratio
\begin{equation}
    \frac{\psi_-(z)}{\psi_+(z)} = \exp\Big(-\frac2\epsilon\int_{b_0}^z\lambda\Big)
\end{equation}
follows from the WKB form $\psi_\pm\propto\lambda^{-1/2}e^{\pm\frac1\epsilon\int\lambda}$ of the two basis elements. It is the abelian parallel transport along the detour that runs from $z^{(1)}$ to the ramification point and back to $z^{(2)}$, since $\lambda$ changes sign between the sheets, as in the detour rule of $\mathcal W$-nonabelianisation.
\end{itemize}
Each of the three trajectories at a branch-point thus contributes a unipotent Stokes matrix, alternating between rays on which $\psi_+$ and $\psi_-$ dominate. Together with the exchange $\psi_\pm\mapsto e^{-i\pi/2}\psi_\mp$ of \S\ref{subsubsec:degenerate-abelianisation}, their product is the identity if and only if all three Stokes multipliers equal~$i$, as for the Airy functions. This fixes $c$, and hence the normalisations $\mu_w$. The twisted sector dressed by the three screening charges is therefore local with respect to the degenerate field, which is the quantum counterpart of the condition in $\mathcal W$-nonabelianisation that the nonabelian connection has trivial monodromy around the branch-points.
These statements hold at leading order in the exact WKB expansion, i.e.~at distances from the branch-point large compared with $|\epsilon|^{2/3}$. Beyond this order, the single-charge jump is proportional to $\psi_-$ only up to a relative correction of the order of the first exact WKB correction, which vanishes only at $c=1$ (\S\ref{subsubsec:c1}).\footnote{The correction is $\frac38\,b^2(1+b^2)\,\epsilon\,(z-b_0)^{-3/2}$, from a Laplace expansion of the single-charge integral, which we have confirmed numerically. It is determined by the local exponents at the crossing point, and is not changed by modifications of the state at the branch-point or by higher orders in $\mu_w$.} Moreover, in the own frames the degenerate field cannot be carried across the lifts of the branch-cuts (\S\ref{subsubsec:degenerate-abelianisation}). We leave the construction beyond leading order to future work.

\subsubsection{The case $c=1$}\label{subsubsec:c1}

For $Q=0$, i.e.~$b^2=-1$ and $\beta=1$, which is the setting of \cite{Hao:2024vlg}, the local model of \S\ref{subsubsec:airy-model} can be solved to all orders in the screening charges. In \cite[\S\S4--5]{Hao:2024vlg}, the screening charges are free-fermion bilinears, and the network operator was shown to remove the twist fields at the branch-points: its terms are logarithmically divergent there, and after a renormalisation each branch-point acquires the dimension $-\frac1{16}$, which cancels the weight $\frac1{16}$ of the twist field. Here we recover this mechanism in the local model, and make its dependence on the normalisation of the screening charges explicit.

\paragraph{The Stokes jump.} At $b^2=-1$, the density~\eqref{eq:airy-screening} becomes $2u^{-1}du$, and the odd contraction $\big(\frac{t-u}{t+u}\big)^{b^2} = \frac{t+u}{t-u}$ has a simple pole at $u=t$. The jump of $I$ across a ray is therefore a residue,
\begin{equation}
    \Delta I = \pm 2\pi i \operatorname*{Res}_{u=t}\Big[\frac2u\, e^{-\frac{4}{3\epsilon}u^3}\,\frac{t+u}{t-u}\Big] = \mp 8\pi i\, e^{-\frac{4}{3\epsilon}t^3},
\end{equation}
which is exactly proportional to $\psi_-/\psi_+$, for all $t$. This agrees with the limit $b^2\to-1$ of~\cref{eq:airy-jump}, in which $\sin(\pi b^2)\,\Gamma(1+b^2)\to-\pi$, but no Laplace expansion is needed, and the corrections in~\cref{eq:airy-jump} vanish. The contraction of $\psi_-$ with the screening charge, $\frac{t-u}{t+u}$, is regular at $u=t$, so that the recessive solution is exactly transparent to the trajectory, rather than up to exponentially small terms. Trivial monodromy then fixes $|\mu| = \frac1{8\pi}$.
\paragraph{The branch-point.} At $c=1$, the screening charges do not decouple from $b_0$: their density $u^{-1}du$ is scale invariant there, and each charge near $b_0$ contributes a logarithm. To resum these contributions, we keep $z$ near $b_0$, with lift $t = (z-b_0)^{1/2}$, and denote by $\Gamma$ the union of the three rays that carry the screening charges. We take the normalisations $\mu$ to be equal on the three rays, since the phases $e^{2\pi i b^2}$ of \S\ref{subsubsec:airy-model} are trivial at $b^2=-1$.

Consider the term of $\Psi_+/\psi_+$ with $n$ screening charges at the points $u_1,\dots,u_n \in \Gamma$. By~\cref{eq:airy-screening} at $b^2=-1$, each charge contributes the factor
\begin{equation}
    w(u) = \frac{2 \mu}{u}\,e^{-\frac{4}{3\epsilon}u^3}\,\frac{t+u}{t-u},
\end{equation}
where the last factor is its odd contraction with the degenerate field at $t$, and each pair of charges contributes their odd contraction $\big(\frac{u_i-u_j}{u_i+u_j}\big)^2$, in which the denominator arises from the image of the charge at $u_j$. Since these pair factors are single-valued and symmetric, the path ordering in $E[\mathcal W]$ reduces to the factor $\frac1{n!}$, and the charges can be integrated independently over $\Gamma$. By Cauchy's determinant formula,
\begin{equation}
    \prod_{i<j}\Big(\frac{u_i-u_j}{u_i+u_j}\Big)^2 = \prod_i 2u_i \,\det\Big[\frac1{u_i+u_j}\Big]_{i,j=1}^n,
\end{equation}
where the diagonal entries $\frac1{2u_i}$ come from the contraction of each charge with its own image. Multiplying the $i$-th row of the determinant by $2u_i\,w(u_i)$, the term with $n$ charges becomes
\begin{align}
\begin{aligned}
    & \frac1{n!}\int_{\Gamma^n}\det\big[K_t(u_i,u_j)\big]_{i,j=1}^n\, du_1\cdots du_n, \\
    & \textrm{with} \quad K_t(u,v) = \frac{2u\,w(u)}{u+v} = 4\mu\, e^{-\frac{4}{3\epsilon}u^3}\,\frac{t+u}{(t-u)(u+v)}.
\end{aligned}
\end{align}

Let $K_t$ also denote the integral operator with this kernel, which acts on functions $f$ on $\Gamma$ by $(K_t f)(u) = \int_\Gamma K_t(u,v)\, f(v)\, dv$, where $dv$ is the line element along the rays. Its Fredholm determinant is defined by the series (see, for instance, \cite{Simon2005TraceIdeals})
\begin{equation}
    \det\big(1+K_t\big) = \sum_{n\ge0}\frac1{n!}\int_{\Gamma^n}\det\big[K_t(u_i,u_j)\big]_{i,j=1}^n\, du_1\cdots du_n,
\end{equation}
the continuum analogue of the expansion of $\det(1+A)$ for a matrix $A$ in terms of its principal minors. Summing over $n$, we therefore find
\begin{equation}\label{eq:c1-fredholm}
    \frac{\Psi_+(z)}{\psi_+(z)} = \det\big(1+K_t\big).
\end{equation}
This reflects that at $c=1$ the screening charges are free-fermion bilinears; it is a local analogue of the Fredholm determinant representation of \cite[\S9.4]{Hao:2024vlg}. Without the degenerate field, the same argument gives $\det(1+K_0)$, where $K_0(u,v) = 4\mu\, e^{-\frac{4}{3\epsilon}u^3}\,\frac1{u+v}$ lacks the contraction with the degenerate field.

The determinants can be evaluated for $|t| \ll |\epsilon|^{1/3}$. For $|u|,|v| \ll |\epsilon|^{1/3}$, the exponential in $K_t$ is close to $1$, and the factor $\frac{t+u}{t-u}$ is close to $+1$ for $|u|\ll|t|$ and to $-1$ for $|u|\gg|t|$, so that the kernel is $\pm g\,\frac1{u+v}$, with the coupling $g = 4\mu$. This kernel is scale invariant: rescaling $u$ and $v$ by the same factor leaves $\frac{dv}{u+v}$ unchanged. To make use of this, write $u = \rho\, e^{i\theta_k}$ on the ray $k$ and $v = \sigma e^{i\theta_l}$ on the ray $l$, and use the logarithmic variables $x=\log\rho$ and $y=\log\sigma$, in which a common rescaling becomes a common translation. Then
\begin{equation}
    \frac{dv}{u+v} = \frac{dy}{e^{x-y}\,e^{i\psi_{kl}}+1},
\end{equation}
with $\psi_{kl} = \theta_k - \theta_l$, only depends on $x-y$. This implies that on the triples $(f_1,f_2,f_3)$ of functions on the three rays, $K_t$ acts as a $3\times 3$ matrix of convolution operators in $x$. Conjugating by $e^{x/2}$, i.e.~replacing $f_l(y)$ by $e^{y/2}f_l(y)$, does not change the determinant, and turns the convolution kernels into
\begin{equation}
    \pm g\, H_{kl}(x-y), \quad \textrm{with} \quad  H_{kl}(x) = \frac1{e^{x/2}\,e^{i\psi_{kl}}+e^{-x/2}},
\end{equation}
which decay for $x\to\pm\infty$. Their Fourier transforms are
\begin{equation}
    M_{kl}(s) = \int_{-\infty}^\infty dx\, e^{-isx}\, H_{kl}(x) = \frac{\pi\, e^{-i\psi_{kl}/2 - s\psi_{kl}}}{\cosh \pi s}, \qquad s\in\R.
\end{equation}

For a matrix of convolution operators restricted to an interval of length $L$ in $x$, the logarithm of the determinant grows linearly in $L$, with a rate given by the average of the logarithm of its Fourier transform: by the continuum analogue of Szegő's theorem for Toeplitz determinants,
\begin{align}
\begin{aligned}
    &\log\det\big(1\pm g\,H\big)\big|_{L} = L\, A(\pm g) + O(1), \\
    &A(g) = \int_{-\infty}^\infty \frac{ds}{2\pi}\, \log\det\big(1+g\,M(s)\big),
\end{aligned}
\end{align}
where $\det$ inside the integral is the determinant of the $3\times3$ matrix $1+g\,M(s)$.\footnote{For a matrix of convolution operators whose symbol is smooth, invertible and has winding number zero, this is the continuous analogue of Szegő's limit theorem, due to Kac and Widom \cite{Kac1954,Widom1974}; see also \cite{Bottcher:2006}. For the coupling $g$, the symbol $1+g\,M(s)$ satisfies these conditions. For $-g$, with the value $g = \frac1{2\pi}$ fixed by the monodromy below, the eigenvalues of $1-g\,M(0)$ are $\frac32,0,0$, so that $\det(1-g\,M(s)) \simeq \frac{\pi^2}2\,s^2$ has a double zero at $s=0$. This case is of Fisher-Hartwig type and not covered by the theorem, although $A(-g)$ remains finite; see the footnote after~\cref{eq:c1-exponent}.} Since the scale invariance extends down to $u=0$, this requires a cutoff $|u|\ge\delta$. The range of $\log|u|$ then runs from $\log\delta$ to $\log|\epsilon|^{1/3}$, and is split at $\log|t|$ into a part of length $\log\frac{|t|}{\delta}$ with the coupling $g$ and a part of length $\log\frac{|\epsilon|^{1/3}}{|t|}$ with the coupling $-g$. Hence, up to bounded terms,
\begin{align}
\begin{aligned}
    &\log\det(1+K_t) \simeq \log\frac{|t|}{\delta}\,A(g) + \log\frac{|\epsilon|^{1/3}}{|t|}\,A(-g), \\
    &\log\det(1+K_0) \simeq \log\frac{|\epsilon|^{1/3}}{\delta}\,A(g).
\end{aligned}
\end{align}

The dependence on the cutoff is the logarithmic divergence of \cite[\S4]{Hao:2024vlg}. It cancels in the normalised correlator, i.e.~in the ratio of the two determinants, which behaves as
\begin{equation}
    \frac{\Psi_+(z)}{\psi_+(z)\,\det(1+K_0)} \propto t^{\kappa(g)}, \qquad \kappa(g) = A(g) - A(-g).
\end{equation}
Evaluating the integrals gives
\begin{equation}\label{eq:c1-exponent}
    \kappa(g) = \frac3\pi\arcsin(\pi g) = \frac3\pi\arcsin(4\pi\mu),
\end{equation}
whose first-order term $12\mu$ is the coefficient of the logarithm contributed by a single charge.\footnote{We have evaluated the integrals numerically, and confirmed~\cref{eq:c1-exponent} by a direct discretisation of the Fredholm determinant~\eqref{eq:c1-fredholm} down to $|t| = 10^{-6}$, for several values of $g$. This also confirms the two steps that go beyond the theorem quoted above: that the transition region $|u|\sim|t|$ between the two intervals only contributes a term independent of $t$, and that the double zero of the symbol for the coupling $-g$ does not produce corrections that grow with $|\log|t||$; at $g = \frac1{2\pi}$, the exponent is $0.500000$ over four decades of $|t|$.} For the normalisation fixed by the monodromy, $|\mu| = \frac1{8\pi}$, this gives $\kappa = \frac3\pi\arcsin\frac12 = \frac12$, so that 
\begin{align}
\psi_+\propto(z-b_0)^{-1/4} = t^{-1/2}
\end{align}
is turned into a function that is regular at $b_0$, as the Airy functions are.\footnote{Trivial monodromy only fixes $|\mu|$. Since $\kappa(-g) = -\kappa(g)$, the sign of $\mu$ decides whether the exponent is shifted towards or away from the regular one; we have not tracked it through the conventions of this section.} The same holds for $\psi_-$, whose contraction with the screening charges has the same structure.
At $c=1$, the screening charges thus act as an exactly marginal deformation at the branch-point, which moves its twisted ground state to the vacuum, consistently with the resolution of the branch-points in \cite{Hao:2024vlg}, and the normalisation that makes the monodromy around $b_0$ trivial is precisely the one that makes the degenerate field regular at $b_0$.\footnote{Since $A(g) = \frac18$ for $g = \frac1{2\pi}$, the determinant $\det(1+K_0)$ scales with the cutoff as $\delta^{-1/8}$, i.e.~the branch-point acquires the scaling dimension $-\frac1{16}$ in the coordinate $z$. This reproduces the renormalisation of the network operator in \cite[(4.4)--(4.5)]{Hao:2024vlg}.}

For $c\neq1$, neither mechanism is available in this form: the jump is not a residue, which leads to the correction of \S\ref{subsubsec:parallel-transport}, and for $\beta<\frac13$, in particular for real $b$, the screening charges decouple from $b_0$ (\S\ref{subsubsec:twisted-sector}). A construction for $c\neq1$ therefore requires an additional ingredient at the branch-points that takes over the role of the marginal screening charges at $c=1$. Such an ingredient could move the state at $b_0$ to the vacuum, but it cannot remove the correction to the Stokes jump, which is determined by the local exponents at the crossing point.

\subsection{CFT-nonabelianisation}\label{subsec:CFT-nonab}

In \S\ref{subsec:globalFF} we proposed a global free-field representation of the Virasoro algebra with respect to any smooth covering $\Sigma \to C$, in two descriptions: in the \emph{common frame}, by a boson $\Phi$ whose derivative is continuous on~$\Sigma$, with the background charge entering through Jacobian factors of the flat metric $|\lambda|^2$; and in the \emph{own frames}, by the Liouville boson $\widetilde\varphi$ with background charges $\pm Q$ on the two sheets, intertwined by branch-cut defects $\mathbf{B}_\mathcal{R}$ supporting the R-matrix $\mathcal R_{1,2}$. In this section, we conjecture the existence of a \emph{CFT-nonabelianisation map}
\begin{align}
\psi^\text{CFT}_{\mathcal W}: \mathrm{CB}^\text{equiv}_{\text{Heis}}(\Sigma) \to \mathrm{CB}_{\text{Liou}}(C)
\end{align}
that builds Liouville conformal blocks on the base $C$ from this free-field construction on $\Sigma$, and generalises the construction of \cite{Hao:2024vlg} to $Q \neq 0$. The recipe, together with our expectations at each step, is as follows:

\begin{enumerate}
\item \emph{Choose a network and a frame.} We start with a spectral network $\mathcal{W}$ subordinate to a smooth covering $\Sigma \to C$. In the common frame, nothing else is needed. In the own frames, we also fix a trivialisation of the covering and insert the branch-cut defects~$\mathbf B_\mathcal R$. We expect the two frames to give the same result, which does not depend on the trivialisation.

\item \emph{Abelianise the vertex operators.} A Liouville primary on $C$ becomes a pair of Heisenberg vertex operators on $\Sigma$,
\begin{align}
    V_{\Delta_\alpha}(z) \rightsquigarrow e^{\alpha\widetilde\varphi}(z^{(1)})\otimes e^{(\alpha-Q)\widetilde\varphi}(z^{(2)}),
\end{align}
which in the common frame can be identified with the odd operator $e^{2p\Phi}$ of momentum $p=\alpha-\frac Q2$. The degenerate operator $V_{2,1}(z)$ becomes
\begin{align}
    V_{2,1}(z)\rightsquigarrow e^{-b\widetilde\varphi}(z^{(1)})\oplus e^{b\widetilde\varphi}(z^{(2)}),
\end{align}
which can be matched with the two lifts of $e^{-b\Phi}$, that are exchanged around a branch-point (see \S\ref{subsubsec:generic-vertex-ops}, \S\ref{subsubsec:degenerate-abelianisation}). For quantities in the Virasoro sector, the defects $\mathbf B_\mathcal R$ can be replaced by the more basic sheet-swapping defects $\mathbf B_\sigma$ (see \S\ref{sec:relation-abelianisations}).

\item \emph{Build a basis of Heisenberg blocks (\S\ref{subsubsec:equiv-heis-blocks}).} We construct a basis 
\begin{align}
\mathcal F^\text{Heis}_{\vec\alpha}\big(\prod_k V^\text{ab}_{\alpha_k}(z_k)\big)
\end{align}
of the space $\mathrm{CB}^\text{equiv}_{\text{Heis}}(\Sigma)$ of $SL(2,\mathbb{C})$-equivariant Heisenberg blocks, labelled by the internal momenta $\vec\alpha$ of the Liouville blocks that we want to reproduce. In contrast to the traditional free-field formalism, there is no restriction on the external or the internal momenta.

\item \emph{Insert the screening charges (\S\ref{subsubsec:abelianisation-spectral-networks} and \S\ref{sec:branch-points}).} We abelianise the screening charges to 
\begin{align}
\mathcal Q_{12}=\int_{w_{12}}\widetilde S_+^\text{ab}\,dz \quad \textrm{and} \quad \mathcal Q_{21}=\int_{w_{21}}\widetilde S_-^\text{ab}\,dz
\end{align}
along the lifts of the critical trajectories of $\mathcal W$ (in the common frame, every trajectory carries the same current $e^{2b\Phi}$), and insert them into the blocks through the network operator $E[\mathcal{W}]$, a product of path-ordered exponentials along the trajectories, see~\cref{eq:EW-def}. As in $\mathcal{W}$-nonabelianisation, we expect that this makes the monodromies around the branch-points on $C$ trivial (see \S\ref{sec:branch-points}). When the covering degenerates to a singular one, the integrand reduces to a Coulomb-gas integrand on the base, and the term of $E[\mathcal W]$ with the neutral number of screening charges on $12$-trajectories and none on $21$-trajectories is the matrix model partition function of \S\ref{sec:MM}.

\item \emph{Identify the resulting blocks (\S\ref{subsubsec:liouville-blocks} and \S\ref{subsubsec:GS-blocks}).} For spectral networks of FN-type, we expect the blocks to be the standard basis of Liouville conformal blocks on $C$.\footnote{We define Liouville conformal blocks as Virasoro conformal blocks normalised to include contributions from the (holomorphic part of) the 3-point functions \cite[\S3]{HollandsMurugesanI}.} For spectral networks of FG-type, we expect the construction to provide a definition of the Goncharov-Shen blocks proposed in \cite{goncharov2019quantum}.

\item \emph{Compare with the quantum torus (\S\ref{subsubsec:GS-blocks}).} The Heisenberg-Verlinde operators 
\begin{align}
X_\gamma=\exp\big(-b\oint_\gamma\partial\Phi\big)
\end{align}
act on the equivariant Heisenberg blocks. On the blocks of step~3 they act diagonally on pants cycles, with the Fenchel-Nielsen length coordinates as eigenvalues. For FN-type networks, the pants cycles can be chosen not to cross the screening contours, so that these eigenvalues persist after inserting $E[\mathcal W]$. For FG-type networks, by contrast, loops around punctures and pants cycles cross screening contours, and the $X_\gamma$ no longer act diagonally on the blocks of step~4 (\S\ref{subsubsec:GS-blocks}). We expect that they reproduce the quantum Fock-Goncharov coordinates of the network, so that spectral networks act as quantum charts on the space of conformal blocks. Furthermore, we expect that the Verlinde loop operators on the Liouville blocks are in agreement with $q$-nonabelianisation, in particular, that they are given by the Laurent polynomials in the $X_\gamma$ from \cite{Neitzke:2020jik, HollandsMurugesanI}.
\end{enumerate}

\subsubsection{Equivariant Heisenberg conformal blocks}\label{subsubsec:equiv-heis-blocks}

Let $\Sigma \to C$ be a smooth double covering. We define the equivariant Heisenberg conformal blocks in the common frame, as the correlation functions
\begin{equation} \label{eq:2n-point-correlation-global}
    \biggl \langle \prod_{k=1}^n V_{\alpha_k}^{\text{ab},\mathrm c}(z_k)  \biggr \rangle
\end{equation}
of the odd pairs~\eqref{eq:abelianisation-primary-common}. For generic vertex operators, the own frames, in the $\mathbf B_\mathcal R$-description, give the same Virasoro correlators, and so does the $\mathbf B_\sigma$-description, since the two are related by moving the defects $\mathbf D^\text{Liou}$ (\S\ref{sec:relation-abelianisations}).

Although free boson correlation functions on arbitrary $\Sigma$ do not admit expressions as simple as the genus-zero correlation functions~\eqref{eq:free-boson-correlation-fn}, they can be evaluated exactly through the Euclidean path integral
\begin{equation}
    \biggl \langle \prod_{k=1}^n  V_{\alpha_k}^{\text{ab},\mathrm c}(z_k)  \biggr \rangle = \int [D\widetilde \varphi]\, e^{-S[\widetilde \varphi]}  \prod_{k=1}^n  V_{\alpha_k}^{\text{ab},\mathrm c}(z_k) \label{eq:free-boson-path-integral}
\end{equation}
for the odd boson $\widetilde \varphi$ on $\Sigma$. In the own frames, the action
\begin{equation}
    S[\widetilde \varphi] = \frac 1 {8\pi} \int_\Sigma d^2 \widetilde z\, \sqrt{\widehat{g}} \left(\widehat{g}^{\mu \nu}\,\partial_\mu \widetilde \varphi \,\partial_\nu \widetilde \varphi + Q(\widetilde z)\, \widehat{R}\, \widetilde\varphi \right), \qquad Q(\widetilde z) = \begin{cases}
        + \,Q & \text{ on sheet } 1, \\
        - \,Q & \text{ on sheet } 2,
    \end{cases} \label{eq:free-boson-action-cover}
\end{equation}
is the action~\eqref{eq:free-boson-action-C} on the base, lifted with a sheet-dependent background charge: since $\widetilde\varphi$ and $Q(\widetilde z)$ both change sign between the sheets, both terms receive equal contributions from the two sheets, which the prefactor $\frac1{8\pi}$ compensates. The net background charge on~$\Sigma$ vanishes. In the common frame, which we use, the background charge couples instead to the curvature of the metric $|\lambda|^2$, which is the origin of the Jacobian factors~\eqref{eq:jacobian-factor}.

On a smooth covering, $\widetilde\varphi^{\mathrm c}$ has no zero mode (\S\ref{subsec:globalFF}), so that, unlike on a singular covering \cite[\S5]{Kapec:2020xaj}, there is \emph{no} momentum conservation constraint on the vertex operator insertions.

\begin{remark}
    Inserting copies of the stress-energy tensor $T_\text{Vir}^\text{ab}(z_i)$ into~\cref{eq:2n-point-correlation-global}, for instance to compute correlation functions of descendants, amounts to the path integral
    \begin{equation}
        \int [D\widetilde \varphi]\, e^{-S[\widetilde \varphi]}  \prod_{k=1}^n  V_{\alpha_k}^{\text{ab},\mathrm c}(z_k) \prod_{i=1}^m T_\text{Vir}^\text{ab}(z_i).
    \end{equation}
\end{remark}

Finally, we count the free parameters of the equivariant Heisenberg blocks. The free boson with background charge depends on two pieces of data on $\Sigma$: its complex structure, and, through the coupling of the background charge to the curvature, a metric in the conformal class. Both are provided by the quadratic differential $\phi_2$. On the one hand, $\Sigma$ is the spectral cover $y^2 = \phi_2(z)$, so that its complex structure is determined by $\phi_2$; conversely, $\phi_2 = \lambda^2$ is determined by $\Sigma$ together with the tautological 1-form $\lambda$. On the other hand, $\lambda$ defines the flat metric $\widehat g_\lambda = \lambda\otimes\overline\lambda$ on $\Sigma$, with conical singularities at the branch-points, and this is the metric to which the background charge couples in the common frame. The parameters of the blocks are therefore those of $\phi_2$.

The singular parts of $\phi_2$ at the punctures are fixed by the external momenta, since the residues of $\lambda$ at the lifts of $z_k$ are $\pm\frac12\epsilon\,m_k = \pm\hbar p_k$, in terms of the masses $m_k$. The remaining freedom is the space of meromorphic quadratic differentials on $C$ with double poles of fixed leading coefficients at the $n$ punctures, an affine space of dimension $(3g-3+2n) - n = 3g-3+n$. This is the Coulomb branch of the corresponding 4d $\mathcal N=2$ $SU(2)$ theory of class S, whose dimension equals the number of Liouville internal momenta, in agreement with the AGT correspondence.

These $3g-3+n$ parameters are fixed by the internal momenta. In terms of the free field, the internal momentum $p$ of a pants cycle is the period of $\partial\widetilde\varphi^{\mathrm c}$ along its odd lift, divided by $2\pi i$, as follows from the residue computation in \S\ref{sec:HV-operators}. Semi-classically, $\partial\widetilde\varphi^{\mathrm c}$ is replaced by its classical value $\lambda_z$ (cf.~\cref{eq:chi-semiclassical}), so that $b p$ is the period of $\lambda$ along the lift of the pants cycle divided by $2\pi i$, including the punctures it encloses. Since the periods of $\lambda$ along a set of pants cycles are local coordinates on the Coulomb branch, the internal momenta determine $\phi_2$, and with it both the cover $\Sigma$ and the metric $\widehat g_\lambda$. Denoting all internal momenta collectively by $\vec \alpha$, a basis of equivariant Heisenberg blocks is therefore
\begin{equation}
    \mathcal F^\text{Heis}_{\vec \alpha} \big(~ \prod_{k=1}^n V_{\alpha_k}^{\text{ab},\mathrm c}(z_k) \big) =  \biggl \langle \prod_{k=1}^n  V_{\alpha_k}^{\text{ab},\mathrm c}(z_k)  \biggr \rangle_{\vec \alpha}, \label{eq:eq-basis-heis-blocks}
\end{equation}
where the correlation function is evaluated on the cover $\Sigma$ with the metric $\widehat g_\lambda$ determined by $\vec\alpha$, in the sector of internal momenta $\vec\alpha$. Inserting the network operator~\eqref{eq:EW-def} of \S\ref{subsubsec:introducing-screening}, we obtain the screened blocks
\begin{equation}
    \mathcal F^\text{Heis}_{\vec \alpha, E[\mathcal W]} =  \biggl \langle \prod_{k=1}^n  V_{\alpha_k}^{\text{ab},\mathrm c}(z_k) \,E[\mathcal W] \biggr \rangle_{\vec \alpha} .\label{eq:Heis-block-EW}
\end{equation}

\subsubsection{Liouville conformal blocks}\label{subsubsec:liouville-blocks}

If we apply the CFT-nonabelianisation map~$\psi^\text{CFT}_{\mathcal{W}_\text{FN}}$ to the basis of equivariant Heisenberg blocks
\begin{equation}
    \mathcal{F}^\text{Heis}_{\Sigma,\, E[\mathcal W], \,\vec{\alpha}}\, ,  \label{eq:Heis-basis-FN}
\end{equation}
we expect to recover the basis of Liouville conformal blocks $\mathcal{F}^\text{Liou}_{C,\vec{\alpha}}$. This conjecture is supported by two analytic results: free-field correlators with screening charges along FN-type contours behave like correlators with closed contours (\cref{subsubsec:Ward-open-contours}), and the Heisenberg-Verlinde operators act diagonally on pants cycles, with the Fenchel-Nielsen length coordinates as eigenvalues (\S\ref{sec:HV-operators}).

To reproduce a Liouville block $\mathcal{F}^\text{Liou}_{C, \vec{\alpha}}$ with respect to a given pants decomposition of~$C$, we fix an FN-type spectral network $\mathcal{W}_\text{FN}$ relative to the pants decomposition, defined with respect to a double covering $\Sigma \to C$, and work either in the common frame or in the $\mathbf B_\mathcal R$-description.  As in $\mathcal W$-abelianisation, we expect CFT-nonabelianisation with respect to FN-type networks to commute with the gluing of gauged 3-spheres, since the internal momenta are carried by the odd periods along the gluing cycles, and the screening charges along FN-type contours are intertwiners of the Virasoro algebra, so that the blocks factorise through the Virasoro modules of the internal channels (\S\ref{subsubsec:Ward-open-contours}). It therefore suffices to verify the proposal for the gauged 3-sphere.

For the 3-punctured sphere, the spectral cover $\Sigma$ has genus zero, and the equivariant Heisenberg blocks are explicit, given by~\cref{eq:self-image} with the Jacobian factors of the screening currents. The free-field integral can therefore be written down as in~\cref{eq:two-beta-mm-eigenvalues}. We conjecture that it reproduces the Liouville correlator
\begin{align}
\begin{aligned}\label{eq:Liou-block-gFF}
&\mathcal{F}^\text{Liou}(\alpha_0,\alpha_1,\alpha_\infty)
= \\
& \sqrt{\frac{ \left( - \gamma(b^2) \, b^{2-2 b^2} \right)^{(Q-\alpha_0-\alpha_1-\alpha_\infty)/b }  \Upsilon_b \left( 2 \alpha_0 \right) \Upsilon_b \left( 2 \alpha_1 \right) \Upsilon_b \left( 2 \alpha_\infty \right) \Upsilon'_b \left( 0 \right) }{\Upsilon_b \left(-\alpha_0+ \alpha_1 + \alpha_\infty \right)\Upsilon_b \left( \alpha_0 - \alpha_1 + \alpha_\infty \right)\Upsilon_b \left( \alpha_0+ \alpha_1 - \alpha_\infty \right) \Upsilon_b \left( \alpha_0+ \alpha_1 + \alpha_\infty - Q \right)  }},
\end{aligned}
\end{align}
the analytic continuation to $\Re(b)>0$ of~\cref{eq:ZMM-3pt-FN}, which we obtained through matrix-model techniques, up to momentum-independent factors that the singular network does not determine (\cref{rem:ordered-vs-analytic}). One would not expect the singular matrix-model integral itself to be symmetric under permutations of the $\alpha_k$, since it is computed with respect to a degenerate FN-network that is not symmetric. The CFT-nonabelianisation map, by contrast, is defined with respect to a symmetric network, and~\cref{eq:Liou-block-gFF} is the simplest symmetric extension of the singular matrix-model result.

\paragraph{Example: the four-punctured sphere.} The four-punctured sphere is the simplest case with an internal momentum, i.e.~with a pants cycle on which the Heisenberg-Verlinde operators act diagonally. It is therefore the first case in which the Fenchel-Nielsen structure of the blocks can be tested against Virasoro blocks with a non-trivial internal channel. We first describe what we compute on both sides, and then compare them order by order in $L$  in the limit of large momenta $p_k = L\hat p_k$ at fixed $b$.

\emph{Setup.} The spectral cover is the torus $\Sigma$: $y^2 = \phi_2(z)\prod_k(z-z_k)^2$, with Abel map $v$, normalised by $\oint_A dv = 1$, and modulus $\tau$. For points $P, P'$ of $\Sigma$, we use the prime form written in the base coordinate $z$,
\begin{align}
    E(P,P') = \frac{\theta_1\big(v(P)-v(P')\,|\,\tau\big)}{\theta_1'(0|\tau)\sqrt{v'(P)\,v'(P')}},\qquad v' = \frac{dv}{dz},
\end{align}
where $v(P)$ and $v'(P)$ depend on the lift of $z(P)$. We take the base point of the Abel map at a ramification point, so that the deck involution acts as $v\mapsto -v$, modulo the lattice $\mathbb Z+\tau\mathbb Z$. We write $v_k = v(z_k^+)$, so that $v(z_k^-) = -v_k$. We normalise $\lambda$ to have the residues $\pm b p_k$ at $z_k^\pm$ and work in the common frame.\footnote{At leading order in $L$, the results do not depend on the value of $b$ at fixed masses $m_k = b\,p_k$; we have confirmed this by repeating the shift-ratio test of \S\ref{subsubsec:GS-blocks} at imaginary and complex $b$. The dependence on $b$, and with it the distinction between the regimes $\beta<0$ and $\beta>0$, only enters through collisions of screening charges and their coupling to the branch-points (\S\ref{subsubsec:twisted-sector}).}

\emph{The Virasoro side.} At order $L^2$, the Virasoro block is determined by $\phi_2$. Its double-pole coefficients are fixed by the momenta, and its simple-pole coefficients are the accessory parameters $c_k = \partial_{z_k}\log Z\big|_{L^2}$,
\begin{align}
    \phi_2(z) = \sum_k\Big[\frac{\delta_k}{(z-z_k)^2} + \frac{c_k}{z-z_k}\Big].
\end{align}
Regularity at $z=\infty$ fixes three of the $c_k$; the remaining one is fixed by prescribing the A-period of $\lambda$, which determines the internal channel. The one-loop term, at order $L^0$, is discussed below.

\emph{The Heisenberg side.} The equivariant Heisenberg block~\eqref{eq:eq-basis-heis-blocks} is the Gaussian correlator of the odd boson on $\Sigma$, with the charges $\pm p_k$ at $z_k^\pm$, in the sector in which the zero mode of the odd boson around the A-cycle has momentum $p$. We read off $p$ from the holomorphic part of $\lambda$: writing $\lambda$ as a sum of differentials of the third kind with residues $\pm bp_k$ at $z_k^\pm$, built from $\partial_v\log\theta_1$, plus a multiple of the holomorphic differential, we define $p$ by setting this multiple equal to $2\pi i b p dv$. The block is then
\begin{align}\label{eq:heis-block-4pt}
\begin{aligned}
    \log\mathcal F^\text{Heis} &= -\sum_k\Delta_{\alpha_k}\log E(z_k^+,z_k^-) - \sum_{k<l}p_kp_l\log\frac{E(z_k^+,z_l^+)\,E(z_k^-,z_l^-)}{E(z_k^+,z_l^-)\,E(z_k^-,z_l^+)} \\
    &\quad - i\pi\tau\,p^2 - 4\pi i\,p\sum_kp_k\,v_k .
    \end{aligned}
\end{align}
The first sum contains the self-energies of the punctures, with the full weights $\Delta_{\alpha_k} = \frac{Q^2}4-p_k^2$; it is the only place where the background charge enters. The second sum contains the contractions of the odd charges between different punctures. The last two terms are the zero-mode factor of the internal channel. They make the block covariant under moving a puncture around the B-cycle: using $\theta_1(u+\tau|\tau) = -e^{-i\pi\tau-2\pi iu}\theta_1(u|\tau)$, one checks that the order-$L^2$ part of~\cref{eq:heis-block-4pt} is invariant under $v_k\to v_k+\tau$ together with $p\to p-2p_k$. That is, moving $z_k$ around the B-cycle shifts the internal momentum by twice its odd charge.\footnote{This is the analogue, for the heavy charge of a puncture, of the action of the Heisenberg-Verlinde operator~$X_B$, which shifts the internal momentum by transporting the charge of the degenerate field around the B-cycle (see \cref{eq:HV-commutator}).}

\emph{Classical order, $L^2$.} At this order, all terms of~\cref{eq:heis-block-4pt} contribute except the $\frac{Q^2}4$ in $\Delta_{\alpha_k}$. We test three relations.
\begin{itemize}
    \item \emph{Classical block.} The derivatives $\partial_{z_k}$ of the order-$L^2$ part of~\cref{eq:heis-block-4pt} equal the accessory parameters $c_k$ at all four punctures, to a relative accuracy of $10^{-5}$.
    \item \emph{Degenerate field.} Adding the degenerate field~\eqref{eq:abelianisation-degenerate-common}, with its self-image factor, its contractions with the punctures, its coupling to the zero mode, and the Jacobian factor $\lambda^{-bQ/2}$, we apply the BPZ equation, including the derivative with respect to~$z_3$. The residual, relative to the largest term, decreases as $L^{-2}$.
  \item \emph{Screening charges.} The four-point comparison does not involve screening charges, but we can check their local structure. In~\cref{eq:heis-block-4pt}, a screening current at a point $y$ of a trajectory contributes like a further insertion on the canonical lift of $y$: its contractions with the punctures and its coupling to the zero mode give the classical exponential, and the remaining factor is the product of the self-image factor $E(y^+,y^-)^{b^2}$ with the Jacobian factor $\lambda(y)^{bQ}$ of the even part. On each trajectory of the network, near each of the four branch-points, this remaining factor vanishes as $(y-b_0)^{(1+3b^2)/2}$, which matches the Airy model of \S\ref{subsubsec:airy-model}. The local behaviour of the screening charges at a branch-point is thus independent of the global geometry.\footnote{Since the pair factors between screening charges near a branch-point are invariant under rescaling the local coordinate, up to a constant, the same local behaviour holds for the full network operator when $\beta<\frac13$. At $c=1$, by contrast, the charges are marginal and their collective effect resolves the twist field (\S\ref{subsubsec:c1}).}
\end{itemize}

\emph{One loop, $L^0$.} On the Virasoro side, the one-loop term is the genus-one free energy of the spectral curve, $F^{(0,1)} + Q^2\,F^{(1,0)}$. In our normalisation it reads\footnote{This parallels known genus-one free energy expressions for hyperelliptic spectral curves in \(\Omega \)-deformed Seiberg--Witten theories (see, e.g.~\cite[eq.~(7.5)]{Eynard:2004mh},~\cite[eq.~(3.9)]{Krefl:2010fm}, and~\cite[eq.~(2.7)]{Huang:2010kf}).}
\begin{equation}\label{eq:oneloop-local} 
F^{(1)} = -\frac{1}{2}\log\frac{da}{du}  + \frac{b^2 + b^{-2}}{24}\sum_{r} \log A_r^2  - 6\log \mathrm{lead} + \mathrm{const.}, 
\end{equation}  
where $a$ is the A-period of $\lambda$, $u$ the accessory parameter of $z_3$, $\lambda_z\simeq A_r(z-b_r)^{1/2}$ at the branch-points, and $\lambda_z\simeq\sqrt{\mathrm{lead}}\,z^{-2}$ at the regular point $z=\infty$. Here $\sum_r\log A_r^2$ plays the role of the discriminant, and the last term is a frame factor.\footnote{We derive~\cref{eq:oneloop-local} from the quantum A-period condition in \cref{sec:app-oneloop}. The derivation also shows where the background charge enters: the double poles $\frac{Q^2}4(z-z_k)^{-2}$ of the weights at the punctures are cancelled by those of the Schwarzian of the flat coordinate, so that the $Q^2$ part of~\cref{eq:oneloop-local} arises from the branch-points, through the double poles $-\frac5{16}(z-b_r)^{-2}$ of \S\ref{subsubsec:twisted-sector}.}

On the Heisenberg side, with the even part $\chi$ treated classically through the Jacobian factors, only the $\frac{Q^2}4$ in the self-energies of~\cref{eq:heis-block-4pt} remains. The difference
\begin{align}\label{eq:oneloop-missing}
\begin{aligned}
    &\log Z - \log\mathcal F^\text{Heis}\big|_{L^0} = \\
    & = -\frac12\log\frac{da}{du} + \frac{b^2+b^{-2}}{24}\Big[\sum_r\log A_r^2 - 6\log\mathrm{lead}\Big] + \frac{Q^2}4\sum_k\log E(z_k^+,z_k^-) + \text{const}
\end{aligned}
\end{align}
is therefore what the construction must still supply at one loop. We have not determined which ingredient produces it. Candidates are the network operator $E[\mathcal W]$, the state at the branch-points, and the quantum corrections of the even part that we have neglected. For a complete construction, this difference would be independent of the positions of the punctures, up to normalisations that depend only on the momenta; its dependence on the $z_k$, through $\frac{da}{du}$, the coefficients $A_r$ and the prime forms, therefore measures what the construction must still supply at one loop.

\subsubsection{Exact WKB and Goncharov-Shen blocks}\label{subsubsec:GS-blocks}

If we apply the CFT-nonabelianisation map~$\psi^\text{CFT}_\mathcal{W}$ to a spectral network of FG-type, the resulting conformal block is defined with respect to an ideal triangulation of $C$, and is therefore a candidate for the generalisation by Goncharov and Shen of conformal blocks dual to ideal triangulations~\cite{goncharov2019quantum}. 
These FG-type blocks satisfy the Ward identities, but their open screening contours end on the punctures, where the screening charges are not intertwiners of the Virasoro algebra (\S\ref{subsubsec:Ward-open-contours}). We therefore do not expect them to be glued like FN-type blocks, by factorisation through the Virasoro modules of the internal channels.
Relatedly, the quantum FG coordinates $X_\gamma^\text{FG}$ are compatible with the FG-network: since trajectories end on the punctures, loops around punctures and pants cycles cross screening contours, so that Verlinde operators around them are no longer diagonal, and there is no notion of a Liouville momentum.

\begin{figure}[h]
   \centering
  \includegraphics[width=0.3\linewidth]{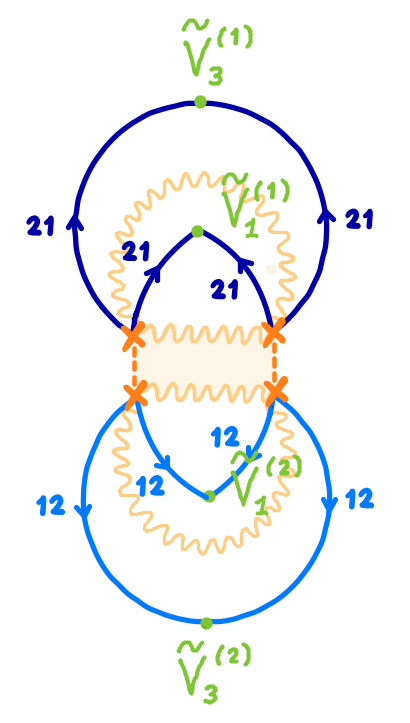}
  \caption{Front view of the double cover of the 3-punctured sphere with respect to the symmetric FG-type network. The global free-field representation on the cover (in the common frame) is defined by inserting abelianised vertex operators~$\widetilde{V}^{(i)}_k$ at the lifts of the three punctures, and by inserting the screening charges through $E[\mathcal W]$. (The vertex operators~$\widetilde{V}^{(i)}_2$ are inserted on the back and not visible in this perspective.)}\label{fig:GS-global-free-field}
\end{figure}

On the 3-punctured sphere, the topology of an FG-network depends on the momenta. We parametrise large momenta as $\alpha_k = \frac Q2 \mp L P_k$ and work in the common frame, with $\lambda$ normalised to have the residues $\pm b\,p_k = \pm\frac12 m_k$, as for the four-punctured sphere.

\paragraph{Big-puncture topology.} For $P_\infty > P_0+P_1$, the puncture at $\infty$ receives four trajectories and the other two receive one each.  For this network topology, we conjecture that the Goncharov-Shen block is proportional to
\begin{align}
\begin{aligned}\label{eq:GS-block}
 \mathcal{F}^{\text{GS}}_\text{big}(\alpha_0,\alpha_1,\alpha_\infty) \sim
 & ~ \frac{\Gamma_b \left( - \alpha_0+ \alpha_1+\alpha_\infty  \right) \Gamma_b \left(   \alpha_0 -\alpha_1+\alpha_\infty \right) }{\Gamma_b \left( Q - 2\alpha_0 \right) \Gamma_b \left( Q - 2\alpha_1 \right)} \,\times \\
 \qquad & \frac {\Gamma_b \left( Q - \alpha_0 - \alpha_1 +\alpha_\infty \right) \Gamma_b \left(  \alpha_0 + \alpha_1 +\alpha_\infty - Q \right) }{\Gamma_b \left( 2 \alpha_\infty \right)},
\end{aligned}
\end{align}
the analytic continuation to $\Re(b)>0$ of~\cref{eq:3-FG-block1}, which we computed with the singular network. Unlike the Liouville block~\eqref{eq:Liou-block-gFF}, which is invariant under $\alpha_k \mapsto Q-\alpha_k$ up to the reflection amplitude, since $\Upsilon_b(Q-x) = \Upsilon_b(x)$, the Goncharov-Shen blocks are not, since the Barnes gamma-function $\Gamma_b$ has no such symmetry. The identification of the momenta, and hence the topology of the network, therefore matters.

To test~\cref{eq:GS-block} against the global free-field construction, we expand both at large $L$. On the Goncharov-Shen side, all arguments of the $\Gamma_b$-functions are of order $L$ with positive coefficients, so that they are free of poles, and the asymptotics of $\Gamma_b$ gives
\begin{align}\label{eq:GS-large-L}
\begin{aligned}
\log \mathcal F^\text{GS}_\text{big} &= \log C_\text{ab} + \sum_k \Big(Q\,p_k+\tfrac{7Q^2+1}{12}\Big)\log|b\,p_k| \\
& \quad - \tfrac{4Q^2+1}{12}\log|D| + (\text{linear in }\alpha_k) + O(1/L).
\end{aligned}
\end{align}
Here $C_\text{ab}$ is the prime-form correlator~\eqref{eq:self-image}, i.e.~the equivariant Heisenberg block of the three-punctured sphere, and $D$ is the discriminant of the numerator of~$\phi_2$. We have written~\cref{eq:GS-large-L} so that it separates what the free-field construction reproduces from what it does not.
\begin{itemize}
    \item \emph{Order $L^2$.} The order-$L^2$ part of $\log\mathcal F^\text{GS}_\text{big}$ is entirely contained in $\log C_\text{ab}$: the Heisenberg block reproduces the Goncharov-Shen block at leading order.
    \item \emph{Order $L\log L$.} The terms $Q p_k\log|b p_k|$ are reproduced by the Jacobian factors~\eqref{eq:jacobian-factor} at the punctures, which are regularised there by the residues $\pm b p_k$ of $\lambda$.
    \item \emph{Order $\log L$.} The remaining logarithms, with the exponents $\frac{7Q^2+1}{12}$ at the punctures and $-\frac{4Q^2+1}{12}$ for the discriminant, are not contained in the Heisenberg block. Their $Q$-independent parts $\pm\frac1{12}$ have the form of the chiral Weyl anomaly of the odd boson, while their $Q^2$-parts are, as for the four-punctured sphere, part of what the construction must still supply; in particular, the discriminant of the spectral curve appears again (cf.~\cref{eq:oneloop-missing}).
\end{itemize}
The degenerate field allows a test beyond these normalisations, which is sensitive to the orientation of the network.
\begin{itemize}
 \item \emph{Degenerate field.} The abelianised degenerate correlator reproduces the exact hypergeometric connection coefficients through $O(L^{-1})$. It also tests the normalisation of the blocks: as the degenerate field approaches $z_k$, the Virasoro correlator is a sum of two fusion channels, $C_\mp(x-z_k)^{\rho_\mp}\mathcal F(\alpha_k\mp\frac b2)$, with fusion coefficients $C_\mp$ that depend only on $\alpha_k$. In the abelianised correlator, the two channels are the two lifts of the degenerate field, and the coefficients of the powers $(x-z_k)^{\rho_\mp}$ on the two lifts are its normalisations in the two channels. Since~\cref{eq:GS-block} is only defined up to factors exponential in the momenta, and $C_\mp$ depend only on $\alpha_k$, we compare the two ratios up to such factors, and find agreement up to $O(L^{-1})$.
 \item \emph{Discriminating tests.} The test is sensitive to both sides of the comparison. Reversing the orientation of the network exchanges the two lifts of each puncture, i.e.~the two fusion channels, and therefore inverts the ratio of the normalisations; the test then fails. It also fails if we replace the Goncharov-Shen block by the DOZZ structure constant, i.e.~compare the same normalisations with the shift ratio of the DOZZ formula. This is as expected, since the DOZZ formula belongs to the FN-type network: it contains $\Gamma_b$-functions at large negative arguments and oscillates at real momenta, whereas the abelianised normalisations are smooth there.
\end{itemize}

\paragraph{Symmetric topology.} As a second example, when the momenta satisfy the triangle inequalities, all three punctures are equivalent, each receiving two trajectories (\cref{fig:GS-global-free-field}). The free-field side is given by the same expressions as before, with the odd charges $p_k = LP_k$ at the lifts at which $\lambda$ has the residues $+b\,p_k$. What changes is the identification with the Liouville momenta: since all punctures are now equivalent, none of them carries the reflected momentum, and $\alpha_k = \frac Q2 - LP_k$ for all three punctures. Since the Goncharov-Shen blocks are not invariant under $\alpha_\infty\mapsto Q-\alpha_\infty$, this leads to a different block, for which we propose
\begin{align}\label{eq:GS-block-sym}
\begin{aligned}
\mathcal F^\text{GS}_\text{sym}(\alpha_0,\alpha_1,\alpha_\infty) \sim & \frac{\Gamma_b(2Q-\alpha_0-\alpha_1-\alpha_\infty)\,\Gamma_b(Q+\alpha_0-\alpha_1-\alpha_\infty)}{\Gamma_b(Q-2\alpha_0)\,\Gamma_b(Q-2\alpha_1)} \times \\ &
\frac{\Gamma_b(Q-\alpha_0+\alpha_1-\alpha_\infty)\, \Gamma_b(Q-\alpha_0-\alpha_1+\alpha_\infty)}{\Gamma_b(Q-2\alpha_\infty)}.
\end{aligned}
\end{align}
The tests are the same as for the big-puncture topology, now with the identification corresponding to the symmetric topology.
\begin{itemize}
    \item \emph{Poles.} Its arguments are positive, i.e.~free of poles, exactly when the triangle inequalities hold.
    \item \emph{Large-$L$ structure.} Its large-$L$ asymptotics has the form~\eqref{eq:GS-large-L}, with $\mathcal F^\text{GS}_\text{big}$ replaced by $\mathcal F^\text{GS}_\text{sym}$.
    \item \emph{Degenerate field.} It passes the same shift-ratio test, and the test fails for the reversed orientation.
\end{itemize}

\paragraph{Near the degeneration.} The tests above are large-$L$ tests, in which the abelian normalisations reproduce the Goncharov-Shen block up to $O(L^{-1})$. There is, however, one regime in which the abelian normalisations differ from the exact result already at order one. As $P_\infty$ decreases towards $P_0+P_1$, the big-puncture network approaches the singular network in the middle of \cref{fig:MM-3pt-contours}, in which the trajectories from $z_0$ and $z_1$ meet at a double point, and a neck forms between the two branch-points. The odd momentum through the neck, $\nu = bL(P_\infty - P_0 - P_1)$, is then of order one even though $L$ is large.

In this regime, the connection coefficient between the Frobenius bases of the degenerate field at $z_0$ and $z_1$, which follows exactly from the BPZ equation, equals the abelian normalisation times
\begin{equation}\label{eq:neck-factor}
    |2\cos\pi\nu|\, \frac{\Gamma(\frac12+\nu)}{\sqrt{2\pi}\,\nu^\nu e^{-\nu}} = \frac{\sqrt{2\pi}}{|\Gamma(\frac12-\nu)|}\, \nu^{-\nu}e^{\nu},
\end{equation}
where the two forms agree by $\Gamma(\frac12+\nu)\Gamma(\frac12-\nu) = \pi/\cos\pi\nu$. The exact coefficient is fixed by the BPZ equation alone; what depends on the network is the abelian approximation to it. For large $\nu$, the factor $\Gamma(\frac12+\nu)/(\sqrt{2\pi}\,\nu^\nu e^{-\nu})$ tends to $1$ by Stirling's formula, and the abelian normalisation is recovered up to the factor $2\cos\pi\nu$. This factor, $2\cos\pi\nu = e^{i\pi\nu}+e^{-i\pi\nu}$, is a coherent sum of two contributions of equal weight: the direct connection on sheet~1, and the detour through the second sheet around the neck, i.e.~the two resolutions of the nearby singular network. A construction based on a single network with fixed lifts contains only one of them. Near a degeneration of the network, both resolutions thus contribute with equal weight, and providing the second one is a role we expect for the network operator $E[\mathcal W]$.

\paragraph{Relation to Borel resummation.} Parallel to the semi-classical case, we conjecture that Goncharov-Shen blocks are related to Liouville blocks by Borel resummation. A Liouville block, defined with respect to an FN-network $\mathcal W^{\vartheta_\text{FN}}(\phi_2)$, has an asymptotic expansion in $\hbar$. Its Borel sum in a direction $\vartheta$ should produce the Goncharov-Shen block defined with respect to the spectral network $\mathcal W^\vartheta(\phi_2)$. In this picture, the Stokes directions of the Borel transform are the phases at which $\mathcal W^\vartheta$ undergoes flips, and the lateral Borel sums on either side of such a direction are related by the quantum dilogarithm transformation of \S\ref{sec:quantum-charts}, as in the matrix-model computation of \S\ref{sec:flips}. This is consistent with the results of \cite{Alim:2021mhp, Grassi:2022zuk} for the semi-classical limit.

\appendix
\crefalias{section}{appendix}

\section*{\texorpdfstring{\Huge Appendix}{Appendix}}

\section{Selberg-type integrals}\label{sec:Selberg-integrals}

\paragraph{Beta function}

Start from the product of two Gamma functions,
\begin{align}
\begin{aligned}
\Gamma(\alpha_1)\Gamma(\alpha_2) &= \int_{0}^{\infty} u^{\,\alpha_1-1} e^{-u}\,du \;
                     \int_{0}^{\infty} v^{\,\alpha_2-1} e^{-v}\,dv \\
&= \int_{0}^{\infty}\!\!\int_{0}^{\infty}
    u^{\,\alpha_1-1} v^{\,\alpha_2-1} e^{-(u+v)}\,du\,dv,
\end{aligned}
\end{align}
which is defined when $\Re(\alpha_1)>0$ as well as $\Re(\alpha_2)>0$. Change variables to
\begin{align}
\begin{aligned}
u &= t z , \\
v &= t(1-z),
\end{aligned}
\end{align}
for $t \in (0,\infty)$ and $z \in (0,1)$.
The Jacobian is
\begin{align}
\left|\frac{\partial(u,v)}{\partial(z,t)}\right| = t,
\end{align}
so that
\begin{align}
\begin{aligned}
\Gamma(\alpha_1)\Gamma(\alpha_2)
= \int_{0}^{\infty}\!\!\int_{0}^{1}
   (t z)^{\,\alpha_1-1} \,(t(1-z))^{\,\alpha_2-1} \, e^{-t}\, t \, dz\,dt \\
= \int_{0}^{\infty} e^{-t} t^{\,\alpha_1+\alpha_2-1}\,dt
   \int_{0}^{1} z^{\,\alpha_1-1}(1-z)^{\,\alpha_2-1}\,dz.
\end{aligned}
\end{align}
Since the \(t\)-integral is equal to gamma-function \(\Gamma(\alpha_1+\alpha_2)\) and 
the \(z\)-integral is equal to the beta function \(B(\alpha_1,\alpha_2)\), we conclude that
\begin{align}
B(\alpha_1,\alpha_2) = \frac{ \Gamma(\alpha_1) \Gamma(\alpha_2)}{ \Gamma(\alpha_1+\alpha_2)}.
\end{align}

\paragraph{Pochhammer contour}

\begin{figure}[h]
    \centering
    \includegraphics[width=0.5\linewidth]{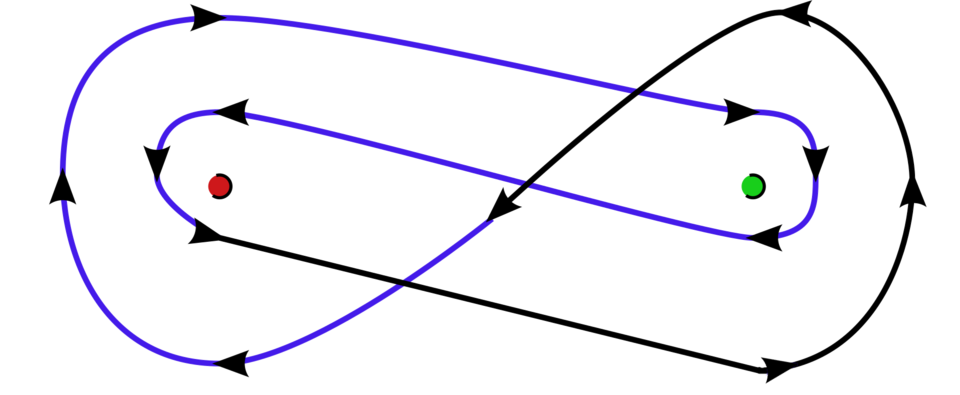}
    \caption{A Pochhammer contour starts above the singularity at $z=1$, winds clockwise around $z=0$, then clockwise around $z=1$, then counter-clockwise around $z=0$, and finally counter-clockwise around $z=1$.  }
    \label{fig:pochhammer}
\end{figure}

Consider the beta-type integral 
\begin{align}\label{eq:Pochhammer-beta}
     \int_C z^{\,\alpha_1-1}(1-z)^{\,\alpha_2-1}\,dz
\end{align}
along the Pochhammer contour $C$, as illustrated in Fig.~\ref{fig:pochhammer}. Choose the branch-cuts of the functions $z^{\alpha_1-1}$ and $(1-z)^{\alpha_2-1}$ running from $(-\infty,0)$ and $(1,\infty)$, respectively, and assume principal values of both functions at the base-point of $C$. The two branch-cuts split the full contour into four strands. The integrals along these four strands are related by simple monodromy factors. For instance, if we denote the integral along the base strand, which contains the base-point with $I_1$, then the integral $I_3$ along the third strand in the sequence is given by 
\begin{align}
    I_3 = e^{2 \pi i (\alpha_1+\alpha_2)} I_1. 
\end{align}
In total, we find that
\begin{align}\label{eq:Pochhammer-integral}
     \int_C z^{\,\alpha_1-1}(1-z)^{\,\alpha_2-1}\,dz = \left(1-e^{2 \pi i \alpha_1}\right)\left(1-e^{2 \pi i \alpha_2} \right) B(\alpha_1,\alpha_2).
\end{align}
Since the Pochhammer contour is compact and stays away from  the singularities, the Pochhammer integral~\eqref{eq:Pochhammer-beta} converges for any values of $\alpha_1$ and $\alpha_2$. The Pochhammer integral therefore gives an analytic continuation of the beta function.

\paragraph{Imaginary axis beta function}

Suppose that we deform the Pochhammer contour into two long vertical strands that run in between the branch-points at $z=0$ and $z=1$, from $c- i R$ to $c+i R$ with $0 < c <1$, and four large semi-circles of radius $R$, on either side of the vertical strands. Also, suppose that 
\begin{align}
    \textrm{Re}(\alpha_1+\alpha_2-1)<0.
\end{align}
When $R \to \infty$ the integrals along the large semi-circles tend to 0, and we find that 
\begin{align}
       \int_C z^{\,\alpha_1-1}(1-z)^{\,\alpha_2-1}\,dz = \left(e^{2 \pi i (\alpha_1+\alpha_2)} -1 \right) \int_{c- i \infty}^{c + i \infty} z^{\,\alpha_1-1}(1-z)^{\,\alpha_2-1}\,dz. 
\end{align}
Substituting the Pochhammer integral~\eqref{eq:Pochhammer-integral}, we may conclude that
\begin{align}
\begin{aligned}
       &\int_{c- i \infty}^{c + i \infty} z^{\,\alpha_1-1}(1-z)^{\,\alpha_2-1}\,dz =  -\frac{ \left(1-e^{2 \pi i \alpha_1}\right)\left(1-e^{2 \pi i \alpha_2} \right)}{\left(1-e^{2 \pi i (\alpha_1+\alpha_2)}  \right)} B(\alpha_1,\alpha_2) \\
       & \qquad =  2 i \, \frac{\sin(\pi \alpha_1) \sin(\pi \alpha_2)}{\sin(\pi (\alpha_1+\alpha_2)} \, \frac{\Gamma(\alpha_1) \Gamma(\alpha_2)}{\Gamma(\alpha_1+\alpha_2)} =  2 \pi i \, \frac{\Gamma(1-\alpha_1-\alpha_2)} {\Gamma(1-\alpha_1) \Gamma(1-\alpha_2)} \\
       & \qquad  =  - \frac{2 \pi i} {\alpha_2 \, B(1-\alpha_1,-\alpha_2)},
\end{aligned}
\end{align}
which indeed agrees with eq.~(5.12.9) in \cite{NIST:DLMF}.

\paragraph{Selberg integral}

The Selberg integral
\begin{align}
S_n(\alpha_1,\alpha_2,\beta) 
&=  \int_0^1 \cdots \int_0^1 \, 
\prod_{s=1}^n\,  z_s^{\,\alpha_1-1} \, (1-z_s)^{\,\alpha_2-1} 
\prod_{1 \leq s < t \leq n} |z_s - z_t|^{2\beta} 
\, dz_1 \cdots dz_n,
\end{align}
is a multi-dimensional generalisation of the beta function. It converges when $\Re(\alpha_1)>0$, $\Re(\alpha_2)>0$ and $\Re(\beta) > -\textrm{min}\left( \frac{1}{n}, \frac{\Re(\alpha_1)}{n-1},\frac{\Re(\alpha_2)}{n-1} \right)$. Selberg's integral formula states that 
\begin{align}\label{eq:selberg-integral-formula}
S_n(\alpha_1,\alpha_2,\beta) 
&= \prod_{s=0}^{n-1} 
\frac{\Gamma(\alpha_1 + \beta s)\,\Gamma(\alpha_2 + \beta s)\,\Gamma(1+\beta (s+1))}
{\Gamma(\alpha_1+\alpha_2 + \beta (n+s-1))\,\Gamma(1+\beta)}.
\end{align}
(Note that this is a holomorphic function of all parameters, even though the Selberg integrand has an absolute value.) References and more recent proofs by Aomoto and Anderson can, for instance, be found in \cite[Chapter 8]{Andrews_Askey_Roy_1999}. 

To get a feeling for these kind of integrals, let us consider the example
\begin{align}
S_2(\alpha_1,\alpha_2,\beta) 
&=  \int_0^1 \int_0^1 z_1^{\alpha_1-1} (1-z_1)^{\alpha_2-1} z_2^{\alpha_1-1} (1-z_2)^{\alpha_2-1} (z_2 - z_1)^{2\beta} \, dz_1 dz_2,
\end{align}
where we assume that $\beta$ is a positive integer.
Expand $(z_2 - z_1)^{2 \beta}$ using the binomial series
\begin{align}
(z_2 - z_1)^{2 \beta} &= z_2^{2 \beta} \left( 1- \frac{z_1}{z_2} \right)^{2 \beta} = \sum_{k=0}^\infty \frac{\Gamma(2 \beta+1)}{\Gamma(k+1) \Gamma(2 \beta +1 - k)} (-z_1)^k \, z_2^{2 \beta - k},
\end{align}
and integrate term by term to obtain
\begin{align}
\begin{aligned}
S_2(\alpha_1,\alpha_2,\beta) 
&=  \sum_{k=0}^\infty (-1)^k \frac{\Gamma(2 \beta)}{\Gamma(k+1) \Gamma(2 \beta - k)}  \int_0^1 z_2^{\alpha_1  -1 + 2 \beta - k} (1-z_2)^{\alpha_2-1} dz_2 \\
& \qquad  \times \int_0^1 z_1^{\alpha_1-1 + k} (1-z_1)^{\alpha_2 -1} dz_1.
\end{aligned}
\end{align}
That is, $S_2$ is an infinite sum over the product of two beta functions. Evaluating the beta integrals yields 
\begin{align}
S_2(\alpha_1,\alpha_2,\beta) 
&= \sum_{k=0}^\infty (-1)^k
\frac{\Gamma(2 \beta)  \Gamma(\alpha_1 + 2\beta - k) \Gamma(\alpha_2)^2  \Gamma(\alpha_1 + k) }{\Gamma(k+1) \Gamma(2 \beta - k)  \Gamma(\alpha_1 + \alpha_2 +  2\beta - k) \Gamma(\alpha_1 + \alpha_2 + k)}.
\end{align}

Now, the last expression can be written in terms of the generalised hypergeometric function ${}_3F_2$ as
\begin{align}
\begin{aligned}
S_2(\alpha_1,\alpha_2,\beta) 
&=  \frac{\Gamma(\alpha_1)  \Gamma(\alpha_2)^2 \Gamma(\alpha_1+2\beta)}{\Gamma(\alpha_1+\alpha_2) \Gamma(\alpha_1+\alpha_2+2\beta)} \times \\
& \qquad \times {}_3F_2\Big(-2 \beta, \alpha_1, -\alpha_1-\alpha_2 - 2 \beta+1; -\alpha_1-2\beta+1, \alpha_1+\alpha_2; 1 \Big).
\end{aligned}
\end{align}
Dixon's identity for ${}_3F_2(1)$ then yields the final formula
\begin{align}
S_2(\alpha_1,\alpha_2,\beta) 
= \frac{\Gamma(\alpha_1) \Gamma(\alpha_2) \Gamma(\alpha_1+\beta) \Gamma(\alpha_2+\beta) \Gamma(1+2\beta)}{\Gamma(\alpha_1+\alpha_2 + \beta) \Gamma(\alpha_1+\alpha_2 + 2\beta) \Gamma(1+\beta)}.
\end{align}

\paragraph{Imaginary axis Selberg integral}

To write the Selberg integral as a multi-dimensional integral along the imaginary axis, we generalise the method we used for the beta function. That is, we first reformulate the Selberg integral as a multi-dimensional integral along the Pochhammer contour and then stretch the Pochhammer contour along the imaginary axis. Let us exemplify this for the Selberg integral $S_2$. 

Consider the Selberg-type integral
\begin{align}
   \int_C  z_1^{\alpha_1-1} (1-z_1)^{\alpha_2-1} \int_C z_2^{\alpha_1-1} (1-z_2)^{\alpha_2-1} (z_2 - z_1)^{2\beta} \, dz_2 \, dz_1, 
\end{align}
along two copies of the Pochhammer contour $C$. As before, choose the branch-cuts of the functions $z_s^{\alpha_1-1}$ and $(1-z_s)^{\alpha_2 -1}$ along the intervals $(-\infty,0)$ and $(1,\infty)$, respectively. This divides the double Pochhammer contour into $4 \times 4$ tuples of strands. 

Now, consider $t_1$ fixed in a given strand. Split the branch-cut of the function $(z_2 - z_1)^{2\beta}$ into two branch-cuts that run on either side of the contour and intersect the contour only near the ends of the strands. This shows that the integrals along all 16 strand tuples are related by simple monodromy factors. In fact, we find that they combine into the product
\begin{align}
\begin{aligned}
   & \int_C  z_1^{\alpha_1-1} (1-z_1)^{\alpha_2-1} \int_C z_2^{\alpha_1-1} (1-z_2)^{\alpha_2-1} (z_2 - z_1)^{2\beta} \, dz_2 dz_1 \, =\\
   & \qquad = \left( 1-e^{2 \pi i \alpha_1} \right) \left( 1-e^{2 \pi i \alpha_2} \right)  \left( 1-e^{ 2 \pi i (\alpha_1+\beta)} \right)  \left( 1-e^{ 2 \pi i ( \alpha_2 + \beta)} \right)  \\
   & \qquad \qquad \times  \int_0^1 \int_0^1  z_1^{\alpha_1-1} (1-z_1)^{\alpha_2-1} z_2^{\alpha_1-1} (1-z_2)^{\alpha_2-1} |z_2 - z_1|^{2\beta} \, dz_2 dz_1.
\end{aligned}
\end{align}

When stretching the Pochhammer contours in the imaginary direction and choosing suitable conditions on the coefficients, we may argue as before that the Pochhammer contour reduces to an integral along the imaginary axis. In this example we find that
\begin{align}
\begin{aligned}
   & \int_C  z_1^{\alpha_1-1} (1-z_1)^{\alpha_2-1} \int_C z_2^{\alpha_1-1} (1-z_2)^{\alpha_2-1} (z_2 - z_1)^{2\beta} \, dz_2 dz_1 \\
   & \qquad = \left( 1-e^{2 \pi i (\alpha_1+\alpha_2 + \beta)} \right) \left( 1-e^{2 \pi i (\alpha_1+\alpha_2+2 \beta)} \right)\\
   & \qquad \qquad \times  \int_{c-i \infty}^{c+i \infty} \int_{c-i \infty}^{c+i\infty}  z_1^{\alpha_1-1} (1-z_1)^{\alpha_2-1} z_2^{\alpha_1-1} (1-z_2)^{\alpha_2-1} |z_2 - z_1|^{2\beta} \, dz_2 dz_1, 
\end{aligned}
\end{align}
so that we conclude that
\begin{align}
\begin{aligned}
   & \frac{1}{(2\pi i)^2} \int_{c-i \infty}^{c+i \infty} \int_{c-i \infty}^{c+i \infty}  z_1^{\alpha_1-1} (1-z_1)^{\alpha_2-1} z_2^{\alpha_1-1} (1-z_2)^{\alpha_2-1} |z_2 - z_1|^{2\beta} \, dz_2 dz_1 \\
   & \qquad =  \frac{\Gamma(1-\alpha_1-\alpha_2 - \beta) \,\Gamma(1-\alpha_1 - \alpha_2 - 2\beta) \, \Gamma(1+2\beta)}{\Gamma(1-\alpha_1) \, \Gamma(1-\alpha_2) \, \Gamma(1-\alpha_1-\beta) \, \Gamma(1-\alpha_2-\beta) \, \Gamma(1+\beta)}.
\end{aligned}
\end{align}

This result can be generalised to the equality
\begin{align}
\begin{aligned}\label{eq:imaginary-Selberg-integral-abs}
   & \frac{1}{(2\pi i)^n} \,\int_{c-i \infty}^{c+i \infty} \cdots \int_{c-i \infty}^{c+i \infty}  \, \prod_{s=1}^N \,z_s^{\alpha_1-1} (1-z_s)^{\alpha_2-1} \prod_{1 \le s < t \le N} |z_s - z_t|^{2\beta} \, dz_1 \cdots dz_n \\
   & \qquad = \prod_{s=0}^{n-1}\,  \frac{\Gamma(1-\alpha_1-\alpha_2 - \beta (n+s-1) ) \, \Gamma(1+\beta (s+1))}{\Gamma(1-\alpha_1 -  \beta s) \, \Gamma(1-\alpha_2 -  \beta s) \, \Gamma(1+ \beta)}.
\end{aligned}
\end{align}
which is quoted, for instance, in eq.~(17.5.2) in \cite{alma991023686939703276} and Exercise 14 in \cite[Chapter 8]{Andrews_Askey_Roy_1999}. 

\paragraph{Aomoto's integral formula}

Aomoto's integral formula is an extension of the Selberg formula, which says that 
\cite{doi:10.1137/0518042}
\begin{align}
\begin{aligned}\label{eq:Aomoto's-formula}
& \int_0^1 \cdots \int_0^1 \, \left(
\prod_{i=1}^k \, z_i \right) \,
\prod_{s=1}^n \, z_s^{\alpha_1-1} \, (1-z_s)^{\alpha_2-1} 
\prod_{1 \le s < t \le n} |z_s - z_t|^{2\beta}\, dz_1 \cdots dz_n \\
& \quad = \int_0^1 \cdots \int_0^1 \, \left(
\prod_{i=k+1}^n z^{-1}_k \right) \,
\prod_{s=1}^n \, z_s^{\alpha_1} \, (1-z_s)^{\alpha_2-1} 
\prod_{1 \le s < t \le n} |z_s - z_t|^{2\beta} dz_1 \cdots dz_n \\
&\qquad = S_n(\alpha_1,\alpha_2,\beta) \prod_{s=n-k}^{n-1}  \frac{(\alpha_1 + \beta s)}{(\alpha_1+\alpha_2 + \beta (n+s-1))} \\
& \qquad \quad = S_n(\alpha_1+1
,\alpha_2,\beta) \, \prod_{s=0}^{n-k-1}  \frac{(\alpha_1 + \alpha_2 +  \beta (n+s-1))}{(\alpha_1 + \beta s)}. 
\end{aligned}
\end{align}

Note that the absolute value bars around the Vandermonde determinant prevent the appearance of additional phase factors when permuting the variables $z_s$. The subset $\{ z_1, \ldots, z_k \}$ may therefore be replaced by any subset of $k$ distinct variables $z_s$.  

Furthermore, after taking away the absolute value bars, the identity~\eqref{eq:Aomoto's-formula} still holds as an integral over any twisted homology cycle $\Gamma$ on $\mathbb{C}^n \backslash \{z_s=0,1,z_t\}$  \cite{aomoto2011theory}. This is because it arises as a solution to a differential Gauss-Manin system. In particular, the same identity holds for the imaginary axis integral.

\paragraph{Kadell's integral formula}

Kadell's formula generalises Aomoto's formula to arbitrary symmetric polynomials, through their expansion in Jack polynomials $P^{(1/\beta)}_\lambda(z_1,\ldots,z_n)$ with parameter $1/\beta$ \cite{KADELL199733}:
\begin{align}\label{eq:Kadell-formula}
\begin{aligned}
    & \int_0^1 \cdots \int_0^1 \, P^{(1/\beta)}_\lambda(z)\,
    \prod_{s=1}^n \, z_s^{\alpha_1-1} \, (1-z_s)^{\alpha_2-1}
    \prod_{1 \le s < t \le n} |z_s - z_t|^{2\beta}\, dz_1 \cdots dz_n \\
    & \qquad = S_n(\alpha_1,\alpha_2,\beta)\; P^{(1/\beta)}_\lambda(1^n) \prod_{i=1}^{n} \frac{\big(\alpha_1 + (n-i)\beta\big)_{\lambda_i}}{\big(\alpha_1+\alpha_2 + (2n-i-1)\beta\big)_{\lambda_i}},
\end{aligned}
\end{align}
where $(x)_m = x(x+1)\cdots(x+m-1)$ is the Pochhammer symbol, and
\begin{equation}
    P^{(1/\beta)}_\lambda(1^n) = \prod_{s\in\lambda}\frac{n - l'(s) + a'(s)/\beta}{a(s)/\beta + l(s) + 1},
\end{equation}
with $a(s)$, $l(s)$ the arm and leg lengths of the box $s$ in the Young diagram of $\lambda$, and $a'(s)$, $l'(s)$ its co-arm and co-leg lengths. For $\lambda = (1^k)$, $P^{(1/\beta)}_{(1^k)} = e_k$ and $P^{(1/\beta)}_{(1^k)}(1^n) = \binom nk$, and~\eqref{eq:Kadell-formula} reduces to~\eqref{eq:Aomoto's-formula}. Like Aomoto's formula, Kadell's formula follows from integration by parts, and therefore holds, after removing the absolute value bars, over any twisted cycle on which the integrand produces no boundary terms.

\section{Four-point free-field correlators and conformal blocks}\label{sec:app-4pt}

In this appendix we review the standard argument that a Coulomb-gas integral computes a conformal block \cite{TsuchiyaKanie1986,Felder:1988zp,FeiginFuchs1990}, and adapt it to the FN-type contours of \S\ref{sec:FF4ptfunction}. It shows that the four-point free-field correlator equals, to all orders in $t$, the product of two three-point functions and the Virasoro conformal block, and that the two resolutions $\textrm{FN}^\pm$ of the FN-type network only affect the three-point functions. The argument has three ingredients: the screened vertex operators are intertwiners of the Virasoro algebra, which requires that the screening contours produce no boundary terms; the two screened vertex operators compose as operators between Fock modules, which requires that their contours are separated; and for generic momenta the intermediate Fock module is a Verma module.

\paragraph{Free-field realisation.} Let $\varphi$ be a chiral free boson with $\varphi(z)\varphi(w)\sim-\frac12\log(z-w)$, and $T = -(\partial\varphi)^2 + Q\,\partial^2\varphi$ the stress-energy tensor of central charge $c = 1+6Q^2$. For each $\alpha\in\C$, let $F_\alpha$ be the Fock module generated from the highest-weight state $|\alpha\rangle$ by the negative modes of $\partial\varphi$; it is a module of the Virasoro algebra, with $L_0|\alpha\rangle = \Delta_\alpha|\alpha\rangle$ and $\Delta_\alpha = \alpha(Q-\alpha)$. We use the vertex operators $V_\alpha(z) = {:}e^{2\alpha\varphi(z)}{:}$, which map $F_\beta$ to (a completion of) $F_{\alpha+\beta}$, and the screening current $S(y) = V_b(y)$. Their operator products are
\begin{equation}
    V_\alpha(z)\,V_{\alpha'}(w) = (z-w)^{-2\alpha\alpha'}\,{:}V_\alpha(z)V_{\alpha'}(w){:},
\end{equation}
so that $S(y)V_\alpha(z)\propto(y-z)^{-2b\alpha}$ and $S(y)S(y')\propto(y-y')^{2\beta}$ with $\beta = -b^2$. With $\mu_k = -2b\hbar\alpha_k$ and $\hbar=1$, these are the exponents of the matrix-model integrand~\eqref{eq:MM-4pt-Z_N}. Each $V_\alpha(z)$ is a Virasoro primary field of weight $\Delta_\alpha$,
\begin{equation}\label{eq:app-primary}
    [L_n, V_\alpha(z)] = \big(z^{n+1}\partial_z + (n+1)\Delta_\alpha z^n\big)V_\alpha(z),
\end{equation}
and since $\Delta_b = 1$, the commutator of the screening current with the Virasoro modes is a total derivative,
\begin{equation}\label{eq:app-screening-total-derivative}
    [L_n, S(y)] = \partial_y\big(y^{n+1}S(y)\big).
\end{equation}

\paragraph{Screened vertex operators.} For $N\ge0$ and a contour $\Gamma_z$ attached to the insertion point $z$, we define the screened vertex operator
\begin{equation}\label{eq:app-screened-vertex}
    \mathcal V^{(N)}_\alpha(z) = \int_{\Gamma_z^N} \prod_{i=1}^N dy_i\; V_\alpha(z)\,\prod_{i=1}^N S(y_i),
\end{equation}
with the branches of the pair factors fixed as in \S\ref{sec:flips}. It maps $F_\beta$ to $F_{\alpha+\beta+Nb}$. We consider the two contours of \S\ref{sec:FF4ptfunction}: $\Gamma^{(1)}$, attached to the pair of points $0$ and $t$, and $\Gamma^{(2)}$, attached to $1$ and $\infty$. These contours are open, and end at singular points of the integrand. The natural framework for such integrals is twisted homology \cite{aomoto2011theory}: contours ending at singular points define regularised twisted cycles, on which Stokes' theorem holds without boundary terms. The FN-type contours, along which the integrand decays exponentially as they wind into the punctures, define such cycles directly.

\begin{lemma}\label{lem:app-intertwiner}
    The screened vertex operators $\mathcal V^{(N)}_\alpha(z)$ satisfy~\eqref{eq:app-primary} with the weight $\Delta_\alpha$, as an identity between matrix elements that are meromorphic in the momenta.
\end{lemma}
\begin{proof}
    By~\eqref{eq:app-primary} and~\eqref{eq:app-screening-total-derivative}, the commutator of $L_n$ with the integrand of~\eqref{eq:app-screened-vertex} is the right-hand side of~\eqref{eq:app-primary} applied to the integrand, plus a sum of total derivatives in the $y_i$. The latter integrate to boundary terms at the endpoints of $\Gamma_z$. In a matrix element between a state of $F_\beta$ and a dual state, the integrand behaves near an endpoint $e$ as $(y-e)^{s}$ times a polynomial, with an exponent $s$ that is affine in the momenta, so that the boundary terms vanish on a non-empty open set of momenta; for FN-type contours, this is the convergence condition itself (\cref{subsubsec:Ward-open-contours}). On this open set the identity holds, and since both sides are meromorphic in the momenta, it holds everywhere by analytic continuation.
\end{proof}

\begin{lemma}\label{lem:app-fock-verma}
    If $\alpha$ is not of the form $\alpha_{r,s} = \frac{1-r}2\,b + \frac{1-s}{2b}$ or $Q-\alpha_{r,s}$ with $r,s\in\Z_{>0}$, the vectors $L_{-\lambda}|\alpha\rangle = L_{-\lambda_1}\cdots L_{-\lambda_k}|\alpha\rangle$, for partitions $\lambda$ with $|\lambda| = n$, form a basis of the level-$n$ subspace of $F_\alpha$, and their Gram matrix $G^{(n)}_{\lambda\mu}(\Delta_\alpha)$ is non-degenerate. In particular, $F_\alpha$ is isomorphic to the Verma module of weight $\Delta_\alpha$.
\end{lemma}
\begin{proof}
    Both the level-$n$ subspace of $F_\alpha$ and of the Verma module have dimension $p(n)$, the number of partitions of $n$. The determinant of the map from the Verma module to $F_\alpha$ at level $n$ is, up to a non-zero constant, $\prod_{rs\le n}\big(\alpha-\alpha_{r,s}\big)^{p(n-rs)}$ or the same expression with $\alpha$ replaced by $Q-\alpha$, depending on the conventions, and the Kac determinant of the Gram matrix vanishes only at $\Delta_\alpha = \Delta_{\alpha_{r,s}}$ \cite{Feigin:1982tg,Kac:1979fz}. Both are non-zero under the assumption.
\end{proof}

\paragraph{The correlator.} Let $N_1, N_2 \ge 0$, and let
\begin{equation}
    \alpha = \alpha_0+\alpha_t+N_1 b, \qquad \alpha_0+\alpha_t+\alpha_1+\alpha_\infty+(N_1+N_2)\,b = Q,
\end{equation}
which is the momentum conservation~\eqref{eq:mom-cons-4pt}. By Wick's theorem, the free-field correlator of \S\ref{sec:FF4ptfunction} with $N_1$ screening charges on $\Gamma^{(1)}$ and $N_2$ on $\Gamma^{(2)}$ is the matrix element
\begin{equation}\label{eq:app-Fff-matrix-element}
    \mathcal F^\text{ff}(t) = \big\langle\alpha_\infty^\vee\big|\,\mathcal V^{(N_2)}_{\alpha_1}(1)\,\mathcal V^{(N_1)}_{\alpha_t}(t)\,\big|\alpha_0\big\rangle,
\end{equation}
where $\langle\alpha_\infty^\vee|$ denotes the dual highest-weight vector of $F_{Q-\alpha_\infty}$; the matrix-model integral is related to it by the vertex-operator contractions, $\mathcal F^\text{ff}(t) = t^{-2\alpha_0\alpha_t}(1-t)^{-2\alpha_1\alpha_t}\,Z^{\beta\text{-mat}}(t)$, as in~\cref{eq:FffvsFmat}. Writing the correlator as a product of two operators requires that the screening charges attached to $t$ lie inside those attached to $1$, so that the expansion of their cross factors in $t$ converges. For the FN-type contours, this holds for small $|t|$, since the charges on $\Gamma^{(1)}$ stay within a distance of order $|t|$ from the origin and those on $\Gamma^{(2)}$ outside a distance of order one. It fails for the contours $[0,t]$ and $[0,1]$, on which the two sets of charges are not separated (\cref{remark:MMS-comparison}).

For a partition $\lambda = (\lambda_1\ge\dots\ge\lambda_k)$, let
\begin{equation}
    \gamma_\lambda(\Delta,\Delta_2,\Delta_1) = \prod_{i=1}^k\Big(\Delta + \lambda_i\Delta_2 - \Delta_1 + \sum_{j<i}\lambda_j\Big),
\end{equation}
so that the Virasoro conformal block is
\begin{equation}\label{eq:app-block}
    \mathcal F^\alpha(t) = \sum_{n\ge0}t^n\sum_{|\lambda| = |\mu| = n}\gamma_\lambda(\Delta_\alpha,\Delta_{\alpha_t},\Delta_{\alpha_0})\,\big(G^{(n)}\big)^{-1}_{\lambda\mu}\,\gamma_\mu(\Delta_\alpha,\Delta_{\alpha_1},\Delta_{\alpha_\infty}).
\end{equation}

\begin{proposition}\label{prop:app-4pt}
    For $\alpha$ as in \cref{lem:app-fock-verma}, and to all orders in $t$,
    \begin{equation}\label{eq:app-main}
        \mathcal F^\text{ff}(t) = \mathcal C^{(2)}\,\mathcal C^{(1)}\; t^{\Delta_\alpha - \Delta_{\alpha_0}-\Delta_{\alpha_t}}\;\mathcal F^\alpha(t),
    \end{equation}
    where $\mathcal C^{(1)} = \langle\alpha^\vee|\mathcal V^{(N_1)}_{\alpha_t}(1)|\alpha_0\rangle$ and $\mathcal C^{(2)} = \langle\alpha_\infty^\vee|\mathcal V^{(N_2)}_{\alpha_1}(1)|\alpha\rangle$ are three-point free-field correlators with $N_1$ and $N_2$ screening charges.
\end{proposition}
\begin{proof}
    Since $\mathcal V^{(N_1)}_{\alpha_t}(t)$ maps $F_{\alpha_0}$ to $F_\alpha$, we may insert in~\eqref{eq:app-Fff-matrix-element} the decomposition of $F_\alpha$ into its $L_0$-eigenspaces. By \cref{lem:app-fock-verma}, the level-$n$ subspace has the basis $L_{-\lambda}|\alpha\rangle$, and the projector onto it is
    \begin{equation}
        \Pi_n = \sum_{|\lambda| = |\mu| = n} L_{-\lambda}|\alpha\rangle\,\big(G^{(n)}\big)^{-1}_{\lambda\mu}\,\langle\alpha^\vee|L_{\mu}^\dagger,
    \end{equation}
    where $L_\mu^\dagger = L_{\mu_k}\cdots L_{\mu_1}$ and $\langle\alpha^\vee|L_\mu^\dagger L_{-\lambda}|\alpha\rangle = G^{(n)}_{\mu\lambda}$. Hence
    \begin{equation}
        \mathcal F^\text{ff}(t) = \sum_{n\ge0}\sum_{|\lambda|=|\mu|=n}\big\langle\alpha_\infty^\vee\big|\mathcal V^{(N_2)}_{\alpha_1}(1)L_{-\lambda}\big|\alpha\big\rangle\,\big(G^{(n)}\big)^{-1}_{\lambda\mu}\,\big\langle\alpha^\vee\big|L_\mu^\dagger\,\mathcal V^{(N_1)}_{\alpha_t}(t)\big|\alpha_0\big\rangle.
    \end{equation}
    By \cref{lem:app-intertwiner}, both screened vertex operators satisfy~\eqref{eq:app-primary}. Commuting the modes $L_{-\lambda_i}$ to the left in the first factor, where $\langle\alpha_\infty^\vee|L_{-m} = 0$ for $m>0$, and the modes $L_{\mu_i}$ to the right in the second, where $L_m|\alpha_0\rangle = 0$ for $m>0$, gives
    \begin{align}
        \big\langle\alpha_\infty^\vee\big|\mathcal V^{(N_2)}_{\alpha_1}(1)L_{-\lambda}\big|\alpha\big\rangle &= \gamma_\lambda(\Delta_\alpha,\Delta_{\alpha_1},\Delta_{\alpha_\infty})\;\mathcal C^{(2)},\\
        \big\langle\alpha^\vee\big|L_\mu^\dagger\,\mathcal V^{(N_1)}_{\alpha_t}(t)\big|\alpha_0\big\rangle &= t^{\Delta_\alpha-\Delta_{\alpha_0}-\Delta_{\alpha_t}+|\mu|}\;\gamma_\mu(\Delta_\alpha,\Delta_{\alpha_t},\Delta_{\alpha_0})\;\mathcal C^{(1)},
    \end{align}
    where the power of $t$ follows from~\eqref{eq:app-primary} with $n=0$ and $n=-1$. Inserting these into the sum gives~\eqref{eq:app-main}.
\end{proof}

\paragraph{Consequences.} The three-point correlators $\mathcal C^{(1)}$ and $\mathcal C^{(2)}$ are the three-point matrix models of \S\ref{sec:FF3ptfunction}, multiplied by the corresponding vertex-operator contractions, with the momenta $(\alpha_0,\alpha_t,\alpha^*)$ and $(\alpha,\alpha_1,\alpha_\infty)$. For the FN-type contours $\Gamma^{(1,2)}_{\textrm{FN}^\pm}$, they are the factors $Z^{\beta\text{-mat}}_{\vartheta^\pm_\textrm{FN}}(\hbar;\mu_0,\mu_t,-2b\hbar Q-a)$ and $Z^{\beta\text{-mat}}_{\vartheta^\pm_\textrm{FN}}(\hbar;a,\mu_1,\mu_\infty)$ of \S\ref{sec:FF4ptfunction}. Three consequences follow.
\begin{itemize}
    \item The two resolutions FN$^\pm$ of the FN-type network only change the normalisations $\mathcal C^{(1,2)}$, and not the $t$-dependence. In particular, the ratios $Z^{\beta\text{-mat}}_{\vartheta^\pm_\textrm{FN},n}/Z^{\beta\text{-mat}}_{\vartheta^\pm_\textrm{FN},0}$ agree for all~$n$, which extends the first-order observation of \S\ref{sec:FF4ptfunction} to all orders.
    \item The proposition applies at integer numbers $N_1$, $N_2$ of screening charges, i.e.~for the discrete family of internal momenta $\alpha = \alpha_0+\alpha_t+N_1 b$. By Kadell's formula~\eqref{eq:Kadell-formula}, each normalised coefficient of the $t$-expansion is a rational function of $N_1$ and $N_2$, so that its continuation to non-integer values is unique, and agrees with the conformal block for all $\alpha$. The non-trivial part of the continuation is therefore contained in the three-point functions.
    \item Taking the geometric mean of the two resolutions, and continuing the three-point functions as in \S\ref{sec:FF3ptfunction}, gives~\cref{eq:FmatFN-4pt} to all orders in $t$.
\end{itemize}

\begin{remark}
    By the AGT correspondence, proven for Virasoro conformal blocks in \cite{Alba_2011}, the conformal block $\mathcal F^\alpha(t)$ equals $(1-t)^{-2\alpha_1\alpha_t}$ times the instanton partition function of the $SU(2)$ theory with four flavours, with $\epsilon_1 = b$, $\epsilon_2 = b^{-1}$, Coulomb parameter $\alpha-\frac Q2$ and masses $\alpha_0+\alpha_t-\frac Q2$, $\alpha_t-\alpha_0+\frac Q2$, $\alpha_1+\alpha_\infty-\frac Q2$ and $\alpha_1-\alpha_\infty+\frac Q2$. By~\cref{eq:FmatFN-4pt}, the normalised matrix-model integral is therefore equal to the instanton partition function itself: the factor $(1-t)^{2\alpha_1\alpha_t}$ is the inverse of the $U(1)$ factor of the AGT correspondence.
\end{remark}

\section{The one-loop term from the quantum A-period condition}\label{sec:app-oneloop}

In this appendix, we explain how the one-loop term~\cref{eq:oneloop-local} of the four-point Virasoro block at large momenta can be computed, and how it is checked. The idea is standard in the exact WKB approach to the Nekrasov-Shatashvili limit: the block is determined by the degenerate correlator, whose monodromy around the pants cycle is fixed exactly by the internal momentum. Order by order in $1/L$, this condition determines the derivatives of the block with respect to the positions. At leading order, it is the classical condition that the A-period of $\lambda$ equals the internal momentum, and fixes the accessory parameters; at the next order, it fixes the one-loop term.

\paragraph{The degenerate correlator.} Let $\psi(x) = \langle V_{2,1}(x)\prod_kV_{\alpha_k}(z_k)\rangle$, in the channel with internal momentum $p$ around the pants cycle $A$ separating $z_1,z_2$ from $z_3,z_4$. Its null-vector condition is the BPZ equation. Using the global Ward identities to eliminate the derivatives with respect to the other positions, it takes the form
\begin{align}\label{eq:BPZ-app}
    \Big(\frac1{b^2}\partial_x^2 + A(x)\,\partial_x + B(x) + C(x)\,\partial_{z_3}\Big)\psi(x) = 0,
\end{align}
where $B(x)$ contains the double poles $\Delta_{\alpha_k}(x-z_k)^{-2}$ of the weights, and $C(x)$ is the coefficient of the remaining derivative. Writing $\psi = Z\,\widehat\psi$, with $Z$ the block without the degenerate field, the derivative $\partial_{z_3}$ acts on $Z$ through $\partial_{z_3}\log Z$, the quantity we want to compute.

\paragraph{Large momenta.} At large momenta $p_k = L\hat p_k$, with the masses $bp_k$ fixed, we expand
\begin{align}
    \partial_{z_3}\log Z = L^2u + \kappa + O(L^{-2}),\qquad \partial_x\log\psi = L\,\sigma_{-1} + \sigma_0 + L^{-1}\sigma_1 + \dots
\end{align}
At order $L^2$, \cref{eq:BPZ-app} gives $\sigma_{-1}^2 \propto \lambda_z^2$: the leading term is the spectral curve, with $u$ the accessory parameter of $z_3$, and $C(x) = \partial_u(\lambda_z^2)$ up to normalisation. At the next orders, \cref{eq:BPZ-app} gives $\sigma_0$ and $\sigma_1$ algebraically; $\sigma_1$ depends linearly on the unknown one-loop term~$\kappa$, through the term $\kappa\,C(x)$, divided by $2\lambda_z$.

\paragraph{The quantum A-period condition.} In the channel with internal momentum $p$, the monodromy of $\psi$ around the A-cycle is fixed exactly. In the expansion, this means that $\oint_A L\sigma_{-1}\,dx$ reproduces the internal momentum, which is the classical condition fixing~$u$, and that the corrections vanish, $\oint_A\sigma_1\,dx = 0$, up to terms already fixed by the normalisation. Since $\sigma_1$ is linear in $\kappa$, this condition is solved by a ratio of two A-periods,
\begin{align}\label{eq:kappa-general}
    \kappa = -\frac{\oint_A N(x)\,\frac{dx}{\lambda_x}}{\oint_A C(x)\,\frac{dx}{\lambda_x}},
\end{align}
where $N(x)$ collects the known terms at this order: the background-charge parts of the weights, and the terms built from $\sigma_0$, which involve $h = \partial\log\lambda_x$ and the self-energy of the degenerate field. The denominator is $2\oint_A\partial_u\lambda = 2\,\frac{da}{du}$, with $a$ the A-period of $\lambda$.

\paragraph{The dependence on $b$.} At fixed masses, the terms in $N$ come with the powers $b^{-2}$, $b^0$ and $b^2$, so that $\kappa = K_{-2}b^{-2} + K_0 + K_2b^2$. We find numerically that $K_2 = K_{-2}$, i.e.~that $\kappa$ is linear in $Q^2 = b^2+2+b^{-2}$, so that its $Q^2$-part is $K_{-2}$.\footnote{To $10^{-7}$ in 18 of 22 configurations; in the remaining four, our implementation of the self-energy of the degenerate field along the A-cycle is not reliable.} The $b^{-2}$ terms are those of the kinetic term $\frac1{b^2}\partial_x^2$, acting on $\sigma_0$, and the background-charge parts $\frac{Q^2}4$ of the weights. With $\sigma_0$ expressed through $h$, they combine into
\begin{align}\label{eq:kappa-Q2}
    \partial_{z_3}\log Z\big|_{Q^2} = -\frac{\oint_A\big(\frac14\beta-\frac12\{w,z\}\big)\,\frac{dz}{\lambda_z}}{2\oint_A\partial_u\lambda},
\end{align}
where $\beta$ is the quadratic differential with the double poles $(z-z_k)^{-2}$, i.e.~the background-charge parts of the weights divided by $\frac{Q^2}4$, and $\{w,z\} = \partial h - \frac12h^2$ is the Schwarzian of the flat coordinate $w$, with $\partial_zw = \lambda_z$. \Cref{eq:kappa-Q2} agrees with the full one-loop computation, i.e.~with a direct numerical solution of the A-period condition, to $10^{-4}$ or better.

The integrand of~\cref{eq:kappa-Q2} has a simple structure. At a puncture, $\{w,z\}\simeq\frac12(z-z_k)^{-2}$, so that the double poles of $\frac14\beta$ and $\frac12\{w,z\}$ cancel. At a branch-point, $\{w,z\}\simeq-\frac58(z-b_r)^{-2}$, which does not cancel. The integrand thus only has poles at the branch-points: the $Q^2$ part of the one-loop term has its sources there. Note that $\frac{Q^2}2\{w,z\}$ is the contribution of the classical even part to the stress-energy tensor of the common frame,~\cref{eq:common-frame-schwarzian}, so that the cancellation at the punctures is the statement that the flat coordinate carries the background-charge part of the weights there.

\paragraph{Closed form.} Evaluating~\cref{eq:kappa-Q2}, and the corresponding expression for the $Q^0$ part, numerically for many configurations, we fit the results to a combination of $\log\frac{da}{du}$, $\log A_r$ and $\log\mathrm{lead}$, and find the rational coefficients of~\cref{eq:oneloop-local}.\footnote{The $Q^2$ part holds to $10^{-10}$ over 22 configurations, and the $Q^0$ part to $10^{-7}$ over 18.} This is a numerical identification, not a derivation. Using $P(z_k) = m_k^2\prod_{l\neq k}(z_k-z_l)^2$ for $P = \phi_2\prod_k(z-z_k)^2$, the result can equivalently be written as
\begin{align}
    -\frac12\log\frac{da}{du}+\frac{b^2+b^{-2}}{24}\log\operatorname{disc}(P) - \frac{b^2+b^{-2}}3\log\prod_{k<l}(z_k-z_l) + \text{const},
\end{align}
which is the form of the genus-one free energies of the Seiberg-Witten curve, $F^{(0,1)} = -\frac12\log\frac{da}{du}-\frac1{12}\log\Delta$ and $F^{(1,0)} = \frac1{24}\log\Delta$, multiplying $1$ and $Q^2$, up to frame factors. This is as expected from the AGT correspondence, by which the large-momentum expansion of the Virasoro block is the genus expansion of the Nekrasov partition function.

\paragraph{An independent check on the one-punctured torus.} To check the closed form independently of the A-period condition, we consider the one-punctured torus, with spectral curve $\lambda^2 = m^2\wp(x)+u$, where the Virasoro block can be computed from the instanton partition function of the $\mathcal N=2^*$ theory. We fix the dictionary between $(a,m)$ and the curve by the classical term, and extract the order-$L^0$ term of the logarithm of the block by fitting in $L$. We find
\begin{align}
    \log F\big|_{L^0} = -\frac12\log\frac{da}{du} + \frac{b^2+b^{-2}}{24}\log\prod_{i=1}^3\big(u+m^2e_i(\tau)\big) - \log\eta(\tau) + \text{const},
\end{align}
where $e_i(\tau)$ are the half-period values of $\wp$. The product is again $\prod_rA_r^2$, up to a constant, i.e.~the discriminant of the curve, and the frame term is now $-\log\eta(\tau)$.\footnote{For five values of $(\tau,a,m)$, to $10^{-3}$ for the $Q^2$ part and $10^{-5}$ for the $Q^0$ part, limited by the extrapolation in $L$; the torus analogue of~\cref{eq:kappa-Q2} alone agrees with the $Q^2$ part to $10^{-7}$ over 15 configurations. We hold $p$ fixed, i.e.~we use the mass $Lm_0+\frac Q2$ in the instanton partition function, and remove from it the factor $\prod_n(1-q^n)^{2\Delta_\text{ext}-1}$.}

\paragraph{Conflict of interest}
The authors declare that there are no conflicts of interest regarding the publication of this manuscript.

\paragraph{Data availability statement}
Data supporting the findings of this study consist of computational derivations performed in Wolfram Mathematica and Python. The corresponding notebooks and scripts are available from the authors upon request. 

\paragraph{Gen AI statement}
During the preparation of version 2 of this paper, the authors used Claude Opus 5.5 for brainstorming, drafting, checking analytic computations, and performing numerical computations. After using this tool, the authors reviewed and edited all content as needed and assume full responsibility for the final publication.

\bibliographystyle{ieeetr}
\bibliography{ref.bib}

\end{document}